\documentclass[11pt, a4paper]{article}
\usepackage{amsmath, bm, amssymb, mathrsfs}
\usepackage{amsthm}
\usepackage{dsfont}
\usepackage{cite}
\usepackage{braket}
\usepackage{bigints}
\usepackage{empheq}
\usepackage{slashed}
\usepackage{graphicx}
\usepackage{enumitem}
\usepackage{xcolor}
\definecolor{internationalorange}{rgb}{1.0, 0.31, 0.0}
\usepackage{extarrows}
\usepackage{setspace}
\usepackage{longtable, array, booktabs, pdflscape}
\usepackage{placeins}
\usepackage{needspace}

\usepackage[top=25mm, bottom=25mm, left=25mm, right=25mm]{geometry}
\usepackage{titlesec}
\titlespacing*{\section}{0pt}{1ex}{-0.1ex}
\titlespacing*{\subsection}{0pt}{1ex}{-0.1ex}
\titlespacing*{\subsubsection}{0pt}{0ex}{-0.2ex}

\usepackage[colorlinks=true, linkcolor=blue, urlcolor=blue, citecolor=blue]{hyperref}

\numberwithin{equation}{section}
\allowdisplaybreaks

\newtheorem{theorem}{Theorem}[section]
\newtheorem{lemma}[theorem]{Lemma}

\theoremstyle{definition}

\theoremstyle{remark}

\theoremstyle{plain}

\newcommand{\Sym}{\operatorname{Sym}}
\newcommand{\bT}{\mathbf{T}}
\newcommand{\bD}{\mathbf{D}}
\newcommand{\bQ}{\mathbf{Q}}
\newcommand{\bC}{\mathbf{C}}
\newcommand{\bF}{\mathbf{F}}
\newcommand{\bJ}{\mathbf{J}}

\newcommand{\bW}{\mathbf{W}}

\newcommand{\red}{{\rm red}}
\newcommand{\bQsym}{\bQ^{\rm sym}}
\providecommand{\llbracket}{[\![}
\providecommand{\rrbracket}{]\!]}
\newcommand\newcdot{\!\cdot\!}

\providecommand{\paperref}[2]{#2}
\providecommand{\paperIeq}[2]{(#2)}

\begin{document}
\thispagestyle{empty}

\vskip 30pt
\begin{center}
{\LARGE\sffamily\bfseries Multiple Soft-Gluon Emission in QCD: Colorful Identities and Non-Abelian Color Reductions\par}
\vskip 30pt

{\large\sc Aiwen Liu$^{\,\omega,\beta}$, Zhengwen Liu$^{\,\omega,\beta}$ and Jia Zhang$^{\,\omega}$}
\\
\vskip 10pt
{\it $^\omega$School of Physics and Shing-Tung Yau Center, Southeast University, Nanjing 210096, China}\\
{\it $^\beta$Chien-Shiung Wu College, Southeast University, Nanjing 211102, China}
\end{center}

\vskip 12mm
\begin{quote}
Interference between soft-gluon emissions in QCD is sensitive to the order in which color charges act on each hard parton. The independent sums over emitters in the soft current and its conjugate allow several charges to act on the same parton. Their commutators generate contact terms that, for some assignments of the hard labels, account for the entire contribution of a color graph. We derive a master identity for products of symmetrized groups of color charges. At leading power, it organizes these commutators in the squared tree-level current for any number of soft gluons. We determine all contact terms in the $9$ classes of three-gluon color graphs and the $37$ classes at four gluons. The resulting identities reduce products of up to eight charges in arbitrary representations without imposing color conservation. For real chain coefficients and a real symmetric polarization sum, only even numbers of charges survive in the fully symmetrized expansion of the complete square at any multiplicity. If each gluon's polarization sum is also independent of the hard labels, dipoles, quadrupoles and their symmetrized products suffice through three gluons. At four gluons, a primitive quartic operator can also contribute, while pairs of tripoles cancel in the complete square. For three or more colors, the quadrupole admits no representation-independent expression as a commutative polynomial in dipoles and quadratic Casimirs. For four or more colors, the primitive quartic operator on four distinct lines is independent of quadrupoles and dipole anticommutators at charge degree four.

\vskip 15mm
\noindent{\sc\today}
\end{quote}

\newpage
\tableofcontents
\newpage

\section{Introduction}\label{sec-B1}

Soft-gluon radiation probes the color correlations among hard partons through interference between emissions from different lines. At leading power in the soft momenta, the tree-level amplitude for emitting $m$ soft gluons factorizes into a soft current acting on the hard amplitude~\cite{Bassetto:1983mvz,Catani:1999ss,Catani:2019nqv}. Squaring the current and summing over the polarizations and colors of the soft gluons gives $|\bJ_m|^2$, an operator on the hard color space~\cite{Catani:1996jh,Catani:1996vz}. This operator is a sum of products of hard-parton color charges $\bT_i^a$, contracted with invariant adjoint tensors and weighted by functions of the momenta.

At next-to-next-to-next-to-leading order (N$^3$LO), the triple-real contributions to soft functions involve integrals of the squared currents for three soft partons~\cite{Caola:2022ayt,Anastasiou:2013srw,Anastasiou:2014vaa,Li:2014afw,Zhu:2014fma,Li:2016ctv,Moult:2018jzp,Liu:2020wmp,Baranowski:2022khd,Moult:2022xzt,Duhr:2022cob,Baranowski:2024vxg,Baranowski:2024ysi,Abreu:2026oxj,Buonocore:2026tsu}. Four soft partons first contribute at N$^4$LO~\cite{Chen:2024hvp,Banik:2026zsf}. The squared current is known for two~\cite{Catani:1999ss,Czakon:2011ve} and three soft gluons~\cite{Catani:2019nqv}.

The difficulty in reducing $|\bJ_m|^2$ is that the hard labels in the current and its conjugate are summed independently. A product can contain up to $2m$ charges, several of which may act on the same parton. Reordering these charges generates commutators, each of which replaces two charges by one multiplied by a structure constant. The resulting {\it contact terms} carry Kronecker deltas that enforce equality of the corresponding hard labels. We determine all contact terms needed to reduce the three- and four-gluon squares on the full hard color space for arbitrary representations. Our results extend the reductions for products of up to four charges~\cite{Somogyi:2005xz,Czakon:2011ve,Almelid:2015jia,Catani:2019nqv,Becher:2023mtx}.

\begin{figure}[t]
\centering
\includegraphics[trim=1pt 1pt 1pt 1pt]{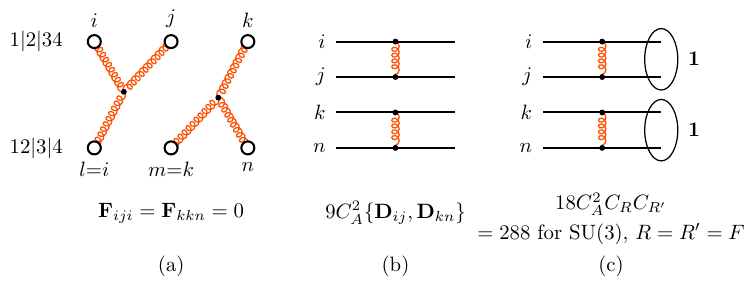}
\caption{Panel (a) shows the six-charge pairing~\eqref{B1-six-charge-pairing} of $1|2|34$ with $12|3|4$ for hard labels $(i,j,k,i,k,n)$. Circles denote hard partons and dots denote structure constants. Panels (b) and (c) show the surviving contact term~\eqref{B1-six-charge-contact} and its expectation value~\eqref{B1-288} in a product of two singlets.}
\label{B1-fig-288}
\end{figure}

A contact term can account for an entire interference contribution at fixed hard labels. To see how this happens, consider two terms in the four-gluon current. Contracting the soft color indices of one term with those of the conjugate of the other gives a color factor that we call a {\it pairing}. In the first term, $1|2|34$, gluons~$1$ and~$2$ are emitted singly from the hard lines~$i$ and~$j$, and gluons~$3$ and~$4$ form a block that is attached through one structure constant to the line~$k$. In the second term, $12|3|4$, gluons~$1$ and~$2$ form the block, attached to the line~$l$, and gluons~$3$ and~$4$ are emitted singly from the lines~$m$ and~$n$. After symmetrizing the charges in each term, we combine the pairing with its conjugate to obtain the anticommutator
\begin{align}
\mathbf{O}_{ijk;lmn}
 =f^{cdc_1}f^{abc_2}
 \Big\{\{\mathbf{T}_i^a,\mathbf{T}_j^b,\mathbf{T}_k^{c_1}\},
       \{\mathbf{T}_l^{c_2},\mathbf{T}_m^c,\mathbf{T}_n^d\}\Big\},
\label{B1-six-charge-pairing}
\end{align}
where the braces denote the unnormalized symmetric products~\eqref{def-symmetrization}. The six hard labels are summed independently over the hard partons. When they are pairwise distinct, all charges commute and the operator is $(3!)^2$ times the anticommutator of the two tripoles~\eqref{eq-tripole-dipoles}, each formed by contracting a structure constant with its three charges,
\begin{align}
\mathbf{O}_{ijk;lmn}=36\{\mathbf{F}_{ijl},\mathbf{F}_{kmn}\}
\qquad (i,j,k,l,m,n\ \text{pairwise distinct}).
\label{B1-six-charge-distinct}
\end{align}
Now set $l=i$ and $m=k$ in the original product~\eqref{B1-six-charge-pairing}, keeping $i,j,k,n$ pairwise distinct. Both tripoles vanish, $\mathbf{F}_{iji}=\mathbf{F}_{kkn}=0$, but the commutators on lines $i$ and $k$ leave a four-charge contact term. The reduction in \S\,\ref{B4-reading} gives
\begin{align}
\mathbf{O}_{ijk;ikn}=9C_A^2\{\mathbf{D}_{ij},\mathbf{D}_{kn}\}
\qquad (i,j,k,n\ \text{pairwise distinct}).
\label{B1-six-charge-contact}
\end{align}
Equation~\eqref{B1-six-charge-contact} holds for arbitrary representations. To evaluate the contact term in a simple example, take $i,j$ in conjugate representations $R,\bar R$ and $k,n$ in $R',\bar R'$. In the product of normalized singlets $|(ij)_{\mathbf 1}(kn)_{\mathbf 1}\rangle$, each pair has zero total color charge. The dipoles $\mathbf{D}_{ij}$ and $\mathbf{D}_{kn}$ therefore have eigenvalues $-C_R$ and $-C_{R'}$, respectively. The contact term has expectation value
\begin{align}
\langle(ij)_{\mathbf 1}(kn)_{\mathbf 1}|\,\mathbf{O}_{ijk;ikn}\,|(ij)_{\mathbf 1}(kn)_{\mathbf 1}\rangle
=18\,C_A^2\,C_R\,C_{R'},
\label{B1-288}
\end{align}
which for two quark--antiquark pairs of $\mathrm{SU}(3)$, with $C_A=3$ and $C_R=C_{R'}=C_F=\tfrac43$, equals $18C_A^2C_F^2=288$. Figure~\ref{B1-fig-288} shows the three steps.

Substituting the coincident labels directly into~\eqref{B1-six-charge-distinct} would give zero. The commutators on the two shared lines account for the entire result. The reduction in~\eqref{B1-six-charge-contact} holds on the full hard color space. Only the evaluation of the matrix element in~\eqref{B1-288} uses the singlet state.

More generally, for pairwise distinct hard labels the reductions in table~\ref{tab-quartic-status} follow from standard color identities by relabeling or a change of basis. When labels coincide, the order of the charges determines which additional terms survive. We compute their coefficients before choosing a basis for the hard color space~\cite{Keppeler:2012ih,Du:2015apa,Sjodahl:2018cca,Alcock-Zeilinger:2022hrk,Keppeler:2023msu,Bolinder:2025gbj,Chargeishvili:2026qke}.

The dipoles, tripoles and quadrupoles that enter this reduction also organize the infrared singularities of multi-leg amplitudes. The soft anomalous dimension of massless partons is a sum over color dipoles through two loops, contains correlations of three and four hard partons starting at three loops, and is constrained at four loops~\cite{Catani:1998bh,Aybat:2006mz,Becher:2009cu,Gardi:2009qi,Becher:2009qa-doi,Dixon:2009ur,Almelid:2015jia,Almelid:2017qju,Becher:2019avh,Falcioni:2021buo,Agarwal:2021ais,Duhr:2025cye,Gardi:2026zxs}. With at least two massive hard partons, tripole correlations can enter at two loops~\cite{Mitov:2009sv,Ferroglia:2009ep,Ferroglia:2009ii,Gardi:2013saa,Falcioni:2014pka,Henn:2023pqn,Gardi:2025ule}. They also occur in two-loop soft functions for heavy-quark production~\cite{Liu:2025ldi}. For one massive and any number of massless partons, the full soft anomalous dimension is known through three loops~\cite{Liu:2022elt,Gardi:2025lws}.

In virtual corrections the exponentiated color factors of webs are fully connected by the non-abelian exponentiation theorem~\cite{Gatheral:1983cz,Frenkel:1984pz,Gardi:2010rn,Mitov:2010rp,Gardi:2011wa,Gardi:2011yz,Dukes:2013wa,Gardi:2013ita,Dukes:2013gea,Vladimirov:2015fea,Agarwal:2020nyc,Agarwal:2021him,Gardi:2021gzz,Agarwal:2022wyk,Agarwal:2022xec,Mishra:2023acr,Agarwal:2023yos,Agarwal:2024srg,Danish:2025xyy}. Section~\ref{B3-connected} compares them with the connected correlations of the squared current. Quartic Casimir invariants first enter QCD anomalous dimensions at four loops, where they break the naive Casimir scaling of the cusp anomalous dimension~\cite{Moch:2017uml,Moch:2018wjh,Lee:2019zop,Henn:2019rmi,Becher:2019avh,Henn:2019swt,vonManteuffel:2020vjv,Duhr:2022yyp,Moult:2022xzt}. In the squared current for four soft gluons, a quartic invariant tensor of the adjoint representation already appears at tree level, contracted with four hard-parton color charges.

To organize the real-emission contributions, we first separate products of charges according to which hard partons they act on. Our master identity (theorem~\ref{B3-master-theorem}) applies to any number of soft gluons and follows by averaging Solomon's decomposition~\cite{Solomon:1968,Reutenauer:1993} over the orderings within each symmetrized group of charges. In the resulting sum over partitions, each block of two or more charges meets at least two groups and contributes a sum of nested commutators with fixed rational weights. Only blocks whose charges act on a single parton contribute. Each nested commutator then reduces to one charge times structure constants. The product of the block factors is fully symmetrized.

Combining the reversal parity of the color factors (lemma~\ref{lem-reversal}) with the phases of the chains gives the even-charge rule~\eqref{parity} at arbitrary multiplicity. For real chain coefficients and a real symmetric polarization sum, terms with an odd number of charges cancel when we combine each pairing with its conjugate (theorem~\ref{B3-parity}). The rule applies both to $-g^{\mu\nu}$ for the reduced current and to real symmetric physical projectors. It does not extend to soft quark--antiquark emission, where the symmetric tensor $d^{abc}$ can couple to three charges~\cite{DelDuca:2022noh,Catani:2022hkb,Chen:2024hvp,Cieri:2026sbo}.

For three and four gluons we can go further and determine the coefficients of the surviving operators. The $27$ color identities in \S\,\ref{sec-B4} and the master identity have a common origin in the Poincar\'e--Birkhoff--Witt decomposition (\S\,\ref{app-pwb}). The two Czakon identities and six triple identities suffice through three gluons. At four gluons we give fifteen quartic identities, one for each unordered pair of the five color factors of the current, and four further identities for other relative permutations of the soft indices. The master identity reproduces the Czakon and triple identities (\S\,\ref{sec-identities}) and supplies the block decomposition used to derive the higher-charge identities in appendix~\ref{app-quartic-D7}.

For products of up to eight charges we give the contact terms for every pattern of coincident labels. For six to eight charges the highest charge layers admit compact operator expressions valid for all label assignments (tables~\ref{tab-quartic-D7-cores} and~\ref{tab-quartic-D7-f3T4-pairs}). We tabulate the remaining contact terms by grouping coincidence patterns related by relabeling symmetries of the pairing (table~\ref{tab-quartic-D8-summary}).

To see why these identities suffice, we classify the pairings by their color graphs. The $36$ ordered pairs for three gluons fall into $9$ classes, and the $576$ for four gluons into $37$ (tables~\ref{tab-three-networks} and~\ref{tab-quartic-networks}). Of the latter, $13$ match the quartic identities directly, $18$ reduce by bubble and triangle contractions to lower-order identities or to $C_A^3\mathbf{D}_{ij}$, and $4$ require the additional permutations. The remaining two graphs, obtained by cutting an edge or removing a vertex of $K_{3,3}$, vanish by antisymmetry of the structure constants (lemma~\ref{lem-k33}).

Some identities reduce a sum of pairings related by {\it endpoint exchanges}, in which two charges carrying a common adjoint index, one in each term, exchange their hard labels. Within the hard-label sums we may average over such exchanges if they preserve the kinematic weight. This condition holds for all exchanges needed here when the chain coefficients are real and the polarization sum factorizes into real symmetric tensors independent of the hard labels, one per gluon (\S\,\ref{sec-physical-endpoint-closures}).

Under these conditions we sum over hard labels and combine conjugate terms to reduce the three-gluon pairings to dipoles $\mathbf{D}_{ij}$, ordered quadrupoles $\mathbf{Q}_{iklm}$~\cite{Catani:2019nqv} and the symmetrized products $\{\mathbf{D},\mathbf{D}\}$ and $\{\mathbf{D},\mathbf{D},\mathbf{D}\}$. At four gluons the additional structures are $\{\mathbf{D},\mathbf{D},\mathbf{D},\mathbf{D}\}$, $\{\mathbf{Q},\mathbf{D}\}$, pairs of tripoles $\{\mathbf{F},\mathbf{F}\}$ and the primitive quartic operator $\widehat{d}_A^{abcd}\{\mathbf{T}_i^a,\mathbf{T}_j^b,\mathbf{T}_k^c,\mathbf{T}_l^d\}$. Here $\widehat{d}_A$ is the traceless part of the symmetrized trace of four adjoint generators. The coefficients are rational linear combinations of $1$ and $1/(N_A+2)$ multiplied by powers of $C_A$ (theorem~\ref{B5-prop-closure}). The tripole pairs cancel between two classes once the kinematic weights are included (\S\,\ref{w1-sec-match}).

Coincident labels also affect whether the quadrupole can be reduced to dipoles. For $N_c\geq3$ a quadrupole with distinct labels within each ordered pair admits no universal expression as a commutative polynomial in dipoles and Casimirs (\S\,\ref{sec-quadrupole-irreducible}). For $\mathbf{Q}_{ikim}$ with $i,k,m$ distinct, this follows from the Gram determinant~\eqref{eq-quadrupole-irreducible-gram}. If the two ordered pairs share one or both labels, even a noncommutative polynomial cannot give a universal identity. With one shared label the quadrupole distinguishes the two singlets of three adjoint partons, and with two it distinguishes the symmetric and antisymmetric adjoint channels of two adjoint partons. In each case, every polynomial in dipoles and Casimirs acts as a single scalar on the two channels (\S\,\ref{sec-coincident-quadrupoles}). For $\mathrm{SU}(3)$, $\mathbf{Q}_{ikik}$ takes the values $0$ and $9$ on the eigenspace $\mathbf{D}_{ik}=-\tfrac32$ of two adjoint partons.

For $N_c\geq4$ the primitive quartic operator on four distinct lines is independent of quadrupoles and dipole anticommutators at charge degree four (\S\,\ref{B6-primitive} and appendix~\ref{app-primitive-tensor}). These independence statements concern identities valid in every representation. Further reductions are possible in fixed representations. On tensor products of fundamental and antifundamental representations the dipoles generate all color-invariant operators (\S\,\ref{app-integrated-fixed-representation-duality}).

We give the color reductions for $\mathrm{SU}(N_c)$, although the master identity holds in any associative algebra over a field of characteristic zero. Section~\ref{app-literature-diagrams} specifies which Lie algebras admit the same reductions, and \S\,\ref{app-math-context} relates the color operators to the terminology of the mathematical literature.

This is the second of three companion papers on multiple soft-gluon emission at tree level, summarized in the Letter~\cite{SoftGluons:L}. We use the single-line Poincar\'e--Birkhoff--Witt decomposition, the current with its real chain coefficients and the strong Ward identity from appendix~\paperref{app-A-pbw}{A}, section~\paperref{sec-A3}{3} and theorem~\paperref{w1-thm-ward}{6.1} in~\cite{SoftGluons:I}. Sections~\paperref{sec-C4}{6} and~\paperref{sec-C5}{7} in~\cite{SoftGluons:III} combine the color operators with the kinematic weights to obtain the three- and four-gluon squares and their connected correlations for any number of hard partons.

Section~\ref{sec-B2} introduces the color operators. We derive the master identity in \S\,\ref{sec-B3}, give the individual color identities in \S\,\ref{sec-B4} and use them to reduce the pairings in \S\,\ref{sec-B5}, returning to the example in~\eqref{B1-six-charge-pairing}. Sections~\ref{sec-B6} and~\ref{sec-B7} establish the independence results and their range of validity. Appendices~\ref{app-czakon-triple-proofs}--\ref{app-quartic-proofs} give the longer proofs, and appendix~\ref{app-adjoint-partons} treats the adjoint channels and their mixing by a cubic invariant.

\section{Color operators and conventions}\label{sec-B2}

\label{sec-color-algebra}
Summing over the emitted gluon colors leaves an operator on the tensor product of the $n$ hard-parton color spaces. Its reduction depends on which charges act on the same factor. On factor $i$, the Hermitian generators $\mathbf{T}_i^a$ of $\mathfrak{su}(N_c)$, with $a=1,\ldots,N_c^2-1$, act in the representation of parton $i$ and obey
\begin{equation}
[\mathbf{T}_i^a,\mathbf{T}_j^b]
 =i\delta_{ij}f^{abc}\mathbf{T}_i^c.
\label{def-color-algebra}
\end{equation}
The factor $\delta_{ij}$ ensures that charges on different partons commute. The real structure constants $f^{abc}$ are fully antisymmetric and satisfy the Jacobi identity,
\begin{equation}
f^{abx}f^{xcd}+f^{bcx}f^{xad}+f^{cax}f^{xbd}=0.
\label{eq-jacobi-id}
\end{equation}
We treat all hard partons as outgoing and describe incoming partons by crossing. An outgoing quark carries the generators $t^a$ of the fundamental representation and an outgoing antiquark carries $-(t^a)^{\mathsf{T}}$. The $t^a$ are traceless, Hermitian and normalized by $\operatorname{Tr}_F(t^at^b)=\tfrac12\delta^{ab}$, so that the adjoint quadratic Casimir is $C_A=N_c$. The adjoint representation has dimension $N_A=N_c^2-1$ and generators $(F_A^a)_{bc}=-if^{abc}$. The symmetric rank-three invariant tensor is $d^{abc}=2\operatorname{Tr}_F(\{t^a,t^b\}t^c)$. We use ordinary traces, $\operatorname{Tr}_R\mathbf{1}=N_R=\dim R$, and display any division by $N_R$ explicitly. The basic contractions of structure constants, the bubble and the triangle, are
\begin{align}
f^{acd}f^{bcd}&=C_A\delta^{ab},
 \label{eq-f-contraction-2}\\*
f^{axy}f^{byz}f^{czx}&=\frac{C_A}{2}f^{abc}.
 \label{eq-f-contraction-3}
\end{align}
On a color-singlet hard state $|\mathcal{M}\rangle$, color conservation gives $\sum_i\mathbf{T}_i^a|\mathcal{M}\rangle=0$ (see equations~(6)--(11) in~\cite{Catani:2000pi} for the outgoing convention and the single-gluon Ward identity). We retain the total charge in identities on the full color space.

\paragraph{Notation.} Repeated adjoint indices $a,b,c,\ldots$ are summed. We write hard-label sums explicitly and allow coincident labels unless stated otherwise. The letter $m$ in a string such as $iklm$ labels a hard parton, whereas the subscript in $|\bJ_m|^2$ counts soft gluons. Positions with equal hard labels form a block of the {\it coincidence pattern}. Each commutator in~\eqref{def-color-algebra} replaces two charges by one and supplies a Kronecker delta identifying their labels. The resulting {\it contact terms} contribute only on patterns selected by these deltas.

We denote the normalized symmetric product by $\operatorname{Sym}$ and the unnormalized product by braces,
\begin{align}
\operatorname{Sym}(A_1,\ldots,A_k)
 &=\frac{1}{k!}\sum_{\sigma\in\mathfrak{S}_k}A_{\sigma(1)}\cdots A_{\sigma(k)},
\label{eq-pbw-sym}\\*
\{A_1,\ldots,A_k\}
 &=k!\,\operatorname{Sym}(A_1,\ldots,A_k),
\qquad \{A,B\}=AB+BA,
\label{def-symmetrization}
\end{align}
where $\mathfrak{S}_k$ permutes the $k$ positions and $\mathfrak{S}_A$ permutes the elements of a set $A$. Repeated arguments count once per position. The notation $+(i\leftrightarrow j)$ adds the image of the entire preceding expression on the same side of the equation, without averaging. A minus sign, as in $-(i\leftrightarrow l)$, subtracts the image. Successive exchanges act from left to right, while exchanges separated by a comma act simultaneously. In the final color operators an odd total number of structure constants carries an overall factor $i$.

\paragraph{Color correlations.} The dipole operator is
\begin{align}
\mathbf{D}_{ij}=\mathbf{T}_i^a\mathbf{T}_j^a,
\qquad \mathbf{D}_{ij}=\mathbf{D}_{ji}.
\label{def-dipole}
\end{align}
The coincident dipole defines the quadratic Casimir on parton $i$:
\begin{align}
C_i\equiv\mathbf{D}_{ii}=\mathbf{T}_i^a\mathbf{T}_i^a,
\qquad [C_i,\mathbf{T}_j^b]=0.
\label{def-casimir}
\end{align}
The Casimir $C_i$ therefore acts on an irreducible representation as a scalar, $C_i=C_A$ for a gluon and $C_i=C_F=(N_c^2-1)/(2N_c)$ for a quark or antiquark, with the identity operator understood.

The tripole is the Hermitian operator
\begin{align}
\mathbf{F}_{ijk}
\equiv f^{abc}\operatorname{Sym}(\mathbf{T}_i^a,\mathbf{T}_j^b,\mathbf{T}_k^c)
=\frac{1}{6} f^{abc}
\{\mathbf{T}_i^a,\mathbf{T}_j^b,\mathbf{T}_k^c\}
=i[\mathbf{D}_{ij},\mathbf{D}_{jk}].
\label{eq-tripole-dipoles}
\end{align}
The factor $1/6$ follows from~\eqref{def-symmetrization}. For distinct labels the commutator on line $j$ gives the last equality (equation~(4.47) in~\cite{Aybat:2006mz}). If two labels coincide, the symmetric product on the left contracts to zero against $f^{abc}$. On the right the dipoles are then equal or one is a Casimir, so their commutator also vanishes. The tripole is therefore totally antisymmetric in its labels. With our phase convention a single tripole enters the color identities as $i\mathbf{F}_{ijk}$, while a pair of tripoles carries no overall $i$.

At coincident labels the unsymmetrized product $f^{abc}\mathbf{T}_i^a\mathbf{T}_j^b\mathbf{T}_k^c$ differs from the tripole by contact terms, $if^{abc}\mathbf{T}_i^a\mathbf{T}_j^b\mathbf{T}_i^c=\tfrac{C_A}{2}(1-2\delta_{ij})\mathbf{D}_{ij}$ and $if^{abc}\mathbf{T}_i^a\mathbf{T}_j^b\mathbf{T}_j^c=-\tfrac{C_A}{2}\mathbf{D}_{ij}$, whereas $\mathbf{F}_{iji}=\mathbf{F}_{ijj}=0$. The sum of the two contact formulas, $if^{abc}\mathbf{T}_i^a\mathbf{T}_j^b(\mathbf{T}_i^c+\mathbf{T}_j^c)=-\delta_{ij}C_A\,C_i$, is~(150) in~\cite{Catani:2011st}; it holds in every representation.

For pairwise distinct partons, the dipoles obey
\begin{align}
[\mathbf{D}_{ij},\mathbf{D}_{kl}]=0\quad(i,j,k,l\ \text{distinct}),
\qquad
[\mathbf{D}_{ij},\mathbf{D}_{ik}+\mathbf{D}_{jk}]=0\quad(i,j,k\ \text{distinct}).
\label{eq-dipole-braid}
\end{align}
For arbitrary labels, two dipoles commute when their label pairs are disjoint or equal, or when one of them is a Casimir. Two dipoles that each have distinct labels and share exactly one parton generally do not commute. For distinct $i,j,l$, a single charge commutator gives $[\mathbf{D}_{ij},\mathbf{D}_{il}]=i\mathbf{F}_{ijl}$. The antisymmetry of the tripole then yields the second relation in~\eqref{eq-dipole-braid}, which also holds for arbitrary coincidences of $i,j,k$. Relations~\eqref{eq-dipole-braid} are the infinitesimal pure braid relations of the Kohno--Drinfeld Lie algebra $t_n$, with one generator $t_{ij}$ per pair of indices, and $t_{ij}\mapsto\mathbf{D}_{ij}$ is an algebra homomorphism (lemma~4.2 in~\cite{Kohno:1985}; table~\ref{tab-mathctx-dictionary}).

The quadrupole operator is defined by
\begin{align}
\mathbf{Q}_{iklm}
 =\frac{1}{2} f^{abe}f^{ecd}
 \Big(\mathbf{T}_l^a\{\mathbf{T}_i^c,\mathbf{T}_k^d\}\mathbf{T}_m^b
     +\mathbf{T}_m^b\{\mathbf{T}_k^d,\mathbf{T}_i^c\}\mathbf{T}_l^a\Big).
\label{def-quadrupole}
\end{align}
The irreducible quadrupoles in (5.3) and (B.5) differ only in the order of the pairs and coincide by (5.16) in~\cite{Catani:2019nqv}. We use the symmetries and Jacobi relation (5.15)--(5.17) there for arbitrary labels, and the color-conservation relations (5.18)--(5.19) only on color singlets (\S\,\ref{sec-B6}).

The quadrupole obeys the symmetries
\begin{align}
\mathbf{Q}_{iklm}=-\mathbf{Q}_{kilm}
=-\mathbf{Q}_{ikml}=\mathbf{Q}_{lmik}.
\label{eq-quadrupole-symmetries}
\end{align}
In particular, $\mathbf{Q}_{iklm}$ vanishes when either ordered pair has equal labels.
The three quadrupoles on four labels obey the Jacobi relation
\begin{align}
\mathbf{Q}_{ijkl}+\mathbf{Q}_{jkil}-\mathbf{Q}_{ikjl}=0,
\label{eq-quadrupole-jacobi}
\end{align}
valid for arbitrary coincidences among $i,j,k,l$ and proved in appendix~\ref{app-quadrupole-jacobi}. Using~\eqref{eq-quadrupole-symmetries}, we obtain $\mathbf{Q}_{iljk}=\mathbf{Q}_{ikjl}-\mathbf{Q}_{ijkl}$. The tables in appendix~\ref{app-quartic-D8} therefore require only $\mathbf{Q}_{ijkl}$ and $\mathbf{Q}_{ikjl}$.

\paragraph{Symmetrized forms of the quadrupole.}
The ordering of the charges in~\eqref{def-quadrupole} matters only at coincident labels. Averaging over all orderings of the four charges gives the fully symmetrized quadrupole $\mathbf{Q}^{\rm sym}$, related to $\mathbf{Q}$ for arbitrary labels by
\begin{align}
\mathbf{Q}^{\rm sym}_{iklm}
&=2f^{abe}f^{ecd}\operatorname{Sym}(\mathbf{T}_i^a,\mathbf{T}_k^b,\mathbf{T}_l^c,\mathbf{T}_m^d),
\nonumber\\*
\mathbf{Q}_{iklm}
&=\mathbf{Q}^{\rm sym}_{iklm}+\frac{C_A^2}{4}\big(\delta_{il}\delta_{km}-\delta_{im}\delta_{kl}\big)\mathbf{D}_{ik}.
\label{Q-relation}
\end{align}
The second line is proved in appendix~\ref{app-four-charge-sym}. The dipole contact term contributes only when both pairs contain the same two distinct labels. Its sign is positive for $\mathbf{Q}_{ikik}$ and negative for $\mathbf{Q}_{ikki}$. In all other cases $\mathbf{Q}_{iklm}=\mathbf{Q}^{\rm sym}_{iklm}$. The operator $\mathbf{Q}^{\rm sym}$ has the symmetries~\eqref{eq-quadrupole-symmetries} and obeys the Jacobi relation~\eqref{eq-quadrupole-jacobi}, which the contact term obeys separately. The reduction in \S\,\ref{sec-B3} yields $\mathbf{Q}^{\rm sym}$. Equation~\eqref{Q-relation} converts it to the ordered quadrupole~\eqref{def-quadrupole} used in \S\,\ref{sec-B4}.

\paragraph{Hermiticity.} Reversal maps $A_1A_2\cdots A_p$ to $A_p\cdots A_2A_1$ and extends by linearity to sums of words with real coefficients. Every symmetric brace of letters $\{A_1,\ldots,A_p\}$ is reversal-even. For reversal-even $U$ and $V$, the anticommutator $\{U,V\}$ is even and the commutator $[U,V]$ is odd. Consider a contraction $\mathbf{X}=i^{\epsilon}f^{a_1b_1c_1}\cdots f^{a_nb_nc_n}\,\mathcal{Y}$ with $\mathcal{Y}$ a real linear combination of words in the charges. We take $\epsilon=0$ for even $n$ and $\epsilon=1$ for odd $n$. Hermiticity of the charges and reality of the structure constants give
\begin{align}
\mathbf{X}^{\dagger}=(-1)^n\,i^{\epsilon}f^{a_1b_1c_1}\cdots f^{a_nb_nc_n}\,\mathcal{Y}^{\mathrm{rev}},
\label{eq-hermiticity}
\end{align}
where $\mathcal{Y}^{\mathrm{rev}}$ is the reversal of $\mathcal{Y}$. For reversal-even $\mathcal{Y}$, $\mathbf{X}$ is Hermitian for even $n$ and anti-Hermitian for odd $n$. For reversal-odd $\mathcal{Y}$ the assignments are reversed. Dipoles, Casimirs, their symmetric products and contractions of symmetric braces with real invariant tensors are Hermitian. In the quadrupole~\eqref{def-quadrupole} the second term is the adjoint of the first. The tripole $\mathbf{F}_{ijk}$ is also Hermitian, since~\eqref{eq-hermiticity} makes $i\mathbf{F}_{ijk}$ anti-Hermitian for $n=1$ and a reversal-even brace.

\paragraph{Charge layers.} Right-hand sides are organized by the number of surviving color charges, from highest to lowest. We assign an operator to the layer $\mathbf{T}^r$ by its leading degree $r$ in the charges, before imposing any equalities on its labels. Kronecker deltas in its coefficient restrict where it contributes. The primitive quartic operator $\widehat{d}_A^{abcd}\{\mathbf{T}_i^a,\mathbf{T}_j^b,\mathbf{T}_k^c,\mathbf{T}_l^d\}$ (with the tensor $\widehat{d}_A$ of \S\,\ref{sec-literature-quartic-invariants}), $\mathbf{Q}$ and $\{\mathbf{D},\mathbf{D}\}$ belong to the $\mathbf{T}^4$ layer. The $\mathbf{T}^6$ layer contains $\{\mathbf{Q},\mathbf{D}\}$, $\{\mathbf{F},\mathbf{F}\}$ and $\{\mathbf{D},\mathbf{D},\mathbf{D}\}$. The product $\{\mathbf{D},\mathbf{D},\mathbf{D},\mathbf{D}\}$ has degree eight, while $C_A^3\mathbf{D}$ has degree two. Commutators on a common line can generate terms of lower degree. The following two assignments of coincident labels in $\{\mathbf{Q}_{ilkn},\mathbf{D}_{jm}\}$ illustrate the dependence on the coincidence pattern. Labels not equated explicitly are distinct.
\begin{align}
j=k:&\quad
\{\mathbf{Q}_{ilkn},\mathbf{D}_{km}\}
=2f^{abe}f^{ecd}\,\mathbf{T}_i^c\mathbf{T}_l^d\mathbf{T}_n^b\mathbf{T}_m^g\{\mathbf{T}_k^a,\mathbf{T}_k^g\}\,,
\nonumber\\*
j=k,\ m=n:&\quad
\{\mathbf{Q}_{ilkn},\mathbf{D}_{kn}\}
=f^{abe}f^{ecd}\,\mathbf{T}_i^c\mathbf{T}_l^d\{\mathbf{T}_k^a,\mathbf{T}_k^g\}\{\mathbf{T}_n^b,\mathbf{T}_n^g\}
-\frac{C_A}{4}\mathbf{Q}_{ilkn}\,.
\label{B4-QD-example}
\end{align}
In the first case, the anticommutator symmetrizes the two charges of the parton $k$, so the operator remains of pure degree six. In the second, commutators on lines $k$ and $n$ leave the degree-four piece $-\tfrac{C_A}{4}\mathbf{Q}_{ilkn}$. To avoid double counting, we subtract the complete higher-layer operators (the {\it cores} displayed in the main text), including all their contact terms at the specified labels. Only the remainder enters the $\mathbf{T}^4$ and $\mathbf{T}^2$ tables in appendix~\ref{app-quartic-D8}. Organizing the reduction by powers of $C_A$ would separate terms of the same degree. For example, the primitive quartic operator, $C_A\mathbf{Q}$ and $C_A^2\{\mathbf{D},\mathbf{D}\}/(N_A+2)$ all belong to the $\mathbf{T}^4$ layer.

\subsection{Quartic invariant tensors}
\label{sec-literature-quartic-invariants}
\label{sec-literature-quartic-soft-anomalous}

A representation $R$ has the generators $T_R^a$ and, if it is irreducible, the quadratic Casimir $C_R$, $T_R^aT_R^a=C_R\mathbf{1}$. Its fully symmetrized trace
\begin{align}
d_R^{abcd}=\frac{1}{4!}\sum_{\sigma\in\mathfrak{S}_4}\operatorname{Tr}_R\big(T_R^{a_{\sigma(1)}}T_R^{a_{\sigma(2)}}T_R^{a_{\sigma(3)}}T_R^{a_{\sigma(4)}}\big)\,,\qquad (a_1,a_2,a_3,a_4)=(a,b,c,d)\,,
\label{eq-dR-def}
\end{align}
without division by $N_R$, enters the physical quartic Casimirs. For $R=A$, with the generators $F_A^a$, the full trace $d_A$ defines the quartic operator $\mathbf{C}_{iklm}=d_A^{abcd}\operatorname{Sym}(\mathbf{T}_i^a,\mathbf{T}_k^b,\mathbf{T}_l^c,\mathbf{T}_m^d)$, which enters the connected four-gluon correlation.
By the cyclicity of the trace, $d_A$ reads
\begin{align}
&d_A^{abcd} \,=\, \frac{1}{6}\sum_{\sigma\in\mathfrak{S}_{\{b,c,d\}}}\operatorname{Tr}_A\big(F_A^{a}F_A^{\sigma(b)}F_A^{\sigma(c)}F_A^{\sigma(d)}\big)\,,
\label{dA-def}\\*
&\operatorname{Tr}_A\big(F_A^aF_A^bF_A^cF_A^d\big)\,=\,f^{xay}f^{ybz}f^{zcw}f^{wdx}\,,
\nonumber
\end{align}
and contracting two copies of $d_A^{abcd}$ gives the adjoint quartic Casimir invariant $d_A^{abcd}d_A^{abcd}/N_A$ after division by $N_A$.
The quartic identities of \S\,\ref{sec-B4} require one further invariant tensor, the traceless part of $d_A$, which we call the primitive quartic tensor
\begin{align}
\widehat{d}_A^{abcd}\equiv d_A^{abcd}-c_A\,\delta_3^{abcd},
\qquad
\delta_3^{abcd}=\delta^{ab}\delta^{cd}+\delta^{ac}\delta^{bd}+\delta^{ad}\delta^{bc},
\qquad
c_A=\frac{5C_A^2}{6(N_A+2)},
\label{eq-quartic-primitive-adjoint}
\end{align}
which we use in intermediate steps of the reduction. It is real and fully symmetric, and the subtraction makes it traceless, $\delta^{ab}\widehat{d}_A^{abcd}=0$ (appendix~\ref{app-primitive-tensor}). Its squared norm is $\widehat{d}_A^{abcd}\widehat{d}_A^{abcd}=N_AN_c^2(N_c^2-4)(N_c^2-9)/(24(N_c^2+1))$,~\eqref{eq-quartic-primitive-norm}: the tensor vanishes identically for $N_c=2$ and $N_c=3$ and is nonzero for every $N_c\geq4$. Among the compact simple Lie algebras it vanishes exactly on Deligne's exceptional series~\cite{Deligne:1996}, formed by $\mathfrak{su}(2)$, $\mathfrak{su}(3)$, $\mathfrak{so}(8)$ and the five exceptional algebras (\S\,\ref{app-integrated-classical-quartic}). For $\mathrm{SU}(2)$ and $\mathrm{SU}(3)$ the primitive term therefore drops out of every identity, and the four-charge terms reduce to quadrupoles and dipole anticommutators, with dipole contact terms at coincident labels.

The reductions of the subtracted trace and the symmetric $ff$ contraction,~\eqref{eq-quartic-trace-dipoles} and \eqref{eq-quartic-symmetric-four-charge}, turn the ordered adjoint traces of the identities into $\widehat{d}_A$, $\mathbf{Q}$ and dipoles. We prove both reductions in appendix~\ref{app-four-charge-sym}. For four distinct partons, $\widehat{d}_A$ is orthogonal to the six tensors $\delta\delta$ and $ff$ that describe dipole products and quadrupoles,~\eqref{eq-quartic-primitive-orthogonality}. Thus, for $N_c\geq4$, no identity valid for all representations reduces the primitive quartic operator to $\mathbf{Q}$, $\{\mathbf{D},\mathbf{D}\}$ and $\mathbf{D}$ (\S\,\ref{B6-primitive}). This independence holds at charge degree four. Whether dipole polynomials of arbitrary degree generate the operator depends on the parton representations, as discussed in \S\S\,\ref{app-integrated-fixed-representation-duality} and~\ref{app-deep-invariant-operators}.

For any simple Lie algebra the ratio $1-C_A/(6C_R)$ in the modified fourth-order Casimir invariant~\cite{Okubo:1982} gives the factor $\tfrac56$ in $c_A$ at $R=A$. The same trace subtraction gives the pure quartic Casimir defined by (7.31)--(7.33) in~\cite{Cvitanovic:2008}. For an irreducible $\mathrm{SU}(N_c)$ representation $R$ we take $\operatorname{Tr}_R(T_R^aT_R^b)=I_2(R)\delta^{ab}$, so that $I_2(R)N_A=C_RN_R$. In this normalization the decomposition into the traceless tensor $d_\perp$ and a trace term (display preceding (13) in~\cite{vanRitbergen:1997}, (150) and (154) in~\cite{vanRitbergen:1998pn}) reads
\begin{align}
d_R^{abcd}
&=I_4(R)\widehat{d}_F^{abcd}
+\frac{I_2(R)(C_R-C_A/6)}{N_A+2}\,
\delta_3^{abcd}.
\label{eq-literature-quartic-dictionary}
\end{align}
Here $\widehat{d}_F$ is the traceless part of the symmetrized trace of the fundamental representation. For $N_c\geq4$, $I_4(F)=1$ fixes the normalization of the fourth-order index. We then have $I_4(A)=2N_c$ by $\operatorname{Tr}_A((\operatorname{ad}X)^4)=2N_c\operatorname{Tr}_F X^4+6(\operatorname{Tr}_F X^2)^2$ (\S\,\ref{app-deep-invariant-polynomials}). This gives $\widehat{d}_A=2N_c\widehat{d}_F$, the first relation in~\eqref{eq-quartic-dA-normalizations}. For $N_c=2,3$ the traceless term vanishes and the metric term determines the full trace.

The conversion needed in physical squared currents follows from the charge algebra. Of the six relative placements in the double metric contraction of $d_R$, four give $C_R^2N_R$ and two give $C_R(C_R-C_A/2)N_R$. Therefore
\begin{align}
\frac{\delta^{ab}\delta^{cd}d_R^{abcd}}{N_R}
&=C_R\left(C_R-\frac{C_A}{6}\right),
\nonumber\\*
\frac{d_R^{abcd}d_A^{abcd}}{N_R}
&=\frac{d_R^{abcd}\widehat{d}_A^{abcd}}{N_R}
+\frac{5C_A^2}{2(N_A+2)}C_R\left(C_R-\frac{C_A}{6}\right).
\label{eq-literature-full-versus-primitive}
\end{align}
For reducible representations the traces add over the irreducible summands with their multiplicities. For $\mathrm{SU}(3)$ the primitive tensor $\widehat{d}_A$ vanishes. The full traces used in~\cite{Becher:2019avh,Henn:2019swt} give $d_F^{abcd}d_A^{abcd}/(N_FC_F)=15/8$ and $d_A^{abcd}d_A^{abcd}/(N_AC_A)=45/8$ by~\eqref{eq-literature-full-versus-primitive}. The unequal ratios show that the full quartic invariants violate Casimir scaling even in this case.

\subsection{\texorpdfstring{Two-parton singlets and symmetrized color operators}{Two-parton singlets and symmetrized color operators}}
\label{sec-B2-conversions}

On the unique singlet of $R\otimes\overline{R}$ with $R$ irreducible,~\eqref{eq-literature-full-versus-primitive} separates the primitive and trace contributions to the four-gluon color-monster coefficient. For the coefficient given by (7.26) and generalized after (7.30) in~\cite{Catani:2019nqv} we obtain
\begin{align}
2\frac{d_R^{abcd}d_A^{abcd}}{N_R}-\frac{C_RC_A^3}{12}
&=2\frac{d_R^{abcd}\widehat{d}_A^{abcd}}{N_R}
+\frac{5C_A^2C_R}{N_A+2}\left(C_R-\frac{C_A}{6}\right)
-\frac{C_A^3C_R}{12}.
\label{eq-lit-monster-primitive}
\end{align}
For $\mathrm{SU}(3)$ the primitive contribution vanishes. The remaining trace terms give coefficients of $2$ for $R=F$ and $27$ for $R=A$, by equation~(\paperref{phys:monster-color-counting}{5.8}) in~\cite{SoftGluons:III}. The interpretation of~\eqref{eq-lit-monster-primitive} as a coefficient of the four-gluon correlation applies to a two-parton singlet. Four charges on distinct hard lines require a separate operator reduction.

The three- and four-charge structures defined by (20) in~\cite{Becher:2019avh} involve averages $(\cdots)_+$ over the orderings on each parton, $\mathcal{T}^{\mathrm{BN}}_{ijk}=if^{abc}(\mathbf{T}_i^a\mathbf{T}_j^b\mathbf{T}_k^c)_+$ and $\mathcal{T}^{\mathrm{BN}}_{ijkl}=f^{ade}f^{bce}(\mathbf{T}_i^a\mathbf{T}_j^b\mathbf{T}_k^c\mathbf{T}_l^d)_+$. Since charges on distinct partons commute, these averages are the symmetrized products $\operatorname{Sym}$. For arbitrary labels, equation~\eqref{Q-relation} then gives
\begin{align}
\mathbf{F}_{ijk}=-i\,\mathcal{T}^{\mathrm{BN}}_{ijk},
\qquad
\mathbf{Q}_{iklm}=2\,\mathcal{T}^{\mathrm{BN}}_{likm}
+\frac{C_A^2}{4}\big(\delta_{il}\delta_{km}-\delta_{im}\delta_{kl}\big)\mathbf{D}_{ik}.
\label{eq-quadrupole-BN}
\end{align}
The antisymmetry of $\mathbf{F}_{ijk}$ accounts for the vanishing of $\mathcal{T}^{\mathrm{BN}}_{ijk}$ at coincident labels noted after (21) in~\cite{Becher:2019avh}.

\section{The master identity and the squared current}\label{sec-B3}

\label{sec-color}

Squaring the soft current brings together two symmetrized groups of charges, one from each side of the square. Products of lower-order correlations can involve more groups. In both cases the noncommutativity of charges on a common hard line generates contact terms. The master identity (theorem~\ref{B3-master-theorem}) collects them into nested commutators, each of which reduces to a single charge times a chain of structure constants. Pairing each interference with its conjugate then leads to the even-charge rule (theorem~\ref{B3-parity}).

\subsection{Symmetrized color correlations}
\label{sec-correlations}

The reduction yields fully symmetrized products of charges contracted with invariant tensors. For an invariant tensor $\tau^{a_1\cdots a_r}$ of the adjoint representation and hard labels $l_1,\ldots,l_r$, not necessarily distinct, define the {\it symmetrized correlation}
\begin{align}\label{sym-correlation}
\big\llbracket\tau\big\rrbracket_{l_1\cdots l_r} \,\equiv\,
\tau^{a_1\cdots a_r}\;\Sym\big(\bT_{l_1}^{a_1},\bT_{l_2}^{a_2},\ldots,\bT_{l_r}^{a_r}\big)\,,
\end{align}
with the normalized symmetrized product~\eqref{eq-pbw-sym}. Since charges on distinct hard lines commute, $\Sym$ averages independently over the orderings of the charges on each line. For $r$ distinct labels it reduces to the ordinary product. The operators of \S\,\ref{sec-B2} needed in the reduction and two intermediate correlations take the form
\begin{align}
\bD_{ik} &\,=\, \llbracket\delta^{ab}\rrbracket_{ik} \,=\, \bT_i\newcdot\bT_k\,,
&\quad
\bF_{ikl} &\,=\, \llbracket f^{abc}\rrbracket_{ikl}\,,
\nonumber\\[0.3em]
\bQsym_{iklm} &\,=\, 2\,\llbracket f^{abe}f^{ecd}\rrbracket_{iklm}\,,
&\quad
\bC_{iklm} &\,=\, \llbracket d_A^{abcd}\rrbracket_{iklm}\,,
\label{correlations-list}\\[0.3em]
\llbracket \delta^{ab}\delta^{cd}\rrbracket_{iklm} &\,=\, \Sym\big(\bT_i^a,\bT_k^a,\bT_l^c,\bT_m^c\big)\,,
&\quad
\llbracket f^{abc}f^{def}\rrbracket_{l_1\cdots l_6} &\,=\, f^{abc}f^{def}\,\Sym\big(\bT_{l_1}^a,\bT_{l_2}^b,\ldots,\bT_{l_6}^f\big)\,,
\nonumber
\end{align}
for the dipole~\eqref{def-dipole}, the tripole~\eqref{eq-tripole-dipoles}, the fully symmetrized quadrupole~\eqref{Q-relation} and the quartic operator of \S\,\ref{sec-literature-quartic-invariants}. The quartic operator $\bC_{iklm}$ and the reduction in this section use the full $d_A$ (\S\,\ref{app-tensors}). Its traceless part $\widehat{d}_A$, defined in~\eqref{eq-quartic-primitive-adjoint}, enters the identities of \S\,\ref{sec-B4}. All the displayed correlations are Hermitian by~\eqref{eq-hermiticity}, since the tensors are real and symmetrization is invariant under reversal.

The last line illustrates the distinction between symmetrizing individual charges and symmetrizing entire dipoles or tripoles. The $\delta\delta$ correlation is symmetric within and between the two pairs. For disjoint pairs it equals $\tfrac12\{\bD_{ik},\bD_{lm}\}$, but overlapping pairs can generate contact terms. The $ff$ correlation is antisymmetric within each triple and symmetric under exchange of the triples.

\subsection{Block decomposition and reversal parity}\label{app-pwb}
\label{app-theta}

The Poincar\'e--Birkhoff--Witt (PBW) decomposition rewrites an ordered word as a sum of symmetric products of nested commutators ((1.2)--(1.3) in~\cite{Solomon:1968}). We use the normalization of~\paperIeq{def-Sym}{2.1} and~\paperIeq{pbw}{A.6} in~\cite{SoftGluons:I}, where appendix~\paperref{app-lie-part}{A.2} derives the formula for a single hard line. Let $A_1,\ldots,A_n$ belong to a Lie algebra over a field of characteristic zero, with products taken in its universal enveloping algebra. We use the normalized symmetric product~\eqref{eq-pbw-sym} and left-nested commutators $[A_1,\ldots,A_n]=[[A_1,\ldots,A_{n-1}],A_n]$, with $[A_1]=A_1$.

The first Eulerian idempotent $E$ extracts the single-block contribution to~\eqref{eq-pbw-phi}. On a word of length $n$ it acts as
\begin{align}
E(A_1\cdots A_n)
=\sum_{\sigma\in\mathfrak{S}_n}
\frac{(-1)^{d(\sigma)}}{n^2\binom{n-1}{d(\sigma)}}
[A_{\sigma(1)},\ldots,A_{\sigma(n)}],
\label{eq-pbw-theta}
\end{align}
where $d(\sigma)$ counts the positions $r$ at which $\sigma(r)>\sigma(r+1)$. In the notation of~\paperIeq{eulerian-idempotent}{3.19} in~\cite{SoftGluons:I}, $E(A_1\cdots A_n)=E_n(A_1,\ldots,A_n)$.

In the word basis, $E$ reads
\begin{align}\label{theta-descent}
E(Z_1\cdots Z_n) \,=\, \sum_{\sigma\in\mathfrak{S}_n}\Theta(\sigma)\;Z_{\sigma(1)}Z_{\sigma(2)}\cdots Z_{\sigma(n)}\,,
\qquad
\Theta(\sigma) \,=\, \frac{(-1)^{d(\sigma)}}{n\binom{n-1}{d(\sigma)}}\,,
\end{align}
with the descent number $d(\sigma)$ in~\eqref{eq-pbw-theta}. The word expansion follows from (2.3) in~\cite{Solomon:1968} and corollary~3.16 in~\cite{Reutenauer:1993}. In the fixed-first basis, $[Z_1,Z_{v_2},\ldots,Z_{v_n}]$ has the same coefficient $\Theta(1,v_2,\ldots,v_n)$ as the word $Z_1Z_{v_2}\cdots Z_{v_n}$ (\paperIeq{theta-fixed-first}{A.4} in~\cite{SoftGluons:I}). For $n\ge2$ full symmetrization gives $\sum_{\sigma\in\mathfrak{S}_n}E(Z_{\sigma(1)}\cdots Z_{\sigma(n)})=0$ by lemma~7 in~\cite{Solomon:1968}.

Let $\Pi(\{1,\ldots,n\})$ be the set of unordered partitions of $\{1,\ldots,n\}$ into nonempty blocks. For $P=\{B_1,\ldots,B_{|P|}\}$, write $A_B=A_{r_1}\cdots A_{r_q}$ for the subword at the positions $r_1<\cdots<r_q$ in a block $B$. The decomposition reads
\begin{align}
A_1\cdots A_n
=\sum_{P\in\Pi(\{1,\ldots,n\})}
\operatorname{Sym}\!\left(
E(A_{B_1}),\ldots,E(A_{B_{|P|}})
\right).
\label{eq-pbw-phi}
\end{align}
Each unordered partition occurs once, so no further factorial multiplies $\operatorname{Sym}$.

Through four letters $E$ takes the values~\paperIeq{theta-list}{3.23} in~\cite{SoftGluons:I},
\begin{align}
E(A)&=A,
\nonumber\\
E(AB) &=\frac{1}{2}[A,B],
\nonumber\\
E(ABC)&=\frac{1}{3}[A,B,C]-\frac{1}{6}[A,C,B],
\nonumber\\
E(ABCD)&=\frac{1}{12}\bigl(
3[A,B,C,D]-[A,B,D,C]-[A,C,B,D]
\nonumber\\
&\hspace{7.4em}-[A,C,D,B]-[A,D,B,C]+[A,D,C,B]\bigr).
\label{eq-pbw-low-theta}
\end{align}
For color charges, we substitute the commutator~\eqref{def-color-algebra} in each block. A partition into $r$ blocks then has $r$ surviving charges and $n-r$ structure constants.
\paragraph{Reversal parity.} The reversal of words and the reversal parity of braces, anticommutators and commutators are defined in the Hermiticity paragraph of \S\,\ref{sec-B2}. The left-hand sides of the identities with three or more charges are word sums that are even or odd under reversal.

\begin{lemma}[Reversal parity; cf.\ proposition~2.8(e) in~\cite{Loday:1989}]\label{lem-reversal}
For the first Eulerian idempotent $E$ defined in~\eqref{eq-pbw-theta},
\begin{align}
E(A_n\cdots A_2A_1)=(-1)^{n-1}\,E(A_1A_2\cdots A_n).
\label{eq-pbw-theta-reversal}
\end{align}
Consequently, if $P_r(w)$ denotes the sum of the terms with $r$ blocks in the decomposition \eqref{eq-pbw-phi} of an $n$-letter word $w$, then
\begin{align}
P_r(w^{\mathrm{rev}})=(-1)^{n-r}P_r(w),
\label{eq-pbw-block-reversal}
\end{align}
and a sum $\mathcal{Y}$ of $n$-letter words that is even (odd) under reversal has $P_r(\mathcal{Y})=0$ for all $r$ with $n-r$ odd (even).
\end{lemma}

\begin{proof}
Applying~\eqref{eq-pbw-theta} to the reversed word and setting $\bar\sigma(r)=n+1-\sigma(r)$ gives
\begin{align}
E(A_n\cdots A_1)
&=\sum_{\sigma\in\mathfrak{S}_n}
\frac{(-1)^{d(\sigma)}}{n^2\binom{n-1}{d(\sigma)}}
[A_{n+1-\sigma(1)},\ldots,A_{n+1-\sigma(n)}]
\nonumber\\*
&=\sum_{\bar\sigma\in\mathfrak{S}_n}
\frac{(-1)^{n-1-d(\bar\sigma)}}{n^2\binom{n-1}{n-1-d(\bar\sigma)}}
[A_{\bar\sigma(1)},\ldots,A_{\bar\sigma(n)}]
\nonumber\\*
&=(-1)^{n-1}\sum_{\bar\sigma\in\mathfrak{S}_n}
\frac{(-1)^{d(\bar\sigma)}}{n^2\binom{n-1}{d(\bar\sigma)}}
[A_{\bar\sigma(1)},\ldots,A_{\bar\sigma(n)}].
\label{eq-pbw-reversal-proof-1}
\end{align}
The second equality holds because $\sigma\mapsto\bar\sigma$ is a bijection of $\mathfrak{S}_n$ and every descent of $\sigma$ is an ascent of $\bar\sigma$, so that $d(\sigma)=n-1-d(\bar\sigma)$. The third follows from the symmetry of the binomial coefficient. By~\eqref{eq-pbw-theta} the last line is $(-1)^{n-1}E(A_1\cdots A_n)$, which proves~\eqref{eq-pbw-theta-reversal}.

For~\eqref{eq-pbw-block-reversal}, apply the decomposition \eqref{eq-pbw-phi} to the reversed word. Reversal induces a bijection on the set partitions of the positions and reverses the order within each block: a block that reads $A_{r_1}\cdots A_{r_q}$ in the original word, $r_1<\cdots<r_q$, reads $A_{r_q}\cdots A_{r_1}$ in the reversed one. By~\eqref{eq-pbw-theta-reversal} each block factor of the reversed word is $(-1)^{q-1}$ times the block factor of the original word, and permuting the $r$ block factors leaves their symmetrized product unchanged. A term with $r$ blocks of sizes $q_1,\ldots,q_r$ is therefore multiplied by $(-1)^{\sum_b(q_b-1)}=(-1)^{n-r}$. Finally, if $\mathcal{Y}^{\mathrm{rev}}=\pm\mathcal{Y}$ as a formal word sum, linearity gives $P_r(\mathcal{Y}^{\mathrm{rev}})=\pm P_r(\mathcal{Y})$, while~\eqref{eq-pbw-block-reversal} gives $P_r(\mathcal{Y}^{\mathrm{rev}})=(-1)^{n-r}P_r(\mathcal{Y})$. Hence $\big(\pm1-(-1)^{n-r}\big)P_r(\mathcal{Y})=0$, and $P_r(\mathcal{Y})$ vanishes unless $\pm(-1)^{n-r}=1$.
\end{proof}

An outer anticommutator of two braces with $n$ letters in total, such as the left-hand sides of~\eqref{Czakon-id-2}, \eqref{eq:triple-sixth-result} and \eqref{eq-fifth-anticommutator}, is reversal-even and retains only the block numbers $r\equiv n\pmod 2$. An outer commutator, such as the left-hand sides of~\eqref{Czakon-id-1} and \eqref{eq-triple-fifth}, is reversal-odd and retains only $r\equiv n+1\pmod 2$. Since a term with $r$ blocks carries $r$ charges and $n-r$ structure constants, these are the degree selections used in the proofs of the fifth and sixth triple identities and throughout appendix~\ref{app-quartic-D7}.

The components $P_r$ are well defined on the enveloping algebra. Each annihilates the ideal generated by $x\otimes y-y\otimes x-[x,y]$ (lemma~11 in~\cite{Solomon:1968}), so the charge layers are independent of the word sum representing an element. Table~\ref{tab-mathctx-dictionary} relates these projections and their reversal parity to the Eulerian idempotents.

\subsection{Statement and proof}
\label{sec-master}

Let $G_1,\ldots,G_g$ be ordered groups of distinct formal slots. Each slot $a$ carries a letter $X_a$. The letters may have equal values and, for color charges, coincident hard labels. Write $\Sym(G_h)$ for the normalized symmetrized product~\eqref{eq-pbw-sym} of the letters of $G_h$. A set partition $P$ of the slots of all groups is {\it mixed} if no block of two or more slots lies inside a single group. For a block $B$ with $s$ slots, $s_h=|B\cap G_h|$ of them in the group $G_h$, list its letters $Z_1,\ldots,Z_s$ group by group, in the order of the groups. Let $U_B$ be the set of the $|U_B|=\prod_hs_h!$ orderings $u=(u_1,\ldots,u_s)$ of $\{1,\ldots,s\}$ that keep the groups in order and permute the letters within each group.

\begin{theorem}[Master identity]\label{B3-master-theorem}
For every $g\geq1$ and all groups $G_1,\ldots,G_g$ of letters of an associative algebra over a field of characteristic zero,
\begin{empheq}[box=\fbox]{align}\label{master-identity}
\Sym(G_1)\,\Sym(G_2)\cdots\Sym(G_g)
\,=\!\!\!\sum_{P\ {\rm mixed}}\!\!
\Sym\big({\overline{E}(B_1),\ldots,\overline{E}(B_{|P|})}\big)\,,
\end{empheq}
where $P=\{B_1,\ldots,B_{|P|}\}$ runs over the mixed partitions of the slots. The {\it block factor} $\overline{E}(B)$ is the average of the first Eulerian idempotent~\eqref{eq-pbw-theta} over the orderings within the groups,
\begin{align}\label{thetabar-def}
\overline{E}(B) \,=\, \frac{1}{|U_B|}\sum_{u\in U_B}E\big(Z_{u_1}Z_{u_2}\cdots Z_{u_s}\big)\,,
\qquad
\overline{E}(\{Z\})\,=\,Z\,.
\end{align}
\end{theorem}

Since $E$ takes values in the space of Lie polynomials (lemmas~5 and~6 in~\cite{Solomon:1968}), so does $\overline{E}(B)$. By the fixed-first property in~\eqref{theta-descent} we can express the block factor in terms of left-nested commutators starting with its first letter,
\begin{align}
\overline{E}(B) &\,=\, \sum_{v:\ v_1=1} c_v\,\big[Z_{v_1},Z_{v_2},\ldots,Z_{v_s}\big]\,,
\label{thetabar-brackets}
\\*
c_v &\,=\, \frac{1}{|U_B|}\sum_{u\in U_B}\Theta\big(u^{-1}\!\circ v\big)\,,
\label{cv-explicit}
\end{align}
where $v$ runs over the permutations of $\{1,\ldots,s\}$ with $v_1=1$, $\Theta$ is that of~\eqref{theta-descent} at $n=s$, and $(u^{-1}\!\circ v)_p=u^{-1}(v_p)$ is the position in $u$ of the letter $Z_{v_p}$. Thus $c_v$ is the coefficient of the word $Z_{v_1}\cdots Z_{v_s}$ in the expansion of $\overline{E}(B)$: by~\eqref{theta-descent}, $E(Z_{u_1}\cdots Z_{u_s})$ contains this word with the coefficient $\Theta(u^{-1}\circ v)$, and a fixed-first word occurs in exactly one fixed-first commutator, with coefficient one. Table~\ref{tab-thetabar} lists $\overline{E}$ for small blocks.

\begin{table}[ht]
\centering
\renewcommand{\arraystretch}{1.25}
\begin{tabular}{@{}c@{\hspace{6pt}}l@{}}
$(s_1,s_2,\ldots)$ & $\overline{E}$ in fixed-first commutators \\[2pt]
\hline
$(1,1)$ & $\tfrac12[X,Y]$ \\
$(2,1)$ & $\tfrac1{12}[X_1,X_2,Y]-\tfrac16[X_1,Y,X_2]$ \\
$(1,2)$ & $\tfrac1{12}[X,Y_1,Y_2]+\tfrac1{12}[X,Y_2,Y_1]$ \\
$(3,1)$, $(1,3)$ & $0$ \\
$(2,2)$ & $\tfrac1{24}[X_1,X_2,Y_1,Y_2]+\tfrac1{24}[X_1,X_2,Y_2,Y_1]-\tfrac1{12}[X_1,Y_1,X_2,Y_2]-\tfrac1{12}[X_1,Y_2,X_2,Y_1]$ \\
$(1,1,1)$ & $\tfrac13[X,Y,Z]-\tfrac16[X,Z,Y]$ \\
$(2,1,1)$ & $\tfrac1{12}\big([X_1,X_2,Y,Z]-[X_1,Y,X_2,Z]-[X_1,Y,Z,X_2]-[X_1,Z,X_2,Y]+[X_1,Z,Y,X_2]\big)$ \\
$(1,2,1)$ & $\tfrac1{12}\big([X,Y_1,Y_2,Z]-[X,Y_1,Z,Y_2]+[X,Y_2,Y_1,Z]-[X,Y_2,Z,Y_1]\big)$ \\
$(1,1,2)$ & $\tfrac1{12}\big([X,Y,Z_1,Z_2]+[X,Y,Z_2,Z_1]-[X,Z_1,Y,Z_2]-[X,Z_2,Y,Z_1]\big)$ \\
\hline
\end{tabular}
\caption{Block factors $\overline{E}$ in~\eqref{thetabar-brackets}. The entries use left-nested commutators starting with the first letter. The integers $s_1,s_2,s_3$ count letters $X,Y,Z$ from the first, second and third groups, respectively. With one letter per group, as for $(1,1)$, $(1,1,1)$ and the unlisted case $(1,1,1,1)$, the average reduces to $E$ in~\eqref{eq-pbw-low-theta}. The entries for $(3,1)$ and $(1,3)$ vanish because $\beta_3=0$ in~\eqref{B3-bernoulli}.}
\label{tab-thetabar}
\end{table}

\begin{proof}[Proof of theorem~\ref{B3-master-theorem}]
We may treat the slots as distinct generators of the free associative algebra, since we can substitute the actual letters at the end. Expand each $\Sym(G_h)$ as a uniform average over the $|G_h|!$ orderings and apply~\eqref{eq-pbw-phi} to each resulting word. For any ordering the positions correspond bijectively to the slots. We can therefore fix a partition $P$ of the slots before averaging. Within a block, letters from different groups retain the order of those groups. For each group $G_h$, any prescribed orders of its letters within the blocks can be interleaved in $|G_h|!/\prod_{B\in P}|G_h\cap B|!$ ways. This count is independent of the prescribed orders, so the averages over the blocks factorize. By multilinearity of $\Sym$, each block contributes~\eqref{thetabar-def}. For a block of two or more slots all from one group, the factor is the full symmetrization of $E$ and vanishes by the property following~\eqref{theta-descent} (see also theorem~3.7 in~\cite{Reutenauer:1993}). Only mixed partitions remain.
\end{proof}

\vskip 5pt
{\bf Relation to the Hausdorff series.} For two groups of one letter each,~\eqref{master-identity} gives $XY=\Sym(X,Y)+\tfrac12[X,Y]$, the decomposition used for the double-soft current (\paperIeq{color-charge-decomp-2}{2.24} in~\cite{SoftGluons:I}). The case of one letter per group is included in theorem~5.6 in~\cite{Hasebe:2023cumulants}. In general, set $X^{(h)}=\sum_{a\in G_h}X_a$. The master identity is the multilinear part of $e^{X^{(1)}}\cdots e^{X^{(g)}}=\exp H$. The part of the Hausdorff series $H$ multilinear in the letters of $B$ gives $\overline{E}(B)$, with Goldberg's coefficients~\cite{Goldberg:1956} in the fixed-first form~\eqref{cv-explicit} (lemma~3.10 and theorem~3.11 in~\cite{Reutenauer:1993}). The block factors with all letters but one in the same group are given by the Magnus coefficients $\beta_\ell$, \paperIeq{K-recursion}{3.24} in~\cite{SoftGluons:I}, defined by $t/(1-e^{-t})=\sum_{\ell\geq0}\beta_\ell\,t^\ell$, so that $\beta_1=\tfrac12$, $\beta_2=\tfrac1{12}$, $\beta_3=0$, $\beta_4=-\tfrac1{720}$ and $\beta_5=0$. For a block with $s$ letters $X_1,\ldots,X_s$ of one group and a single letter $Y$ of a later group, and for a block with a single letter $X$ of one group and $s$ letters $Y_1,\ldots,Y_s$ of a later group,
\begin{align}\label{B3-bernoulli}
\overline{E}\big(X_1,\ldots,X_s\,\big|\,Y\big) &\,=\, \beta_s\!\sum_{u\in\mathfrak{S}_s}{\rm ad}_{X_{u_1}}\cdots{\rm ad}_{X_{u_s}}Y\,,
\nonumber\\*
\overline{E}\big(X\,\big|\,Y_1,\ldots,Y_s\big) &\,=\, (-1)^s\beta_s\!\sum_{u\in\mathfrak{S}_s}{\rm ad}_{Y_{u_1}}\cdots{\rm ad}_{Y_{u_s}}X\,,
\end{align}
with ${\rm ad}_XY=[X,Y]$. The second formula gives the part of $\log(e^Xe^Y)$ that is linear in $X$, corollary~3.24 in~\cite{Reutenauer:1993}, and the first formula follows by $\log(e^Xe^Y)=-\log(e^{-Y}e^{-X})$.

\subsection{Reduction of the squared current}
\label{sec-reduction}

Each partition $\pi=\{B_1,\ldots,B_k\}$ of the soft gluons contributes $\Sym\big(\mathbf{K}(B_1),\ldots,\mathbf{K}(B_k)\big)$ to the tree-level current. The sum over partitions gives~\paperIeq{full-current-master}{3.17} in~\cite{SoftGluons:I}, with examples in~\paperIeq{J1-full}{2.20} and~\paperIeq{J3-full}{5.12} there. Writing each group with the braces in~\eqref{def-symmetrization} introduces a factor $1/k!$.

The expansion extends the double-soft decomposition~\cite{Catani:1999ss} and reproduces the three-gluon structure (3.1)--(3.3) in~\cite{Catani:2019nqv}. For the reduced current used to form the square (section~\paperref{w1-sec-current}{2.2} in~\cite{SoftGluons:III}), the open three-gluon tensors agree separately on each hard line. The Feynman-gauge current differs by terms proportional to a gluon's own momentum $q_r^{\mu_r}$ (section~\paperref{sec-sev-3}{5.1}, after~\paperIeq{J3-full}{5.12}, and corollary~\paperref{w1-cor-proj}{E.7} in~\cite{SoftGluons:I}).

Summing the square over soft colors and physical polarizations gives a double sum over current terms, equations~(\paperref{w1-Jsq-def}{2.11}) and~(\paperref{eq-double-sum}{2.24}) in~\cite{SoftGluons:III}. For a block $B$ emitted from the hard line $i$, the irreducible kernel of $\mathbf{J}_{\rm red}$,~\paperIeq{K-from-gamma}{3.43} in~\cite{SoftGluons:I}, is a sum over the $(|B|-1)!$ words $w$ of $B$ with $w_1=\min B$,
\begin{align}
\mathbf{K}_i(B)&=\sum_{w}\widehat\Gamma_i(w)\,\mathbf{c}_i(w)
=i^{|B|-1}\sum_{w}\widehat\Gamma_i(w)\;\varphi_w^{c}\,\mathbf{T}_i^c,
\label{eq-quartic-networks-chain}\\*
\mathbf{c}_i(w)&=[\cdots[[\mathbf{T}_i^{a_{w_1}},\mathbf{T}_i^{a_{w_2}}],\mathbf{T}_i^{a_{w_3}}],\ldots,\mathbf{T}_i^{a_{w_{|B|}}}],
\qquad
\varphi_w^{c}=\varphi^{c}_{a_{w_1}a_{w_2}\cdots a_{w_{|B|}}},
\nonumber\\*
\varphi^{c}_{c_1c_2\cdots c_k}&=f^{c_1c_2b_1}f^{b_1c_3b_2}\cdots f^{b_{k-2}c_kc},
\qquad
\varphi^{c}_{c_1}=\delta^{c_1c},
\nonumber
\end{align}
where each term contracts a \emph{chain} $\varphi_w^c$ of $|B|-1$ structure constants with a single charge on line $i$. We separate the phase $i^{|B|-1}$ from the real reduced chain coefficient $\widehat\Gamma_i(w)$, which carries the Lorentz indices of the gluons in $B$ (see~\paperIeq{f-chain}{2.5} and the definition after~\paperIeq{K-from-gamma}{3.43} in~\cite{SoftGluons:I}). A block of one gluon $r$ carries $\mathbf{c}_i(r)=\mathbf{T}_i^{a_r}$ and no structure constant. For $|B|\ge2$, with $c$ the color index of the last leg, the chains of a block are the half-ladder color factors of the $(|B|+1)$-gluon tree amplitude ((2.1)--(2.4) in~\cite{DelDuca:1999rs}). Their number $(|B|-1)!$ equals the number of independent color-ordered amplitudes after imposing the Kleiss--Kuijf relations~\cite{Kleiss:1988ne}.

A term $t=w^{(1)}|\cdots|w^{(k)}$ of the $m$-gluon current consists of a set partition of the soft gluons into $k$ blocks and a fixed-first word $w^{(b)}$ for each block. Its color tensor is the product $\varphi_t^{c_1\cdots c_k}=\prod_b\varphi^{c_b}_{w^{(b)}}$ of the block chains, evaluated at the soft color indices of the letters in each word. Its charges are symmetrized, and each block carries its coefficient $\widehat\Gamma_{l}(w)$, with the hard label $l$ of the block summed over the hard lines. An ordered pair $(t,t')$ of terms, with $k$ and $k'$ blocks, contributes to $|\bJ_m|^2$
\begin{align}\label{B3-term}
(-1)^m\,i^{\,k-k'}\!\!\sum_{l_1,\ldots,l_k}\,\sum_{l'_1,\ldots,l'_{k'}}\!\varphi_t^{c_1\cdots c_k}\,\varphi_{t'}^{c'_1\cdots c'_{k'}}\;
\Sym\big(\bT_{l_1}^{c_1},\ldots,\bT_{l_k}^{c_k}\big)\,\Sym\big(\bT_{l'_1}^{c'_1},\ldots,\bT_{l'_{k'}}^{c'_{k'}}\big)\;H_{tt'}\,,
\end{align}
where we contract the soft color indices of $\varphi_t$ with those of $\varphi_{t'}$ and sum each hard label independently, including coincidences. Following equation~(\paperref{w1-monomial}{2.27}) in~\cite{SoftGluons:III}, we write the kinematic weight as the {\it monomial} $H_{tt'}=\big\langle\prod_b\widehat\Gamma_{l_b}(w^{(b)})\,\big|\,\prod_b\widehat\Gamma_{l'_b}(w'^{(b)})\big\rangle$. For real chain coefficients and a real symmetric polarization sum, $H_{tt'}$ is real and symmetric under exchange of the two sides. The phase $i^{k-k'}$ is the product of $i^{-(m-k)}$ from the conjugate term $t$ and $i^{m-k'}$ from $t'$. In~\eqref{B3-term} we contract Lorentz indices with $g^{\mu\nu}$ and display the factor $(-1)^m$ from the $m$ metric sums $-g^{\mu\nu}$ explicitly. With physical projectors included in $H_{tt'}$ this external factor is absent.

Apply~\eqref{master-identity} with $g=2$ to the two symmetrized products in~\eqref{B3-term}, with the charges $\bT_{l_b}^{c_b}$ and $\bT_{l'_b}^{c'_b}$ as letters. Each mixed block contributes a Lie polynomial in its $s$ charges. Since charges on distinct lines commute, the polynomial vanishes unless all $s$ charges act on one hard line. On that line the fixed-first form~\eqref{thetabar-brackets} reduces the block to a single charge times a chain by the identity $[\bT_l^{z_1},\ldots,\bT_l^{z_s}]=i^{s-1}\varphi^{e}_{z_1\cdots z_s}\bT_l^{e}$,~\paperIeq{color-chain-collapse}{2.6} in~\cite{SoftGluons:I}:
\begin{align}\label{block-collapse}
\overline{E}(B) \,=\, \Big(\prod_{p=2}^{s}\delta_{\,l(Z_1)\,l(Z_p)}\Big)\;
i^{\,s-1}\sum_{v:\ v_1=1}c_v\,\varphi^{e}_{z_{v_1}z_{v_2}\cdots z_{v_s}}\;\bT_{l(Z_1)}^{e}\,,
\end{align}
where $z_1,\ldots,z_s$ are the adjoint indices and $l(Z_p)$ the hard labels of the charges $Z_1,\ldots,Z_s$ of the block, and $e$ is the index of the chain contracted with the surviving charge. The reduction therefore gives a sum of terms of the form
\begin{empheq}[box=\fbox]{align}\label{reduced-term}
(-1)^{m}\,i^{\,k-k'}\prod_{b=1}^{r}\big(i^{\,s_b-1}c_{v_b}\big)\;
\sum_{l_1,\ldots,l_r}\big\llbracket\,\tau\,\big\rrbracket_{l_1\cdots l_r}\;
\Big\langle\prod_{b=1}^{r}\prod_{w\in t_b}\widehat\Gamma_{l_b}(w)\,\Big|\,\prod_{b=1}^{r}\prod_{w'\in t'_b}\widehat\Gamma_{l_b}(w')\Big\rangle\,,
\end{empheq}
with one term for every ordered pair $(t,t')$, every mixed partition $P$ of the $k+k'$ charges into $r$ blocks of sizes $s_1,\ldots,s_r$ and every choice of a fixed-first bracket $v_b$ for each block of two or more charges, with $c_{v_b}=1$ for a single charge. The block $b$ carries the words $t_b$ of $t$ and $t'_b$ of $t'$ whose charges were merged into it. We sum the $r$ hard labels $l_b$ independently, including coincidences, as in~\eqref{B3-term}. The tensor $\tau$ results from contracting $\varphi_t\varphi_{t'}$ with the block chains. It is an invariant tensor with $r$ open indices, one per block. The monomial is that of~\eqref{B3-term}, with the chain coefficients of the merged charges now carrying the same hard label.

For real chain coefficients and a real symmetric polarization sum for each gluon, we can exchange the two sides independently in each connected component of the Lorentz contraction. Its vertices are the individual words of $t$ and $t'$, joined when they share a gluon. Words on the same hard line may belong to different components. Collecting equal monomials in this way reveals two cancellations at four gluons. The tripole pairs cancel in the complete square. In the full-trace basis the correlations $\llbracket\delta^{ab}\delta^{cd}\rrbracket$ cancel against products of lower correlations when forming $\mathbf{W}_4$ (section~\paperref{sec-W4}{7.1} in~\cite{SoftGluons:III}).

For two current terms $\zeta_X i^{r_X}X$ and $\zeta_Y i^{r_Y}Y$, with $X,Y$ Hermitian after their explicit phases are removed and $h=\zeta_X^*\zeta_Y$ after the Lorentz and spin contractions, the interference is
\begin{align}
i^{r_Y-r_X}hXY+i^{r_X-r_Y}h^*YX.
\label{eq-lit-interference-phase}
\end{align}
For real $h$, the interference is proportional to $\{X,Y\}$ for even $r_Y-r_X$ and to $i[X,Y]$ for odd $r_Y-r_X$. For complex $h$ and $r_Y-r_X=1$ it becomes $i\operatorname{Re}(h)[X,Y]-\operatorname{Im}(h)\{X,Y\}$. The rule of \S\,\ref{sec-color-algebra}, which assigns to each final operator with an odd number of structure constants an overall factor $i$, thus applies to real tree-level interferences in the chosen convention.

\vskip 5pt
{\bf The even-charge rule.} With the sign convention in~\eqref{B3-term}, the phase multiplying a term in~\eqref{reduced-term} with $r$ charges is
\begin{align}
(-1)^m i^{k-k'}\,i^{k+k'-r}=(-1)^{m+k}i^{-r}.
\label{eq-mixed-pbw-phase}
\end{align}
For even $r$ the phase is real. For odd $r$ it is imaginary, so a real monomial multiplying the Hermitian correlation $\llbracket\tau\rrbracket$ gives an anti-Hermitian contribution once the phase is included. Hermiticity requires the sum of all such contributions to vanish. We now show that the cancellation occurs pairwise.

\begin{theorem}[Even-charge rule]\label{B3-parity}
Let the squared current be the sum of~\eqref{B3-term} over all ordered pairs $(t,t')$ of terms of the current, with
(i) real chain coefficients, as for the tree-level current at real momenta;
{(ii) a real symmetric polarization sum, so that $H_{t't}=H_{tt'}$;}
(iii) both orders $(t,t')$ and $(t',t)$ of every pair present, as in the Hermitian combination of the interference terms; and
(iv) the charges of every term symmetrized, as in~\eqref{B3-term}.
Then the terms in~\eqref{reduced-term} with an odd number $r$ of charges cancel, for every number $m$ of soft gluons, and
\begin{align}\label{parity}
|\bJ_m|^2 \,=\, \sum_{r\ {\rm even}}\ \sum_{l_1\ldots l_r}\big\llbracket\tau\big\rrbracket_{l_1\cdots l_r}\,(\ldots)\,,
\end{align}
so that the squared current contains only correlations with an even number of charges.
\end{theorem}

\begin{proof}
Sum~\eqref{reduced-term} over the brackets $v_b$, so that every block carries its block factor $\overline{E}(B)$, and call the result the term of $(t,t',P)$. Its {\it mirror} is the term of $(t',t,\tilde P)$, where $\tilde P$ consists of the same blocks of charges, the charges of $t'$ now forming the first group and those of $t$ the second. The two terms have the same tensor contraction, the same hard labels and, by (i) and (ii), the same monomial. Exchanging the two groups in a block of $s$ charges multiplies its factor by $(-1)^{s-1}$. Equation~\eqref{eq-pbw-theta-reversal} gives this sign for each ordering $u\in U_B$, and reversing the order within each group leaves the average over $U_B$ unchanged.

The color operators of the two terms therefore differ by $\prod_b(-1)^{s_b-1}=(-1)^{k+k'-r}$, and their phases differ by $i^{k'-k}/i^{k-k'}=(-1)^{k-k'}$. The total relative sign is $(-1)^{k+k'-r}(-1)^{k-k'}=(-1)^r$. By (iii) the mirror of every term is present, and by (iv) the master identity applies to both. Mirroring is an involution. Distinct mirror terms cancel for odd $r$ and are equal for even $r$. A self-mirror term vanishes for odd $r$. A term is its own mirror only if $t=t'$, with the same words, and $\tilde P=P$; equality of the two soft partitions alone does not suffice.
\end{proof}

At arbitrary multiplicity we may therefore omit odd-$r$ partitions on the full hard color space. Both the metric sum and the sum over all physical polarizations satisfy (ii). For $\bJ_\red$ they give the same square on hard color singlets by the strong Ward identity (theorem~\paperref{w1-thm-ward}{6.1} in~\cite{SoftGluons:I}). The even-charge rule extends to the connected correlations $\bW_m$. In the inverse partition formula of \S\,\ref{B3-connected}, every symmetrized product of reduced squares is reversal-even and starts with an even total number of charges. By lemma~\ref{lem-reversal} only partitions with an even number of blocks survive. The rule excludes a single tripole $\bF_{ikl}$, as found through three gluons in~\cite{Catani:2019nqv}, but allows pairs of tripoles.

For fixed helicities or complex chain coefficients, $H_{t't}=H_{tt'}^*$ can differ from $H_{tt'}$. Such phases arise, for instance, from analytic continuation at loop level~\cite{Catani:2000pi,Catani:2021kcy,Czakon:2022dwk,Herzog:2023sgb}. The full interference formula~\eqref{eq-lit-interference-phase} then allows odd-$r$ terms proportional to $\operatorname{Im}H_{tt'}$.

Theorem~\ref{B3-parity} holds for any hard density matrix. A separate cancellation in tree-level matrix elements follows when both the dipoles and the hard density matrix are real and symmetric in the same basis. A commutator of two real dipole sums is then antisymmetric and has vanishing trace with the density matrix (section~5 in~\cite{Forshaw:2012}, see also~\cite{Seymour:2008}).

\subsection{Pairings and color graphs}
\label{sec-quartic-networks}
An ordered pair $(t,t')$ in~\eqref{B3-term} contributes a kinematic weight and a color factor. The weight contracts the Lorentz indices with the polarization sums. The color factor, which we call a \emph{pairing}, contracts the soft adjoint indices between the two products of chains $\varphi_t$ and $\varphi_{t'}$, leaving the two symmetrized groups of charges. When the order is immaterial, we use the same term for the Hermitian combination of $(t,t')$ and $(t',t)$ in~\eqref{eq-lit-interference-phase}, or for the diagonal term if $t=t'$.

\paragraph{Color graphs.}
The vertices of the \emph{color graph} of a pairing represent structure constants and charges. Each charge is marked by the factor to which it belongs. Edges represent contracted adjoint indices, including the $m$ soft indices shared by the factors and the internal indices of each chain. Two pairings belong to the same \emph{class of color graphs} if their graphs are isomorphic with these vertex types preserved, allowing a simultaneous exchange of the two factors. They obey the same identity up to relabeling of the hard partons and a sign from the antisymmetry of the structure constants.

We denote a graph by the block words of a representative pairing. For instance, $1\,|\,234\times2\,|\,143$ denotes the pairing of $\delta^{a_1c}\mathbf{T}^c\cdot f^{a_2a_3x}f^{xa_4c'}\mathbf{T}^{c'}$ with $\delta^{a_2d}\mathbf{T}^d\cdot f^{a_1a_4y}f^{ya_3d'}\mathbf{T}^{d'}$, with all four gluon indices contracted. The numbers label gluons, and each block uses its fixed-first word (\S\,\ref{sec-reduction}). The letters used for the soft indices on the left-hand side of an identity need not follow this numbering. In~\eqref{eq-quartic-ff-ff-adjacent-box} the gluons $1,2,3,4$ of $1|234\times2|143$ carry $d,a,b,c$, and \S\,\ref{sec-quartic-four-further} states the correspondence for each of its identities.

\begin{figure}[t]
\centering
\includegraphics[trim=1pt 1pt 1pt 1pt]{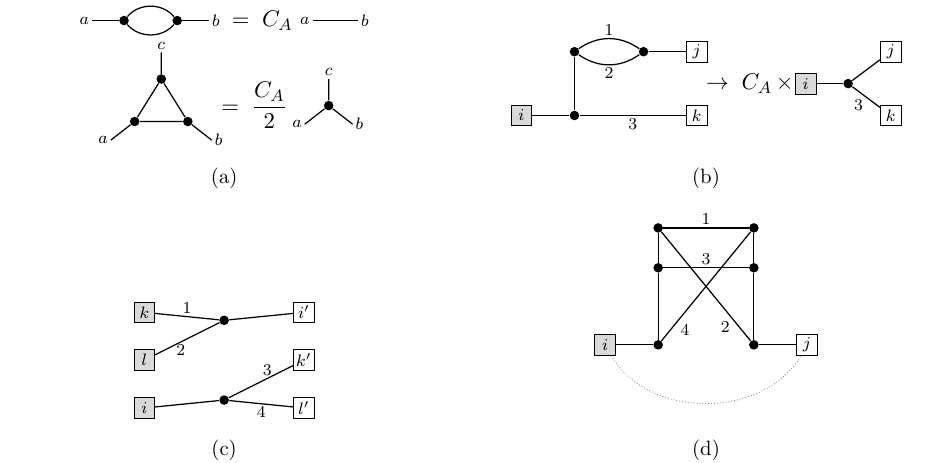}
\caption{Panel (a) shows the bubble and triangle contractions in~\eqref{eq-f-contraction-2} and~\eqref{eq-f-contraction-3}. In (b), contracting the bubble in $123\times12|3$ gives the graph in~\eqref{Czakon-id-1}. Panel (c) shows $1|2|34\times12|3|4$ in~\eqref{eq-quartic-f3-f3-disconnected}. In (d), $1234\times1432$ gives $K_{3,3}$ with the dotted edge cut. Dots denote structure constants. Gray and white boxes represent charges in the first and second factors, respectively. Each box is labeled by hard line. Edges denote contracted adjoint indices, with gluon labels on soft edges.}
\label{fig-networks}
\end{figure}

\label{w1-sec-networks}
\paragraph{Bubbles and triangles.} A color graph contains a {\it bubble} where two structure constants share two indices and a {\it triangle} where three structure constants share one index per pair. The contractions~\eqref{eq-f-contraction-2} and \eqref{eq-f-contraction-3} remove them with the factors $C_A$ and $\tfrac{C_A}{2}$ (figure~\ref{fig-networks}a). Contracting bubbles and triangles until none remain yields a {\it residual color graph}, with fewer structure constants and the same charges, times a factor $\pm C_A^{n_{\rm bub}+n_{\rm tri}}/2^{n_{\rm tri}}$ for $n_{\rm bub}$ contracted bubbles and $n_{\rm tri}$ contracted triangles. The residual graph represents another pairing.

\subsection{Endpoint symmetrization}
\label{sec-physical-endpoint-closures}

Some color identities reduce a sum of pairings related by exchanges of hard labels. We call the sum of a bare pairing and its images under the indicated exchanges, such as $+(k\leftrightarrow m)$, its \emph{endpoint-symmetrized closure}. The closure can replace the bare pairing under the hard-label sums, up to normalization, if the exchanges preserve the kinematic weight.

Let $I$ be a tuple of independently summed hard-line labels and $\sigma$ an involution of its positions that preserves the summation domain. For a kinematic weight $H_I$ and a color operator $\mathcal{C}_I$, relabeling gives
\begin{align}
\sum_I H_I \mathcal{C}_I
&=\frac{1}{2}\sum_I\big(H_I \mathcal{C}_I+H_{\sigma I}\mathcal{C}_{\sigma I}\big).
\label{eq-lit-closure-general}
\end{align}
If $H_{\sigma I}=H_I$, we may therefore replace $\mathcal{C}_I$ under the sum by $(\mathcal{C}_I+\mathcal{C}_{\sigma I})/2$. For $n_{\rm ex}$ independent commuting exchanges $\mathsf{P}_1,\ldots,\mathsf{P}_{n_{\rm ex}}$ that preserve $H$, the average is $2^{-n_{\rm ex}}\prod_{s=1}^{n_{\rm ex}}(1+\mathsf{P}_s)\,\mathcal{C}_I$. This is precisely $2^{-n_{\rm ex}}$ times the closure in tables~\ref{tab-quartic-networks} and~\ref{tab-three-networks}. We average before restricting any sums to distinct labels, so coincident labels carry no extra weights.

For real chain coefficients and the factorized polarization sums below, this symmetry holds if the exchanged charges lie at the ends of a \emph{common block} $B$ with the same word $w$ in both factors. This condition holds in every closure class of the three- and four-gluon squares (\S\,\ref{sec-pairing-classification}). Let the two chains end on lines $i$ and $i'$. The chain coefficient $\widehat\Gamma_i^{\mu_B}(w)$ in~\eqref{eq-quartic-networks-chain}, which carries the Lorentz indices $\mu_B$ of the gluons of $B$, is contracted gluon by gluon with a real symmetric tensor $\eta^{(r)}_{\mu_r\nu_r}$ independent of the hard labels. This tensor is either $\eta^{(r)}_{\mu\nu}=-g_{\mu\nu}$ or the physical projector $\eta^{(r)}_{\mu\nu}=d_{r,\mu\nu}$, the sum $d_r^{\mu\nu}=d^{\mu\nu}(q_r,n_r)$ over the physical polarizations of the gluon $r$, with a reference vector $n_r$ ($q_r\cdot n_r\neq0$) independent of the hard labels~\cite{Catani:2000pi}. If the other blocks have independently summed hard labels, their weight $H_{\mathrm{rest}}$ factors out,
\begin{align}
H_I
&=H_{\mathrm{rest}}
\widehat\Gamma_i^{\mu_B}(w)
\left(\prod_{r\in B}\eta^{(r)}_{\mu_r\nu_r}\right)
\widehat\Gamma_{i'}^{\nu_B}(w),
\qquad H_I=H_{\sigma I},\quad \sigma:(i\leftrightarrow i').
\label{eq-lit-common-block-closure}
\end{align}
Exchanging the two Lorentz-index tuples proves the second equality, even when independently summed labels coincide. For $\eta^{(r)}_{\mu\nu}=-g_{\mu\nu}$ the weight $H_I$ includes the common factor $(-1)^m$ displayed separately in~\eqref{B3-term}, which leaves the exchange symmetry unchanged. For the reduced current $\mathbf{J}_{\rm red}$ this choice gives the physical square on hard color singlets by the strong Ward identity (theorem~\paperref{w1-thm-ward}{6.1} and corollary~\paperref{w1-cor-polsum}{6.2} in~\cite{SoftGluons:I}). Section~\paperref{w1-sec-closure}{6.1} in~\cite{SoftGluons:III} gives the weighted form of the criterion for every pair of terms of $|\mathbf{J}_3|^2$ and $|\mathbf{J}_4|^2$.

\subsection{Bases of invariant tensors}
\label{app-tensors}

The tensor $\tau$ in~\eqref{reduced-term} factorizes into connected components. Through four soft gluons, these components reduce to the spanning sets~\eqref{tensor-bases}, with coefficients given by rational numbers times powers of $C_A$. These coefficients are the same for every simple Lie algebra. The PBW derivation in section~\paperref{sec-W4}{7.1} in~\cite{SoftGluons:III} uses this reduction both for the complete square and for the products of lower-order correlations subtracted to obtain $\bW_4$ (\S\,\ref{B3-connected}).

A term with $r_{\rm tot}$ surviving charges has $m-k$ structure constants in the chains of $t$, $m-k'$ in those of $t'$ and $k+k'-r_{\rm tot}$ in the block factors, hence $2m-r_{\rm tot}$ in all. Each component has an open index because every chain ends on a surviving charge. A component with just one open index vanishes for a simple Lie algebra, which has no invariant adjoint vector. For a connected component with $V$ trivalent vertices and $r$ external legs, counting edges gives the loop number $L=1+(V-r)/2$, also valid for a single $\delta$ with $V=0$. Since $V\le 2m-r_{\rm tot}\le 2m-r$, we have $0\le L\le m+1-r$. Through four gluons, $r$ is therefore at most five and the loop numbers at $r=2,3,4,5$ are at most $3,2,1,0$, respectively. We use the following spanning sets
\begin{align}\label{tensor-bases}
\begin{aligned}
r=2:&\quad \delta^{ab}\,,
\\
r=3:&\quad f^{abc}\,,
\\
r=4:&\quad \delta^{ab}\delta^{cd},\ \delta^{ac}\delta^{bd},\ \delta^{ad}\delta^{bc},\ \ \varphi^{d}_{abc},\ \varphi^{d}_{acb},\ \ d_A^{abcd}\,,
\\
r=5:&\quad \varphi^{a_5}_{a_1a_{\sigma(2)}a_{\sigma(3)}a_{\sigma(4)}}\,,\quad \sigma\in\mathfrak{S}_{\{2,3,4\}}\,,
\end{aligned}
\end{align}
each element multiplied by the power of $C_A$ that homogeneity in the structure constants requires. A component with $V$ structure constants has the factor $C_A^{V/2}$ in front of $\delta^{ab}$ or of a product of two Kronecker deltas, $C_A^{(V-1)/2}$ in front of $f^{abc}$, $C_A^{(V-2)/2}$ in front of a chain $\varphi^{d}_{abc}$ and $C_A^{(V-4)/2}$ in front of $d_A^{abcd}$. The five-index components are trees with $V=3$ and rational coefficients. For $\mathrm{SU}(N_c)$ the two- and three-index cases follow from Schur's lemma and charge conjugation. This automorphism reverses the sign of $d^{abc}$ and preserves any tensor built solely from structure constants, so that no $d^{abc}$ can appear.

The four-index one-loop tensors are spanned by the three $\delta\delta$'s, the two Jacobi-independent chains and the adjoint trace. The three orderings of the trace satisfy $\operatorname{Tr}_A(F_A^aF_A^cF_A^bF_A^d)-\operatorname{Tr}_A(F_A^aF_A^bF_A^cF_A^d)=\tfrac12C_A(\varphi^{d}_{abc}-\varphi^{d}_{acb})$, so a single quartic element suffices, and we choose the totally symmetric $d_A$ because it is invariant under relabelings. The adjoint trace is
\begin{align}\label{box-dA}
\operatorname{Tr}_A\big(F_A^aF_A^bF_A^cF_A^d\big) \,=\, d_A^{abcd} + \frac{C_A}{6}\big(\varphi^{d}_{acb}-2\varphi^{d}_{abc}\big)\,,
\end{align}
so its nonsymmetric part contributes only quadrupole tensors. The decomposition follows from (42) in~\cite{vanRitbergen:1998pn} at $R=A$, or (7.18) in~\cite{Cvitanovic:2008}. Choosing the primitive quartic tensor $\widehat d_A=d_A-c_A\delta_3$ defined in~\eqref{eq-quartic-primitive-adjoint} in place of $d_A$ shifts the $\delta\delta$ coefficients by terms proportional to $1/(N_A+2)$. The five-index trees are the Del Duca--Dixon--Maltoni basis~\cite{DelDuca:1999rs} of chains with the first and last indices fixed. The generator normalization $\operatorname{Tr}(\lambda^a\lambda^b)=\delta^{ab}$ used there gives structure constants $\sqrt{2}$ times ours, which matters in converting their half-ladder factors. The tensor $d_A^{abcd}$ and the quartic Casimirs are normalized as in~\cite{vanRitbergen:1998pn,Moch:2018wjh,Catani:2019nqv}.

\begin{lemma}
\label{lem-k33}
For any totally antisymmetric $f^{abc}$, in particular for the structure constants of any Lie algebra expressed in a basis orthonormal with respect to an invariant nondegenerate bilinear form (lemma~A.1.3 in~\cite{Chmutov:2012} and its corollary),
\begin{align}
\operatorname{Tr}_A\big(F_A^aF_A^bF_A^cF_A^aF_A^bF_A^c\big)=0,
\label{eq-quartic-k33-trace}
\end{align}
and consequently the non-planar two-point contraction of six structure constants and its three-point cut vanish,
\begin{align}
f^{abc_1}f^{c_1cc_2}f^{c_2de}\,f^{adc_3}f^{c_3cc_4}f^{c_4bh}=0,
\qquad
f^{abc_1}f^{c_1cc_2}f^{c_2de}\,f^{bdc_3}f^{c_3ch}=0 .
\label{eq-quartic-k33-cut}
\end{align}
\end{lemma}
In each case a relabeling of the summed indices fixes the free indices and reverses the sign of the contraction (appendix~\ref{app-quartic-D9}). This is the antisymmetry criterion of lemma~5.6.3 in~\cite{Chmutov:2012}.

A self-contraction at a vertex vanishes by antisymmetry. Through four gluons, only three of the remaining graphs with loops contain neither a bubble nor a triangle. The one-loop box has four open indices. The other two graphs come from the complete bipartite graph $K_{3,3}$, a hexagon with its three long diagonals. Cutting one edge gives the two-index graph (figure~\ref{fig-networks}d), while removing one vertex from $K_{3,3}$ gives the three-index graph. The box is reduced by~\eqref{box-dA}, and the two graphs obtained from $K_{3,3}$ vanish by lemma~\ref{lem-k33}. We reduce the remaining loop components using the bubble~\eqref{eq-f-contraction-2}, the triangle~\eqref{eq-f-contraction-3} and the Jacobi identity. The Jacobi identity alone reduces trees to the basis chains. The rational coefficients are therefore independent of the algebra (for five gluons see \S\,\ref{sec-B8}).

\vskip 5pt
The six four-index tensors in~\eqref{tensor-bases} are independent for $\mathrm{SU}(N_c)$ with $N_c\geq4$ by~\eqref{eq-deep-four-tensor-gram-determinants}. The change from $\widehat d_A$ in the Gram matrix to $d_A$ here only adds a combination of the first three tensors. For $\mathrm{SO}(5)$, $\mathrm{SO}(6)$ and $\mathrm{SO}(7)$, exact computation gives independence at each rank in~\eqref{tensor-bases}. For $\mathrm{SU}(2)$ and $\mathrm{SU}(3)$ the four-index set is dependent because $d_A=c_A\delta_3$ (\S\,\ref{B6-primitive}). The reductions are identities among tensors and remain valid there, but the decomposition is not unique. The mirror pairing in theorem~\ref{B3-parity} removes terms with an odd {\it total} number of open indices. Two odd-rank components, such as a pair of $f^{abc}$ tensors, are allowed by this rule.

\subsection{Full and connected correlations}\label{B3-connected}

Relating full and connected correlations requires the master identity for more than two groups. For the current on a hard line $i$, the irreducible kernels $\mathbf{K}_i(B)$ are the coefficients of the logarithm of the generating series of the currents $\mathbf{J}_i(B)$ in commuting nilpotent markers,~\paperIeq{magnus-generating}{3.10} in~\cite{SoftGluons:I}. In the logarithm an ordered product of $k$ blocks has the coefficient $(-1)^{k-1}/k$, and its $k!$ orders sum to $k!$ times the normalized symmetric product. Retaining the operator order so that the block currents need not commute, we obtain
\begin{align}
\mathbf{K}_i(B)
&=\sum_{P\in\Pi(B)}(-1)^{|P|-1}(|P|-1)!
\operatorname{Sym}\big(\mathbf{J}_i(B_1),\ldots,\mathbf{J}_i(B_{|P|})\big),
\nonumber\\*
\mathbf{J}_i(B)
&=\sum_{P\in\Pi(B)}
\operatorname{Sym}\big(\mathbf{K}_i(B_1),\ldots,\mathbf{K}_i(B_{|P|})\big),
\qquad P=\{B_1,\ldots,B_{|P|}\},
\label{eq-current-log-partitions}
\end{align}
where $\Pi(B)$ is the set of partitions of $B$. The first coefficient is the M\"obius function $\mu(P,\hat1)$, $\hat1=\{B\}$, of the partition lattice ((3.37) in~\cite{Stanley:EC1}). The second line reproduces equation~\paperIeq{pbw-collect}{A.7} in~\cite{SoftGluons:I}. To show that $\mathbf{K}_i(B)$ contains a single hard-line charge, one also uses the shuffle property of the ordered eikonal weights.

The same partition formula defines the connected correlations $\bW(B)$ of the squared current. Equivalently, the logarithm of the generating functional for the squares yields $\bW$ ((\paperref{eq-exponentiation}{1.2}) and (\paperref{w4-gf}{5.13})--(\paperref{w4-gf-exp}{5.14}) in~\cite{SoftGluons:III}). On color singlets this prescription defines the irreducible correlations (section~8 in~\cite{Catani:2019nqv}). For example, the three-gluon square $|\mathbf{J}(123)|^2$ equals
\begin{align}
\frac{1}{6}\{\mathbf{W}(1),\mathbf{W}(2),\mathbf{W}(3)\}
+\frac{1}{2}\sum_{\{r,s,t\}=\{1,2,3\},\ s<t}
\{\mathbf{W}(r),\mathbf{W}(st)\}
+\mathbf{W}(123),
\label{eq-lit-squared-cumulants}
\end{align}
where the middle sum has three terms. We define the connected correlation $\bW(123)$ by subtracting the first two terms, which contain only products of lower-order correlations. For Wilson lines, connectedness refers to the color factors in the exponent (theorem~2.1 in~\cite{Gardi:2013ita}).

At arbitrary multiplicity the inverse relation, equation~(\paperref{W-recursion}{2.17}) in~\cite{SoftGluons:III}, assigns a symmetrized product of squared currents to each partition $P$. We first reduce each square to a sum of symmetrized products of charges as in~\eqref{reduced-term}. Each ordering then contains $g=|P|$ groups to which we apply~\eqref{master-identity}, with up to four groups for four gluons.

\section{Color identities with all contact terms}\label{sec-B4}

We retain all contact terms in the two-, three- and four-gluon pairings for arbitrary representations on the full hard color space. At three gluons the last two of the six triple identities require products of five and six charges. At four gluons the five color factors give fifteen pairings in a one-step cyclic ordering of the soft indices. Four further identities in \S\,\ref{sec-quartic-four-further} account for other relative permutations. Table~\ref{tab-quartic-status} lists the operators that occur after we sum over hard labels and combine each interference with its conjugate.

When an exchange such as $+(k\leftrightarrow m)$ is included, the identity reduces the endpoint-symmetrized closure of the pairing. This closure can replace the bare pairing under the hard-label sums when the weight is invariant under the exchanges, with the averaging factor of \S\,\ref{sec-physical-endpoint-closures}.

\subsection{Czakon identities}\label{sec-B4-czakon}
We denote a pairing by its two color factors joined by $\otimes$, with the brackets in each formula fixing the operator ordering. For two soft gluons we use the two identities with dipole contact terms given by (B.6) and the following display in~\cite{Czakon:2011ve}. The contracted commutator for the pairing $(f\mathbf{T})\otimes(\mathbf{T}\mathbf{T})$ vanishes for distinct labels and gives a dipole when $k$ coincides with just one of $i,j$,
\begin{align}
i f^{abc}[\{\mathbf{T}_i^a,\mathbf{T}_j^b\},\mathbf{T}_k^c]
=2C_A(\delta_{ik}-\delta_{jk})\mathbf{D}_{ij}.
\label{Czakon-id-1}
\end{align}
Applying the Leibniz rule to the commutator gives
\begin{align*}
i f^{abc}[\{\mathbf{T}_i^a,\mathbf{T}_j^b\},\mathbf{T}_k^c]
&=-\delta_{ik}f^{abc}f^{acd}\{\mathbf{T}_i^d,\mathbf{T}_j^b\}
 -\delta_{jk}f^{abc}f^{bcd}\{\mathbf{T}_i^a,\mathbf{T}_j^d\}
\\*
&=C_A(\delta_{ik}-\delta_{jk})\{\mathbf{T}_i^a,\mathbf{T}_j^a\}.
\end{align*}

Closed under $j\leftrightarrow l$, the pairing $(\mathbf{T}\mathbf{T})\otimes(\mathbf{T}\mathbf{T})$ gives the anticommutator of two dipoles, with dipole contact terms:
\begin{align}
&\big\{\{\mathbf{T}_i^a,\mathbf{T}_j^b\},
          \{\mathbf{T}_k^a,\mathbf{T}_l^b\}\big\}
 +\big\{\{\mathbf{T}_i^a,\mathbf{T}_l^b\},
          \{\mathbf{T}_k^a,\mathbf{T}_j^b\}\big\}
\nonumber\\*
&=8\{\mathbf{D}_{ik},\mathbf{D}_{jl}\}
 +2C_A\Big(3\delta_{il}\delta_{jk}\mathbf{D}_{ij}
           +3\delta_{ij}\delta_{kl}\mathbf{D}_{ik}
\nonumber\\*
&\hspace{7em}{}-2\delta_{ij}\delta_{jk}\mathbf{D}_{il}
           -2\delta_{ij}\delta_{jl}\mathbf{D}_{ik}
 -2(\delta_{ik}\delta_{kl}+\delta_{jk}\delta_{kl})\mathbf{D}_{ij}\Big).
\label{Czakon-id-2}
\end{align}
Subtracting the dipole anticommutator leaves six terms with two commutators each, which appendix~\ref{app-czakon-proof} reduces. If all labels coincide, the result is $16C_i^2-4C_AC_i$.
The bare pairing, before its $(j\leftrightarrow l)$ image is added, reduces to
\begin{align}
\big\{\{\mathbf{T}_i^a,\mathbf{T}_j^b\},
          \{\mathbf{T}_k^a,\mathbf{T}_l^b\}\big\}
&=4\{\mathbf{D}_{ik},\mathbf{D}_{jl}\}
 +2C_A\Big(2\delta_{il}\delta_{jk}\mathbf{D}_{ij}
           +\delta_{ij}\delta_{kl}\mathbf{D}_{ik}
           -\delta_{ij}\delta_{ik}\mathbf{D}_{il}
           -\delta_{ij}\delta_{il}\mathbf{D}_{ik}
\nonumber\\*
&\qquad\qquad\qquad\qquad\quad
           -\delta_{ik}\delta_{il}\mathbf{D}_{ij}
           -\delta_{jk}\delta_{jl}\mathbf{D}_{ij}\Big),
\label{Czakon-id-2-bare}
\end{align}
which appendix~\ref{app-czakon-proof} proves by the same method. Since the outer anticommutator is symmetric, the image under $i\leftrightarrow k$ is the same operator as the image under $j\leftrightarrow l$: \eqref{Czakon-id-2} is the closure of the bare pairing under the exchange of either pair of charges sharing an index. The bare pairing also follows from~(6.7) in~\cite{Somogyi:2005xz}.

\subsection{Triple identities}\label{sec-B4-triple}
The three-gluon current has three color structures, $ff\mathbf{T}$, $i f\mathbf{T}\mathbf{T}$ and $\mathbf{T}\mathbf{T}\mathbf{T}${. Of the six pairings, the first two reduce by elementary contractions and the first Czakon identity. The next two follow by summing the four-charge relations (B.7), (B.9) and (B.11) in~\cite{Catani:2019nqv} over the orderings within the braces (appendix~\ref{app-triple-first-four}). We derive the remaining two identities for five and six charges in appendices~\ref{app-fifth-proof} and~\ref{app-sixth-proof}.}

The two pairings of $ff\mathbf{T}$ with a factor that carries a structure constant reduce to dipoles, $(ff\mathbf{T})\otimes(ff\mathbf{T})$ for arbitrary labels and $(ff\mathbf{T})\otimes(f\mathbf{T}\mathbf{T})$ only where $k$ coincides with $i$ or $j$:
\begin{align}
f^{abe}f^{ecd}f^{bcg}f^{gah}\mathbf{T}_i^d\mathbf{T}_j^h
&=-\frac{C_A^2}{2}\mathbf{D}_{ij},
\label{eq-triple-ff-ff}\\
i f^{abd}f^{bce}f^{eah}
[\{\mathbf{T}_i^d,\mathbf{T}_j^c\},\mathbf{T}_k^h]
&=C_A^2(\delta_{jk}-\delta_{ik})\mathbf{D}_{ij}.
\label{eq-triple-ff-fTT}
\end{align}

With two structure constants and four charges, the pairings $(ff\mathbf{T})\otimes(\mathbf{T}\mathbf{T}\mathbf{T})$ and $(f\mathbf{T}\mathbf{T})\otimes(f\mathbf{T}\mathbf{T})$ give the quadrupole~\eqref{def-quadrupole} at distinct labels, with dipole contact terms:
\begin{align}
 &f^{cde}f^{eab}
 \big\{\mathbf{T}_m^b,
       \{\mathbf{T}_i^c,\mathbf{T}_k^d,\mathbf{T}_l^a\}\big\}
 =6\mathbf{Q}_{iklm}
 +\frac{3C_A^2}{2}
   (\delta_{il}+\delta_{kl})(\delta_{im}-\delta_{km})\mathbf{D}_{ik},
\label{eq-triple-ff-TTT}\\[0.5em]
 &f^{cde}f^{eab}
 \big\{\{\mathbf{T}_i^c,\mathbf{T}_l^a\},
       \{\mathbf{T}_m^b,\mathbf{T}_k^d\}\big\}
 \nonumber\\*
 &=4\mathbf{Q}_{iklm}
 +C_A^2\Bigl(
   (\delta_{il}\delta_{im}+\delta_{kl}\delta_{km}
        -\delta_{il}\delta_{km})\mathbf{D}_{ik}
   +\delta_{ik}(\delta_{im}-2\delta_{lm})\mathbf{D}_{il}
   +\delta_{ik}\delta_{il}\mathbf{D}_{im}\Bigr).
\label{eq-triple-fTT-fTT}
\end{align}

With one structure constant, the pairing $(f\mathbf{T}\mathbf{T})\otimes(\mathbf{T}\mathbf{T}\mathbf{T})$ is reduced by taking its closure under $k\leftrightarrow m$. Its commutator has no term at distinct labels. At coincident labels, it gives dipole anticommutators, quadrupoles and dipoles:
\begin{align}\label{eq-triple-fifth}
&i f^{abd}\Big[
 \{\mathbf{T}_i^a,\mathbf{T}_j^b,\mathbf{T}_k^c\},
 \{\mathbf{T}_l^d,\mathbf{T}_m^c\}\Big]+(k\leftrightarrow m)
\nonumber\\
&\quad=12C_A(\delta_{il}-\delta_{jl})
 \{\mathbf{D}_{ij},\mathbf{D}_{km}\}
\nonumber\\
&\qquad+6\Bigl(
 (\delta_{im}-\delta_{ik})\mathbf{Q}_{jlmk}
 +(\delta_{jk}-\delta_{jm})\mathbf{Q}_{likm}
 +(\delta_{lm}-\delta_{kl})\mathbf{Q}_{ijkm}\Bigr)
\nonumber\\
&\qquad+\frac{3C_A^2}{2}\Bigl(
 7(\delta_{il}-\delta_{jl})
   (\delta_{ik}\delta_{jm}+\delta_{im}\delta_{jk})
 -6(\delta_{il}\delta_{ik}\delta_{im}
     -\delta_{jl}\delta_{jk}\delta_{jm})
\nonumber\\
&\hspace{6em}
 +4(\delta_{jl}\delta_{ik}\delta_{im}
     -\delta_{il}\delta_{jk}\delta_{jm})\Bigr)\mathbf{D}_{ij}.
\end{align}
Each of the three quadrupole terms is symmetric under $k\leftrightarrow m$, because its coefficient and its quadrupole are both antisymmetric. For real kinematic weights the relative phase selects the commutator in~\eqref{eq-triple-fifth} by~\eqref{eq-lit-interference-phase}. The corresponding outer anticommutator gives the auxiliary identity
\begin{align}\label{eq-fifth-anticommutator}
&i f^{abd}\Big\{
 \{\mathbf{T}_i^a,\mathbf{T}_j^b,\mathbf{T}_k^c\},
 \{\mathbf{T}_l^d,\mathbf{T}_m^c\}\Big\}+(k\leftrightarrow m)
\nonumber\\
&\quad=24i\big\{\mathbf{F}_{ijl},\mathbf{D}_{km}\big\}
\nonumber\\
&\qquad+3iC_A\Bigl(
 3\delta_{lm}(\delta_{ik}+\delta_{jk})
 +3\delta_{kl}(\delta_{im}+\delta_{jm})
\nonumber\\
&\hspace{5.2em}
 +2(\delta_{ik}\delta_{jm}+\delta_{im}\delta_{jk})
 -4(\delta_{ik}\delta_{im}+\delta_{jk}\delta_{jm}
     +\delta_{kl}\delta_{lm})\Bigr)
 \mathbf{F}_{ijl}
\nonumber\\
&\qquad+6iC_A\Bigl(
 \delta_{il}(\delta_{jk}-\delta_{jm})
 -\delta_{jl}(\delta_{ik}-\delta_{im})\Bigr)
 \mathbf{F}_{klm},
\end{align}
with the tripole~\eqref{eq-tripole-dipoles} (proof in appendix~\ref{app-fifth-anticommutator}).

Without structure constants, the pairing $(\mathbf{T}\mathbf{T}\mathbf{T})\otimes(\mathbf{T}\mathbf{T}\mathbf{T})$ is reduced by taking its closure under $i_2\leftrightarrow j_2$ and $i_3\leftrightarrow j_3$. For distinct labels, this closure is a symmetrized product of three dipoles. The sum over the $24$ relabelings permutes the three pairs $(i_1,j_1)$, $(i_2,j_2)$, $(i_3,j_3)$ in all $3!$ ways and exchanges the two endpoints in zero or two of the pairs. The left-hand side has four terms.
\begin{align}
&\Big\{\{\mathbf{T}_{i_1}^{a_1},\mathbf{T}_{i_2}^{a_2},
\mathbf{T}_{i_3}^{a_3}\},
\{\mathbf{T}_{j_1}^{a_1},\mathbf{T}_{j_2}^{a_2},
\mathbf{T}_{j_3}^{a_3}\}\Big\}+(i_2\leftrightarrow j_2)+(i_3\leftrightarrow j_3)
\nonumber\\
&=48\{\mathbf{D}_{i_1j_1},\mathbf{D}_{i_2j_2},\mathbf{D}_{i_3j_3}\}
\nonumber\\
&\quad+\frac{1}{2}\sum_{\text{24 relabelings}}
\Bigl( -36C_A\delta_{i_1j_1}\delta_{i_1i_2}
       \{\mathbf{D}_{i_1j_2},\mathbf{D}_{i_3j_3}\}
\nonumber\\
&\hspace{4em}
 +27C_A\delta_{i_1i_2}\delta_{j_1j_2}
       \{\mathbf{D}_{i_1j_1},\mathbf{D}_{i_3j_3}\}
 +42\delta_{i_1i_2}\delta_{j_1i_3}
       \mathbf{Q}_{j_3j_1j_2i_1}
\nonumber\\
&\hspace{4em}
 +C_A^2\delta_{j_1j_2}\delta_{j_1j_3}
 \big(24\delta_{j_1i_2}\delta_{j_1i_3}
     -60\delta_{i_1i_2}\delta_{j_1i_3}
     +31\delta_{i_1i_2}\delta_{i_1i_3}\big)
 \mathbf{D}_{i_1j_1}
\nonumber\\
&\hspace{4em}
 +9C_A^2\delta_{i_1j_1}\delta_{i_1i_3}
 \delta_{i_2j_2}\delta_{i_2j_3}\mathbf{D}_{i_1i_2}\Bigr).
\label{eq:triple-sixth-result}
\end{align}
The even-endpoint restriction loses no placement: it halves every orbit multiplicity, as appendix~\ref{app-sixth-proof} proves. The factor $1/2$ does not average the four terms on the left. When all six labels are equal, the result is
\begin{align*}
288C_i^3-216C_AC_i^2+48C_A^2C_i.
\end{align*}

\paragraph{Four-charge contractions on two and three lines.} For two hard lines, $(i,k,l,m)=(1,2,1,2)$, the fourth identity~\eqref{eq-triple-fTT-fTT} gives $2f^{abe}f^{cde}\{\mathbf{T}_1^a,\mathbf{T}_1^c\}\{\mathbf{T}_2^b,\mathbf{T}_2^d\}=4\mathbf{Q}_{1212}-C_A^2\mathbf{D}_{12}$. Thus the structure $f^{abe}f^{cde}\{\mathbf{T}_1^a,\mathbf{T}_1^c\}\{\mathbf{T}_2^b,\mathbf{T}_2^d\}+\tfrac12C_A^2\mathbf{D}_{12}$ reduces to $2\mathbf{Q}_{1212}$. Equation~(17) in~\cite{Almelid:2015jia} contains this combination. With color conservation, the three-loop soft anomalous dimension (7) there also contains the three-line contraction $f^{abe}f^{cde}\{\mathbf{T}_i^a,\mathbf{T}_i^d\}\mathbf{T}_j^b\mathbf{T}_k^c$. The two-line operator $S_1$ defined by (6.45) in~\cite{Becher:2023mtx} is the negative of the four-charge contraction and equals $-2\mathbf{Q}_{1212}+\tfrac12C_A^2\mathbf{D}_{12}$.

\subsection{Derivation from the master identity}
\label{sec-identities}

The Czakon and triple identities are instances of~\eqref{master-identity} with the kinematic weight stripped off and the hard labels kept as free symbols. A merged block then contributes a chain multiplied by Kronecker deltas that equate the labels of its charges. The reduction of \S\,\ref{sec-reduction} yields the identities in the fully symmetrized form of \S\,\ref{sec-correlations}, which agrees with the forms above once the symmetrized correlations are converted.

\vskip 3pt
{\it $(f\bT)\otimes(\bT\bT)$.} With $[\{\bT_i^a,\bT_j^b\},\bT_k^c]=2\big(\Sym(\bT_i^a,\bT_j^b)\,\bT_k^c-\bT_k^c\,\Sym(\bT_i^a,\bT_j^b)\big)$, the fully symmetrized three-charge terms cancel between the two orders, the three-charge blocks cancel by the reversal property, and the two-charge blocks, with the block factors $\pm\tfrac12[\bT_i^a,\bT_k^c]$ and $\pm\tfrac12[\bT_j^b,\bT_k^c]$, add:
\begin{align*}
if^{abc}\big[\{\bT_i^a,\bT_j^b\},\bT_k^c\big] &\,=\, 2\,i f^{abc}\Big(\Sym\big([\bT_i^a,\bT_k^c],\bT_j^b\big)+\Sym\big(\bT_i^a,[\bT_j^b,\bT_k^c]\big)\Big)
\\*
&\,=\, 2C_A\big(\delta_{ik}-\delta_{jk}\big)\bD_{ij}\,,
\end{align*}
reproducing~\eqref{Czakon-id-1}. {\it $(\bT\bT)\otimes(\bT\bT)$.} The second identity is the case of two groups of two charges with the tensor $\delta^{ac}\delta^{bd}$; the reduction gives
\begin{align}\label{czakon-2}
&\big\{\{\bT_i^a,\bT_j^b\},\{\bT_k^a,\bT_l^b\}\big\}+\big\{\{\bT_i^a,\bT_l^b\},\{\bT_k^a,\bT_j^b\}\big\}
\nonumber\\ &\quad
\,=\, 16\,\Sym\big(\bT_i^a,\bT_k^a,\bT_j^b,\bT_l^b\big)
+2C_A\big[\delta_{ij}\delta_{kl}\bD_{ik}+\delta_{il}\delta_{jk}\bD_{ij}\big]
\nonumber\\ &\qquad
-\tfrac43C_A\big[\delta_{ij}\delta_{ik}\bD_{il}+\delta_{ij}\delta_{il}\bD_{ik}+\delta_{ik}\delta_{il}\bD_{ij}+\delta_{jk}\delta_{jl}\bD_{ij}\big]\,,
\end{align}
which gives~\eqref{Czakon-id-2} after converting the symmetric product of four charges to a dipole anticommutator,
\begin{align*}
16\,\Sym\big(\bT_i^a,\bT_k^a,\bT_j^b,\bT_l^b\big)-8\{\bD_{ik},\bD_{jl}\}
\,=\,& 4C_A\big[\delta_{ij}\delta_{kl}\bD_{ik}+\delta_{il}\delta_{jk}\bD_{ij}\big]
\\* &
-\tfrac83C_A\big[\delta_{ij}\delta_{ik}\bD_{il}+\delta_{ij}\delta_{il}\bD_{ik}+\delta_{ik}\delta_{il}\bD_{ij}+\delta_{jk}\delta_{jl}\bD_{ij}\big]\,.
\end{align*}
The contact terms of the two forms therefore differ: the coefficients $2C_A$ and $-\tfrac43C_A$ of the fully symmetrized form~\eqref{czakon-2} become $6C_A$ and $-4C_A$ in~\eqref{Czakon-id-2}.

{\it The triple identities.} The six triple identities~\eqref{eq-triple-ff-ff}--\eqref{eq-triple-fifth} and~\eqref{eq:triple-sixth-result} follow by the same reduction. For example, using the unnormalized braces defined in~\eqref{def-symmetrization},
\begin{align*}
f^{cde}f^{eab}\big\{\bT_m^b,\{\bT_i^c,\bT_k^d,\bT_l^a\}\big\}
&\,=\, 6\,\bQsym_{iklm}+\tfrac32C_A^2\big(\delta_{il}\delta_{im}-\delta_{kl}\delta_{km}\big)\bD_{ik}
\\*
&\,=\, 6\,\bQ_{iklm}+\tfrac{3C_A^2}{2}\big(\delta_{il}+\delta_{kl}\big)\big(\delta_{im}-\delta_{km}\big)\bD_{ik}\,,
\end{align*}
where the second form,~\eqref{eq-triple-ff-TTT}, follows from the first by~\eqref{Q-relation}. At $m=4$ the reduction of \S\,\ref{sec-reduction} applies to every pairing as well. The fifteen quartic identities and the four further ones are stated pairing by pairing in \S\S\,\ref{sec-quartic}--\ref{sec-quartic-four-further} and proved in appendix~\ref{app-quartic-proofs}.

\subsection{Quartic identities}
\label{sec-quartic}
If we suppress the chain coefficients, real signs, parton labels and the operator symmetrizations associated with them, the five color factors of the four-gluon current are
\begin{align}
\mathbf{J}^{a_1a_2a_3a_4}\sim{}
&\mathbf{T}^{a_1}\mathbf{T}^{a_2}\mathbf{T}^{a_3}\mathbf{T}^{a_4}
\oplus i f^{a_1a_2c}\mathbf{T}^c\mathbf{T}^{a_3}\mathbf{T}^{a_4}
\nonumber\\
&\oplus f^{a_1a_2b}f^{ba_3c}\mathbf{T}^c\mathbf{T}^{a_4}
\oplus f^{a_1a_2b}f^{a_3a_4c}\mathbf{T}^b\mathbf{T}^c
\nonumber\\
&\oplus i f^{a_1a_2c_1}f^{c_1a_3c_2}f^{c_2a_4c_3}
 \mathbf{T}^{c_3}.
\label{eq-quartic-color-structures}
\end{align}
Counting charges and structure constants, we call them $\mathbf{T}\mathbf{T}\mathbf{T}\mathbf{T}$, $f\mathbf{T}\mathbf{T}\mathbf{T}$, $ff\mathbf{T}\mathbf{T}$ and $fff\mathbf{T}$. The two $ff\mathbf{T}\mathbf{T}$ color factors differ in topology. In the \emph{chain} $f^{a_1a_2b}f^{ba_3c}\mathbf{T}^c\mathbf{T}^{a_4}$ the two structure constants share an index. Three soft indices lie on the $ff$ tree, while the fourth is carried by a charge. In the \emph{split} $f^{a_1a_2b}f^{a_3a_4c}\mathbf{T}^b\mathbf{T}^c$ the two structure constants are disjoint and each carries two soft indices. Counting them separately gives five color factors and therefore $\binom{5}{2}+5=15$ unordered pairs of color factors, the structure pairs.

\paragraph{Relative permutations.} We read the soft indices of each color factor in the order shown in~\eqref{eq-quartic-color-structures}. A pairing is then fixed by the relative permutation that assigns the index slots of the second factor to those of the first. The quartic identities treat the \emph{one-step cyclic} pairing, in which the second factor carries the indices of the first shifted by one slot,
\begin{align*}
(a_1,a_2,a_3,a_4)\otimes(a_2,a_3,a_4,a_1),
\qquad\text{written below as}\qquad
(a,b,c,d)\otimes(b,c,d,a).
\end{align*}
Thus in~\eqref{eq-quartic-fff-fff} the first $fff\mathbf{T}$ carries $(a,b,c,d)$ and the second $(b,c,d,a)$, and in~\eqref{eq-quartic-ff-split-split} the two split color factors are $f^{abc_1}f^{cdc_2}$ and $f^{bcc_3}f^{dac_4}$. When one factor is the fully symmetrized brace $\mathbf{T}\mathbf{T}\mathbf{T}\mathbf{T}$, all relative permutations are equivalent up to a relabeling of the partons, and the pairing is unique, as in~\eqref{eq-quartic-fff-T4}, \eqref{eq-quartic-ff-T4-chain}, \eqref{eq-quartic-ff-T4-split}, \eqref{eq-quartic-fTTT-T4} and \eqref{eq-quartic-T4-T4}. When both factors carry structure constants, other relative permutations of the four indices are in general inequivalent contractions; \S\,\ref{sec-pairing-classification} classifies those that occur in the square of the four-gluon current, and \S\,\ref{sec-quartic-four-further} reduces the four that need an identity of their own.

\paragraph{Reducible pairings and pairings with~$\widehat{d}_A$.} Seven of the fifteen pairings contain the triangle contraction $f^{abc_1}f^{c_1cc_2}f^{bcc_3}$, which~\eqref{eq-quartic-common-triangle} reduces to $-\tfrac{C_A}{2}f^{ac_2c_3}$. The remaining factors reduce to a pure structure-constant contraction or to a Czakon or triple identity (table~\ref{tab-quartic-status}), and their right-hand sides contain only $\mathbf{Q}$, $\{\mathbf{D},\mathbf{D}\}$ and dipoles. The other eight contain the primitive quartic operator. Where $\widehat{d}_A$ appears, it enters through the decomposition~\eqref{eq-quartic-adjoint-ring} of the ordered adjoint trace into $\widehat{d}_A$, the sum $\delta_3$ of the three products of Kronecker deltas and two $ff$ trees. For $\mathrm{SU}(N_c)$,~(6.22) in~\cite{Becher:2023mtx} writes the same trace in terms of $\delta^{ab}$, $f^{abc}$ and the symmetric invariant $d^{abc}$.

\paragraph{Bare pairings and closures.} Of the fifteen quartic identities, ten reduce the bare pairing. For the other five we reduce only the endpoint-symmetrized closure (table~\ref{tab-quartic-status}). Its relabeling symmetries allow us to collect the contact terms into the orbits tabulated in appendix~\ref{app-quartic-D8}.

\begin{table}[htbp]
\centering
\scriptsize
\setlength{\tabcolsep}{2.5pt}
\renewcommand{\arraystretch}{1.15}
\begin{tabular}{@{}>{\raggedright\arraybackslash}p{26mm}cc>{\raggedright\arraybackslash}p{19mm}l>{\raggedright\arraybackslash}p{34mm}ll@{}}
\hline
Pairing & Identity & $f$, $\mathbf{T}$ & Object & Distinct labels & Operators by layer & Source & Proof\\
\hline
$f\mathbf{T}\otimes\mathbf{T}\mathbf{T}$ & \eqref{Czakon-id-1} & 1, 3 & bare & $0$ & $C_A\mathbf{D}$ & \cite{Czakon:2011ve} & \ref{sec-B4-czakon}\\
$\mathbf{T}\mathbf{T}\otimes\mathbf{T}\mathbf{T}$ & \eqref{Czakon-id-2} & 0, 4 & $+(j\leftrightarrow l)$ & $8\{\mathbf{D},\mathbf{D}\}$ & $\{\mathbf{D},\mathbf{D}\}$; $C_A\mathbf{D}$ & \cite{Czakon:2011ve} & \ref{app-czakon-proof}\\
\hline
$ff\mathbf{T}\otimes ff\mathbf{T}$ & \eqref{eq-triple-ff-ff} & 4, 2 & bare & $-\tfrac12C_A^2\mathbf{D}$ & $C_A^2\mathbf{D}$ & elementary & \ref{app-first-proof}\\
$ff\mathbf{T}\otimes f\mathbf{T}\mathbf{T}$ & \eqref{eq-triple-ff-fTT} & 3, 3 & bare & $0$ & $C_A^2\mathbf{D}$ & \eqref{Czakon-id-1} & \ref{app-second-proof}\\
$ff\mathbf{T}\otimes\mathbf{T}\mathbf{T}\mathbf{T}$ & \eqref{eq-triple-ff-TTT} & 2, 4 & bare & $6\mathbf{Q}$ & $\mathbf{Q}$; $C_A^2\mathbf{D}$ & \cite{Catani:2019nqv} & \ref{app-third-proof}\\
$f\mathbf{T}\mathbf{T}\otimes f\mathbf{T}\mathbf{T}$ & \eqref{eq-triple-fTT-fTT} & 2, 4 & bare & $4\mathbf{Q}$ & $\mathbf{Q}$; $C_A^2\mathbf{D}$ & \cite{Catani:2019nqv} & \ref{app-fourth-proof}\\
$f\mathbf{T}\mathbf{T}\otimes\mathbf{T}\mathbf{T}\mathbf{T}$ & \eqref{eq-triple-fifth} & 1, 5 & $+(k\leftrightarrow m)$ & $0$ & $\mathbf{Q}$, $C_A\{\mathbf{D},\mathbf{D}\}$; $C_A^2\mathbf{D}$ & this work & \ref{app-fifth-proof}\\
$\mathbf{T}\mathbf{T}\mathbf{T}\otimes\mathbf{T}\mathbf{T}\mathbf{T}$ & \eqref{eq:triple-sixth-result} & 0, 6 & $+(i_r\leftrightarrow j_r)$, $r=2,3$ & $48\{\mathbf{D},\mathbf{D},\mathbf{D}\}$ & $\{\mathbf{D},\mathbf{D},\mathbf{D}\}$; $\mathbf{Q}$, $C_A\{\mathbf{D},\mathbf{D}\}$; $C_A^2\mathbf{D}$ & this work & \ref{app-sixth-proof}\\
\hline
$fff\mathbf{T}\otimes fff\mathbf{T}$ & \eqref{eq-quartic-fff-fff} & 6, 2 & bare & $-\tfrac14C_A^3\mathbf{D}$ & $C_A^3\mathbf{D}$ & elementary & \ref{app-quartic-D3}\\
$fff\mathbf{T}\otimes ff\mathbf{T}\mathbf{T}$, chain & \eqref{eq-quartic-fff-ff-chain} & 5, 3 & bare & $0$ & $C_A^3\mathbf{D}$ & \eqref{Czakon-id-1} & \ref{app-quartic-D3}\\
$fff\mathbf{T}\otimes ff\mathbf{T}\mathbf{T}$, split & \eqref{eq-quartic-fff-ff-split} & 5, 3 & bare & $0$ & $C_A^3\mathbf{D}$ & \eqref{Czakon-id-1} & \ref{app-quartic-D3}\\
$fff\mathbf{T}\otimes f\mathbf{T}\mathbf{T}\mathbf{T}$ & \eqref{eq-quartic-fff-fTTT} & 4, 4 & bare & $3C_A\mathbf{Q}$ & $C_A\mathbf{Q}$; $C_A^3\mathbf{D}$ & $\tfrac{C_A}{2}$\eqref{eq-triple-ff-TTT} & \ref{app-quartic-D3}\\
$fff\mathbf{T}\otimes\mathbf{T}\mathbf{T}\mathbf{T}\mathbf{T}$ & \eqref{eq-quartic-fff-T4} & 3, 5 & bare & $0$ & $\widehat{d}_A$, $C_A\mathbf{Q}$, $C_A^2\{\mathbf{D},\mathbf{D}\}$; $C_A^3\mathbf{D}$ & this work & \ref{app-quartic-D4}\\
$ff\mathbf{T}\mathbf{T}\otimes ff\mathbf{T}\mathbf{T}$, chain--chain & \eqref{eq-quartic-ff-ff-triangle} & 4, 4 & bare & $2C_A\mathbf{Q}$ & $C_A\mathbf{Q}$; $C_A^3\mathbf{D}$ & $\tfrac{C_A}{2}$\eqref{eq-triple-fTT-fTT} & \ref{app-quartic-D3}\\
$ff\mathbf{T}\mathbf{T}\otimes ff\mathbf{T}\mathbf{T}$, chain--split & \eqref{eq-quartic-ff-ff-triangle} & 4, 4 & bare & $2C_A\mathbf{Q}$ & $C_A\mathbf{Q}$; $C_A^3\mathbf{D}$ & $\tfrac{C_A}{2}$\eqref{eq-triple-fTT-fTT} & \ref{app-quartic-D3}\\
$ff\mathbf{T}\mathbf{T}\otimes ff\mathbf{T}\mathbf{T}$, split--split & \eqref{eq-quartic-ff-split-split} & 4, 4 & bare & $\mathbf{T}^4$ layer & $\widehat{d}_A$, $C_A\mathbf{Q}$, $C_A^2\{\mathbf{D},\mathbf{D}\}$; $C_A^3\mathbf{D}$ & this work & \ref{app-quartic-D5}\\
$ff\mathbf{T}\mathbf{T}\otimes f\mathbf{T}\mathbf{T}\mathbf{T}$, chain & \eqref{eq-quartic-ff-fTTT-triangle} & 3, 5 & $+(k\leftrightarrow m)$ & $0$ & $C_A\mathbf{Q}$, $C_A^2\{\mathbf{D},\mathbf{D}\}$; $C_A^3\mathbf{D}$ & $\tfrac{C_A}{2}$\eqref{eq-triple-fifth} & \ref{app-quartic-D3}\\
$ff\mathbf{T}\mathbf{T}\otimes f\mathbf{T}\mathbf{T}\mathbf{T}$, split & \eqref{eq-quartic-ff-fTTT-split} & 3, 5 & bare & $0$ & $\widehat{d}_A$, $C_A\mathbf{Q}$, $C_A^2\{\mathbf{D},\mathbf{D}\}$; $C_A^3\mathbf{D}$ & this work & \ref{app-quartic-D6}\\
$ff\mathbf{T}\mathbf{T}\otimes\mathbf{T}\mathbf{T}\mathbf{T}\mathbf{T}$, chain & \eqref{eq-quartic-ff-T4-chain} & 2, 6 & $+(j\leftrightarrow m)$ & $48\{\mathbf{Q},\mathbf{D}\}$ & $\{\mathbf{Q},\mathbf{D}\}$; $\widehat{d}_A$, $C_A\mathbf{Q}$, $C_A^2\{\mathbf{D},\mathbf{D}\}$; $C_A^3\mathbf{D}$ & this work & \ref{BS4-layers}, \ref{app-quartic-D8}\\
$ff\mathbf{T}\mathbf{T}\otimes\mathbf{T}\mathbf{T}\mathbf{T}\mathbf{T}$, split & \eqref{eq-quartic-ff-T4-split} & 2, 6 & bare & $-48\{\mathbf{F},\mathbf{F}\}$ & $\{\mathbf{F},\mathbf{F}\}$; $\widehat{d}_A$, $C_A\mathbf{Q}$, $C_A^2\{\mathbf{D},\mathbf{D}\}$; $C_A^3\mathbf{D}$ & this work & \ref{BS4-layers}, \ref{app-quartic-D8}\\
$f\mathbf{T}\mathbf{T}\mathbf{T}\otimes f\mathbf{T}\mathbf{T}\mathbf{T}$ & \eqref{eq-quartic-fTTT-fTTT} & 2, 6 & $+(k\leftrightarrow m)$ & $36\{\mathbf{Q},\mathbf{D}\}$ & $\{\mathbf{Q},\mathbf{D}\}$; $\widehat{d}_A$, $C_A\mathbf{Q}$, $C_A^2\{\mathbf{D},\mathbf{D}\}$; $C_A^3\mathbf{D}$ & this work & \ref{BS4-layers}, \ref{app-quartic-D8}\\
$f\mathbf{T}\mathbf{T}\mathbf{T}\otimes\mathbf{T}\mathbf{T}\mathbf{T}\mathbf{T}$ & \eqref{eq-quartic-fTTT-T4} & 1, 7 & $+(j\leftrightarrow m)$\newline$+(k\leftrightarrow n)$ & $0$ & $\{\mathbf{Q},\mathbf{D}\}$, $C_A\{\mathbf{D},\mathbf{D},\mathbf{D}\}$; $\widehat{d}_A$, $C_A\mathbf{Q}$, $C_A^2\{\mathbf{D},\mathbf{D}\}$; $C_A^3\mathbf{D}$ & this work & \ref{BS4-layers}, \ref{app-quartic-D8}\\
$\mathbf{T}\mathbf{T}\mathbf{T}\mathbf{T}\otimes\mathbf{T}\mathbf{T}\mathbf{T}\mathbf{T}$ & \eqref{eq-quartic-T4-T4} & 0, 8 & $+(i_r\leftrightarrow j_r)$, $r=2,3,4$ & $384\{\mathbf{D},\mathbf{D},\mathbf{D},\mathbf{D}\}$ & $\{\mathbf{D},\mathbf{D},\mathbf{D},\mathbf{D}\}$; $C_A\{\mathbf{D},\mathbf{D},\mathbf{D}\}$, $\{\mathbf{Q},\mathbf{D}\}$; $\widehat{d}_A$, $C_A\mathbf{Q}$, $C_A^2\{\mathbf{D},\mathbf{D}\}$; $C_A^3\mathbf{D}$ & this work & \ref{BS4-layers}, \ref{app-quartic-D8}\\
\hline
$f\mathbf{T}\mathbf{T}\mathbf{T}\otimes f\mathbf{T}\mathbf{T}\mathbf{T}$, disconnected & \eqref{eq-quartic-f3-f3-disconnected} & 2, 6 & bare & $36\{\mathbf{F},\mathbf{F}\}$ & $\{\mathbf{F},\mathbf{F}\}$; $\widehat{d}_A$, $C_A\mathbf{Q}$, $C_A^2\{\mathbf{D},\mathbf{D}\}$; $C_A^3\mathbf{D}$ & this work & \ref{BS4-layers}, \ref{app-quartic-D8}\\
$ff\mathbf{T}\mathbf{T}\otimes f\mathbf{T}\mathbf{T}\mathbf{T}$, last leg & \eqref{eq-quartic-ff-fTTT-lastleg} & 3, 5 & bare & $0$ & $\widehat{d}_A$, $C_A\mathbf{Q}$, $C_A^2\{\mathbf{D},\mathbf{D}\}$; $C_A^3\mathbf{D}$ & this work & \ref{app-quartic-D6}\\
$fff\mathbf{T}\otimes f\mathbf{T}\mathbf{T}\mathbf{T}$, box & \eqref{eq-quartic-fff-fTTT-box} & 4, 4 & bare & $\mathbf{T}^4$ layer & $\widehat{d}_A$, $C_A\mathbf{Q}$, $C_A^2\{\mathbf{D},\mathbf{D}\}$; $C_A^3\mathbf{D}$ & this work & \ref{app-quartic-D5}\\
$ff\mathbf{T}\mathbf{T}\otimes ff\mathbf{T}\mathbf{T}$, adjacent box & \eqref{eq-quartic-ff-ff-adjacent-box} & 4, 4 & bare & $\mathbf{T}^4$ layer & $\widehat{d}_A$, $C_A\mathbf{Q}$, $C_A^2\{\mathbf{D},\mathbf{D}\}$; $C_A^3\mathbf{D}$ & this work & \ref{app-quartic-D5}\\
\hline
\end{tabular}
\caption{Color identities for the two-, three- and four-gluon squares. The last four rows cover the relative permutations in \S\,\ref{sec-quartic-four-further}. Column three counts structure constants and charges. Column four specifies the bare pairing or the exchanges generating its closure. For distinct labels, only terms without deltas survive (the $\mathbf{T}^4$ layer denotes all four-charge terms). Semicolons separate charge layers in descending order, with $\widehat{d}_A$ denoting the primitive quartic operator. The source refers to the complete reduction, including contact terms. Elementary reductions use bubbles and triangles. An equation number gives the lower identity, with its factor, after a triangle contraction. The last column locates the proof.}
\label{tab-quartic-status}
\end{table}

\subsection{Pairings with at most five charges}
\label{sec-quartic-upto5}
The Kronecker deltas of a contact term partition its labels into blocks of equal labels. We denote this partition, the support of the term, by the product of the deltas, such as $\delta_{jk}$.

\subsubsection{\texorpdfstring{$(fff\mathbf{T})\otimes(fff\mathbf{T})$}{fffT x fffT}}
\label{sec-quartic-fff-fff}
With six structure constants and two charges, the pairing is a single dipole for arbitrary labels:
\begin{align}
&f^{abc_1}f^{c_1cc_2}f^{c_2de}
 f^{bcc_3}f^{c_3dc_4}f^{c_4ah}\,
 \mathbf{T}_i^e\mathbf{T}_j^h
=-\frac{C_A^3}{4}\mathbf{D}_{ij}.
\label{eq-quartic-fff-fff}
\end{align}

\subsubsection{\texorpdfstring{$(fff\mathbf{T})\otimes (ff\mathbf{T}\mathbf{T})$}{fffT x ffTT}}
\label{sec-quartic-fff-ffTT}
For the chain color factor,
\begin{align}
&i f^{abc_1}f^{c_1cc_2}f^{c_2de}f^{bcc_3}f^{c_3dc_4}
 \big[\{\mathbf{T}_i^{c_4},\mathbf{T}_j^a\},\mathbf{T}_k^e\big]
\nonumber\\*
&\qquad=\frac{C_A^3}{2}(\delta_{jk}-\delta_{ik})\mathbf{D}_{ij},
\label{eq-quartic-fff-ff-chain}
\end{align}
and for the split color factor,
\begin{align}
&i f^{abc_1}f^{c_1cc_2}f^{c_2de}f^{bcc_3}f^{dac_4}
 \big[\{\mathbf{T}_i^{c_3},\mathbf{T}_j^{c_4}\},\mathbf{T}_k^e\big]
\nonumber\\*
&\qquad=\frac{C_A^3}{2}(\delta_{ik}-\delta_{jk})\mathbf{D}_{ij}.
\label{eq-quartic-fff-ff-split}
\end{align}
Both sides vanish when $k$ differs from $i$ and $j$, because charges on distinct partons commute, and when $i=j=k$, where the two deltas cancel.

\subsubsection{\texorpdfstring{$(fff\mathbf{T})\otimes (f\mathbf{T}\mathbf{T}\mathbf{T})$}{fffT x fTTT}}
\label{sec-quartic-fff-fTTT}
The common triangle leaves $\tfrac{C_A}{2}$ times the pairing of~\eqref{eq-triple-ff-TTT}, and accordingly
\begin{align}
&f^{abc_1}f^{c_1cc_2}f^{c_2de}f^{bcc_3}
 \Big\{\mathbf{T}_m^e,
 \{\mathbf{T}_i^a,\mathbf{T}_k^{c_3},\mathbf{T}_l^d\}\Big\}
\nonumber\\*
&\quad=3C_A\mathbf{Q}_{iklm}
 +\frac{3C_A^3}{4}
 (\delta_{il}+\delta_{kl})(\delta_{im}-\delta_{km})
 \mathbf{D}_{ik}.
\label{eq-quartic-fff-fTTT}
\end{align}
When all four labels are equal, both sides vanish. The color tensor $\tfrac{C_A}{2}f^{ac_3c_2}f^{c_2de}$ that the common triangle leaves is antisymmetric in the slots $a,c_3$ of the inner brace, so $\mathbf{Q}_{iiii}=0$ by~\eqref{eq-quadrupole-symmetries}, and the delta bracket vanishes.

\subsubsection{\texorpdfstring{$(fff\mathbf{T})\otimes (\mathbf{T}\mathbf{T}\mathbf{T}\mathbf{T})$}{fffT x TTTT}}
\label{sec-quartic-fff-T4}
The pairing of an $fff\mathbf{T}$ chain with four charges is the first without the common triangle. The commutator vanishes for distinct labels. For arbitrary labels we obtain
\begin{align}
&i f^{abc_1}f^{c_1cc_2}f^{c_2de}
 \Big[\{\mathbf{T}_i^b,\mathbf{T}_j^c,
          \mathbf{T}_k^d,\mathbf{T}_l^a\},\mathbf{T}_m^e\Big]
\nonumber\\
&\quad=\delta_{im}\widehat{d}_A^{wxyz}
 \{\mathbf{T}_i^w,\mathbf{T}_j^x,\mathbf{T}_k^y,\mathbf{T}_l^z\}
\nonumber\\
&\qquad+C_A\Bigl(2\delta_{im}(\mathbf{Q}_{ijkl}-2\mathbf{Q}_{ikjl})
 -3(\delta_{jm}-2\delta_{km})\mathbf{Q}_{jkil}\Bigr)
\nonumber\\
&\qquad+\frac{10C_A^2}{N_A+2}\delta_{im}\Bigl(
 \{\mathbf{D}_{ij},\mathbf{D}_{kl}\}
 +\{\mathbf{D}_{ik},\mathbf{D}_{jl}\}
 +\{\mathbf{D}_{il},\mathbf{D}_{jk}\}\Bigr)
\nonumber\\
&\qquad+C_A^3\left(\frac{5}{2}+\frac{10}{N_A+2}\right)\delta_{im}
 \Bigl(\delta_{ik}\delta_{jl}\mathbf{D}_{ij}
     +\delta_{ij}\delta_{kl}\mathbf{D}_{ik}\Bigr)
\nonumber\\
&\qquad+\frac{10C_A^3}{N_A+2}\Bigl(
 \delta_{ij}\delta_{ik}\delta_{lm}\mathbf{D}_{il}
 +\delta_{jk}\delta_{jl}\delta_{jm}\mathbf{D}_{ij}\Bigr)
 -(i\leftrightarrow l).
\label{eq-quartic-fff-T4}
\end{align}
As the commutator requires, every term is supported on a coincidence of $m$ with one of $i,j,k,l$. The $1/(N_A+2)$ parts of the coefficients are produced by the trace subtraction in $\widehat{d}_A$. The subtracted $i\leftrightarrow l$ image reflects the antisymmetry of the left-hand side under $i\leftrightarrow l$, which exchanges the slots $a$ and $b$ of $f^{abc_1}$, so that both sides vanish at $i=l$. The proof uses the Leibniz expansion of the commutator, the decomposition~\eqref{eq-quartic-adjoint-ring} of the two ordered adjoint traces and the four-charge reductions~\eqref{eq-quartic-trace-dipoles} and~\eqref{eq-quartic-symmetric-four-charge}.

\subsubsection{\texorpdfstring{$(ff\mathbf{T}\mathbf{T})\otimes (ff\mathbf{T}\mathbf{T})$}{ffTT x ffTT}}
\label{sec-quartic-ffTT-ffTT}
The two $ff\mathbf{T}\mathbf{T}$ color factors can be contracted chain--chain, chain--split or split--split. The first two contractions contain the common triangle and give the same operator:
\begin{align}
&f^{abc_1}f^{c_1cc_2}f^{bcc_3}f^{c_3dc_4}
 \Big\{\{\mathbf{T}_i^{c_2},\mathbf{T}_l^d\},
          \{\mathbf{T}_m^{c_4},\mathbf{T}_k^a\}\Big\}
\nonumber\\
&\quad=f^{abc_1}f^{c_1cc_2}f^{bcc_3}f^{dac_4}
 \Big\{\{\mathbf{T}_i^{c_2},\mathbf{T}_l^d\},
          \{\mathbf{T}_m^{c_4},\mathbf{T}_k^{c_3}\}\Big\}
\nonumber\\
&\quad=2C_A\mathbf{Q}_{iklm}
 +\frac{C_A^3}{2}\Bigl(
 (\delta_{il}\delta_{im}+\delta_{kl}\delta_{km}
  -\delta_{il}\delta_{km})\mathbf{D}_{ik}
 +\delta_{ik}(\delta_{im}-2\delta_{lm})\mathbf{D}_{il}
 +\delta_{ik}\delta_{il}\mathbf{D}_{im}\Bigr).
\label{eq-quartic-ff-ff-triangle}
\end{align}
The split--split pairing contains no triangle:
\begin{align}
&f^{abc_1}f^{cdc_2}f^{bcc_3}f^{dac_4}
 \Big\{\{\mathbf{T}_i^{c_1},\mathbf{T}_j^{c_2}\},
          \{\mathbf{T}_k^{c_3},\mathbf{T}_l^{c_4}\}\Big\}
\nonumber\\
&\quad=\frac{1}{3}\widehat{d}_A^{wxyz}
 \{\mathbf{T}_i^w,\mathbf{T}_j^x,\mathbf{T}_k^y,\mathbf{T}_l^z\}
 -\frac{2C_A}{3}\big(\mathbf{Q}_{jkil}+\mathbf{Q}_{ikjl}\big)
\nonumber\\
&\qquad+\frac{10C_A^2}{3(N_A+2)}\Bigl(
 \{\mathbf{D}_{ij},\mathbf{D}_{kl}\}
 +\{\mathbf{D}_{ik},\mathbf{D}_{jl}\}
 +\{\mathbf{D}_{il},\mathbf{D}_{jk}\}\Bigr)
\nonumber\\
&\qquad+\frac{C_A^3}{3}
 \left(1+\frac{10}{N_A+2}\right)\Bigl(
 \delta_{ij}\delta_{kl}\mathbf{D}_{ik}
 -\delta_{ij}(\delta_{ik}\mathbf{D}_{il}
              +\delta_{il}\mathbf{D}_{ik})
 +(\delta_{ik}-\delta_{jk})(\delta_{jl}-\delta_{il})\mathbf{D}_{ij}\Bigr).
\label{eq-quartic-ff-split-split}
\end{align}
The split--split pairing is the first in which the primitive quartic operator survives for four distinct labels, since the $\mathbf{T}^4$ layer carries no Kronecker delta. The proof separates the symmetric adjoint trace from the two $ff$ trees.

\subsubsection{\texorpdfstring{$(ff\mathbf{T}\mathbf{T})\otimes (f\mathbf{T}\mathbf{T}\mathbf{T})$}{ffTT x fTTT}}
\label{sec-quartic-ffTT-fTTT}
For the chain color factor,
\begin{align}
&i f^{abc_1}f^{c_1cc_2}f^{bcc_3}
 \Big[\{\mathbf{T}_l^{c_2},\mathbf{T}_m^d\},
       \{\mathbf{T}_i^{c_3},\mathbf{T}_j^a,\mathbf{T}_k^d\}\Big]
 +(k\leftrightarrow m)
\nonumber\\
&\quad=3C_A(\delta_{im}-\delta_{ik})\mathbf{Q}_{jlmk}
 +3C_A(\delta_{lm}-\delta_{kl})\mathbf{Q}_{ikjm}
+6C_A^2\delta_{il}\{\mathbf{D}_{ij},\mathbf{D}_{km}\}
\nonumber\\
&\qquad+\frac{3C_A^3}{4}\Bigl(
 7\delta_{il}(\delta_{ik}\delta_{jm}+\delta_{im}\delta_{jk})
 -6\delta_{il}\delta_{ik}\delta_{im}
 +4\delta_{jl}\delta_{ik}\delta_{im}\Bigr)\mathbf{D}_{ij}
 -(i\leftrightarrow j).
\label{eq-quartic-ff-fTTT-triangle}
\end{align}
The subtracted $i\leftrightarrow j$ image reflects the oddness of the left-hand side under $i\leftrightarrow j$, which interchanges the slots $c_3$ and $a$ of the color tensor $-\tfrac{C_A}{2}f^{ac_2c_3}$. For the split color factor,
\begin{align}
&i f^{abc_1}f^{cdc_2}f^{bcc_3}
 \Big[\{\mathbf{T}_i^{c_1},\mathbf{T}_j^{c_2}\},
       \{\mathbf{T}_k^{c_3},\mathbf{T}_l^d,\mathbf{T}_m^a\}\Big]
\nonumber\\
&\quad=\frac{1}{2}\delta_{jm}\widehat{d}_A^{wxyz}
 \{\mathbf{T}_i^w,\mathbf{T}_j^x,\mathbf{T}_k^y,\mathbf{T}_l^z\}
\nonumber\\
&\qquad+C_A\Bigl(
 \delta_{jm}(\mathbf{Q}_{ijkl}+\mathbf{Q}_{ikjl})
 +3\delta_{jk}\mathbf{Q}_{jlim}
 +6\delta_{jl}\mathbf{Q}_{jkim}\Bigr)
\nonumber\\
&\qquad+\frac{5C_A^2}{N_A+2}\delta_{jm}\Bigl(
 \{\mathbf{D}_{ij},\mathbf{D}_{kl}\}
 +\{\mathbf{D}_{ik},\mathbf{D}_{jl}\}
 +\{\mathbf{D}_{il},\mathbf{D}_{jk}\}\Bigr)
\nonumber\\
&\qquad+C_A^3\left(\frac{5}{4}+\frac{5}{N_A+2}\right)\delta_{ij}
 \Bigl(\delta_{ik}\delta_{il}\mathbf{D}_{im}
     +\delta_{im}\delta_{kl}\mathbf{D}_{ik}\Bigr)
\nonumber\\
&\qquad+C_A^3\left(\frac{1}{2}+\frac{5}{N_A+2}\right)
 \delta_{ik}\delta_{jm}(\delta_{jl}-2\delta_{il})\mathbf{D}_{ij}
\nonumber\\
&\qquad+C_A^3\delta_{ik}\delta_{im}
 \left(\frac{5}{N_A+2}\delta_{il}+\frac{3}{2}\delta_{jl}\right)
 \mathbf{D}_{ij}
 -\bigl(i\leftrightarrow j,\;l\leftrightarrow m\bigr).
\label{eq-quartic-ff-fTTT-split}
\end{align}
The subtracted image reflects the oddness of the left-hand side under the simultaneous exchange $(i\leftrightarrow j,\;l\leftrightarrow m)$, which interchanges the slots $c_1,c_2$ and $a,d$ of the color tensor $f^{abc_1}f^{cdc_2}f^{bcc_3}$ and, after the dummy indices are renamed, reverses its sign. For five distinct labels, both sides of each identity vanish because the charges of the two braces then commute.

\subsection{Pairings with six to eight charges}
\label{sec-quartic-six-eight}
For the five pairings with six to eight charges, the right-hand sides consist of short cores and contact terms in the $\mathbf{T}^4$ and $\mathbf{T}^2$ layers. The cores are built from $\{\mathbf{Q},\mathbf{D}\}$, $\{\mathbf{F},\mathbf{F}\}$, $\{\mathbf{D},\mathbf{D},\mathbf{D}\}$ and $\{\mathbf{D},\mathbf{D},\mathbf{D},\mathbf{D}\}$. The contact terms are reduced to the primitive quartic operator, $\mathbf{Q}$, $\{\mathbf{D},\mathbf{D}\}$ and $\mathbf{D}$, so that no ordered adjoint trace remains. With the convention of \S\,\ref{sec-B2}, the cores are subtracted as complete operators at every coincidence. The $\mathbf{T}^4$ and $\mathbf{T}^2$ layers, which have many inequivalent supports, are listed as tables of orbit representatives in appendix~\ref{app-quartic-D8}.

\paragraph{Orbit sums.} Each table row pairs a set partition $P$ of the label positions with an operator $X_P$. We number the positions in the order shown and use vertical bars to separate the blocks, so that $1|23|456$ has the blocks $\{1\}$, $\{2,3\}$ and $\{4,5,6\}$ (appendix~\ref{app-quartic-D8}). The product $\Delta_P$ of the Kronecker deltas equating the labels inside each block of $P$ has support $P$. For the positions $(1,\ldots,6)=(i,j,k,l,m,n)$ the row $1|23|456$ carries $\Delta_P=\delta_{jk}\delta_{lm}\delta_{ln}$. A relabeling group $G$, chosen among the symmetries of the left-hand side (appendix~\ref{app-quartic-D7}), acts on the parton labels. A generator written with a subscript sign, such as $(k\ n)_-$, multiplies the relabeled expression by that sign, and the sign of a product of generators is the product of their signs. The term $\Delta_PX_P$ represents the orbit of the row under $G$. The table sum of a list of tables under $G$ is the operator
\begin{align}
\sum_{P}\frac{|G\newcdot P|}{|G|}\sum_{g\in G}g\big(\Delta_P X_P\big),
\label{eq-quartic-table-sum}
\end{align}
where $P$ runs over the rows of the listed tables, $g$ acts on the complete product $\Delta_P X_P$ (sign included), and $|G\cdot P|=|G|/|\mathrm{Stab}_G(P)|$ is the number of distinct set partitions in the orbit of $P$, given in the last column of the tables. The weight $|G\cdot P|/|G|$ compensates for the stabilizer, so that each distinct image of the support is counted once. The stabilizer of $P$ fixes $\Delta_PX_P$ as an operator, modulo the symmetries~\eqref{eq-quadrupole-symmetries} and the Jacobi relation~\eqref{eq-quadrupole-jacobi} of $\mathbf{Q}$, which is why the sum runs over group elements rather than over formally distinct images.

\paragraph{Evaluating a pairing.} Let $\pi$ be the coincidence pattern (\S\,\ref{sec-B2}) of an assignment of hard partons to the labels of an identity. The product of Kronecker deltas $\Delta_Q$ of a set partition $Q$ equals $1$ at $\pi$ if every block of $Q$ lies inside a block of $\pi$, that is, if $Q$ refines $\pi$, and $0$ otherwise. First evaluate each core at the assigned hard labels, retaining all contact terms within that operator. A row $(P,X_P)$ of a table contributes through the distinct images $Q=g(P)$, $g\in G$, of its support that refine $\pi$. For each such $Q$, choose any $g_Q$ with $g_Q(P)=Q$ and evaluate the relabeled entry, including the sign of $g_Q$. The signed entry is independent of the choice because the stabilizer of $P$ fixes the row, as shown in appendix~\ref{app-quartic-D7}. The orbit-stabilizer relation~\eqref{eq-quartic-D7-stabilizer} counts each image once.

The displayed group sums of the $\mathbf{T}^6$ layers in~\eqref{eq-quartic-fTTT-T4} and~\eqref{eq-quartic-T4-T4} are table sums of the same kind, and displayed terms with Kronecker deltas, as in the triple identities, are evaluated directly. A support with $r$ blocks refines $\pi$ only if $\pi$ has at most $r$ blocks, so the rows of a $\mathbf{T}^4$ table contribute only at patterns with at most four blocks and those of a $\mathbf{T}^2$ table only at patterns with at most two. At pairwise distinct labels only terms without deltas survive, so~\eqref{eq-quartic-fTTT-T4} gives zero. In $\mathrm{SU}(2)$ and $\mathrm{SU}(3)$, where $\widehat d_A=0$ (\S\,\ref{sec-literature-quartic-invariants}), the $\widehat d_A$ terms of the entries drop out. These rules follow directly from~\eqref{eq-quartic-table-sum}.

\paragraph{Determination of the coefficients.} We derive the charge decomposition, the reversal selection rule, the $\mathbf{T}^8$ and $\mathbf{T}^6$ cores, the $\mathbf{T}^6$ tables and the orbit sums analytically. In the lower layers, the color algebra fixes each coefficient to be a rational linear combination of $1$ and $1/(N_A+2)$ times a power of $C_A$. We determine the rational weights in the $\mathbf{T}^4$ and $\mathbf{T}^2$ tables by evaluating every set partition of the slots in exact arithmetic (appendix~\ref{app-quartic-D7}).

\subsubsection{\texorpdfstring{$(ff\mathbf{T}\mathbf{T})\otimes (\mathbf{T}\mathbf{T}\mathbf{T}\mathbf{T})$}{ffTT x TTTT}}
\label{sec-quartic-ff-T4}
For the chain and split color factors, respectively,
\begin{align}
&f^{abc_1}f^{c_1cc_2}
 \Big\{\{\mathbf{T}_i^{c_2},\mathbf{T}_j^d\},
 \{\mathbf{T}_k^b,\mathbf{T}_l^c,\mathbf{T}_m^d,\mathbf{T}_n^a\}\Big\}
 +(j\leftrightarrow m)
=48\{\mathbf{Q}_{ilkn},\mathbf{D}_{jm}\}
 +\mathcal{X}_{\mathrm{ch}},
\label{eq-quartic-ff-T4-chain}\\[0.5em]
&f^{abc_1}f^{cdc_2}
 \Big\{\{\mathbf{T}_i^{c_1},\mathbf{T}_j^{c_2}\},
 \{\mathbf{T}_k^b,\mathbf{T}_l^c,\mathbf{T}_m^d,\mathbf{T}_n^a\}\Big\}
=-48\{\mathbf{F}_{ikn},\mathbf{F}_{jlm}\}
 +\mathcal{X}_{\mathrm{sp}},
\label{eq-quartic-ff-T4-split}
\end{align}
where $\mathbf{F}$ is the Hermitian tripole~\eqref{eq-tripole-dipoles}, $\mathcal{X}_{\mathrm{ch}}$ and $\mathcal{X}_{\mathrm{sp}}$ are the table sums~\eqref{eq-quartic-table-sum} of tables~\ref{tab-quartic-ffT4-chain-r4} and~\ref{tab-quartic-ffT4-chain-r2} under $G_{\mathrm{ch}}$ and of tables~\ref{tab-quartic-ffT4-split-r4} and~\ref{tab-quartic-ffT4-split-r2} under $G_{\mathrm{sp}}$, and the relabeling groups are
\begin{align}
&G_{\mathrm{ch}}=\big\langle(j\ m)_+,\;(k\ n)_-\big\rangle,\quad |G_{\mathrm{ch}}|=4,
\nonumber\\*
&G_{\mathrm{sp}}=\big\langle(l\ m)_-,\;(k\ n)_-,\;(i\ j)(k\ l)(m\ n)_+\big\rangle,\quad |G_{\mathrm{sp}}|=8.
\label{eq-quartic-ffT4-groups}
\end{align}

\subsubsection{\texorpdfstring{$(f\mathbf{T}\mathbf{T}\mathbf{T})\otimes (f\mathbf{T}\mathbf{T}\mathbf{T})$}{fTTT x fTTT}}
\label{sec-quartic-fTTT-fTTT}
Closed under $k\leftrightarrow m$, the pairing has an anticommutator of a quadrupole and a dipole as its core:
\begin{align}
&f^{abc_1}f^{bcc_2}
 \Big\{\{\mathbf{T}_i^{c_1},\mathbf{T}_j^c,\mathbf{T}_k^d\},
          \{\mathbf{T}_l^{c_2},\mathbf{T}_m^d,\mathbf{T}_n^a\}\Big\}
 +(k\leftrightarrow m)
\nonumber\\*
&\quad=36\{\mathbf{Q}_{injl},\mathbf{D}_{km}\}
 +\mathcal{X}_{33},
\label{eq-quartic-fTTT-fTTT}
\end{align}
where $\mathcal{X}_{33}$ is the table sum~\eqref{eq-quartic-table-sum} of tables~\ref{tab-quartic-f3-f3-r4} and~\ref{tab-quartic-f3-f3-r2} under the relabeling group
\begin{align}
G_{33}=\big\langle(k\ m),\;(i\ j)(l\ n),\;(i\ l)(j\ n)\big\rangle,\qquad |G_{33}|=8,
\label{eq-quartic-f3f3-group}
\end{align}
with all generators unsigned.

\subsubsection{\texorpdfstring{$(f\mathbf{T}\mathbf{T}\mathbf{T})\otimes (\mathbf{T}\mathbf{T}\mathbf{T}\mathbf{T})$}{fTTT x TTTT}}
\label{sec-quartic-fTTT-T4}
Because the left-hand side is a commutator, every term is supported on at least one coincidence: there is no $\mathbf{T}^7$ layer, and the leading layer is $\mathbf{T}^6$. The closure under $j\leftrightarrow m$ and $k\leftrightarrow n$ reduces to
\begin{align}
&i f^{abc_1}
 \left[\{\mathbf{T}_i^{c_1},\mathbf{T}_j^c,\mathbf{T}_k^d\},
       \{\mathbf{T}_l^b,\mathbf{T}_m^c,
          \mathbf{T}_n^d,\mathbf{T}_p^a\}\right]
 +(j\leftrightarrow m)+(k\leftrightarrow n)
\nonumber\\
&\quad=\sum_{g\in G_{34}}g\Bigl(
 -36\delta_{np}\{\mathbf{Q}_{ilkn},\mathbf{D}_{jm}\}
 -18\delta_{ij}\{\mathbf{Q}_{imlp},\mathbf{D}_{kn}\}
 +12C_A\delta_{il}\{\mathbf{D}_{ip},\mathbf{D}_{jm},\mathbf{D}_{kn}\}\Bigr)
\nonumber\\
&\qquad
 +\mathcal{X}_{34},
\label{eq-quartic-fTTT-T4}
\end{align}
where $\mathcal{X}_{34}$ is the table sum~\eqref{eq-quartic-table-sum} of tables~\ref{tab-quartic-f3T4-r4} and~\ref{tab-quartic-f3T4-r2} under the signed relabeling group
\begin{align}
G_{34}=\big\langle(j\ m)_+,\;(k\ n)_+,\;(j\ k)(m\ n)_+,\;(l\ p)_-\big\rangle,\qquad |G_{34}|=16.
\label{eq-quartic-f3T4-group}
\end{align}

\subsubsection{\texorpdfstring{$(\mathbf{T}\mathbf{T}\mathbf{T}\mathbf{T}) \otimes(\mathbf{T}\mathbf{T}\mathbf{T}\mathbf{T})$}{TTTT x TTTT}}
\label{sec-quartic-T4-T4}
The eight-term closure has the symmetrized product of four dipoles as its core:
\begin{align}
&\Big\{\{\mathbf{T}_{i_1}^{a_1},\mathbf{T}_{i_2}^{a_2},
              \mathbf{T}_{i_3}^{a_3},\mathbf{T}_{i_4}^{a_4}\},
        \{\mathbf{T}_{j_1}^{a_1},\mathbf{T}_{j_2}^{a_2},
              \mathbf{T}_{j_3}^{a_3},\mathbf{T}_{j_4}^{a_4}\}\Big\}
 +(i_2\leftrightarrow j_2)+(i_3\leftrightarrow j_3)
 +(i_4\leftrightarrow j_4)
\nonumber\\
&\quad=384\{\mathbf{D}_{i_1j_1},\mathbf{D}_{i_2j_2},
              \mathbf{D}_{i_3j_3},\mathbf{D}_{i_4j_4}\}
\nonumber\\
&\qquad+\sum_{g\in G_{44}}g\Bigl(
 6C_A\delta_{j_3j_4}(3\delta_{i_3i_4}-4\delta_{j_3i_4})
 \{\mathbf{D}_{i_1j_1},\mathbf{D}_{i_2j_2},\mathbf{D}_{i_3j_3}\}
 -84\delta_{j_2i_3}\delta_{j_3i_4}
 \{\mathbf{Q}_{i_2j_2j_3j_4},\mathbf{D}_{i_1j_1}\}\Bigr)
\nonumber\\
&\qquad
 +\mathcal{X}_{44},
\label{eq-quartic-T4-T4}
\end{align}
where $\mathcal{X}_{44}$ is the table sum~\eqref{eq-quartic-table-sum} of tables~\ref{tab-quartic-T4T4-r4} and~\ref{tab-quartic-T4T4-r2} under the relabeling group of the eight-term closure, the pair symmetry group
\begin{align}
G_{44}&=\big\langle(i_1\ i_2)(j_1\ j_2),\;(i_2\ i_3)(j_2\ j_3),\;(i_3\ i_4)(j_3\ j_4),\;
(i_1\ j_1),\;(i_2\ j_2),\;(i_3\ j_3),\;(i_4\ j_4)\big\rangle
\nonumber\\*
&\cong \mathfrak{S}_4\ltimes(\mathbb{Z}_2)^4,\qquad |G_{44}|=384,
\label{eq-quartic-T4T4-group}
\end{align}
with all generators unsigned. When all eight labels are equal, the result is
\begin{align}
&9216\,C_i^4-13824\,C_AC_i^3
+\Big(7872+\frac{4800}{N_A+2}\Big)C_A^2C_i^2
-\Big(1664+\frac{800}{N_A+2}\Big)C_A^3C_i
+80\,X_4,
\nonumber\\*
&X_4=\widehat{d}_A^{wxyz}\{\mathbf{T}_i^w,\mathbf{T}_i^x,\mathbf{T}_i^y,\mathbf{T}_i^z\},
\label{eq-quartic-T4-T4-all-equal}
\end{align}
where $X_4$, like $C_i$, acts as a scalar on each irreducible representation (\S\,\ref{app-literature-duflo}). The quartic eigenvalue $X_4$ vanishes for $N_c=2,3$ and equals $630/17$ in the fundamental representation of $\mathrm{SU}(4)$. The right-hand side is $180$ in the fundamental representation of $\mathrm{SU}(2)$ and $162000$ in the adjoint representation of $\mathrm{SU}(3)$, where $X_4=0$. It is $22905/4$ in the fundamental and $476160$ in the adjoint representation of $\mathrm{SU}(4)$, where $X_4$ contributes.

\paragraph{Origin of the coincident value.}
At equal labels $\mathbf{D}_{ii}=C_i$, every quadrupole vanishes by its antisymmetry in each pair of labels,~\eqref{eq-quadrupole-symmetries}, and the primitive quartic operator becomes $X_4$, so that the $\mathbf{T}^8$, $\mathbf{T}^6$, $\mathbf{T}^4$ and $\mathbf{T}^2$ layers in~\eqref{eq-quartic-T4-T4} give multiples of $C_i^4$, of $C_AC_i^3$, of $C_A^2C_i^2$ and $X_4$, and of $C_A^3C_i$. The terms carrying $1/(N_A+2)$ originate in the trace subtraction~\eqref{eq-quartic-primitive-adjoint} and nowhere else.

\subsection{Other relative permutations}
\label{sec-quartic-four-further}
For four structure pairs, the four-gluon square contains both the one-step cyclic pairing and a pairing with a different relative permutation. The latter has a nonvanishing color graph with neither a bubble nor a triangle (\S\,\ref{sec-pairing-classification}). We derive a separate identity for each of these four pairings. Together with the eight one-step identities that contain $\widehat{d}_A$ (\S\,\ref{sec-quartic}), these make up the twelve identities whose right-hand sides contain the primitive quartic operator.
\subsubsection{\texorpdfstring{$(f\mathbf{T}\mathbf{T}\mathbf{T})\otimes(f\mathbf{T}\mathbf{T}\mathbf{T})$}{fTTT x fTTT}, disconnected}
\label{sec-quartic-f3-f3-disc}
Two structure constants are contracted with an anticommutator of two threefold braces, six charges in all, as in \S\,\ref{sec-quartic-fTTT-fTTT}, but in the relative permutation in which the two structure constants share no index. Each is contracted with the chain charge of its own factor and with two single charges of the other factor (the color graph $1|2|34\times12|3|4$ of table~\ref{tab-quartic-networks}, its gluons $1,2,3,4$ carrying $a,b,c,d$).
The signed relabeling group is
\begin{align}
G_{\mathrm{d}}=\big\langle(i\ j)_-,\;(m\ n)_-,\;(i\ m)(j\ n)(k\ l)_+\big\rangle,\qquad |G_{\mathrm{d}}|=8.
\label{eq-quartic-f3f3disc-group}
\end{align}
For six distinct labels, the pairing equals $(3!)^2$ times the anticommutator of the two tripoles $\mathbf{F}_{ijl}$ and $\mathbf{F}_{kmn}$, each formed by contracting a structure constant with its three charges,~\eqref{eq-tripole-dipoles}. Every other term is supported on at least two coincidences, because the left-hand side is reversal-even and by lemma~\ref{lem-reversal} has no five-block layer. The complete result is
\begin{align}
&f^{cdc_1}f^{abc_2}
 \Big\{\{\mathbf{T}_i^a,\mathbf{T}_j^b,\mathbf{T}_k^{c_1}\},
       \{\mathbf{T}_l^{c_2},\mathbf{T}_m^c,\mathbf{T}_n^d\}\Big\}
\nonumber\\*
&\quad=36\{\mathbf{F}_{ijl},\mathbf{F}_{kmn}\}
 +\mathcal{X}_{\mathrm{d}},
\label{eq-quartic-f3-f3-disconnected}
\end{align}
where $\mathcal{X}_{\mathrm{d}}$ is the table sum~\eqref{eq-quartic-table-sum} of tables~\ref{tab-quartic-f3f3disc-r4} and~\ref{tab-quartic-f3f3disc-r2} under $G_{\mathrm{d}}$, and the $\mathbf{T}^6$ core is subtracted as a complete operator at every coincidence, as in \S\,\ref{sec-quartic-ff-T4}. The $\mathbf{T}^4$ layer has $40$ supports forming seven orbits, and the $\mathbf{T}^2$ layer eight supports forming two. Their entries are reduced to the primitive quartic operator $\widehat{d}_A^{wxyz}\{\mathbf{T}_i^w,\mathbf{T}_j^x,\mathbf{T}_k^y,\mathbf{T}_l^z\}$, quadrupoles, dipole anticommutators and dipoles, and no ordered adjoint trace remains. Appendix~\ref{BS4-layers} derives the core analytically, and the procedure of appendix~\ref{app-quartic-D7} gives the tables. The tripole pair $\{\mathbf{F},\mathbf{F}\}$ is the structure of the core in~\eqref{eq-quartic-ff-T4-split}, with the opposite sign and with $36$ in place of $48$.

\subsubsection{\texorpdfstring{$(ff\mathbf{T}\mathbf{T})\otimes(f\mathbf{T}\mathbf{T}\mathbf{T})$}{ffTT x fTTT} at the last leg of the chain}
\label{sec-quartic-ff-fTTT-lastleg}
Three structure constants are contracted with a commutator of a twofold and a threefold brace, five charges in all, as in \S\,\ref{sec-quartic-ffTT-fTTT}. The structure constant of the $f\mathbf{T}\mathbf{T}\mathbf{T}$ factor joins the legs $b,c$ of the chain $f^{abc_1}f^{c_1cc_2}$ in the chain topology~\eqref{eq-quartic-ff-fTTT-triangle}, closing a triangle. In the color graph $1|234\times12|3|4$, which corresponds to the split topology in~\eqref{eq-quartic-ff-fTTT-split} (table~\ref{tab-quartic-networks}), it joins the first leg of the chain to the gluon carried by the single charge of the $ff\mathbf{T}\mathbf{T}$ factor (gluon~$1$ of the color graph). For the remaining relative permutation, shown by the color graph $1|243\times2|13|4$, it joins the last leg $c$ of the chain to that gluon, written $d$ below, and the gluons $1,2,3,4$ carry $d,a,c,b$:
\begin{align}
&i f^{abc_1}f^{c_1cc_2}f^{dcc_3}
 \Big[\{\mathbf{T}_i^d,\mathbf{T}_j^{c_2}\},
       \{\mathbf{T}_k^a,\mathbf{T}_l^{c_3},\mathbf{T}_m^b\}\Big]
\nonumber\\
&\quad=\frac{1}{2}\delta_{im}\widehat{d}_A^{wxyz}
 \{\mathbf{T}_i^w,\mathbf{T}_j^x,\mathbf{T}_k^y,\mathbf{T}_l^z\}
 -\frac{1}{2}\delta_{ik}\widehat{d}_A^{wxyz}
 \{\mathbf{T}_i^w,\mathbf{T}_j^x,\mathbf{T}_l^y,\mathbf{T}_m^z\}
\nonumber\\
&\qquad+C_A\Bigl(
 \delta_{im}(\mathbf{Q}_{ijkl}-2\mathbf{Q}_{ikjl})
 -\delta_{ik}(\mathbf{Q}_{ijlm}-2\mathbf{Q}_{iljm})
 +6\delta_{il}\mathbf{Q}_{ijkm}
\nonumber\\
&\qquad\qquad
 +3\delta_{jm}(\mathbf{Q}_{ijkl}-\mathbf{Q}_{ikjl})
 +3\delta_{jk}\mathbf{Q}_{iljm}
 -3\delta_{jl}\mathbf{Q}_{ijkm}\Bigr)
\nonumber\\
&\qquad+\frac{5C_A^2}{N_A+2}\delta_{im}\Bigl(
 \{\mathbf{D}_{ij},\mathbf{D}_{kl}\}
 +\{\mathbf{D}_{ik},\mathbf{D}_{jl}\}
 +\{\mathbf{D}_{il},\mathbf{D}_{jk}\}\Bigr)
\nonumber\\
&\qquad-\frac{5C_A^2}{N_A+2}\delta_{ik}\Bigl(
 \{\mathbf{D}_{ij},\mathbf{D}_{lm}\}
 +\{\mathbf{D}_{il},\mathbf{D}_{jm}\}
 +\{\mathbf{D}_{im},\mathbf{D}_{jl}\}\Bigr)
\nonumber\\
&\qquad+C_A^3\left(\frac{5}{4}+\frac{5}{N_A+2}\right)\delta_{ij}
 \Bigl(\delta_{ik}\delta_{il}\mathbf{D}_{im}
     +\delta_{im}\delta_{kl}\mathbf{D}_{ik}
     -\delta_{il}\delta_{im}\mathbf{D}_{ik}
     -\delta_{ik}\delta_{lm}\mathbf{D}_{il}\Bigr)
\nonumber\\
&\qquad-C_A^3\left(2+\frac{5}{N_A+2}\right)
 \big(\delta_{ik}\delta_{il}\delta_{jm}-\delta_{il}\delta_{im}\delta_{jk}\big)\mathbf{D}_{ij}
\nonumber\\
&\qquad+C_A^3\left(\frac{1}{2}+\frac{5}{N_A+2}\right)
 \big(\delta_{ik}\delta_{jl}\delta_{jm}-\delta_{im}\delta_{jk}\delta_{jl}\big)\mathbf{D}_{ij}.
\label{eq-quartic-ff-fTTT-lastleg}
\end{align}
The identity vanishes for five distinct labels, because the charges of the two braces then commute. The left-hand side is odd under $k\leftrightarrow m$, which interchanges the slots $a,b$ of $f^{abc_1}$. The right-hand side has the same antisymmetry as an operator. To see this, use the Jacobi relation~\eqref{eq-quadrupole-jacobi} to return the quadrupoles to the two displayed orderings, which share the first label. The identity is a consequence of~\eqref{eq-quartic-ff-fTTT-split}. The Jacobi identity on the internal index $c_1$ of the chain expresses the color tensor $f^{abc_1}f^{c_1cc_2}f^{dcc_3}$ as the negative of the sum of two split-topology tensors. The right-hand side of~\eqref{eq-quartic-ff-fTTT-lastleg} is that of~\eqref{eq-quartic-ff-fTTT-split} with the labels $(k,l,m)$ replaced by $(m,k,l)$, minus its $(k\leftrightarrow m)$ image (appendix~\ref{app-quartic-D6}).

\subsubsection{\texorpdfstring{$(fff\mathbf{T})\otimes(f\mathbf{T}\mathbf{T}\mathbf{T})$}{fffT x fTTT}, box contraction}
\label{sec-quartic-fff-fTTT-box}
Four structure constants are contracted with an anticommutator of a single charge and a threefold brace, as in \S\,\ref{sec-quartic-fff-fTTT}. In the present relative permutation, the structure constant $f^{bdc_4}$ of the $f\mathbf{T}\mathbf{T}\mathbf{T}$ factor joins the second and fourth legs $b,d$ of the chain $f^{abc_1}f^{c_1cc_2}f^{c_2dc_3}$. The other two charges of this factor carry the first and third legs. In the color graph $1324\times1|2|34$ the gluons $1,2,3,4$ carry $a,c,b,d$. The four structure constants then form a four-cycle with no triangle:
\begin{align}
&f^{abc_1}f^{c_1cc_2}f^{c_2dc_3}f^{bdc_4}
 \Big\{\mathbf{T}_i^{c_3},\{\mathbf{T}_j^a,\mathbf{T}_k^c,\mathbf{T}_l^{c_4}\}\Big\}
\nonumber\\
&\quad=\frac{1}{2}\widehat{d}_A^{wxyz}
 \{\mathbf{T}_i^w,\mathbf{T}_j^x,\mathbf{T}_k^y,\mathbf{T}_l^z\}
 +C_A\big(\mathbf{Q}_{ijkl}-2\mathbf{Q}_{ikjl}\big)
\nonumber\\
&\qquad+\frac{5C_A^2}{N_A+2}\Bigl(
 \{\mathbf{D}_{ij},\mathbf{D}_{kl}\}
 +\{\mathbf{D}_{ik},\mathbf{D}_{jl}\}
 +\{\mathbf{D}_{il},\mathbf{D}_{jk}\}\Bigr)
\nonumber\\
&\qquad+C_A^3\left(\frac{1}{4}-\frac{5}{N_A+2}\right)
 \Bigl(\delta_{ij}\delta_{ik}\mathbf{D}_{il}+\delta_{ij}\delta_{il}\mathbf{D}_{ik}
 -\delta_{ik}\delta_{jl}\mathbf{D}_{ij}-\delta_{il}\delta_{jk}\mathbf{D}_{ij}\Bigr)
\nonumber\\
&\qquad+C_A^3\left(\frac{1}{2}+\frac{5}{N_A+2}\right)
 \Bigl(\delta_{ij}\delta_{kl}\mathbf{D}_{ik}-\delta_{ik}\delta_{il}\mathbf{D}_{ij}\Bigr)
\nonumber\\
&\qquad-\frac{5C_A^3}{N_A+2}\,\delta_{jk}\delta_{jl}\mathbf{D}_{ij}.
\label{eq-quartic-fff-fTTT-box}
\end{align}
For four distinct labels only the $\widehat{d}_A$ term, the two quadrupoles and the three dipole anticommutators survive. The four structure constants contract to the ordered adjoint trace $\operatorname{Tr}_A(F_A^aF_A^cF_A^{c_3}F_A^{c_4})$, the color tensor of the split--split pairing~\eqref{eq-quartic-ff-split-split}, with the charges $\mathbf{T}_j^a,\mathbf{T}_k^c,\mathbf{T}_i^{c_3},\mathbf{T}_l^{c_4}$ around the ring in the cyclic order $j,k,i,l$. Here the trace contracts with twelve words from the anticommutator of a single charge and a threefold brace. The split--split pairing involves eight words from an anticommutator of two anticommutators. The generic part is therefore $\tfrac32$ times that of~\eqref{eq-quartic-ff-split-split}, $\tfrac12$ in place of $\tfrac13$ for the primitive term and $5$ in place of $\tfrac{10}{3}$ for the dipole anticommutators. The $\{\mathbf{D},\mathbf{D}\}$ terms arise entirely from the trace subtraction of $\widehat{d}_A$. The contact terms differ, because the third triple identity~\eqref{eq-triple-ff-TTT}, not the fourth, reduces the two $ff$ trees of the ring decomposition~\eqref{eq-quartic-adjoint-ring}. Appendix~\ref{app-quartic-D5} gives the proof.

\subsubsection{\texorpdfstring{$(ff\mathbf{T}\mathbf{T})\otimes(ff\mathbf{T}\mathbf{T})$}{ffTT x ffTT}, adjacent box contraction}
\label{sec-quartic-ff-ff-adjacent}
Two chains are contracted with an anticommutator of two anticommutators, as in~\eqref{eq-quartic-ff-split-split}. Here the chains $f^{abc_1}f^{c_1cc_2}$, carrying $\mathbf{T}_j^{c_2}$, and $f^{dcc_3}f^{c_3bc_4}$, carrying $\mathbf{T}_l^{c_4}$, share two legs. Leg $c$ comes last in the first chain and in the middle of the second. Leg $b$ occupies the middle position in the first and the last in the second. The remaining legs $d$ and $a$ are carried by the single charges $\mathbf{T}_i^d$ of the first and $\mathbf{T}_k^a$ of the second factor. In the color graph $1|234\times2|143$ the gluons $1,2,3,4$ carry $d,a,b,c$. The four structure constants again form a four-cycle. The two charges of each factor are now adjacent, whereas in~\eqref{eq-quartic-ff-split-split} they alternate:
\begin{align}
&f^{abc_1}f^{c_1cc_2}f^{dcc_3}f^{c_3bc_4}
 \Big\{\{\mathbf{T}_i^d,\mathbf{T}_j^{c_2}\},\{\mathbf{T}_k^a,\mathbf{T}_l^{c_4}\}\Big\}
\nonumber\\
&\quad=\frac{1}{3}\widehat{d}_A^{wxyz}
 \{\mathbf{T}_i^w,\mathbf{T}_j^x,\mathbf{T}_k^y,\mathbf{T}_l^z\}
 -\frac{2C_A}{3}\big(2\mathbf{Q}_{ijkl}-\mathbf{Q}_{ikjl}\big)
\nonumber\\
&\qquad+\frac{10C_A^2}{3(N_A+2)}\Bigl(
 \{\mathbf{D}_{ij},\mathbf{D}_{kl}\}
 +\{\mathbf{D}_{ik},\mathbf{D}_{jl}\}
 +\{\mathbf{D}_{il},\mathbf{D}_{jk}\}\Bigr)
\nonumber\\
&\qquad+C_A^3\left(\frac{1}{6}-\frac{10}{3(N_A+2)}\right)
 \Bigl(\delta_{ij}\delta_{ik}\mathbf{D}_{il}+\delta_{ij}\delta_{il}\mathbf{D}_{ik}
 +\delta_{ik}\delta_{il}\mathbf{D}_{ij}+\delta_{jk}\delta_{jl}\mathbf{D}_{ij}
 -\delta_{ij}\delta_{kl}\mathbf{D}_{ik}\Bigr)
\nonumber\\
&\qquad+C_A^3\left(\frac{1}{3}+\frac{10}{3(N_A+2)}\right)\delta_{ik}\delta_{jl}\mathbf{D}_{ij}
\nonumber\\
&\qquad-C_A^3\left(\frac{2}{3}-\frac{10}{3(N_A+2)}\right)\delta_{il}\delta_{jk}\mathbf{D}_{ij}.
\label{eq-quartic-ff-ff-adjacent-box}
\end{align}
As in~\eqref{eq-quartic-fff-fTTT-box}, only the $\widehat{d}_A$ term, the two quadrupoles and the three dipole anticommutators survive at four distinct labels. The color tensor is the ordered adjoint trace $\operatorname{Tr}_A(F_A^aF_A^{c_2}F_A^dF_A^{c_4})$, that of~\eqref{eq-quartic-ff-split-split} with the labels $j$ and $k$ interchanged. The generic part is accordingly that of~\eqref{eq-quartic-ff-split-split} with the two quadrupole orderings interchanged, $\mathbf{Q}_{ijkl}\leftrightarrow\mathbf{Q}_{ikjl}$. The same interchange applies to the $1/(N_A+2)$ parts of the contact terms, which come from the trace subtraction. The rational parts of the contact terms differ because one of the two $ff$ trees of the ring decomposition now carries both indices of one anticommutator. We must split this tree using the Jacobi identity before the fourth triple identity~\eqref{eq-triple-fTT-fTT} applies. Appendix~\ref{app-quartic-D5} gives the proof.

\paragraph{Checks.}
As a check on the derivation, we evaluated the quartic identities, including the tabulated contact terms, with explicit generators for fundamental, antifundamental and adjoint partons at small $N_c$. The same test covered the Czakon and triple identities used in \S\,\ref{sec-quartic-upto5}. We also reconstructed the right-hand sides of the fifteen one-step quartic identities from their left-hand sides in exact rational arithmetic and checked~\eqref{eq-pbw-phi} in the free associative algebra.

\section{Classification of the pairings}\label{sec-B5}

The identities in \S\,\ref{sec-B4} suffice for every pairing in the three- and four-gluon squares. Grouping the ordered pairs of current terms by their color graphs gives nine classes at three gluons and 37 at four. Each class vanishes, reduces to a dipole or matches one of these identities. For each class requiring an endpoint average we identify the exchanges that preserve the real kinematic weight.

\subsection{Color graphs of the squared currents}
\label{sec-B5-graphs}

\paragraph{Terms of the current and their pairings.}
The terms of the current, with their chains~\eqref{eq-quartic-networks-chain} and real chain coefficients, are those of \S\,\ref{sec-reduction}.

The five color factors in~\eqref{eq-quartic-color-structures} correspond to the five block-size patterns of partitions of four gluons, represented by $1|2|3|4$, $1|2|34$, $1|234$, $12|34$ and $1234$. A block structure $\pi$ has $\prod_{B\in\pi}(|B|-1)!$ words, the modulus of the M\"obius function of the lattice $\Pi(\{1,\ldots,m\})$ of set partitions ordered by refinement ((3.37) in~\cite{Stanley:EC1}),
\begin{align}
\mu(\hat{0},\pi)=\prod_{B\in \pi}(-1)^{|B|-1}(|B|-1)!,
\label{eq-quartic-networks-moebius}
\end{align}
not the coefficient $\mu(P,\hat1)$ in~\eqref{eq-current-log-partitions}. The current thus has $\sum_\pi\prod_B(|B|-1)!=m!$ terms, $6$ for $m=3$ and $24$ for $m=4$, as the identity
\begin{align}
\sum_{\pi\in\Pi(\{1,\ldots,m\})}\mu(\hat{0},\pi)\,x^{|\pi|}=x(x-1)\cdots(x-m+1),\qquad |\pi|=\text{number of blocks of }\pi,
\label{eq-quartic-networks-stanley}
\end{align}
((3.38) in~\cite{Stanley:EC1}) shows at $x=-1$.

\paragraph{Classes and structure pairs.}
One structure pair can give several color graphs, and different structure pairs can also give the same graph. The graph retains the contractions of the adjoint indices but does not record which factor supplied a given structure constant. The chain and split topologies~\eqref{eq-quartic-fff-ff-chain} and \eqref{eq-quartic-fff-ff-split} of \S\,\ref{sec-quartic-fff-ffTT}, images of each other under $i\leftrightarrow j$, are one color graph, and so are the two forms in~\eqref{eq-quartic-ff-ff-triangle}. Hence~\eqref{eq-quartic-ff-ff-triangle} displays its two forms as equal, and table~\ref{tab-quartic-networks} lists~\eqref{eq-quartic-fff-ff-chain} and \eqref{eq-quartic-fff-ff-split} in one row. For example, the pairing of two split factors in~\eqref{eq-quartic-ff-split-split} belongs to the same class as $1|234\times2|134$, a pairing of two chain factors.

\paragraph{Reduction through bubbles and triangles.}
Contracting the bubbles and triangles in a pairing can reduce it to the left-hand side of a lower identity. In the pairing $123\times12|3$ the bubble $f^{a_1a_2x}f^{a_1a_2y}=C_A\delta^{xy}$ of the chains $f^{a_1a_2x}f^{xa_3e}$ and $f^{a_1a_2y}$ leaves a single structure constant joining the charge of the first factor to the two charges of the second. The residual pairing reduces by Czakon's first identity~\eqref{Czakon-id-1} (figure~\ref{fig-networks}b and \S\,\ref{sec-example-three-gluon}). In the pairing $123\times132$ a triangle followed by a bubble leaves $\tfrac12C_A^2\delta^{ee'}$, a dipole. Appendix~\ref{app-quartic-D3} reduces seven of the fifteen one-step cyclic pairings in this way.

\subsection{\texorpdfstring{Three- and four-gluon pairings}{Three- and four-gluon pairings}}
\label{sec-pairing-classification}

\paragraph{Four-gluon pairings.}
For $m=4$ the $24^2=576$ ordered pairs of terms of the current fall into $37$ classes of color graphs, listed in four groups in table~\ref{tab-quartic-networks}. Thirteen classes, with $323$ ordered pairs, are the left-hand sides of the one-step cyclic identities of \S\S\,\ref{sec-quartic-fff-fff}--\ref{sec-quartic-T4-T4}. Eighteen, with $173$, reduce through bubbles and triangles to the Czakon identities, to the triple identities~\eqref{eq-triple-ff-TTT}--\eqref{eq-triple-fifth} and~\eqref{eq:triple-sixth-result}, or to $C_A^3\mathbf{D}_{ij}$. The remaining six are bubble- and triangle-free color graphs with a relative permutation other than the one-step cyclic one. Two of them, with $26$ ordered pairs, vanish identically by lemma~\ref{lem-k33}. The other four, with $54$, are the left-hand sides of the four further identities of \S\,\ref{sec-quartic-four-further} (figure~\ref{fig-networks}c shows the first).

\paragraph{The two vanishing color graphs.}
\label{w1-sec-k33}
The graphs $1234\times1432$ and $1234\times1|243$ vanish for arbitrary kinematics and hard-parton representations, eliminating $6+20=26$ ordered pairs. In $1234\times1432$, two $fff\mathbf{T}$ chains have the last three gluons in opposite order. The six structure constants form $K_{3,3}$ with one edge cut open. The ends of the cut edge carry the indices of the two chain charges (figure~\ref{fig-networks}d). The anticommutator $\{\mathbf{T}_i^e,\mathbf{T}_j^h\}$ of these charges multiplies the first contraction in~\eqref{eq-quartic-k33-cut}, a multiple of $\delta^{eh}$ whose coefficient is, up to a sign, $\tfrac{1}{N_A}\operatorname{Tr}_A(F_A^aF_A^bF_A^cF_A^aF_A^bF_A^c)=0$.

In $1234\times1|243$, an $fff\mathbf{T}$ chain is paired with an $ff\mathbf{T}\mathbf{T}$ chain attached to its second, fourth and third legs in that order. The five structure constants form $K_{3,3}$ with one vertex removed. The three open legs carry the indices of the three charges. The commutator $i[\mathbf{T}_i^e,\{\mathbf{T}_j^a,\mathbf{T}_k^h\}]$ of the chain charge with the two charges of the $ff\mathbf{T}\mathbf{T}$ factor is contracted with the second tensor in~\eqref{eq-quartic-k33-cut}, which vanishes identically. Both contractions vanish by lemma~\ref{lem-k33}, which uses only the total antisymmetry of $f^{abc}$.

\paragraph{Three-gluon pairings.} For $m=3$ the $6^2=36$ ordered pairs fall into the nine classes of table~\ref{tab-three-networks}. Six classes correspond to the six triple identities. For two of these classes, table~\ref{tab-three-networks} contracts a triangle first. The pairing $123\times132$ gives $+\tfrac12 C_A^2\mathbf{D}_{ij}$ because interchanging gluons $1$ and $2$ turns $123\times231$ of~\eqref{eq-triple-ff-ff} into $213\times132$, and reversing the first two indices of the first chain introduces a minus sign. For $123\times1|23$ the reduction gives~\eqref{Czakon-id-1} as in~\eqref{eq-triple-ff-fTT} (\S\,\ref{w1-sec-match}). Bubble contractions reduce the remaining three classes to the Czakon identities or to $C_A^2\mathbf{D}_{ij}$. Thus the two Czakon and six triple identities suffice for all nine classes.

\begin{table}[htbp]
\centering
\footnotesize
\setlength{\tabcolsep}{4pt}
\renewcommand{\arraystretch}{1.0}
\begin{tabular}{llrlll}
\hline
structure pair & class (one pairing) & ordered & contractions & reduces to & closure\\
 & & pairs & taken first & & blocks\\
\hline
\multicolumn{6}{l}{\textit{One-step cyclic identities, \S\S\,\ref{sec-quartic-fff-fff}--\ref{sec-quartic-T4-T4} ($13$ classes, $323$ ordered pairs)}}\\
$\mathbf{T}\mathbf{T}\mathbf{T}\mathbf{T}\otimes\mathbf{T}\mathbf{T}\mathbf{T}\mathbf{T}$ & $1|2|3|4\times1|2|3|4$ & 1 & -- & \eqref{eq-quartic-T4-T4} & three of $1,2,3,4$\\
$f\mathbf{T}\mathbf{T}\mathbf{T}\otimes\mathbf{T}\mathbf{T}\mathbf{T}\mathbf{T}$ & $1|2|34\times1|2|3|4$ & 12 & -- & \eqref{eq-quartic-fTTT-T4} & $1,2$\\
$ff\mathbf{T}\mathbf{T}\otimes\mathbf{T}\mathbf{T}\mathbf{T}\mathbf{T}$ & $1|234\times1|2|3|4$ & 16 & -- & \eqref{eq-quartic-ff-T4-chain} & $1$\\
$ff\mathbf{T}\mathbf{T}\otimes\mathbf{T}\mathbf{T}\mathbf{T}\mathbf{T}$ & $12|34\times1|2|3|4$ & 6 & -- & \eqref{eq-quartic-ff-T4-split} & --\\
$fff\mathbf{T}\otimes\mathbf{T}\mathbf{T}\mathbf{T}\mathbf{T}$ & $1234\times1|2|3|4$ & 12 & -- & \eqref{eq-quartic-fff-T4} & --\\
$f\mathbf{T}\mathbf{T}\mathbf{T}\otimes f\mathbf{T}\mathbf{T}\mathbf{T}$ & $1|2|34\times1|23|4$ & 24 & -- & \eqref{eq-quartic-fTTT-fTTT} & $1$\\
$ff\mathbf{T}\mathbf{T}\otimes f\mathbf{T}\mathbf{T}\mathbf{T}$ & $1|234\times12|3|4$ & 56 & -- & \eqref{eq-quartic-ff-fTTT-split} & --\\
$ff\mathbf{T}\mathbf{T}\otimes f\mathbf{T}\mathbf{T}\mathbf{T}$ & $1|234\times1|2|34$ & 32 & -- & \eqref{eq-quartic-ff-fTTT-triangle} & $1$\\
$fff\mathbf{T}\otimes f\mathbf{T}\mathbf{T}\mathbf{T}$ & $1342\times1|2|34$ & 24 & -- & \eqref{eq-quartic-fff-fTTT} & --\\
$ff\mathbf{T}\mathbf{T}\otimes ff\mathbf{T}\mathbf{T}$ & $1|234\times2|134$ & 20 & -- & \eqref{eq-quartic-ff-split-split} & --\\
$ff\mathbf{T}\mathbf{T}\otimes ff\mathbf{T}\mathbf{T}$ & $1|234\times12|34$ & 52 & -- & \eqref{eq-quartic-ff-ff-triangle} & --\\
$fff\mathbf{T}\otimes ff\mathbf{T}\mathbf{T}$ & $1234\times1|234$ & 56 & -- & \eqref{eq-quartic-fff-ff-chain}, \eqref{eq-quartic-fff-ff-split} & --\\
$fff\mathbf{T}\otimes fff\mathbf{T}$ & $1234\times1342$ & 12 & -- & \eqref{eq-quartic-fff-fff} & --\\
\hline
\multicolumn{6}{l}{\textit{Reduced through bubbles and triangles ($18$ classes, $173$ ordered pairs)}}\\
$f\mathbf{T}\mathbf{T}\mathbf{T}\otimes f\mathbf{T}\mathbf{T}\mathbf{T}$ & $1|2|34\times1|2|34$ & 6 & $C_A$ & \eqref{eq:triple-sixth-result} & two of $1,2,34$\\
$ff\mathbf{T}\mathbf{T}\otimes f\mathbf{T}\mathbf{T}\mathbf{T}$ & $1|234\times1|23|4$ & 16 & $C_A$ & \eqref{eq-triple-fifth} & $1$\\
$ff\mathbf{T}\mathbf{T}\otimes f\mathbf{T}\mathbf{T}\mathbf{T}$ & $12|34\times1|2|34$ & 12 & $C_A$ & \eqref{eq-triple-fifth} & $34$\\
$fff\mathbf{T}\otimes f\mathbf{T}\mathbf{T}\mathbf{T}$ & $1234\times12|3|4$ & 12 & $C_A$ & \eqref{eq-triple-ff-TTT} & --\\
$fff\mathbf{T}\otimes f\mathbf{T}\mathbf{T}\mathbf{T}$ & $1234\times1|2|34$ & 12 & $\tfrac{C_A}{2}$ & \eqref{eq-triple-ff-TTT} & --\\
$ff\mathbf{T}\mathbf{T}\otimes ff\mathbf{T}\mathbf{T}$ & $1|234\times1|234$ & 8 & $C_A\times C_A$ & \eqref{Czakon-id-2} & $1$ or $234$\\
$ff\mathbf{T}\mathbf{T}\otimes ff\mathbf{T}\mathbf{T}$ & $1|234\times1|243$ & 8 & $\tfrac{C_A}{2}\times C_A$ & \eqref{Czakon-id-2} & $1$\\
$ff\mathbf{T}\mathbf{T}\otimes ff\mathbf{T}\mathbf{T}$ & $2|134\times132|4$ & 6 & $C_A$ & \eqref{eq-triple-fTT-fTT} & --\\
$ff\mathbf{T}\mathbf{T}\otimes ff\mathbf{T}\mathbf{T}$ & $1|234\times23|14$ & 16 & $C_A$ & \eqref{eq-triple-fTT-fTT} & --\\
$fff\mathbf{T}\otimes ff\mathbf{T}\mathbf{T}$ & $1324\times1|243$ & 8 & $\tfrac{C_A}{2}\times\tfrac{C_A}{2}$ & \eqref{Czakon-id-1} & --\\
$fff\mathbf{T}\otimes ff\mathbf{T}\mathbf{T}$ & $1324\times2|134$ & 12 & $C_A\times\tfrac{C_A}{2}$ & \eqref{Czakon-id-1} & --\\
$fff\mathbf{T}\otimes ff\mathbf{T}\mathbf{T}$ & $1342\times2|134$ & 12 & $C_A\times C_A$ & \eqref{Czakon-id-1} & --\\
$fff\mathbf{T}\otimes ff\mathbf{T}\mathbf{T}$ & $1342\times2|143$ & 12 & $\tfrac{C_A}{2}\times C_A$ & \eqref{Czakon-id-1} & --\\
$ff\mathbf{T}\mathbf{T}\otimes ff\mathbf{T}\mathbf{T}$ & $12|34\times12|34$ & 3 & $C_A\times C_A$ & \eqref{Czakon-id-2} & $12$ or $34$\\
$fff\mathbf{T}\otimes ff\mathbf{T}\mathbf{T}$ & $1234\times12|34$ & 12 & $C_A\times\tfrac{C_A}{2}$ & \eqref{Czakon-id-1} & --\\
$fff\mathbf{T}\otimes fff\mathbf{T}$ & $1234\times1234$ & 6 & $C_A\times C_A\times C_A$ & $C_A^3\mathbf{D}_{ij}$ & --\\
$fff\mathbf{T}\otimes fff\mathbf{T}$ & $1234\times1243$ & 6 & $C_A\times\tfrac{C_A}{2}\times C_A$ & $\tfrac{1}{2}C_A^3\mathbf{D}_{ij}$ & --\\
$fff\mathbf{T}\otimes fff\mathbf{T}$ & $1234\times1324$ & 6 & $\tfrac{C_A}{2}\times C_A\times C_A$ & $\tfrac{1}{2}C_A^3\mathbf{D}_{ij}$ & --\\
\hline
\multicolumn{6}{l}{\textit{Four further identities, \S\S\,\ref{sec-quartic-f3-f3-disc}--\ref{sec-quartic-ff-ff-adjacent} ($4$ classes, $54$ ordered pairs)}}\\
$f\mathbf{T}\mathbf{T}\mathbf{T}\otimes f\mathbf{T}\mathbf{T}\mathbf{T}$ & $1|2|34\times12|3|4$ & 6 & -- & \eqref{eq-quartic-f3-f3-disconnected} & --\\
$ff\mathbf{T}\mathbf{T}\otimes f\mathbf{T}\mathbf{T}\mathbf{T}$ & $1|243\times2|13|4$ & 16 & -- & \eqref{eq-quartic-ff-fTTT-lastleg} & --\\
$fff\mathbf{T}\otimes f\mathbf{T}\mathbf{T}\mathbf{T}$ & $1324\times1|2|34$ & 24 & -- & \eqref{eq-quartic-fff-fTTT-box} & --\\
$ff\mathbf{T}\mathbf{T}\otimes ff\mathbf{T}\mathbf{T}$ & $1|234\times2|143$ & 8 & -- & \eqref{eq-quartic-ff-ff-adjacent-box} & --\\
\hline
\multicolumn{6}{l}{\textit{Vanishing by the $K_{3,3}$ lemma, lemma~\ref{lem-k33} ($2$ classes, $26$ ordered pairs)}}\\
$fff\mathbf{T}\otimes ff\mathbf{T}\mathbf{T}$ & $1234\times1|243$ & 20 & -- & $0$ & --\\
$fff\mathbf{T}\otimes fff\mathbf{T}$ & $1234\times1432$ & 6 & -- & $0$ & --\\
\hline
\end{tabular}
\caption{The table groups the $37$ classes of four-gluon color graphs by reduction method. Columns one and two give the color factors and the block words of a representative pairing, with gluons numbered $1,\ldots,4$. Column three counts ordered pairs ($24^2=576$ in total), and column four lists the bubble and triangle factors in contraction order, with ``--'' for a direct reduction. The last two columns give the reduction identity and the common blocks whose endpoints generate the closure (\S\,\ref{sec-physical-endpoint-closures}). Here ``or'' indicates alternatives, ``two of'' and ``three of'' allow any two or three of the listed blocks, and ``--'' denotes a bare pairing.}
\label{tab-quartic-networks}
\end{table}

\begin{table}[htbp]
\centering
\footnotesize
\setlength{\tabcolsep}{4pt}
\renewcommand{\arraystretch}{1.1}
\begin{tabular}{llrlll}
\hline
structure pair & class (one pairing) & ordered & contractions & reduces to & closure\\
 & & pairs & taken first & & blocks\\
\hline
$ff\mathbf{T}\otimes ff\mathbf{T}$ & $123\times123$ & 2 & $C_A\times C_A$ & $C_A^2\mathbf{D}_{ij}$ & --\\
$ff\mathbf{T}\otimes ff\mathbf{T}$ & $123\times132$ & 2 & $\tfrac{C_A}{2}\times C_A$ & $\tfrac12C_A^2\mathbf{D}_{ij}$ & --\\
$ff\mathbf{T}\otimes f\mathbf{T}\mathbf{T}$ & $123\times12|3$ & 4 & $C_A$ & \eqref{Czakon-id-1} & --\\
$ff\mathbf{T}\otimes f\mathbf{T}\mathbf{T}$ & $123\times1|23$ & 8 & $\tfrac{C_A}{2}$ & \eqref{Czakon-id-1} & --\\
$ff\mathbf{T}\otimes\mathbf{T}\mathbf{T}\mathbf{T}$ & $123\times1|2|3$ & 4 & -- & \eqref{eq-triple-ff-TTT} & --\\
$f\mathbf{T}\mathbf{T}\otimes f\mathbf{T}\mathbf{T}$ & $1|23\times12|3$ & 6 & -- & \eqref{eq-triple-fTT-fTT} & --\\
$f\mathbf{T}\mathbf{T}\otimes f\mathbf{T}\mathbf{T}$ & $1|23\times1|23$ & 3 & $C_A$ & \eqref{Czakon-id-2} & $1$ or $23$\\
$f\mathbf{T}\mathbf{T}\otimes\mathbf{T}\mathbf{T}\mathbf{T}$ & $1|23\times1|2|3$ & 6 & -- & \eqref{eq-triple-fifth} & $1$\\
$\mathbf{T}\mathbf{T}\mathbf{T}\otimes\mathbf{T}\mathbf{T}\mathbf{T}$ & $1|2|3\times1|2|3$ & 1 & -- & \eqref{eq:triple-sixth-result} & two of $1,2,3$\\
\hline
\end{tabular}
\caption{The $9$ classes of three-gluon color graphs, with gluons numbered $1,2,3$. The columns follow the format of table~\ref{tab-quartic-networks}. The counts in column three sum to $6^2=36$.}
\label{tab-three-networks}
\end{table}

\paragraph{Bare and closure identities.}
Eight of the identities reached in tables~\ref{tab-quartic-networks} and~\ref{tab-three-networks} are stated for the endpoint-symmetrized closure of their pairing rather than for the bare pairing:~\eqref{Czakon-id-2}, \eqref{eq-triple-fifth}, \eqref{eq:triple-sixth-result}, \eqref{eq-quartic-ff-fTTT-triangle}, \eqref{eq-quartic-ff-T4-chain}, \eqref{eq-quartic-fTTT-fTTT}, \eqref{eq-quartic-fTTT-T4} and \eqref{eq-quartic-T4-T4}. These require only seven distinct reductions, since~\eqref{eq-quartic-ff-fTTT-triangle} is $\tfrac{C_A}{2}$ times the fifth triple identity~\eqref{eq-triple-fifth}. The first three also reduce three of the three-gluon classes. All other identities of the tables reduce the bare pairing.

To apply~\eqref{eq-lit-closure-general}, it suffices to generate the closure by exchanging the two end charges of common blocks, so that each exchange preserves the weight by~\eqref{eq-lit-common-block-closure}. Such a choice exists in the eleven closure rows of table~\ref{tab-quartic-networks} and all three closure rows of table~\ref{tab-three-networks}. In each case, the two exchanged charges either carry a gluon that forms a one-gluon block in both factors or belong to identical chains with the same word. In the latter case, bubble contractions link the chain charges directly {(the row $1|23\times1|23$ of table~\ref{tab-three-networks} and the rows} $1|2|34\times1|2|34$, $1|234\times1|234$, $12|34\times12|34$ and $12|34\times1|2|34$).

When there are more common blocks than required exchanges, the choice need not be unique. For $1|2|3|4\times1|2|3|4$ any three of the four common one-gluon blocks generate the closure, because the simultaneous exchange of all four pairs of charges only interchanges the two factors of the outer anticommutator. The same holds for any two of the three common blocks of $1|2|34\times1|2|34$ and of $1|2|3\times1|2|3$. We can apply these exchanges successively. In the class $1|234\times1|243$, the contractions link the chain charges of the two different words $234$ and $243$, whose chain coefficients on the lines $i$ and $i'$ give a kinematic weight that is in general not symmetric under $i\leftrightarrow i'$. For this class the closure~\eqref{Czakon-id-2} is generated by the exchange of the two charges of gluon~$1$, a one-gluon block in both factors (\S\,\ref{B5-sec-example}). The closures therefore suffice for every class of the three- and four-gluon squares, and the bare form~\eqref{Czakon-id-2-bare} is not needed for the squared current.

\subsection{Completeness of the reduction}
\label{w1-sec-match}

\paragraph{Matching.} Let $X$ and $X'$ be the color factors of $t$ and $t'$ with their phases removed. For $t\ne t'$ the two orderings share the same real weight $H_{tt'}$ for real chain coefficients and a real symmetric polarization sum. By~\eqref{eq-lit-interference-phase} their sum involves $\{X,X'\}$ for even $k-k'$ and $i[X,X']$ for odd $k-k'$. This parity is also that of the number $2m-k-k'$ of structure constants. We keep the remaining sign from $i^{k-k'}$ and the metric factor $(-1)^m$ separate from $H_{tt'}$, as in~\eqref{B3-term}.

Even for $t=t'$ we sum the two tuples of hard labels independently. Exchanging the tuples leaves the weight invariant, so under the sum we may replace $XX'$ by $\tfrac12\{X,X'\}$.

We compare the residual color graph of the pair with the graphs on the left-hand sides of the identities in \S\,\ref{sec-B4}. For two single charges we use the definition~\eqref{def-dipole} of the dipole, $\{\mathbf{T}_i^c,\mathbf{T}_j^c\}=2\mathbf{D}_{ij}$. When the graphs are isomorphic, we can choose a bijection $\varpi$ between the $k+k'$ charges of the pair and the parton labels of the identity and a constant $\kappa$ such that
\begin{align}\label{w1-kappa}
T_{\rm pair}\,=\,\kappa\;T_{\rm identity}\circ\varpi\,,
\end{align}
where $T_{\rm pair}$ is the invariant tensor of the pair. It is the product $\varphi_t\varphi_{t'}$ of the chains in the two terms, contracted over the soft indices with one open index per charge. The tensor $T_{\rm identity}$ comes from the left-hand side of the identity, with its open indices assigned to the charges by $\varpi$. The constant $\kappa=\pm C_A^{n_{\rm bub}+n_{\rm tri}}/2^{n_{\rm tri}}$ follows from the bubble and triangle contractions in tables~\ref{tab-quartic-networks} and~\ref{tab-three-networks} and from the orientation of the structure constants. Its sign depends on the choice of $\varpi$ among the bijections allowed by the symmetries of the identity. Equation~\eqref{w1-kappa} relates contractions of structure constants. It uses only the Jacobi identity, the antisymmetry of $f^{abc}$ and the contractions~\eqref{eq-f-contraction-2} and \eqref{eq-f-contraction-3}, and therefore holds in every simple Lie algebra.

We use $\varpi^{-1}$ to express the identity in the hard labels of the pair and multiply its right-hand side by $\pm\kappa\,2^{-n_{\rm ex}}/(k!\,k'!)$. We call the result the \emph{unweighted right-hand side} of the class. The factorials convert the normalized symmetrizations to the braces in the identities. The extra minus sign applies when a commutator appears in the opposite order. For a bare pairing $n_{\rm ex}=0$ and the identity holds for the Hermitian combination at fixed hard labels. For a closure, each of the $n_{\rm ex}$ endpoint exchanges supplies a factor $\tfrac12$ under the hard-label sums by~\eqref{eq-lit-closure-general}, provided the weight is invariant under that exchange.

Each of the $36$ and $576$ ordered pairs is matched in this way or belongs to one of the two vanishing classes of \S\,\ref{w1-sec-k33}. To assemble the square we sum over unordered pairs as in section~\paperref{w1-sec-closure}{6.1} in~\cite{SoftGluons:III}, restoring $H_{tt'}$, the interference and polarization signs, and the normalization of the matched left-hand side. For~\eqref{def-dipole}, \eqref{eq-triple-ff-ff} and~\eqref{eq-quartic-fff-fff}, the two single charges occur in an ordered product. Their contracted anticommutator gives twice that product. Independently of this conversion and of the endpoint average, each diagonal pair carries the factor $\tfrac12$.

\paragraph{Choice of identity.} A class may admit more than one reduction. Five of the thirteen one-step classes have triangles in their color graphs. We can use the corresponding one-step identity directly or first contract the triangles and any bubbles. In the latter case, we use the lower identities \eqref{eq-triple-fifth}, \eqref{eq-triple-ff-TTT}, \eqref{eq-triple-fTT-fTT}, \eqref{Czakon-id-1} or the definition~\eqref{def-dipole} of the dipole in place of \eqref{eq-quartic-ff-fTTT-triangle}, \eqref{eq-quartic-fff-fTTT}, \eqref{eq-quartic-ff-ff-triangle}, \eqref{eq-quartic-fff-ff-chain} (equivalently~\eqref{eq-quartic-fff-ff-split} with $i,j$ exchanged) or \eqref{eq-quartic-fff-fff}, respectively. Both methods give the same operator, since appendix~\ref{app-quartic-D3} derives those one-step identities through the triangle. Likewise, at three gluons the color graphs in \eqref{eq-triple-ff-ff} and \eqref{eq-triple-ff-fTT} reduce through a triangle to \eqref{def-dipole} and \eqref{Czakon-id-1}. The unweighted right-hand side of a class does not depend on the choice.

\paragraph{Operator content of the squares.} The classification, the identities, the endpoint conditions and the matching combine into the following statement.
\begin{theorem}[Completeness of the reduction]
\label{B5-prop-closure}
Consider the tree-level square $|\mathbf{J}_m|^2$ for $m=3,4$ in $\mathrm{SU}(N_c)$, with real chain coefficients and a polarization sum that factorizes into real symmetric tensors independent of the hard labels, one per gluon (\S\,\ref{sec-physical-endpoint-closures}). Sum the hard labels independently, allowing coincidences, and combine each interference term with its conjugate. Under these sums the color factor of each diagonal term or combined interference reduces to a linear combination of the operators
\begin{align*}
m=3:&\quad C_A^2\mathbf{D}_{ij},\ \ \mathbf{Q}_{ijkl},\ \ C_A\{\mathbf{D},\mathbf{D}\},\ \ \{\mathbf{D},\mathbf{D},\mathbf{D}\};\\
m=4:&\quad C_A^3\mathbf{D}_{ij},\ \ C_A\mathbf{Q}_{ijkl},\ \ \widehat{d}_A^{abcd}\{\mathbf{T}_i^a,\mathbf{T}_j^b,\mathbf{T}_k^c,\mathbf{T}_l^d\},\ \ C_A^2\{\mathbf{D},\mathbf{D}\},\\
&\quad C_A\{\mathbf{D},\mathbf{D},\mathbf{D}\},\ \ \{\mathbf{D},\mathbf{D},\mathbf{D},\mathbf{D}\},\ \ \{\mathbf{Q},\mathbf{D}\},\ \ \{\mathbf{F},\mathbf{F}\},
\end{align*}
where $\{\mathbf{D},\mathbf{D}\}$ stands for $\{\mathbf{D}_{ij},\mathbf{D}_{kl}\}$ with any labels, and likewise for the other symmetrized products. The color reduction coefficients have the form $a+b/(N_A+2)$, with $a$ and $b$ rational, multiplied where necessary by products of Kronecker deltas of the hard labels, and coincident labels are allowed in every operator ($\mathbf{D}_{ii}=C_i$). In particular, no operator with an odd number of charges is required. Coefficients with $b\neq0$ occur only for $m=4$, only in the twelve classes whose identity contains $\widehat{d}_A$, and only for $C_A^3\mathbf{D}_{ij}$ and $C_A^2\{\mathbf{D},\mathbf{D}\}$.
\end{theorem}
\begin{proof}[Proof of theorem~\ref{B5-prop-closure}]
Tables~\ref{tab-three-networks} and~\ref{tab-quartic-networks} account for all $36$ and $576$ ordered pairs in $9$ and $37$ classes, respectively. Two four-gluon classes vanish by lemma~\ref{lem-k33}. For each remaining class~\eqref{w1-kappa} matches the contracted tensor to that of a listed identity or a dipole, up to relabeling and the factor $\kappa$. In each closure class we choose generators that exchange the end charges of common blocks (\S\,\ref{sec-physical-endpoint-closures}). The kinematic weights of $|\mathbf{J}_m|^2$ are real and, by~\eqref{eq-lit-common-block-closure}, symmetric under these exchanges, so that by~\eqref{eq-lit-closure-general}, applied exchange by exchange, the bare pairings may be replaced by $2^{-n_{\rm ex}}$ times their closures.

The reductions in table~\ref{tab-quartic-status}, including the orbit tables of appendix~\ref{app-quartic-D8}, use only the operators listed in the theorem, with coefficients of the stated form. The coefficients proportional to $1/(N_A+2)$ come only from the trace subtraction in the definition~\eqref{eq-quartic-primitive-adjoint} of $\widehat{d}_A$, which multiplies dipole anticommutators and, at coincident labels, dipoles (appendix~\ref{app-quartic-D2}). The tensor $\widehat{d}_A$ occurs in no identity used at $m=3$ and, at $m=4$, in exactly twelve classes, the eight one-step classes so marked in table~\ref{tab-quartic-status} and the four classes of \S\S\,\ref{sec-quartic-f3-f3-disc}--\ref{sec-quartic-ff-ff-adjacent}.

The power of $C_A$ that accompanies each operator is fixed by homogeneity. A common rescaling of all charges and structure constants preserves~\eqref{def-color-algebra} and multiplies $C_A$ by the square of the scale factor and $\widehat{d}_A$ by its fourth power. A pairing in $|\mathbf{J}_m|^2$ with $k$ and $k'$ blocks has $2m-k-k'$ structure constants and $k+k'$ charges. It therefore scales as the $2m$-th power of the scale factor. Finally, the Hermitian combination of a pairing is a word sum whose reversal parity matches the parity of the number $k+k'$ of charges. By lemma~\ref{lem-reversal} only even numbers of blocks then occur in its decomposition~\eqref{eq-pbw-phi}, so that no operator with an odd number of charges survives. The argument applies unchanged to every simple Lie algebra, and more generally under the condition of \S\,\ref{app-literature-diagrams}.
\end{proof}
Only the classes $12|34\times1|2|3|4$ and $1|2|34\times12|3|4$ produce tripole pairs $\{\mathbf{F},\mathbf{F}\}$, through~\eqref{eq-quartic-ff-T4-split} and~\eqref{eq-quartic-f3-f3-disconnected}. Their coefficients cancel between the two classes when we restore the kinematic weights. Section~\paperref{sec-four}{6.3} in~\cite{SoftGluons:III} gives this cancellation, and \S\,\paperref{C5-sec-compare}{7.4} there compares the weighted result with direct squaring over finite fields.

\subsection{Worked examples}
\label{sec-worked-examples}

We illustrate the procedure with three examples. We match the three-gluon pairing $123\times12|3$ to Czakon's first identity, perform the endpoint exchange for $1|234\times1|243$, and follow the six-charge pairing in~\eqref{B1-six-charge-pairing} down to the two-charge level as further hard labels coincide.

\subsubsection{Matching a three-gluon pairing}
\label{sec-example-three-gluon}
The pairing $123\times12|3$ combines the chain $f^{a_1a_2x}f^{xa_3e}$ on line $i$ with the chain $f^{a_1a_2y}$ on line $j$ and gluon $3$ on line $k$. The odd number of structure constants gives $i$ times the commutator of the two charge products. Contracting the bubble yields $C_A\,f^{ya_3e}\,i[\bT_i^e,\tfrac12\{\bT_j^y,\bT_k^{a_3}\}]$. With $(a,b,c)=(y,a_3,e)$ and hard labels $(i,j,k)$ mapped to $(j,k,i)$, this is $-\tfrac{C_A}{2}$ times the left-hand side of Czakon's first identity~\eqref{Czakon-id-1}. Hence
\begin{align}\label{w1-example-czakon}
i\,f^{a_1a_2x}f^{xa_3e}f^{a_1a_2y}\,\big[\bT_i^e,\Sym\big(\bT_j^y,\bT_k^{a_3}\big)\big]
\,=\,-C_A^2\big(\delta_{ij}-\delta_{ik}\big)\,\bD_{jk}\,,
\end{align}
the unweighted right-hand side of the class $123\times12|3$. In the square, $\delta_{ij}$ places the three-gluon chain on the line of the two-gluon chain, while $\delta_{ik}$ places it on the line of the single gluon. The corresponding chain coefficients then share a hard label (section~\paperref{sec-matching}{6.1} in~\cite{SoftGluons:III}).

\subsubsection{A pairing with one endpoint exchange}
\label{B5-sec-example}

For $1|234\times1|243$ a triangle and a bubble leave the bare pairing in the second Czakon identity. The two endpoints of either contracted index can be exchanged in the color algebra. Only one of these exchanges is guaranteed to preserve the kinematic weight.

We use the notation of equation~\paperIeq{A5-shared-example}{5.28} in~\cite{SoftGluons:I}. In $1|234$ gluon~$1$ attaches to line $k$ and the block $234$ attaches to line $i$. In $1|243$ the corresponding lines are $l$ and $j$, with the three-gluon word reordered to $243$. We sum all four hard labels independently, allowing coincidences. Removing the chain phases gives the color factors
\begin{align}
X&=\Sym\big(\bT_k^{a_1},\varphi_{234}^{c}\bT_i^{c}\big),&
\varphi_{234}^{c}&=f^{a_2a_3x}f^{xa_4c},
\nonumber\\*
X'&=\Sym\big(\bT_l^{a_1},\varphi_{243}^{d}\bT_j^{d}\big),&
\varphi_{243}^{d}&=f^{a_2a_4y}f^{ya_3d},
\label{B5-example-words}
\end{align}
each a normalized symmetrization of two blocks; the phases $i^2$ of the two three-gluon chains combine to $(i^2)^*\,i^2=1$. The pairing has four structure constants and is the anticommutator $\{X,X'\}$, with the soft indices $a_1,\ldots,a_4$ summed.

\paragraph{Contraction.} The index $a_1$ links the two charges of gluon~$1$, and $a_2$, $a_3$, $a_4$ link the two chains. Their four structure constants contain the triangle $f^{a_2a_3x}f^{xa_4c}f^{a_2a_4y}=\tfrac{C_A}{2}f^{ya_3c}$, and the fourth one closes a bubble with it, $f^{ya_3c}f^{ya_3d}=C_A\delta^{cd}$:
\begin{align}
\varphi_{234}^{c}\,\varphi_{243}^{d}=f^{a_2a_3x}f^{xa_4c}\,f^{a_2a_4y}f^{ya_3d}=\frac{C_A^2}{2}\,\delta^{cd}.
\label{B5-example-chain}
\end{align}
With $\Sym(A,B)=\tfrac12\{A,B\}$ the color factor of the pair is therefore
\begin{align}
\{X,X'\}=\frac14\,\varphi_{234}^{c}\varphi_{243}^{d}\,
\big\{\{\bT_k^{a_1},\bT_i^{c}\},\{\bT_l^{a_1},\bT_j^{d}\}\big\}
=\frac{C_A^2}{8}\,\big\{\{\bT_k^{a},\bT_i^{b}\},\{\bT_l^{a},\bT_j^{b}\}\big\},
\label{B5-example-bare}
\end{align}
the bare second Czakon pairing,~\eqref{Czakon-id-2-bare}, with its labels $(i,j,k,l)$ on the lines $(k,i,l,j)$. In the notation introduced in~\eqref{w1-kappa}, $\kappa=C_A^2/2$, from one triangle and one bubble, and $1/(2!\,2!)=1/4$ converts the two normalized symmetrizations into braces.

\paragraph{Endpoint exchange.} In each of two pairs, one charge from each factor carries the same adjoint index. The pairs are the charges $\bT_k^a$ and $\bT_l^a$ of gluon~$1$, and the chain charges $\bT_i^b$ and $\bT_j^b$. Gluon~$1$ is a common block, so~\eqref{eq-lit-common-block-closure} allows $k\leftrightarrow l$. For the chain lines, symmetry of the metric exchanges the two coefficients together with their words, whereas $i\leftrightarrow j$ exchanges only the line labels. The contractions $\langle\widehat\Gamma_i(234)|\widehat\Gamma_j(243)\rangle$ and $\langle\widehat\Gamma_j(234)|\widehat\Gamma_i(243)\rangle$ can therefore differ (section~\paperref{C4-sec-example}{6.4} in~\cite{SoftGluons:III}). The image of the bare pairing under the admissible exchange equals its image under $i\leftrightarrow j$, because the outer anticommutator is symmetric,
\begin{align*}
\big\{\{\bT_l^{a},\bT_i^{b}\},\{\bT_k^{a},\bT_j^{b}\}\big\}=\big\{\{\bT_k^{a},\bT_j^{b}\},\{\bT_l^{a},\bT_i^{b}\}\big\},
\end{align*}
so that the closure under $k\leftrightarrow l$ is the left-hand side of the second Czakon identity~\eqref{Czakon-id-2}, whose exchange $j\leftrightarrow l$ acts on these lines as $i\leftrightarrow j$. By~\eqref{eq-lit-closure-general} the bare pairing may be replaced in the square by one half of
\begin{align}
\mathbf{Z}&\equiv\big\{\{\bT_k^{a},\bT_i^{b}\},\{\bT_l^{a},\bT_j^{b}\}\big\}+\big\{\{\bT_l^{a},\bT_i^{b}\},\{\bT_k^{a},\bT_j^{b}\}\big\}
\nonumber\\*
&=8\{\bD_{ij},\bD_{kl}\}
+2C_A\Big(3\delta_{il}\delta_{jk}\bD_{ik}+3\delta_{ik}\delta_{jl}\bD_{kl}
-2\delta_{ik}\delta_{il}\bD_{jk}-2\delta_{ij}\delta_{ik}\bD_{kl}
-2(\delta_{il}+\delta_{kl})\delta_{jl}\bD_{ik}\Big),
\label{B5-Z}
\end{align}
which is~\eqref{Czakon-id-2} on the lines $(k,i,l,j)$. The first term is the dipole anticommutator, the only surviving term for four distinct lines, $\mathbf{Z}=16\,\bD_{ij}\bD_{kl}$. The terms with $C_A$ are contact terms that arise when two of the four charges act on the same hard line and do not commute. When all four lines coincide, $\mathbf{Z}=16C_i^2-4C_AC_i$. Reducing the bare pairing with~\eqref{Czakon-id-2-bare} instead gives the same result after the sum over the lines, since the bare pairing and $\tfrac12\mathbf{Z}$ differ by an operator that is odd under $k\leftrightarrow l$.

\paragraph{Unweighted right-hand side.} Collecting the factors, we find that the unweighted right-hand side (\S\,\ref{w1-sec-match}) of the class $1|234\times1|243$ is
\begin{align*}
\Big(\frac{1}{2!}\Big)^2\times\frac{C_A^2}{2}\times\frac12\;\mathbf{Z}=\frac{C_A^2}{16}\,\mathbf{Z}.
\end{align*}
The factor $(1/2!)^2$ comes from the two normalized symmetrizations, $C_A^2/2$ from the triangle and the bubble, and $1/2$ from the endpoint average. Here $H_{tt'}$ is the product of the contraction of the eikonal factors of gluon~$1$ on lines $k$ and $l$ and the contraction of $\widehat\Gamma_i(234)$ with $\widehat\Gamma_j(243)$. The two terms have the same number of blocks and $m=4$, so the relative phase and the metric sign are both unity. Sections~\paperref{C4-sec-example}{6.4} and~\paperref{C5-sec-example}{7.3} in~\cite{SoftGluons:III} attach the kinematic weight and carry the pairing, combined with the other terms of its family, to the connected correlation.

\subsubsection{A six-charge contact coefficient}\label{B4-reading}\label{B6-six-charge}
The six-charge pairing in~\eqref{B1-six-charge-pairing} shows how to extract a contact term from the tables. We obtain~\eqref{B1-six-charge-contact} from a single row using the rule in \S\,\ref{sec-quartic-six-eight}, then derive it directly from the left-hand side of~\eqref{eq-quartic-f3-f3-disconnected}.

Take $(i,j,k,l,m,n)=(i,j,k,i,k,n)$ in $\mathbf{O}_{ijk;lmn}$,~\eqref{B1-six-charge-pairing}, with $i,j,k,n$ pairwise distinct. Both tripoles in the core $36\{\mathbf{F}_{iji},\mathbf{F}_{kkn}\}$ vanish. In~\eqref{eq-quartic-table-sum} a support contributes only if it refines the four-block pattern $14|2|35|6$. Since tables~\ref{tab-quartic-f3f3disc-r4} and~\ref{tab-quartic-f3f3disc-r2} have at most four blocks per support, only this pattern itself contributes. Its row in table~\ref{tab-quartic-f3f3disc-r4} gives $9C_A^2\{\mathbf{D}_{ij},\mathbf{D}_{kn}\}$ with $\Delta_P=\delta_{il}\delta_{km}$. The three other images require $j=l$ or $k=n$.

The direct calculation explains why this term survives. (a) Within each brace, the three charges act on distinct partons and commute. The brace therefore equals six times the ordered product of its charges, giving the first line of~\eqref{B4-worked-steps}. (b) The charges of the partons $j$ and $n$ commute with all others. For the two charges on each shared line, we use $A_1A_1'A_2A_2'+A_1'A_1A_2'A_2=\tfrac12\big(\{A_1,A_1'\}\{A_2,A_2'\}+[A_1,A_1'][A_2,A_2']\big)$, with $A_1=\mathbf{T}_i^a$, $A_1'=\mathbf{T}_i^{c_2}$, $A_2=\mathbf{T}_k^{c_1}$ and $A_2'=\mathbf{T}_k^c$. This gives the second line. (c) The anticommutator $\{\mathbf{T}_i^a,\mathbf{T}_i^{c_2}\}$ is symmetric in $a$ and $c_2$, while $f^{abc_2}$ is antisymmetric. The first term in the bracket therefore vanishes. Equivalently, the tripole $\mathbf{F}_{iji}$ vanishes, eliminating the six-charge layer. (d) The commutators are $[\mathbf{T}_i^a,\mathbf{T}_i^{c_2}]=if^{ac_2e}\mathbf{T}_i^e$ and $[\mathbf{T}_k^{c_1},\mathbf{T}_k^c]=if^{c_1cg}\mathbf{T}_k^g$. Applying the bubble contraction~\eqref{eq-f-contraction-2} yields $f^{abc_2}f^{ac_2e}=-C_A\delta^{be}$ and $f^{cdc_1}f^{c_1cg}=C_A\delta^{dg}$, which gives the last line:
\begin{align}
\mathbf{O}_{ijk;ikn}
&=36\,f^{cdc_1}f^{abc_2}\big\{\mathbf{T}_i^a\mathbf{T}_j^b\mathbf{T}_k^{c_1},\,\mathbf{T}_i^{c_2}\mathbf{T}_k^c\mathbf{T}_n^d\big\}
\nonumber\\
&=18\,f^{cdc_1}f^{abc_2}\,\mathbf{T}_j^b\mathbf{T}_n^d\Big(\{\mathbf{T}_i^a,\mathbf{T}_i^{c_2}\}\{\mathbf{T}_k^{c_1},\mathbf{T}_k^c\}+[\mathbf{T}_i^a,\mathbf{T}_i^{c_2}]\,[\mathbf{T}_k^{c_1},\mathbf{T}_k^c]\Big)
\nonumber\\
&=-18\,f^{abc_2}f^{ac_2e}\,f^{cdc_1}f^{c_1cg}\,\mathbf{T}_j^b\mathbf{T}_n^d\mathbf{T}_i^e\mathbf{T}_k^g
=18\,C_A^2\,\mathbf{D}_{ij}\mathbf{D}_{kn}
=9C_A^2\{\mathbf{D}_{ij},\mathbf{D}_{kn}\}.
\label{B4-worked-steps}
\end{align}
Equation~\eqref{B4-worked-steps} establishes~\eqref{B1-six-charge-contact} for arbitrary representations of the four partons. The coefficient $18C_A^2$ of $\mathbf{D}_{ij}\mathbf{D}_{kn}$ combines the factor $36$ from step~(a), $\tfrac12$ from step~(b) and $C_A^2$ from the two commutators in step~(d). Since the dipoles act on disjoint lines, the table entry is $9C_A^2\{\mathbf{D}_{ij},\mathbf{D}_{kn}\}$. On the product of singlets in~\eqref{B1-288}, $\mathbf{D}_{ij}=-C_R$ and $\mathbf{D}_{kn}=-C_{R'}$ give the eigenvalue $18C_A^2C_RC_{R'}$. For two quark--antiquark pairs this equals $\tfrac92(N_c^2-1)^2$. In $\mathrm{SU}(3)$ the eigenvalue rises from $288$ to $648$ when one pair is replaced by an adjoint pair.

\paragraph{Further coincidences.} Setting $n=j$ as well gives the pattern $14|26|35$ with three blocks. Steps (a) and (b) still apply with three shared lines. Each product in the anticommutator contains an ordered pair of charges on each of the lines $i$, $j$ and $k$. Their sum is $\tfrac14$ times the sum of the four products that contain one anticommutator or commutator per line, with an even number of commutators. Every product containing $\{\mathbf{T}_i^a,\mathbf{T}_i^{c_2}\}$ or $\{\mathbf{T}_k^{c_1},\mathbf{T}_k^c\}$ vanishes as in step~(c). What remains is $9f^{cdc_1}f^{abc_2}[\mathbf{T}_i^a,\mathbf{T}_i^{c_2}]\{\mathbf{T}_j^b,\mathbf{T}_j^d\}[\mathbf{T}_k^{c_1},\mathbf{T}_k^c]$, which step~(d) turns into $9C_A^2\,\mathbf{T}_i^b\mathbf{T}_k^d\{\mathbf{T}_j^b,\mathbf{T}_j^d\}=9C_A^2\{\mathbf{D}_{ij},\mathbf{D}_{kj}\}$: the coefficient is unchanged. In the lookup rule the row $14|2|35|6$ again contributes, and two images of the row $14|25|3|6$ also refine the pattern, $14|26|3|5$ and $1|26|35|4$. Their entries become the quadrupoles $\mathbf{Q}_{ijkk}$ and $\mathbf{Q}_{kjii}$, which vanish because one of their pairs has equal labels.

\paragraph{The two-charge level.} Setting $k=i$ as well gives the two-block pattern $1345|26$ for the slots $(i,j,i,i,i,j)$. Each brace now contains two charges on one parton, so we apply the orbit tables in place of step~(a). The core vanishes, $\mathbf{F}_{iji}=\mathbf{F}_{iij}=0$. The seven rows of table~\ref{tab-quartic-f3f3disc-r4} yield twelve images of their supports. The entries for the two images of $14|25|3|6$ vanish at these labels. Since the pattern has two blocks, the row $1345|26$ of table~\ref{tab-quartic-f3f3disc-r2} contributes its dipole. With $\mathbf{D}_{ii}=C_i$ and $\mathbf{Q}$ vanishing whenever one of its pairs has equal labels, the sum is
\begin{align}
\mathbf{O}_{iji;iij}
={}&\frac34\,\widehat{d}_A^{wxyz}\{\mathbf{T}_i^w,\mathbf{T}_i^x,\mathbf{T}_j^y,\mathbf{T}_j^z\}
-21\,C_A\mathbf{Q}_{ijij}
+\Big(18+\frac{30}{N_A+2}\Big)C_A^2\,\mathbf{D}_{ij}^2
+\frac{15\,C_A^2}{N_A+2}\,C_iC_j
\nonumber\\*
&+C_A^3\Big(\frac{39}{4}+\frac{15}{2(N_A+2)}\Big)\mathbf{D}_{ij}.
\label{B4-worked-two-block}
\end{align}
The last term is the two-charge contact term for this pattern. Its coefficient comes from row $1345|26$ alone. At these labels, the two images of the row $13|25|4|6$ and the image $1|26|34|5$ of the row $15|2|34|6$ carry multiples of $\{\mathbf{D}_{ij},\mathbf{D}_{ii}\}=2C_i\mathbf{D}_{ij}$ and of the primitive brace $\widehat{d}_A^{wxyz}\{\mathbf{T}_i^w,\mathbf{T}_i^x,\mathbf{T}_i^y,\mathbf{T}_j^z\}$. The corresponding coefficients sum to zero. Row $14|2|35|6$ contributes to all three patterns, giving $9C_A^2\{\mathbf{D}_{ij},\mathbf{D}_{kn}\}$, $9C_A^2\{\mathbf{D}_{ij},\mathbf{D}_{kj}\}$ and finally $9C_A^2\{\mathbf{D}_{ij},\mathbf{D}_{ij}\}=18C_A^2\mathbf{D}_{ij}^2$, the rational part of the coefficient of $\mathbf{D}_{ij}^2$ in~\eqref{B4-worked-two-block}. The terms with $1/(N_A+2)$ originate in the trace subtraction~\eqref{eq-quartic-primitive-adjoint}, and the primitive brace is absent for $N_c=2$ and $N_c=3$.
\section{Independence of the color structures}\label{sec-B6}

Which operators can be eliminated by identities valid in every representation? For $N_c\geq3$ the answer for the quadrupole depends on both the dipole ordering and the hard labels. With four distinct labels, the quadrupole is a nested commutator of three dipoles,~\eqref{eq-quadrupole-nested}, but no commutative polynomial in dipoles and Casimirs represents it. If the two pairs overlap and each has distinct entries, even allowing arbitrary orderings does not suffice. For $N_c\geq4$ the primitive quartic operator $\widehat{d}_A^{abcd}\{\mathbf{T}_i^a,\mathbf{T}_j^b,\mathbf{T}_k^c,\mathbf{T}_l^d\}$ lies outside the linear span of quadrupoles and dipole anticommutators for four distinct partons in nontrivial representations.

A counterexample on a single color-singlet subspace suffices to rule out a universal identity, as we show in \S\,\ref{sec-coincident-quadrupoles}. Conversely, a special representation can satisfy additional relations (\S\S\,\ref{sec-quadrupole-irreducible} and~\ref{app-integrated-fixed-representation-duality}). Color conservation (\S\,\ref{sec-color-algebra}) can make operators that differ on the full color space act identically on singlets. The quadrupole vanishes on every color singlet of two hard partons, (5.19) in~\cite{Catani:2019nqv}. On color singlets of three adjoint partons, every dipole formed from two distinct partons acts as the same scalar $-C_A/2$,~\eqref{eq-c4-singlet-dipoles}.

\subsection{Independence of the quadrupole}\label{sec-quadrupole-irreducible}
Let $N_c\geq3$ and let each ordered pair of the quadrupole contain two distinct labels. No commutative polynomial in dipoles and quadratic Casimirs represents this operator in every representation. We evaluate each monomial as the symmetrized product of its factors. In particular, the linear span of $\{\mathbf{D},\mathbf{D}\}$, $C\,\mathbf{D}$ and $\mathbf{D}$ does not suffice. By~\eqref{eq-quadrupole-symmetries} a single coincidence between the pairs gives $\pm\mathbf{Q}_{ikim}$ up to relabeling. We treat the double coincidence $\mathbf{Q}_{ikik}=-\mathbf{Q}_{ikki}$ in \S\,\ref{B6-double}. Equal labels within either pair give zero.

It suffices to keep the $p\leq4$ partons of the quadrupole, assigning trivial representations to any others. An identity in every representation must hold for the leading symbols in the enveloping algebra~\eqref{eq-deep-invariant-pbw}, where charges commute. To see this, choose a nonzero component of a putative leading symbol of the difference, with degree $r_i$ on parton $i$. Represent that parton on $F^{\otimes r_i}$, its charge acting as the sum over copies. Project onto traceless matrices in every copy. Only terms with exactly one generator per copy survive, giving the symmetric coefficient tensor of that multidegree times $\prod_i r_i!$. Linear independence of the fundamental generators then detects any nonzero symbol.

The symbols of the dipoles and Casimirs of $p$ partons are the entries $\mathbf{T}_i\cdot\mathbf{T}_k$ of the Gram matrix of $p$ charge vectors in $\mathbb{R}^{N_A}$. For $N_A\geq p$, every positive-definite real symmetric $p\times p$ matrix is realized in this way. Such matrices form a nonempty open set in the space of real symmetric matrices, so the upper-triangular entries satisfy no nontrivial polynomial relation. Thus for $p\leq4$ and $N_c\geq3$ a commutative polynomial of degree $q$ in the dipoles has a nonzero symbol with $2q$ charges. Since $\mathbf{Q}$ has four charges, we need only consider quadratic polynomials in the dipoles. Of their terms, only those with the same number of charges on each parton as $\mathbf{Q}$ can contribute.

For four distinct partons $i,k,l,m$ the symbol of $\mathbf{Q}_{iklm}$ is $2f^{abe}f^{ecd}\,\mathbf{T}_i^c\mathbf{T}_k^d\mathbf{T}_l^a\mathbf{T}_m^b$. The dipole products with one charge on each parton are $\mathbf{D}_{ik}\mathbf{D}_{lm}$, $\mathbf{D}_{il}\mathbf{D}_{km}$ and $\mathbf{D}_{im}\mathbf{D}_{kl}$, with the coefficient tensors $\delta^{cd}\delta^{ab}$, $\delta^{ca}\delta^{db}$ and $\delta^{cb}\delta^{da}$ in the same slots. A quadratic polynomial in the dipoles can match the symbol of $\mathbf{Q}_{iklm}$ only if its part with one charge on each parton, $\xi_1\,\mathbf{D}_{ik}\mathbf{D}_{lm}+\xi_2\,\mathbf{D}_{il}\mathbf{D}_{km}+\xi_3\,\mathbf{D}_{im}\mathbf{D}_{kl}$, has the same symbol. Since the monomials $\mathbf{T}_i^c\mathbf{T}_k^d\mathbf{T}_l^a\mathbf{T}_m^b$ with different index values are linearly independent, this requires $f^{abe}f^{ecd}=\tfrac{1}{2}(\xi_1\,\delta^{ab}\delta^{cd}+\xi_2\,\delta^{ac}\delta^{bd}+\xi_3\,\delta^{ad}\delta^{bc})$. Antisymmetry in $a,b$ forces $\xi_1=0$ and $\xi_3=-\xi_2$. Contracting with $\delta^{ac}$ and using~\eqref{eq-f-contraction-2} gives $C_A\delta^{bd}=\tfrac{1}{2}\xi_2(N_A-1)\delta^{bd}$. Finally, contracting each side with itself gives
\begin{align}
f^{abe}f^{ecd}f^{abg}f^{gcd}=C_A^2N_A,
\qquad
\tfrac{1}{4}\xi_2^2\big(\delta^{ac}\delta^{bd}-\delta^{ad}\delta^{bc}\big)\big(\delta^{ac}\delta^{bd}-\delta^{ad}\delta^{bc}\big)
=\frac{2C_A^2N_A}{N_A-1},
\label{eq-quadrupole-irreducible-norms}
\end{align}
which agree only for $N_A=3$. For $\mathrm{SU}(2)$, $f^{abe}f^{ecd}=\delta^{ac}\delta^{bd}-\delta^{ad}\delta^{bc}$ and $\mathbf{Q}_{iklm}=2(\mathbf{D}_{il}\mathbf{D}_{km}-\mathbf{D}_{im}\mathbf{D}_{kl})$ for four distinct partons.

With one coincidence, say $\mathbf{Q}_{ikim}$ with three distinct partons $i,k,m$, define the three tensors
\begin{align}
u^{abcd}=f^{abe}f^{ecd}+f^{cbe}f^{ead},
\qquad
v_1^{abcd}=\delta^{ad}\delta^{cb}+\delta^{cd}\delta^{ab},
\qquad
v_2^{abcd}=\delta^{ac}\delta^{bd},
\label{eq-quadrupole-irreducible-tensors}
\end{align}
all symmetric under $a\leftrightarrow c$. The symbol of $\mathbf{Q}_{ikim}$ is $u^{abcd}\,\mathbf{T}_i^a\mathbf{T}_i^c\mathbf{T}_k^d\mathbf{T}_m^b$. The quadratic dipole monomials with two charges on $i$ and one on each of $k$ and $m$ are $\mathbf{D}_{ik}\mathbf{D}_{im}$ and $C_i\mathbf{D}_{km}$, whose symbols carry the tensors $\tfrac12 v_1^{abcd}$ and $v_2^{abcd}$ in the same slots. The scalar products $t\cdot t'=t^{abcd}t'^{abcd}$ follow from~\eqref{eq-f-contraction-2} and \eqref{eq-f-contraction-3}; the cross term of $u\cdot u$ is the fully contracted tetrahedron $f^{abe}f^{ecd}f^{cbg}f^{gad}=\tfrac{1}{2}C_A^2N_A$, a triangle followed by a bubble. One finds
\begin{align}
u\newcdot u&=3C_A^2N_A,&
u\newcdot v_1&=-2C_AN_A,&
u\newcdot v_2&=2C_AN_A,
\nonumber\\*
v_1\newcdot v_1&=2N_A(N_A+1),&
v_1\newcdot v_2&=2N_A,&
v_2\newcdot v_2&=N_A^2.
\label{eq-quadrupole-irreducible-products}
\end{align}
The Gram determinant
\begin{align}
\det\begin{pmatrix}
u\newcdot u & u\newcdot v_1 & u\newcdot v_2\\
v_1\newcdot u & v_1\newcdot v_1 & v_1\newcdot v_2\\
v_2\newcdot u & v_2\newcdot v_1 & v_2\newcdot v_2
\end{pmatrix}
=6C_A^2N_A^3(N_A+2)(N_A-3)
\label{eq-quadrupole-irreducible-gram}
\end{align}
vanishes only for $\mathrm{SU}(2)$. Hence $u$ is not a combination of $v_1$ and $v_2$ for $N_c\geq3$, so no commutative polynomial in the dipoles and Casimirs can represent $\mathbf{Q}_{ikim}$ universally.

Fixing the representation on the repeated line can change this conclusion (\S\,\ref{app-integrated-fixed-representation-duality}). If the repeated line $i$ is fundamental, inserting $\{t^a,t^c\}=\delta^{ac}\mathbf{1}/N_c+d^{acx}t^x$ in~\eqref{def-quadrupole} and using~\eqref{eq-f-contraction-2} and~\eqref{eq-literature-cubic-contractions} gives $\mathbf{Q}_{ikim}=\tfrac12\mathbf{D}_{km}+\tfrac{N_c}{2}\{\mathbf{D}_{ik},\mathbf{D}_{im}\}$.

The leading-symbol argument leaves room for commutators, since the highest-degree terms in the two orderings cancel. A commutator of two dipoles has at most three charges. For four distinct partons a further commutator gives the quadrupole,
\begin{align}
\mathbf{Q}_{iklm}
=2i\big[\mathbf{F}_{ikl},\mathbf{D}_{lm}\big]
=-2\big[\big[\mathbf{D}_{ik},\mathbf{D}_{kl}\big],\mathbf{D}_{lm}\big]
\qquad(i,k,l,m\ \text{distinct}),
\label{eq-quadrupole-nested}
\end{align}
with the tripole~\eqref{eq-tripole-dipoles}. Both equalities follow by expanding the commutators. For four distinct labels, all charges commute, so the definition~\eqref{def-quadrupole} collapses to $\mathbf{Q}_{iklm}=2f^{abe}f^{ecd}\,\mathbf{T}_i^c\mathbf{T}_k^d\mathbf{T}_l^a\mathbf{T}_m^b$. The right-hand side contributes one charge commutator on parton $k$ and one on parton $l$ and gives $2i[\mathbf{F}_{ikl},\mathbf{D}_{lm}]=-2f^{abc}f^{cde}\,\mathbf{T}_i^a\mathbf{T}_k^b\mathbf{T}_l^e\mathbf{T}_m^d$. The two expressions agree after the relabeling $(a,b,c,d,e)\to(c,d,e,b,a)$ of the contracted indices and one use of the antisymmetry of $f^{abc}$.

For $N_c\geq3$ a shared label can invalidate~\eqref{eq-quadrupole-nested}. For example, at $(i,k,l,m)=(1,2,1,3)$ both commutators vanish because $\mathbf{F}_{121}=0$ by~\eqref{eq-tripole-dipoles}, yet $\mathbf{Q}_{1213}$ is nonzero on the antisymmetric three-adjoint singlet,~\eqref{eq-c4-singlet-quadrupole-eigenvalues}. More generally, if the two pairs overlap but each has distinct entries, the quadrupole is $\mathbf{Q}_{1213}$ or $\mathbf{Q}_{1212}$ up to relabeling and sign by~\eqref{eq-quadrupole-symmetries}. Both are nonzero on this singlet, whereas the dipoles act as scalars and their commutators vanish (\S\,\ref{sec-coincident-quadrupoles}). If either pair has equal entries, both sides of~\eqref{eq-quadrupole-nested} vanish because $\mathbf{F}_{iil}=0$ or $\mathbf{D}_{ll}$ is central.

\subsection{Coincident quadrupoles}
\label{sec-coincident-quadrupoles}

When the two pairs of a quadrupole overlap, we can test any proposed dipole polynomial by comparing states on which all dipoles and Casimirs have the same eigenvalues. For $N_c\geq3$ the quadrupole $\mathbf{Q}_{1213}$ distinguishes the two color singlets $|f\rangle$ and $|d\rangle$ of three adjoint partons. We use color conservation on these states to determine the action of $\mathbf{Q}_{ikik}$ on the two adjoint channels of a pair of adjoint partons (\S\,\ref{B6-double}).

The three-parton singlet values below reproduce (B.14)--(B.18) in~\cite{Catani:2019nqv}. In particular, (B.17)--(B.18) already exclude a function of $\mathbf{D}_{12}$ on those singlets, and the discussion below (B.13) excludes proportionality of $\mathbf{Q}_{kiki}$ to the dipole. The irreducibility of the quadrupole with one shared label was also noted after (6.14) in~\cite{Becher:2023mtx}.

\subsubsection{A single coincidence}
\label{app-c4-coincident-quadrupole}

For $N_c\geq3$ the singlet space of three adjoint partons is spanned by the states $|f\rangle$ and $|d\rangle$ with components $f^{abc}$ and $d^{abc}$: the invariant traces of three traceless matrices are spanned by $\operatorname{Tr}(XYZ)$ and $\operatorname{Tr}(XZY)$, whose antisymmetric and symmetric combinations give those tensors. Color conservation gives
\begin{align}
\mathbf{D}_{ij}|v\rangle=-\frac{N_c}{2}|v\rangle\quad(i\ne j),
\qquad C_i|v\rangle=N_c|v\rangle,
\qquad v\in\{f,d\}.
\label{eq-c4-singlet-dipoles}
\end{align}
For the first equality, use $(\mathbf{T}_i^a+\mathbf{T}_j^a)|v\rangle=-\mathbf{T}_k^a|v\rangle$ and $[\mathbf{T}_i^a+\mathbf{T}_j^a,\mathbf{T}_k^a]=0$, and sum over $a$, so that $(\mathbf{T}_i+\mathbf{T}_j)^2|v\rangle=C_k|v\rangle$. Every polynomial in these dipoles and Casimirs, regardless of ordering or degree, therefore acts as the same scalar on the two states.

When only charges on different partons are commuted, the definition of the quadrupole becomes
\begin{align}
\mathbf{Q}_{1213}
=f^{abe}f^{ecd}\{F_A^a,F_A^c\}\otimes F_A^d\otimes F_A^b.
\label{eq-c4-singlet-quadrupole-matrix}
\end{align}
The operator maps singlets to singlets and commutes with charge conjugation: the automorphism $t^a\mapsto-(t^a)^{\mathsf{T}}$ leaves every structure constant, hence $\mathbf{Q}_{1213}$ and $|f\rangle$, invariant and changes the sign of $d^{abc}$, hence of $|d\rangle$. The two singlets therefore cannot mix, and each is an eigenvector. In components the definition is the real contraction
\begin{align}
(\mathbf{Q}_{1213}v)^{xyz}
=f^{abe}f^{ecd}
\big(f^{axc_4}f^{cc_4c_1}+f^{cxc_4}f^{ac_4c_1}\big)
 f^{dyc_2}f^{bzc_3}v^{c_1c_2c_3}.
\label{eq-c4-singlet-component-certificate}
\end{align}

Appendix~\ref{app-singlet-trace-count} evaluates~\eqref{eq-c4-singlet-component-certificate} for general $N_c$ using fundamental traces and the completeness relation. Every term carries the common factor $-\tfrac18$, and the two final traces have the signed orientation counts $6N_c$ and $-6N_c$. The $f$ eigenvalue follows from the difference of the two rows of the table in appendix~\ref{app-singlet-trace-count}, and the $d$ eigenvalue follows from their sum. Thus each ordering on the first parton contributes $-\tfrac{1}{8}(6N_c+6N_c)=-3N_c/2$ to the $f$ eigenvalue and zero to the $d$ eigenvalue. Adding the two orderings proves
\begin{align}
\mathbf{Q}_{1213}|f\rangle=-3N_c|f\rangle,
\qquad \mathbf{Q}_{1213}|d\rangle=0.
\label{eq-c4-singlet-quadrupole-eigenvalues}
\end{align}

Equations~\eqref{eq-c4-singlet-dipoles} and \eqref{eq-c4-singlet-quadrupole-eigenvalues} exclude a dipole polynomial representing $\mathbf{Q}_{1213}$ on this singlet space, and hence a universal identity. Additional partons cannot remove the obstruction, since they may be given the trivial representation. In the triple-soft square the two channels can therefore receive different quadrupole contributions, depending on the kinematic weight and the hard state.

\subsubsection{The double coincidence \texorpdfstring{$\mathbf{Q}_{ikik}$}{Q\_ikik}}\label{B6-double}
On a two-parton singlet both $\mathbf{Q}_{ikik}=-\mathbf{Q}_{ikki}$ and $\mathbf{D}_{ik}+\tfrac12(C_i+C_k)=\tfrac12(\mathbf{T}_i+\mathbf{T}_k)^2$ vanish. To test polynomials of arbitrary degree, we need the action of the quadrupole in a channel with nonzero total color. We extract it from the three-parton singlet eigenvalues~\eqref{eq-c4-singlet-quadrupole-eigenvalues}. For every color-singlet state $|\psi\rangle$ and all labels $i,k,l$, coincident or not,
\begin{align}
\sum_m\mathbf{Q}_{iklm}|\psi\rangle=0,
\label{B6-singlet-sum}
\end{align}
where $m$ runs over all hard partons. By~\eqref{eq-quadrupole-symmetries} this sum over the last label is equivalent to the sum over the first label given by (5.18) in~\cite{Catani:2019nqv}. To verify the relation directly, consider the two terms in~\eqref{def-quadrupole}. In the first term the sum over $m$ produces $\sum_m\mathbf{T}_m^b|\psi\rangle=0$. In the second, the total charge $\sum_m\mathbf{T}_m^b$ annihilates $|\psi\rangle$ and therefore acts only through its commutators $[\sum_m\mathbf{T}_m^b,\mathbf{T}_j^x]=if^{bxy}\mathbf{T}_j^y$ with the three charges to its right. By~\eqref{eq-f-contraction-2} and~\eqref{eq-f-contraction-3} the commutators with $\mathbf{T}_k^d$, $\mathbf{T}_i^c$ and $\mathbf{T}_l^a$ give $\tfrac{i}{4}C_A$, $\tfrac{i}{4}C_A$ and $-\tfrac{i}{2}C_A$ times the same operator $f^{acy}\{\mathbf{T}_k^y,\mathbf{T}_i^c\}\mathbf{T}_l^a|\psi\rangle$, and the three contributions cancel.

On a singlet of three partons $i,k,m$, relation~\eqref{B6-singlet-sum} with $l=i$ and $\mathbf{Q}_{ikii}=0$ gives $\mathbf{Q}_{ikik}|\psi\rangle=-\mathbf{Q}_{ikim}|\psi\rangle$. Now let $1$ and $2$ be adjoint partons and add an adjoint parton $3$. Up to normalization the singlets of \S\,\ref{app-c4-coincident-quadrupole} are $|v\rangle=\sum_c|v_c\rangle\otimes|c\rangle$, $v\in\{f,d\}$, where $|c\rangle$ runs over a basis of the color space of parton $3$ and $|v_c\rangle=\sum_{a,b}v^{abc}|a\rangle\otimes|b\rangle$. For $v=f$ the $N_A$ vectors $|v_c\rangle$ span the antisymmetric adjoint channel $A_a$ of $A\otimes A$, and for $v=d$ they span the symmetric channel $A_s$. Combining the singlet relation with~\eqref{eq-c4-singlet-quadrupole-eigenvalues} gives $\mathbf{Q}_{1212}|f\rangle=3N_c|f\rangle$ and $\mathbf{Q}_{1212}|d\rangle=0$. Since $\mathbf{Q}_{1212}$ does not act on parton $3$ and the $|c\rangle$ are linearly independent, the coefficient of each $|c\rangle$ gives $\mathbf{Q}_{1212}|f_c\rangle=3N_c|f_c\rangle$ and $\mathbf{Q}_{1212}|d_c\rangle=0$ for every $c$. Both channels have total quadratic Casimir $C_A$ and $C_i=C_k=C_A$, so that $\mathbf{D}_{ik}=\tfrac12\big((\mathbf{T}_i+\mathbf{T}_k)^2-C_i-C_k\big)$ acts on both as $-C_A/2$. Thus for two adjoint partons $i\neq k$ and $N_c\geq3$,
\begin{align}
\left.\mathbf{Q}_{ikik}\right|_{A_a}=3C_A\,\mathbf{1},
\qquad
\left.\mathbf{Q}_{ikik}\right|_{A_s}=0,
\qquad
\left.\mathbf{D}_{ik}\right|_{A_a\oplus A_s}=-\frac{C_A}{2}\,\mathbf{1}.
\label{B6-Qikik-adjoint}
\end{align}
For $\mathrm{SU}(3)$ the two channels are the octets $8_A$ and $8_S$ of $8\otimes8$, which together form the sixteen-dimensional eigenspace $\mathbf{D}_{ik}=-\tfrac32$; on it $\mathbf{Q}_{ikik}$ commutes with $\mathbf{D}_{ik}$ and has the eigenvalue $9$ on $8_A$ and $0$ on $8_S$.

The dipole $\mathbf{D}_{ik}$ and the Casimirs $C_i$ and $C_k$ commute with one another and act on $A_a\oplus A_s$ as the scalars $-C_A/2$, $C_A$ and $C_A$, so every polynomial in these operators acts there as a single scalar, regardless of degree. The two eigenvalues in~\eqref{B6-Qikik-adjoint} therefore exclude an identity $\mathbf{Q}_{ikik}=p(\mathbf{D}_{ik},C_i,C_k)$ valid in all representations for every $N_c\geq3$. In fact, the identity already fails in the fixed representation $A\otimes A$. Additional partons cannot alter this conclusion, since they may carry the trivial representation. As in the case of a single coincidence, the quadrupole with a double coincidence lies outside the algebra generated by the dipoles and the Casimirs.

The obstruction is the multiplicity of the adjoint in $A\otimes A$. The two embeddings defined by $f^{abc}$ and $d^{abc}$ are injective by irreducibility. On these channels the dipole is a scalar and the permutation of the two partons is diagonal:
\begin{align}
\left.\mathbf{D}_{12}\right|_{A_s\oplus A_a}
=-\frac{C_A}{2}\mathbf{1},
\qquad
\left.P_{12}\right|_{A_s\oplus A_a}
=\begin{pmatrix}1&0\\0&-1\end{pmatrix}\otimes\mathbf{1}_A.
\label{eq-literature-adjoint-dipole-obstruction}
\end{align}
The permutation $P_{12}$ is color invariant and distinguishes the two channels, whereas every polynomial in the dipoles of the two partons acts on them as one scalar. These dipoles therefore cannot generate all color-invariant operators on $A\otimes A$. The double-coincidence quadrupole $\mathbf{Q}_{1212}$ distinguishes the two channels as well,~\eqref{B6-Qikik-adjoint}, and the cubic invariant $d^{abc}\mathbf{T}_1^a\mathbf{T}_1^b\mathbf{T}_2^c$ mixes them (appendix~\ref{app-cubic-invariant}).
The obstruction survives total color conservation: on the two color singlets of three adjoint partons dipole polynomials remain scalar,~\eqref{eq-c4-singlet-dipoles}, while $P_{12}$ distinguishes the two states and the cubic invariant mixes them.

\subsection{The primitive quartic operator}\label{B6-primitive}
For $N_c\geq4$ no identity valid in all representations expresses the primitive quartic operator as a linear combination of quadrupoles and dipole anticommutators, and the primitive quartic Casimir operator of a single parton lies outside the algebra generated by the dipoles. For $\mathrm{SU}(2)$ and $\mathrm{SU}(3)$ the primitive quartic tensor~\eqref{eq-quartic-primitive-adjoint} vanishes (\S\,\ref{sec-literature-quartic-invariants}), and every primitive term drops out of the identities of \S\,\ref{sec-B4}.

For $N_c\geq4$ the tensor $\widehat{d}_A$ is nonzero and orthogonal to the six $\delta\delta$ and $ff$ tensors that carry the dipole products and the quadrupoles,~\eqref{eq-quartic-primitive-orthogonality}. For four distinct partons in nontrivial representations the products $\mathbf{T}_i^a\mathbf{T}_j^b\mathbf{T}_k^c\mathbf{T}_l^d$ are linearly independent. Hence $\widehat{d}_A^{abcd}\{\mathbf{T}_i^a,\mathbf{T}_j^b,\mathbf{T}_k^c,\mathbf{T}_l^d\}$ is not a linear combination of quadrupoles and dipole anticommutators with numerical coefficients, and no identity valid in all representations removes a primitive term whose four labels are unrestricted. This is the result of part~(c) of appendix~\ref{app-quartic-D2}. In the language of Vassiliev invariants $\widehat{d}_A$ is carried by the four-wheel (table~\ref{tab-mathctx-dictionary}).

The primitive quartic Casimir operator $\widehat{d}_A^{abcd}\mathbf{T}_i^a\mathbf{T}_i^b\mathbf{T}_i^c\mathbf{T}_i^d$ of a single parton also lies outside the algebra generated by the dipoles for $N_c\geq4$ (\S\,\ref{app-deep-invariant-operators}). With the normalization of \S\,\ref{sec-B2} the quartic polynomial defined by the traceless tensor is
\begin{align}
\widehat{d}_A^{abcd}x^ax^bx^cx^d
 =2N_c\operatorname{Tr}_F X^4
 -\frac{2(2N_c^2-3)}{N_c^2+1}(\operatorname{Tr}_F X^2)^2,
\qquad X=x^at^a.
\label{eq-deep-primitive-polynomial}
\end{align}
The key property, proved in \S\,\ref{app-deep-invariant-polynomials}, is that this polynomial is independent of the square of the quadratic invariant. If the symmetrization of $\widehat{d}_A^{abcd}\mathbf{T}_i^a\mathbf{T}_i^b\mathbf{T}_i^c\mathbf{T}_i^d$ were a polynomial in the dipoles, it would remain so if we assigned the trivial representation to every other parton, setting their charges to zero. Only $\mathbf{D}_{ii}=C_i$ survives, so the primitive quartic Casimir operator would be a polynomial in $C_i$. Its degree-four symbol would then be a multiple of the square of the quadratic invariant, contradicting~\eqref{eq-deep-primitive-polynomial}. This statement applies only in the enveloping algebra. The operator is central and acts as a scalar in every irreducible representation, and \S\,\ref{app-integrated-fixed-representation-duality} shows how dipoles can generate all invariant matrices in some tensor products.

The quartic operator $\mathbf{C}_{iklm}$ in the connected correlation $\mathbf{W}_4$ keeps the full trace $d_A=\widehat{d}_A+c_A\delta_3$,~\eqref{eq-quartic-primitive-adjoint}. For arbitrary labels,~\eqref{eq-quartic-trace-dipoles} reduces the trace term to dipole anticommutators and dipole contact terms. The trace term alone gives the operator for $\mathrm{SU}(2)$ and $\mathrm{SU}(3)$, with $c_A=\tfrac23$ and $\tfrac34$, respectively (see (\paperref{eq-W4-note}{4.1}), (\paperref{phys:su3-trace-dipoles}{5.17}) and~(\paperref{C6-coincident}{5.18}) in~\cite{SoftGluons:III}).

\subsection{Fixed representations}
\label{app-integrated-fixed-representation-duality}
\label{app-literature-gaudin-multiplicities}

With fundamental and antifundamental partons alone, one cannot establish independence from {\it arbitrary ordered} dipole polynomials. On any product $V=F^{\otimes p}\otimes\overline{F}^{\otimes q}$ of fundamental and antifundamental representations of $\mathrm{SU}(N_c)$ the pairwise dipoles and the identity generate the algebra $\operatorname{End}_{\mathrm{SU}(N_c)}V$ of all color-invariant operators, whereas for two adjoint partons with $N_c\geq3$ they do not,~\eqref{eq-literature-adjoint-dipole-obstruction}. Schur--Weyl duality and its mixed-tensor extension~\cite{Brauer:1937,Koike:1989} give generators consisting of permutations of like factors and contractions of opposite factors, which fundamental completeness expresses as
\begin{align}
P_{ij}=2\mathbf{D}_{ij}+\frac{1}{N_c}\mathbf{1}
\quad\text{on like factors},
\qquad
\mathcal{E}_{i\bar\jmath}=\frac{1}{N_c}\mathbf{1}-2\mathbf{D}_{i\bar\jmath}
\quad\text{on opposite factors},
\label{eq-integrated-mixed-duality-generators}
\end{align}
where $\mathcal{E}_{i\bar\jmath}$ contracts the two indices and reinserts their invariant tensor, so that $\mathcal{E}_{i\bar\jmath}^2=N_c\mathcal{E}_{i\bar\jmath}$. This generation statement does not restrict the degree or ordering of the dipole polynomials, so it does not contradict independence inside the charge layer $\mathbf{T}^4$.

On $V^{\otimes r}$, $r\geq2$, a sufficient condition for dipoles to generate all invariant operators is that $V$ be strongly multiplicity free. The strongly multiplicity-free irreducible representations are the fundamental representation of $\mathrm{SU}(k)$, $k>2$, and its conjugate, the defining representations of $\mathrm{SO}(2k+1)$ and $\mathrm{Sp}(2k)$, $k\geq2$, the seven-dimensional representation of $G_2$ and every irreducible representation of $\mathrm{SU}(2)$ of dimension larger than one (theorems~3.13 and~3.4 in~\cite{LehrerZhang:2006}). For $\mathrm{SU}(2)$ the generation result extends to arbitrary tensor products of irreducible representations (theorem~5.5 there), with the order of the factors retained. For $\mathrm{SU}(N_c)$ with $N_c\geq3$ the adjoint occurs twice in $A\otimes A$, so the sufficient condition fails. Equation~\eqref{eq-literature-adjoint-dipole-obstruction} gives the explicit obstruction in this case.

\section{Invariant theory and range of validity}\label{sec-B7}

\label{app-literature-algebra}
\label{app-deep-mathematics}
\label{app-integrated-mathematics}

The independence results in \S\,\ref{sec-B6} depend on the invariant tensors available for a given gauge group. We first determine these tensors for $\mathrm{SU}(N_c)$ and evaluate the primitive quartic operator on a single hard line in an arbitrary irreducible representation, as required for~\eqref{eq-quartic-T4-T4-all-equal}. We then examine which steps in the reduction carry over to other groups.

The color operators belong to $(U(\mathfrak{g})^{\otimes n})^{\mathfrak{g}}$, where $\mathfrak{g}=\mathfrak{sl}(N_c)$, the complexification of $\mathfrak{su}(N_c)$, acts diagonally on the $n$ hard partons. Choosing the parton representations maps this algebra into $\operatorname{End}(V_1\otimes\cdots\otimes V_n)$. Unless stated otherwise, the invariant metric is $\delta^{ab}$ in the basis of Hermitian generators normalized in \S\,\ref{sec-B2}, so that $f^{acd}f^{bcd}=C_A\delta^{ab}$ with $C_A=N_c$, and each $V_i$ is an arbitrary finite-dimensional representation. To establish linear independence it suffices to show that the leading PBW symbols are linearly independent. These symbols belong to the associated graded algebra, where the charges commute. Equivariance of PBW symmetrization identifies this graded algebra with the algebra of invariant polynomials on the direct sum:
\begin{align}
\operatorname{gr}\bigl((U(\mathfrak{g})^{\otimes n})^{\mathfrak{g}}\bigr)
 \simeq S(\mathfrak{g}^{\oplus n})^{\mathfrak{g}}.
\label{eq-deep-invariant-pbw}
\end{align}
The inclusion of the left-hand side into the right-hand side follows by taking leading symbols. For surjectivity, symmetrizing an invariant polynomial gives an invariant operator with that leading symbol. Thus operators of the same leading PBW degree are linearly independent if their leading symbols are linearly independent polynomials.

\subsection{Quartic invariant polynomials}
\label{app-deep-invariant-polynomials}

The single-parton case explains why the primitive tensor $\widehat{d}_A$ in~\eqref{eq-quartic-primitive-adjoint} cannot be absorbed into the quadratic Casimir for $N_c\ge4$. For $\mathfrak{g}=\mathfrak{sl}(N_c)$ we can check this before choosing a representation of the hard parton.

Restriction to diagonal traceless matrices gives the invariant algebra and its Hilbert series
\begin{align}
S(\mathfrak{g})^{\mathfrak{g}}
 \simeq\mathbb{C}[\operatorname{Tr}_F X^2,\operatorname{Tr}_F X^3,\ldots,\operatorname{Tr}_F X^{N_c}],
\qquad
\sum_{r\geq0}\dim(S^r\mathfrak{g})^{\mathfrak{g}}z^r
 =\prod_{q=2}^{N_c}\frac{1}{1-z^q}.
\label{eq-deep-single-site-invariants}
\end{align}
Theorem~A in~\cite{Chevalley:1955} establishes the polynomiality of invariants for a finite reflection group in characteristic zero. The symmetric invariant rank-four tensors thus form a space of dimension two for $N_c\geq4$, with one decomposable direction $(\operatorname{Tr}_F X^2)^2$, and of dimension one for $N_c=2,3$.

For diagonal $X$ with eigenvalues $\lambda_r$, $\operatorname{ad}X$ has eigenvalues $\lambda_r-\lambda_s$ on the off-diagonal matrix units and vanishes on the Cartan subalgebra. Summing the fourth powers gives $\operatorname{Tr}_A((\operatorname{ad}X)^4)=2N_c\operatorname{Tr}_F X^4+6(\operatorname{Tr}_F X^2)^2$. Subtracting the metric trace proves~\eqref{eq-deep-primitive-polynomial}. For $N_c=2,3$ Cayley--Hamilton gives $\operatorname{Tr}_F X^4=(\operatorname{Tr}_F X^2)^2/2$, so the primitive polynomial vanishes. For $N_c\geq4$, $\operatorname{Tr}_F X^4$ in~\eqref{eq-deep-primitive-polynomial} is an independent generator of the invariant algebra.

\subsubsection{From invariants to color operators}
\label{app-deep-invariant-operators}

Choose a homogeneous trace-word generating set of the right-hand side of~\eqref{eq-deep-invariant-pbw}, and symmetrize its members on each tensor factor. These lifts generate the whole invariant operator algebra. To prove this, express the leading symbol of an invariant operator as a polynomial in the generating symbols, subtract the same polynomial in their lifts, and repeat at the lower filtration degree. The process terminates. Trace-word invariant theory thus gives a complete starting point for higher color reductions, while PBW supplies the ordering corrections.

For $N_c\geq3$ a cubic invariant obstructs the generation of all universal invariants by dipoles. The automorphism $X_i\mapsto-X_i^{\mathsf{T}}$ on each summand $\mathfrak{sl}(N_c)$ fixes every dipole and changes the sign of the symmetric cubic tensor. Therefore, for distinct partons $i,j,k$,
\begin{align}
d^{abc}\mathbf{T}_i^a\mathbf{T}_j^b\mathbf{T}_k^c
 \notin\mathbb{C}\langle\mathbf{D}_{lm}:1\leq l,m\leq n\rangle.
\label{eq-deep-cubic-dipole-obstruction}
\end{align}
The nonzero cubic tensor gives a nonzero PBW symbol, which proves the obstruction in the universal enveloping algebra. The antisymmetric tripole is even under this automorphism.

\subsection{Rank-four invariant tensors}
\label{app-deep-four-tensor-completeness}

The $\mathbf{T}^4$ layer of the quartic identities combines invariant tensors with four adjoint indices, contracted with four charges. For $N_c\geq4$ the six tensors~\eqref{eq-deep-six-tensor-basis} used in the reductions form a basis of those that are even under $X\mapsto-X^{\mathsf{T}}$. To see how the basis changes at $N_c=2,3$, we compute the Gram matrix in the conventions of \S\,\ref{app-deep-invariant-polynomials}.

In characteristic zero the multilinear invariants of matrices under simultaneous conjugation are linear combinations of products of traces along permutation cycles. Young antisymmetrizers give their relations (theorems~1.2 and~4.3 and corollary~4.4 in~\cite{Procesi:1976}). Restricting to traceless matrices gives the adjoint invariant tensors.

For four independent traceless matrices $M_1,M_2,M_3,M_4$ the surviving permutation cycles are the three products
\begin{align}
\operatorname{Tr}(M_1M_2)\operatorname{Tr}(M_3M_4),\qquad
\operatorname{Tr}(M_1M_3)\operatorname{Tr}(M_2M_4),\qquad
\operatorname{Tr}(M_1M_4)\operatorname{Tr}(M_2M_3),
\label{eq-deep-four-pair-traces}
\end{align}
and the six cyclic words $\operatorname{Tr}(M_1M_{\sigma(2)}M_{\sigma(3)}M_{\sigma(4)})$, $\sigma\in\mathfrak{S}_{\{2,3,4\}}$. A permutation with a fixed point contributes a single-matrix trace and vanishes. These nine functions are independent for $N_c\geq4$. Indeed, for each permutation $\sigma\in\mathfrak{S}_4$ without a fixed point, set $M_r=\mathsf{e}_{r,\sigma(r)}$, with the matrix units $\mathsf{e}_{\alpha\beta}$ of appendix~\ref{app-singlet-trace-count} and four different fundamental indices. Every $M_r$ is traceless, and the cycle trace of a permutation $\sigma'$ equals one if $\sigma'=\sigma$ and zero otherwise, so the nine evaluations give the identity matrix. The automorphism $X\mapsto-X^{\mathsf{T}}$ fixes the three pair-trace products and exchanges each four-cycle with its reversal. The even and odd invariant subspaces thus have dimensions six and three for $N_c\geq4$. The metric and $f^{abc}$ are invariant under this automorphism, so their contractions lie in the even subspace.

For $N_c=3$ the only relation among the nine traces is the restriction of Procesi's fundamental trace identity:
\begin{align}
&\operatorname{Tr}(M_1M_2)\operatorname{Tr}(M_3M_4)
 +\operatorname{Tr}(M_1M_3)\operatorname{Tr}(M_2M_4)
 +\operatorname{Tr}(M_1M_4)\operatorname{Tr}(M_2M_3)
\nonumber\\*
&\hspace{2em}
 =\sum_{\sigma\in\mathfrak{S}_{\{2,3,4\}}}
 \operatorname{Tr}(M_1M_{\sigma(2)}M_{\sigma(3)}M_{\sigma(4)}).
\label{eq-deep-su3-four-trace}
\end{align}
Restriction introduces no further relation. Replacing arbitrary matrices by their traceless parts in a proposed identity gives a relation among all $24$ permutation traces, whose coefficients on the nine permutations without fixed points are unchanged. By corollary~4.4 the full space of degree-four trace relations is one-dimensional, and the displayed relation spans its restriction. The relation is even under charge conjugation, so the even and odd subspaces have dimensions five and three, respectively. For $N_c=2$ the traceless $2\times2$ identity
\begin{align}
\operatorname{Tr}(M_1M_2M_3M_4)
 =\frac{1}{2}\Bigl(
 \operatorname{Tr}(M_1M_2)\operatorname{Tr}(M_3M_4)
 -\operatorname{Tr}(M_1M_3)\operatorname{Tr}(M_2M_4)
 +\operatorname{Tr}(M_1M_4)\operatorname{Tr}(M_2M_3)\Bigr)
\label{eq-deep-su2-four-trace}
\end{align}
leaves only the three metric pairings, all even.

For the six tensors used in the reductions, in the order
\begin{align}
\delta^{ab}\delta^{cd},\quad
\delta^{ac}\delta^{bd},\quad
\delta^{ad}\delta^{bc},\quad
f^{abe}f^{cde},\quad
f^{ace}f^{bde},\quad
\widehat{d}_A^{abcd},
\label{eq-deep-six-tensor-basis}
\end{align}
contract all four adjoint indices to form the Gram matrix. The last tensor is orthogonal to the first five by tracelessness and complete symmetry. The remaining block is
\begin{align}
G_5=N_A
\begin{pmatrix}
N_A&1&1&0&N_c\\
1&N_A&1&N_c&0\\
1&1&N_A&-N_c&-N_c\\
0&N_c&-N_c&N_c^2&N_c^2/2\\
N_c&0&-N_c&N_c^2/2&N_c^2
\end{pmatrix}.
\label{eq-deep-four-tensor-gram}
\end{align}
Only the quadratic $f$ contraction and the Jacobi identity are required: the three $ff$ channels have equal norms, and their Jacobi relation fixes the off-diagonal entry to half the norm. The full Gram matrix is $G_6=G_5\oplus(\widehat{d}_A^{abcd}\widehat{d}_A^{abcd})$, with determinants
\begin{align}
\det G_5&=\frac{3}{4}N_c^4(N_c^2-4)^2(N_c^2-1)^5(N_c^2+1),
\nonumber\\*
\det G_6&=\frac{1}{32}N_c^6(N_c^2-4)^3(N_c^2-9)(N_c^2-1)^6.
\label{eq-deep-four-tensor-gram-determinants}
\end{align}
The nonzero determinant and the trace-cycle argument show that these tensors form a basis for $N_c\geq4$. For $N_c=3$ the first five tensors form a basis and the sixth vanishes. For $N_c=2$ all $ff$ tensors reduce to metric pairings and the primitive quartic tensor vanishes. The dimensions of the full and even invariant spaces are $(9,6)$, $(8,5)$ and $(3,3)$ for $N_c\geq4$, $N_c=3$ and $N_c=2$; the $\mathrm{SU}(3)$ count agrees with the result in~\cite{Dittner:1971}. For four distinct partons in nontrivial representations, attaching charges preserves linear independence (appendix~\ref{app-primitive-tensor}, part~(c)). With coincident labels, symmetrizing charges on the same line can annihilate tensor components, and ordering corrections can contribute at lower degree (appendix~\ref{app-quartic-proofs}).

\subsection{Eigenvalues of the primitive quartic operator}
\label{app-literature-duflo}

An invariant contraction of charges on a single parton commutes with all its charges and acts as a scalar in each irreducible representation. We compute this scalar for the primitive quartic operator $\widehat{d}_A^{abcd}\{\mathbf{T}_i^a,\mathbf{T}_i^b,\mathbf{T}_i^c,\mathbf{T}_i^d\}$, which enters the all-coincident value~\eqref{eq-quartic-T4-T4-all-equal}. Duflo's theorem, stated below with its hypotheses, is not specific to $\mathrm{SU}(N_c)$. The expansion~\eqref{eq-literature-duflo-expansion} and the scalar correction~\eqref{eq-literature-duflo-primitive} use only adjoint traces and hold for every simple Lie algebra with the metric normalized by $f^{acd}f^{bcd}=C_A\delta^{ab}$, as used in \S\,\ref{app-integrated-classical-quartic}. We give the highest-weight formulas for $\mathrm{SU}(N_c)$ and an irreducible representation of the parton.

\paragraph{The value of $X_4$.}
Because $\widehat{d}_A$ is totally symmetric, $X_4=24\,\widehat{d}_A^{wxyz}\mathbf{T}_i^w\mathbf{T}_i^x\mathbf{T}_i^y\mathbf{T}_i^z$. On an irreducible representation $R$ of dimension $N_R$ its value is fixed by the trace,
\begin{align}
X_4(R)=\frac{24}{N_R}\,\widehat{d}_A^{abcd}\,d_R^{abcd},
\label{eq-quartic-X4-closed}
\end{align}
with $d_R$ defined in~\eqref{eq-dR-def}. Only its traceless part contributes because $\widehat{d}_A^{abcd}\delta_3^{abcd}=0$. Thus $X_4(A)$ is $24$ times the normalized squared norm~\eqref{eq-quartic-primitive-norm}. For $\mathrm{SU}(N_c)$ with $N_c\geq4$ the traceless part of every $d_R$ is proportional to $\widehat{d}_A$, since the space of totally symmetric invariant quartics has dimension two and one direction is $\delta_3$ (appendix~\ref{app-primitive-tensor} and~\cite{Okubo:1982}). For the fundamental representation the multiple is fixed by $\widehat{d}_A=2N_c\,\widehat{d}_F$ (\S\,\ref{sec-literature-quartic-invariants}), the ratio $I_4(A)/I_4(F)=2N_c$ of the quartic indices tabulated by van Ritbergen, Vermaseren and Larin~\cite{vanRitbergen:1997}. Hence
\begin{align}
X_4\big|_{\text{fund}}
&=\frac{12\,\widehat{d}_A^{abcd}\widehat{d}_A^{abcd}}{C_A^2}
=\frac{(N_c^2-1)(N_c^2-4)(N_c^2-9)}{2(N_c^2+1)},
\nonumber\\*
X_4\big|_{\text{adj}}
&=\frac{24\,\widehat{d}_A^{abcd}\widehat{d}_A^{abcd}}{N_A}
=\frac{N_c^2(N_c^2-4)(N_c^2-9)}{N_c^2+1},
\label{eq-quartic-X4-fund-adj}
\end{align}
and the value $630/17$ quoted after~\eqref{eq-quartic-T4-T4-all-equal} is the first of these formulas at $N_c=4$. The highest-weight formula~\eqref{eq-literature-primitive-highest-weight} below gives $X_4$ on every irreducible representation.

\paragraph{Duflo's theorem.} On one parton the symmetrization~\eqref{eq-pbw-sym} defines the map $\operatorname{sym}$, which sends a polynomial in commuting variables $x^a$ to the normalized symmetrized product of the charges, $\operatorname{sym}(x^{a_1}\cdots x^{a_k})=\operatorname{Sym}(T^{a_1},\ldots,T^{a_k})$, with the Hermitian generators $T^a$. By equivariance $\operatorname{sym}$ sends an invariant polynomial to a central element, but it is not an algebra morphism. Duflo's map restores multiplicativity on invariant polynomials. By theorem~2 in~\cite{Duflo:1977}, for every finite-dimensional Lie algebra over a field of characteristic zero, the composition of $\operatorname{sym}$ with the infinite-order constant-coefficient differential operator attached to the formal series $\det{}^{1/2}\!\big(\sinh(\tfrac12\operatorname{ad}X)/(\tfrac12\operatorname{ad}X)\big)$ is an algebra isomorphism from $S(\mathfrak{g})^{\mathfrak{g}}$ onto the center $Z(U(\mathfrak{g}))$ of the enveloping algebra. On the complex Lie algebra spanned by our Hermitian generators this map reads
\begin{align}
\operatorname{Duf}(p)
 &=\operatorname{sym}\big(j^{1/2}(\partial)p\big),
&
j^{1/2}(x)
 &=\det_{\mathfrak{g}}^{1/2}\!\left(
 \frac{\sinh(\operatorname{ad}_x/2)}{\operatorname{ad}_x/2}\right).
\label{eq-literature-duflo-map}
\end{align}
The square root has constant term one. As a series in adjoint traces (section~8.3.4 in~\cite{Kontsevich:1997vb}), $j^{1/2}(\partial)$ is the operator attached to
\begin{align}
\exp\sum_{k\ge1}\frac{B_{2k}}{4k\,(2k)!}\,
 \operatorname{Tr}_A\!\big((\operatorname{ad}_x)^{2k}\big),
\label{eq-pbw-duflo-series}
\end{align}
with the Bernoulli numbers $B_{2k}$ and with $x^a$ replaced by $\partial_a$. Two adjoint traces determine the first two terms. Let $\operatorname{ad}_x=x^aF_A^a$ be the adjoint matrix in the basis of Hermitian generators to which $\operatorname{sym}$ refers. Then $\operatorname{Tr}_A\big((\operatorname{ad}_x)^2\big)=C_Ax^ax^a$ by~\eqref{eq-f-contraction-2}, and $\operatorname{Tr}_A\big((\operatorname{ad}_x)^4\big)=d_A^{abcd}x^ax^bx^cx^d$ with the fully symmetrized adjoint trace $d_A$ defined in~\eqref{dA-def}, whose traceless part is $\widehat d_A$. With the coordinate Laplacian $\Delta_x=\partial_a\partial_a$ the degree-two and degree-four terms of the exponent are therefore $+\tfrac{C_A}{48}\Delta_x$ and $-\tfrac{1}{5760}d_A^{abcd}\partial_a\partial_b\partial_c\partial_d$. Thus, through differential order four,
\begin{align}
j^{1/2}(\partial)
 =1+\frac{C_A}{48}\Delta_x
 +\frac{C_A^2}{4608}\Delta_x^2
 -\frac{1}{5760}d_A^{abcd}
 \partial_a\partial_b\partial_c\partial_d
 +O(\partial^6).
\label{eq-literature-duflo-expansion}
\end{align}
Equation~\eqref{eq-literature-duflo-expansion} follows by expanding $\tfrac{1}{2}\log(\sinh(z/2)/(z/2))=z^2/48-z^4/5760+O(z^6)$ and exponentiating, which produces the term $C_A^2\Delta_x^2/4608=\tfrac12(C_A\Delta_x/48)^2$. The expansion is exact on quartic polynomials. Up to the factor $-1/5760$, $d_A$ is thus the degree-four term of the exponent of Duflo's factor; diagrammatically, the Duflo correction is the wheeling map (table~\ref{tab-mathctx-dictionary}).

The map $\operatorname{sym}$ fails to be multiplicative already for $q=x^ax^a$ on one parton $i$. The six orders of two repeated adjoint indices give
\begin{align}
\operatorname{sym}(q)&=C_i,
&
\operatorname{sym}(q^2)&=C_i^2-\frac{C_A}{6}C_i.
\label{eq-literature-duflo-quadratic-product}
\end{align}
Of these orders, $aabb$, $abba$, $baab$ and $bbaa$ contract to $C_i^2$ by $\mathbf{T}_i^a\mathbf{T}_i^a=C_i$. The alternating orders $abab$ and $baba$ contract to $C_i^2-\tfrac12C_AC_i$ by $f^{abc}\mathbf{T}_i^b\mathbf{T}_i^c=\tfrac{i}{2}C_A\mathbf{T}_i^a$, which is~\eqref{eq-f-contraction-2} applied to $\tfrac12f^{abc}[\mathbf{T}_i^b,\mathbf{T}_i^c]$. The $24$ orderings of the brace produce each of the six orders four times.

For the primitive polynomial $p_4(x)=\widehat{d}_A^{abcd}x^ax^bx^cx^d$ tracelessness implies $\Delta_x p_4=0$, and orthogonality to the metric tensors gives $d_A^{abcd}\widehat{d}_A^{abcd}=\widehat{d}_A^{abcd}\widehat{d}_A^{abcd}$. Its Duflo image is consequently
\begin{align}
\operatorname{Duf}(p_4)
 &=\frac{1}{24}\widehat{d}_A^{abcd}
 \{\mathbf{T}_i^a,\mathbf{T}_i^b,\mathbf{T}_i^c,\mathbf{T}_i^d\}
 -\frac{\widehat{d}_A^{abcd}\widehat{d}_A^{abcd}}{240}\mathbf{1}.
\label{eq-literature-duflo-primitive}
\end{align}
For the traceless quartic only the scalar correction survives; this relates the brace of \S\,\ref{sec-quartic} to its Duflo quantization.

\paragraph{Highest-weight eigenvalues.} On an irreducible representation $R$ of highest weight $\lambda$ the primitive quartic operator of one parton acts as the scalar $X_4(R)$ in~\eqref{eq-literature-primitive-highest-weight}. The proof combines~\eqref{eq-literature-duflo-primitive} with the compatibility of Duflo quantization with the Harish-Chandra projection, theorem~7.4 in~\cite{AlekseevMeinrenken:2005}. For $\mathfrak{sl}(N_c)$ take $\lambda_1\geq\cdots\geq\lambda_{N_c}$, $\sum_r\lambda_r=0$, with integral successive differences, and $\rho_r=(N_c+1-2r)/2$; Young-diagram row lengths $\ell_a$ give $\lambda_a=\ell_a-(\sum_b \ell_b)/N_c$. We write $p_4(w)$ for the value of $p_4$ at $\mathsf{h}_w=\operatorname{diag}(w_1,\ldots,w_{N_c})/2$, where the factor $1/2$ comes from the fundamental trace normalization. The eigenvalues on the off-diagonal matrix units are $(w_r-w_s)/2$, giving
\begin{align}
p_4(w)
 &=\frac{N_c}{8}\sum_{r=1}^{N_c}w_r^4
 -\frac{2N_c^2-3}{8(N_c^2+1)}
 \left(\sum_{r=1}^{N_c}w_r^2\right)^2,
\nonumber\\*
p_4(\rho)
 &=-\frac{(N_c^2-1)N_c^2(N_c^2-4)(N_c^2-9)}{5760(N_c^2+1)}
 =-\frac{\widehat{d}_A^{abcd}\widehat{d}_A^{abcd}}{240}.
\label{eq-literature-primitive-cartan}
\end{align}
For the first line, expand $\sum_{r,s}(w_r-w_s)^4/16$ and subtract the metric term. The second follows from $\sum_r\rho_r^2=N_c(N_c^2-1)/12$ and $\sum_r\rho_r^4=N_c(N_c^2-1)(3N_c^2-7)/240$. The Duflo image acts at highest weight $\lambda$ by $p_4(\lambda+\rho)$, so~\eqref{eq-literature-duflo-primitive} gives the eigenvalue $X_4(R)$ of the unnormalized brace,
\begin{align}
\widehat{d}_A^{abcd}
 \{T_R^a,T_R^b,T_R^c,T_R^d\}
 =X_4(R)\mathbf{1}_R
 =24\big(p_4(\lambda+\rho)-p_4(\rho)\big)\mathbf{1}_R.
\label{eq-literature-primitive-highest-weight}
\end{align}
On a reducible representation the brace acts by~\eqref{eq-literature-primitive-highest-weight} on each irreducible component. The trace formula~\eqref{eq-quartic-X4-closed} then gives the mean of the eigenvalues weighted by the component dimensions. The operator need not be a multiple of the identity. The same highest-weight convention gives
\begin{align}
C_R=\frac{1}{2}\sum_{r=1}^{N_c}\lambda_r(\lambda_r+2\rho_r).
\label{eq-deep-quadratic-highest-weight}
\end{align}
Equations~\eqref{eq-literature-primitive-highest-weight} and \eqref{eq-deep-quadratic-highest-weight} evaluate the all-coincident value~\eqref{eq-quartic-T4-T4-all-equal} on any irreducible representation of the parton and on each irreducible channel of the combined charge $\mathbf{T}_{i\cup j}^a=\mathbf{T}_i^a+\mathbf{T}_j^a$,~\eqref{eq-literature-charge-fusion}; on the fundamental and adjoint representations they give~\eqref{eq-quartic-X4-fund-adj}. For $\mathrm{SU}(4)$ the primitive quartic eigenvalues in the two-index symmetric and antisymmetric representations are $3024/17$ and $-1680/17$, respectively.

\paragraph{The center in degree eight.} When all eight labels in~\eqref{eq-quartic-T4-T4} are equal, every adjoint index of the left-hand side is contracted by an invariant tensor, so the result lies in the center of $U(\mathfrak{g})$. The Harish-Chandra isomorphism identifies this center with the polynomials on a Cartan subalgebra that are invariant under the Weyl action shifted by half the sum of the positive roots (lemma~36, theorem~5, lemma~38 and the corollary to lemma~39 in~\cite{HarishChandra:1951}). In filtration degree eight, this center contains more than the polynomials in $C_i$ and $X_4$: for $N_c\geq3$ it contains, for instance, $C_i(d^{abc}\mathbf{T}_i^a\mathbf{T}_i^b\mathbf{T}_i^c)^2$. Contractions of structure constants alone can produce such a term because the symmetrized sextic adjoint trace contains $(d^{abc}x^ax^bx^c)^2$: with $X=x^at^a$ and $X_A=x^aF_A^a$, $\operatorname{Tr}_AX_A^6=2N_c\operatorname{Tr}_FX^6+30\operatorname{Tr}_FX^2\operatorname{Tr}_FX^4-20\big(\operatorname{Tr}_FX^3\big)^2$ and $\operatorname{Tr}_FX^3=\tfrac14d^{abc}x^ax^bx^c$. For the all-coincident value~\eqref{eq-quartic-T4-T4-all-equal}, the layer structure of~\eqref{eq-quartic-T4-T4} leaves only $C_i$, $C_A$ and $X_4$ (\S\,\ref{sec-quartic-T4-T4}).

\paragraph{Several partons.} For $U(\mathfrak{g}^{\oplus n})\simeq U(\mathfrak{g})^{\otimes n}$ the Duflo factor is a product over the individual partons. Every nonconstant term differentiates at least twice in the variables of one parton and therefore annihilates a polynomial that is linear in the variables of each parton. In particular, the contraction of $\widehat{d}_A$ with four charges of distinct partons receives no correction. Duflo multiplicativity on this direct sum applies to invariance under each summand separately. Dipoles and quadrupoles are invariant under the diagonal action, for which that multiplicativity statement is insufficient.

\paragraph{The layer-by-layer reduction.} Duflo's theorem does not determine the products needed for the squared current. Each factor has open color indices, and only the contraction of the two covariant factors is invariant. The product $\operatorname{sym}(p)\operatorname{sym}(q)$ of two symmetrized elements is $\operatorname{sym}(p\star q)$, with $\star$ the star product of Gutt~\cite{Gutt:1983}, a series in nested brackets. The decomposition~\eqref{eq-pbw-phi} evaluates it term by term. For several partons, $\star$ is the Gutt star product for the direct sum of the parton Lie algebras. The corresponding linear Poisson bracket $\{x_i^a,x_j^b\}_{\mathrm{P}}=i\delta_{ij}f^{abc}x_i^c$ carries the Kronecker delta of the parton labels. At first order, $x_i^a\star x_j^b=x_i^ax_j^b+\tfrac{i}{2}\delta_{ij}f^{abc}x_i^c$. The difference is already visible for four charges on a single parton, where
\begin{align}
\sum_{ab}\operatorname{sym}(x^ax^b)\,\operatorname{sym}(x^ax^b)&=C_i^2-\tfrac14C_AC_i,
\nonumber\\*
\operatorname{sym}\big((x\newcdot x)^2\big)&=C_i^2-\tfrac16C_AC_i,
\label{eq-pbw-duflo-contrast}
\end{align}
that is, $\sum_{ab}\{\mathbf{T}_i^a,\mathbf{T}_i^b\}\{\mathbf{T}_i^a,\mathbf{T}_i^b\}=4C_i^2-C_AC_i$ and $\{\mathbf{T}_i^a,\mathbf{T}_i^a,\mathbf{T}_i^b,\mathbf{T}_i^b\}=24C_i^2-4C_AC_i$. The second line coincides with the second formula in~\eqref{eq-literature-duflo-quadratic-product}. It is $\operatorname{sym}$ of an invariant and thus falls within the scope of Duflo's theorem. The first line follows from $\{\mathbf{T}_i^a,\mathbf{T}_i^b\}=2\mathbf{T}_i^a\mathbf{T}_i^b-if^{abc}\mathbf{T}_i^c$, whose square contracts to $4\big(C_i^2-\tfrac12C_AC_i\big)+2C_AC_i-C_AC_i$. Here we contract two symmetrizations of non-invariant monomials, so the coefficient of $C_AC_i$ is different. The left-hand sides of all identities of \S\,\ref{sec-B4} are of the latter kind. We must therefore use the decomposition~\eqref{eq-pbw-phi} to obtain their coefficients term by term.

\paragraph{Representation zeros.} For the exterior-power representation $\Lambda^jF$ of $\mathrm{SU}(N_c)$ the highest weight is $\lambda_a=(N_c-j)/N_c$ for $a\leq j$ and $\lambda_a=-j/N_c$ otherwise. Substitution gives
\begin{align}
X_4(\Lambda^j F)
=\frac{(N_c+1)(N_c+2)(N_c+3)}{2(N_c^2+1)}
j(N_c-j)\big(N_c(N_c+1)-6j(N_c-j)\big).
\label{eq-integrated-quartic-exterior}
\end{align}
The last factor, $N_c(N_c+1)-6j(N_c-j)$, shows that the quartic eigenvalue can change sign or vanish even when $\widehat{d}_A\ne0$. For $\mathrm{SU}(4)$ it is positive at $j=1$ and negative at $j=2$, where $X_4(\Lambda^2F)=-1680/17$. For $\mathrm{SU}(8)$ it vanishes at $j=2$, giving $X_4(\Lambda^2F)=0$ on the $\mathbf{28}$. With the conversion~\eqref{eq-integrated-okubo-conversion}, this expression agrees with the exterior-power result in~\cite{Okubo:1982}, which also gives a special trace identity for the $\mathbf{28}$.

\paragraph{Normalization of the quartic eigenvalue.} For comparison with other conventions we use $X_4=3N_cJ_4/(N_c^2+1)$,~\eqref{eq-integrated-okubo-conversion}, and $X_4=90\,c^{(4)}/(N_c^2+1)$ (table~\ref{tab-primitive-normalizations}). The fundamental and adjoint values~\eqref{eq-quartic-X4-fund-adj} then reproduce $J_4(F)=(N_c^2-1)(N_c^2-4)(N_c^2-9)/(6N_c)$ and $J_4(A)=N_c(N_c^2-4)(N_c^2-9)/3$~\cite{Okubo:1982}, as well as $c^{(4)}(F)=(N_c^2-1)(N_c^2-4)(N_c^2-9)/180$ and $c^{(4)}(A)=2^3N_c^2(N_c^2-4)(N_c^2-9)/6!$ ((57) and (63) in~\cite{Azcarraga:2000}). Equivalently, $X_4(F)$ is $3N_A$ times the defining quartic Dynkin index $(N_c^2-4)(N_c^2-9)/(6(N_c^2+1))$ and the ratio of the adjoint to the defining index is $2N_c$ (table~7.4 in~\cite{Cvitanovic:2008}).

\subsection{Other gauge groups}
\label{app-integrated-classical-quartic}

The primitive quartic tensor $\widehat{d}_A$ is nonzero for every compact simple Lie algebra except $\mathfrak{su}(2)$, $\mathfrak{su}(3)$, $\mathfrak{so}(8)$ and the five exceptional algebras. These exceptions form Deligne's series. The $\widehat{d}_A$ terms of the identities occur for every other compact simple Lie algebra. The norm of the primitive tensor follows from the Weyl vector,~\eqref{eq-integrated-quartic-root-norm}. Here $\mathfrak{g}$ is any compact simple Lie algebra, with $N_A=\dim\mathfrak{g}$ and the invariant metric normalized by $f^{acd}f^{bcd}=C_A\delta^{ab}$. The only representation used is the trivial representation in the Duflo map of \S\,\ref{app-literature-duflo}.

The adjoint trace is invariant under every automorphism. For Deligne's series the only such quartic polynomials are multiples of the square of the quadratic invariant (paragraph following~(G) in~\cite{Deligne:1996}), so the same trace subtraction gives $\widehat{d}_A=0$ throughout the series. For $\mathfrak{su}(2)$, $\mathfrak{su}(3)$ and the five exceptional algebras there is no degree-four generator even under inner automorphisms alone. In every irreducible representation one then has $\operatorname{Tr}X^4=K(\lambda)\,(\operatorname{Tr}X^2)^2$ ((1.1)--(1.2) in~\cite{Okubo:1979}). For $\mathfrak{su}(N)$ with $N\ge4$, $\mathfrak{so}(N)$ with $N\ge5$ and $\mathfrak{sp}(2r)$ with $r\ge2$ there is one further independent invariant quartic, except for $\mathfrak{so}(8)$, where there are two (section~2 in~\cite{Okubo:1979}, see also~\cite{Okubo:1982}).

For $\mathfrak{so}(8)$ the degrees alone are inconclusive. The basic invariants have degrees $2,4,4,6$, so the invariant quartic polynomials form a three-dimensional space. Nevertheless, the adjoint trace has no primitive part. In standard Cartan coordinates $h_1,\ldots,h_r$ of type $D_r$, summing over the roots $\pm e_i\pm e_j$ gives
\begin{align}
\operatorname{Tr}_A\big((\operatorname{ad}\mathsf{h})^4\big)
&=\sum_{i<j}2\big((h_i+h_j)^4+(h_i-h_j)^4\big)
\nonumber\\*
&=4(r-4)\sum_i h_i^4+12\left(\sum_i h_i^2\right)^2.
\label{eq-integrated-D-root-trace}
\end{align}
At $r=4$ the root sum is a multiple of $(\sum_ih_i^2)^2$, so $\widehat{d}_A=0$ by polarization and uniqueness of the traceless subtraction. Nevertheless, $\mathfrak{so}(8)$ has two primitive quartic invariants, the traceless part of the quartic trace in the vector representation and the Pfaffian. Triality rotates the plane they span through $2\pi/3$. Since the adjoint trace is invariant under triality, it has no component in this plane~\cite{Okubo:1982}. Explicitly, with $\Sigma_2=\sum_ih_i^2$ and $\Sigma_4=\sum_ih_i^4$, the quartic trace is $2\Sigma_4$ in the vector representation and $\tfrac32\Sigma_2^2-\Sigma_4\pm12\,h_1h_2h_3h_4$ in the two half-spin representations. Triality permutes these three traces, and their sum $3\Sigma_2^2$ is one quarter of~\eqref{eq-integrated-D-root-trace} at $r=4$.

To locate all zeros in the classical families we compare the squared norms of the primitive tensors. The ratio $\widehat d_A^{abcd}\widehat d_A^{abcd}/(N_AC_A^4)$, which does not depend on the normalization of the invariant bilinear form, is
\begin{align}
\mathfrak{su}(N)&:\quad \frac{(N^2-4)(N^2-9)}{24N^2(N^2+1)},
\nonumber\\
\mathfrak{so}(N)&:\quad \frac{(N-8)^2(N-3)(N+1)(N+2)}{24(N-2)^3(N^2-N+4)},
\nonumber\\
\mathfrak{sp}(2r)&:\quad \frac{(r-1)(2r+8)^2(2r-1)(2r+3)}{192(r+1)^3(2r^2+r+2)}.
\label{eq-quartic-primitive-norm-classical}
\end{align}
These three expressions, derived below from the Weyl vector and the roots, hold for every rank, with the orthogonal case restricted to $N\ge5$. The factor $(N-8)^2$ makes $\mathfrak{so}(8)$, treated above, the third zero among the classical algebras and gives it multiplicity two. Table~\ref{tab-primitive-normalizations} gives the conversion from the quartic indices and norms in~\cite{vanRitbergen:1997,Cvitanovic:2008} to all three ratios.

\paragraph{Norm from the Weyl vector.} Equation~\eqref{eq-literature-duflo-primitive} for the primitive polynomial $p_4$ uses only the adjoint trace and tracelessness, so it holds for any compact simple Lie algebra. The central eigenvalue at highest weight $\lambda$ is $p_4(\lambda+\rho)$, with weights identified by the invariant metric. Evaluation in the trivial representation gives
\begin{align}
\widehat{d}_A^{abcd}\widehat{d}_A^{abcd}=-240\,p_4(\rho).
\label{eq-integrated-quartic-norm-rho}
\end{align}
This argument does not assume that the space of primitive quartics is one-dimensional. It concerns the particular traceless tensor obtained from the adjoint trace.

Let $\Phi$ be the root system, $\rho$ its Weyl vector and $h^\vee$ the dual Coxeter number. Normalize long roots to squared length two and choose $C_A=h^\vee$. If $(\ ,\ )$ denotes this root-space metric, the metric-dual Cartan element associated with a weight $w$ satisfies $\alpha(\mathsf{h}_w)=(\alpha,w)/2$ and $q(\mathsf{h}_w)=(w,w)/2$. Therefore
\begin{align}
p_4(w)
&=\frac{1}{16}\sum_{\alpha\in\Phi}(\alpha,w)^4
-\frac{5(h^\vee)^2}{8(N_A+2)}(w,w)^2,
\nonumber\\*
\widehat{d}_A^{abcd}\widehat{d}_A^{abcd}
&=-15\sum_{\alpha\in\Phi}(\alpha,\rho)^4
+\frac{150(h^\vee)^2}{N_A+2}(\rho,\rho)^2.
\label{eq-integrated-quartic-root-norm}
\end{align}
The resulting ratios are independent of the normalization of the invariant metric. Write $S_2=\sum_i\rho_i^2$ and $S_4=\sum_i\rho_i^4$ in the usual coordinate basis. In type $A_{N-1}$ the root sum in~\eqref{eq-integrated-quartic-root-norm} is $2NS_4+6S_2^2$, with $\rho_i=(N+1-2i)/2$. In types $B_r$ and $D_r$ it is $(4r-14)S_4+12S_2^2$ and $(4r-16)S_4+12S_2^2$, with $\rho_i=r-i+1/2$ and $\rho_i=r-i$, respectively. In type $C_r$, where $(e_i,e_i)=1/2$ and $\rho_i=r-i+1$, it is $(r+4)S_4/4+3S_2^2/4$, while $(\rho,\rho)=S_2/2$. Substitution of the elementary sums of second and fourth powers proves the three rational functions~\eqref{eq-quartic-primitive-norm-classical}, the orthogonal one for $N\geq5$ and the symplectic one for every rank $r\geq1$. In these ranges they vanish only for $\mathfrak{su}(2)\simeq\mathfrak{so}(3)\simeq\mathfrak{sp}(2)$, $\mathfrak{su}(3)$ and $\mathfrak{so}(8)$. These zeros agree with those of the adjoint fourth-order index~\cite{Okubo:1982}. Together with the five exceptional algebras they exhaust Deligne's series.

\subsection{Range of validity}
\label{app-literature-diagrams}
\label{app-integrated-diagram-scope}

The identities in \S\,\ref{sec-B4} hold for all $N_c\geq2$, all hard-parton representations and all coincidences of hard labels. To identify the assumptions needed for other groups, consider the proofs in appendices~\ref{app-czakon-triple-proofs}, \ref{app-primitive-tensor} and~\ref{app-quartic-proofs}. The block decomposition~\eqref{eq-pbw-phi} holds in any associative algebra over a field of characteristic zero. The commutator~\eqref{def-color-algebra}, the Jacobi identity~\eqref{eq-jacobi-id} and the total antisymmetry of $f^{abc}$ require only a Lie algebra with an invariant nondegenerate symmetric bilinear form. Their use at coincident labels depends on retaining the order of the charges (\S\,\ref{B7-related}).

The bubble and triangle contractions~\eqref{eq-f-contraction-2} and~\eqref{eq-f-contraction-3} further require that the adjoint Casimir act as a single scalar $C_A$. Under this condition the reductions hold for arbitrary finite-dimensional representations on the hard lines. In particular, for each compact simple Lie algebra we use its own $C_A$, $N_A$ and $\widehat{d}_A$ in~\eqref{eq-quartic-primitive-adjoint}. Among compact simple Lie algebras, the $\widehat{d}_A$ terms vanish precisely for the algebras in Deligne's series (\S\,\ref{app-integrated-classical-quartic}). Neither the $\mathrm{SU}(N_c)$ norms nor the dimensions of its spaces of rank-four invariants enter the reductions.

\paragraph{The first level: identities of diagrams.}
In a Jacobi diagram, each hard parton is an oriented strand, each charge $\mathbf{T}_i^a$ a univalent vertex on strand $i$, and each structure constant a trivalent vertex with a cyclic ordering of its three edges. Reversing this order changes the sign of the diagram (AS). The Jacobi identity~\eqref{eq-jacobi-id} gives $[I]=[H]-[X]$ on an internal edge (IHX), while the commutator~\eqref{def-color-algebra} gives the corresponding relation on a strand (STU). Modulo these relations the diagrams span the algebra $\mathcal{A}(n)$. For one strand STU implies AS and IHX (theorem~6 in~\cite{BarNatan:1995}). Each strand may carry its own representation (propositions~2.10--2.11 and remark~2.12 there, sections~5.2.2--5.2.7 in~\cite{Chmutov:2012}). Relations derived with AS, IHX and STU alone therefore hold for every Lie algebra with an invariant nondegenerate bilinear form. Their numerical evaluation can still depend on $N_c$. Coincident labels correspond to ordered insertions on the same strand (\S\,\ref{app-literature-coincidences}). The contractions in lemma~\ref{lem-k33} vanish by AS alone.

The unnormalized symmetric product defined in~\eqref{def-symmetrization} also belongs to this level: it is Bar-Natan's symmetrization map $\chi$, a sum over orderings (table~\ref{tab-mathctx-dictionary}). The failure of $\chi$ to preserve products (remark~5.7 in~\cite{BarNatan:1995}) underlies the layer-by-layer reduction in \S\,\ref{app-literature-duflo}. The image of a tripod with all three legs on one strand under $\chi$ vanishes, $3[Y]+3[Y^{\mathrm{rev}}]=0$ by AS. Diagrammatically, this explains why $\mathbf{F}_{ijk}$ vanishes whenever two of its labels coincide,~\eqref{eq-tripole-dipoles}, and hence why the six-charge term is absent in~\eqref{B1-six-charge-contact}.

With anti-Hermitian generators $X^a$, the bracket reads $[X^a,X^b]=f^{abc}X^c$. Passing to Hermitian generators $\mathbf{T}^a=iX^a$ gives $[\mathbf{T}^a,\mathbf{T}^b]=if^{abc}\mathbf{T}^c$. Each bracket therefore contributes a factor $i$ in the convention of \S\,\ref{sec-color-algebra}.

\paragraph{The second level: values of a weight system.}
Evaluating the diagrams for a particular Lie algebra and invariant metric fixes $C_A$, $N_A$ and the norm of $\widehat{d}_A$. When the adjoint Casimir acts as a scalar, inserting a bubble on an edge multiplies the value of the diagram by that scalar. The bubble factor $C_A$ in~\eqref{eq-f-contraction-2} depends on the metric and is unity in the Killing-form normalization (section~7.2.4, lemma~6.2.2 and the following remark in~\cite{Chmutov:2012}). A triangle gives half the bubble factor by one IHX step and AS (lemma~7.2.5 there, or (44) in~\cite{vanRitbergen:1998pn} for open legs). This fixes the ratio $\tfrac12$ in~\eqref{eq-f-contraction-3} independently of the metric.

The ordered adjoint trace~\eqref{eq-quartic-adjoint-ring} admits a similar separation. In the diagram algebra a rung across a tree gives a four-valent vertex plus a universal scalar times each of two trees~\cite{Vogel:2011}. The scalar is one third of a generator of Vogel's commutative algebra $\Lambda$, which acts on modules of diagrams and, for a simple Lie algebra, through a single character. Appendix~\ref{app-quartic-D2} derives the trace decomposition used here. The denominator $N_A+2$ in the trace subtraction also has a simple expression in Vogel's parameters $\alpha,\beta,\gamma$. With $t=\alpha+\beta+\gamma$, $s=\alpha\beta+\beta\gamma+\gamma\alpha$ and $p=\alpha\beta\gamma$, the dimension formula $N_A=(\alpha-2t)(\beta-2t)(\gamma-2t)/p$~\cite{Vogel:2011} gives
\begin{align}
\frac{1}{N_A+2}\,=\,\frac{-p}{4t^3+2ts-3p}\,,
\label{eq-vogel-NA2}
\end{align}
which is $1/(N_c^2+1)$ for $\mathrm{SU}(N_c)$, $(\alpha,\beta,\gamma)=(-2,2,N_c)$.

\subsection{Coincident labels}
\label{B7-related}
\label{app-literature-coincidences}

To treat coincident labels in $\mathcal{A}(n)$, one must retain the order of the insertions on each strand from the outset (\S\,\ref{app-literature-diagrams}). Relations that rely on commutativity on distinct strands need not hold once the strands are identified. The presentations of the dipole relations in the mathematical literature --- Kohno's infinitesimal pure braid algebra (lemma~4.2 in~\cite{Kohno:1985}), the Gaudin algebra~\cite{Aguirre:2011} and the horizontal chord algebra (section~5.11 in~\cite{Chmutov:2012}) --- assume pairwise distinct labels.

Identifying two parton labels after an operator has been simplified can change the identity. In $U(\mathfrak{g})\otimes U(\mathfrak{g})$ the elements $X\otimes\mathbf{1}$ and $\mathbf{1}\otimes Y$ commute, whereas their images $X$ and $Y$ in a single copy of $U(\mathfrak{g})$ need not commute. Thus multiplication of the two tensor factors is linear but fails to preserve products for non-abelian $\mathfrak{g}$. Setting two labels equal replaces one letter by another in a word. For a non-abelian algebra this substitution does not define an algebra homomorphism of $U(\mathfrak{g})^{\otimes n}$ onto $U(\mathfrak{g})^{\otimes p}$. For four pairwise distinct labels, for instance, the dipoles satisfy the two defining relations~\eqref{eq-dipole-braid} of the Kohno--Drinfeld algebra, but putting $k=i$ in the first would give zero, whereas by~\eqref{eq-tripole-dipoles}
\begin{align}
[\mathbf{D}_{ij},\mathbf{D}_{il}]=-i\mathbf{F}_{jil}\neq0 ,
\label{eq-mathctx-coincidence-dk}
\end{align}
and likewise both commutator forms in~\eqref{eq-quadrupole-nested} vanish at $l=i$, whereas $\mathbf{Q}_{ikim}$ does not (\S\,\ref{sec-quadrupole-irreducible}). Both examples miss commutators on a common line. To retain the contact terms in the identities and orbit tables of appendix~\ref{app-quartic-D8}, we impose label coincidences on the original ordered charges before using $[\mathbf{T}_i^a,\mathbf{T}_j^b]=i\delta_{ij}f^{abc}\mathbf{T}_i^c$.

Combining two independent color charges is a different, well-defined operation. The coproduct gives $\mathbf{T}_{i\cup j}^a=\mathbf{T}_i^a+\mathbf{T}_j^a$, with
\begin{align}
[\mathbf{T}_{i\cup j}^a,\mathbf{T}_{i\cup j}^b]
 &=i f^{abc}\mathbf{T}_{i\cup j}^c,
\nonumber\\*
\mathbf{D}_{i\cup j,k}&=\mathbf{D}_{ik}+\mathbf{D}_{jk},
\qquad
C_{i\cup j}=C_i+C_j+2\mathbf{D}_{ij}.
\label{eq-literature-charge-fusion}
\end{align}
The combined representation is $V_i\otimes V_j$ and may be projected onto an irreducible channel. The coproduct preserves products, so these fusion formulas also hold before that projection. For irreducible $V_i$ and $V_j$, the last relation gives the dipole eigenvalue on each irreducible channel $\nu$ of $V_i\otimes V_j$ as $\tfrac12(C_\nu-C_i-C_j)$. When all labels coincide, each dipole reduces to $C_i$, but equation~\eqref{eq-quartic-T4-T4-all-equal} also contains the quartic term $80X_4$. For partially coincident labels, the order of the charges fixes the contact terms in appendix~\ref{app-quartic-D8}.

\subsection{Names in the mathematical literature}

\label{app-math-context}

Table~\ref{tab-mathctx-dictionary} relates our color operators to the terminology of the mathematical literature. The identifications with elements of the Kohno--Drinfeld algebra apply to distinct labels (\S\,\ref{B7-related}).

\begingroup
\footnotesize
\renewcommand{\arraystretch}{1.25}
\setlength{\tabcolsep}{3pt}
\begin{longtable}{>{\raggedright\arraybackslash}p{42mm}>{\raggedright\arraybackslash}p{62mm}>{\raggedright\arraybackslash}p{48mm}}
\caption{Objects in \S\S\,\ref{sec-B2}--\ref{sec-B7}, their names in the mathematical literature, and the corresponding references.}
\label{tab-mathctx-dictionary}\\
\hline
object & name in the mathematical literature & source\\
\hline
\endfirsthead
\hline
object & name in the mathematical literature & source\\
\hline
\endhead
$\mathbf{T}_i^a$,~\eqref{def-color-algebra}; the brace $\{A_1,\ldots,A_n\}$,~\eqref{def-symmetrization}
 & univalent vertex on the $i$-th strand of a Jacobi diagram; the symmetrization map $\chi$ (the $k$ legs attached to the circle in all $k!$ ways and summed), which does not preserve products; in~\cite{Chmutov:2012} the mean over orderings gives a graded isomorphism, the PBW symmetrization~\eqref{eq-pbw-sym} on one strand or applied strand by strand
 & propositions~2.10--2.11, section~5.2 and remark~5.7 in~\cite{BarNatan:1995}; section~5.7, theorems~5.7.1 and~6.3.1 and section~6.3.5 in~\cite{Chmutov:2012}\\
$C_i$,~\eqref{def-casimir}
 & central element, acting on an irreducible representation by the highest-weight value of a polynomial fixed by the element, $(\lambda,\lambda+2\rho)$ for the quadratic Casimir, with $\lambda$ the highest weight, $\rho$ the Weyl vector and the inner product induced by $2\operatorname{Tr}_F(XY)$
 & lemma~36 and theorem~5 in~\cite{HarishChandra:1951}; section~2 in~\cite{Gould:1985}\\
$\mathbf{D}_{ij}$,~\eqref{def-dipole}; the relations~\eqref{eq-dipole-braid}
 & image of the generator $t_{ij}$ of the Kohno--Drinfeld Lie algebra (the holonomy Lie algebra $t_n$ of the complement of the diagonals; infinitesimal pure braid relations) under the algebra homomorphism $t_{ij}\mapsto\mathbf{D}_{ij}$; polarized quadratic Casimir
 & lemma~4.2 in~\cite{Kohno:1985}; (1.1.4) and section~1.1 in~\cite{Kohno:1987}; \cite{Aguirre:2011}; theorem~2.1 in~\cite{LehrerZhang:2006}\\
$\mathbf{F}_{ijk}$,~\eqref{eq-tripole-dipoles}
 & image of a degree-two element of the Kohno--Drinfeld algebra
 & (4.47) in~\cite{Aybat:2006mz}\\
$\mathbf{Q}_{iklm}$,~\eqref{def-quadrupole}
 & irreducible quadrupole; image of a degree-three element of the Kohno--Drinfeld algebra,~\eqref{eq-quadrupole-nested}
 & (5.3) in~\cite{Catani:2019nqv}\\
$\widehat{d}_A$,~\eqref{eq-quartic-primitive-adjoint}
 & Okubo's modified fourth-order Casimir invariant, or pure quartic Casimir
 & \cite{Okubo:1982}; (7.31)--(7.33) in~\cite{Cvitanovic:2008}\\
$\widehat{d}_A^{abcd}\{\mathbf{T}_i^a,\mathbf{T}_i^b,\mathbf{T}_i^c,\mathbf{T}_i^d\}$, \S\,\ref{app-literature-duflo}
 & $24\operatorname{sym}$ of the trace-subtracted symbol of the four-wheel (a square with four legs on one strand; symbol of the $n$-wheel $\operatorname{Tr}(\operatorname{ad}e_{i_1}\cdots\operatorname{ad}e_{i_n})\,e_{i_1}\cdots e_{i_n}$; weight: the symmetrized adjoint trace before the subtraction); the four-wheel is a polynomial in the quadratic Casimir for $\mathfrak{sl}(2)$, $\mathfrak{sl}(3)$ and an independent central generator for $\mathfrak{sl}(4)$, $\mathfrak{sl}(5)$; its leading term is the one degree-four central element in the subleading part of every Lie-algebra weight system, proportional to the squared quadratic Casimir for $\mathfrak{sl}(2)$, $\mathfrak{sl}(3)$; for $\mathfrak{sl}(2)$ the $2n$-wheel is twice the $n$-th power of the two-leg diagram
 & sections~6.3.3 and~6.2.7 in~\cite{Chmutov:2012}; remark~1 of section~4.3 and section~2.3 in~\cite{ChmutovVarchenko:1997}; lemmas~6.4 and~6.5 in~\cite{BarNatanLeThurston:2003}\\
$X_4$,~\eqref{eq-quartic-T4-T4-all-equal}
 & eigenvalue of the modified quartic Casimir operator
 & \cite{Okubo:1982}; table~7.4 in~\cite{Cvitanovic:2008}\\
$\operatorname{Duf}$,~\eqref{eq-literature-duflo-map}
 & Duflo isomorphism; the wheeling map
 & theorem~2 in~\cite{Duflo:1977}; sections~8.3 and~8.3.4 in~\cite{Kontsevich:1997vb}; theorem~2 and (1)--(3) in~\cite{BarNatanLeThurston:2003}\\
$E$ and the block decomposition,~\eqref{eq-pbw-theta} and \eqref{eq-pbw-phi}
 & Solomon's formula; first Eulerian idempotent, valued in and projecting onto the free Lie algebra (Specht--Wever); set-partition components: Garsia--Reutenauer idempotents; block-size components: Solomon's descent algebra; traced, symmetric invariant tensors, with projections as in~\eqref{eq-pbw-low-theta}
 & (1.2)--(1.3) and lemmas~5--6 in~\cite{Solomon:1968}; lemmas~4.1 and~5.2 and proposition~5.1 in~\cite{Patras:1993}; \cite{GarsiaReutenauer:1989}; theorem~9.16 in~\cite{Reutenauer:1993}; \cite{Solomon:1976}; (2.7), (2.9) and (2.14) in~\cite{Bandiera:2020aqn}\\
$P_r$ of lemma~\ref{lem-reversal}
 & Eulerian idempotents $e^{(r)}=(\log\operatorname{id})^{*r}/r!$ of a connected graded cocommutative Hopf algebra in characteristic zero, mutually orthogonal; the antipode is $(-1)^r$ on $e^{(r)}$
 & theorem~3.5 and proposition~3.4 in~\cite{Patras:1993}; section~1.4 in~\cite{AguiarLauve:2015}; chapter~3 in~\cite{Reutenauer:1993}; (99) and (262)--(263) in~\cite{AguiarMahajan:2013}\\
lemma~\ref{lem-reversal}
 & Eulerian idempotents under the antipode; in the descent algebra $\omega(\Phi_k)=(-1)^{k-1}\Phi_k$
 & proposition~2.8(e) and section~1.12 in~\cite{Loday:1989}; (49) in~\cite{Gelfand:1994hg}\\
lemma~\ref{lem-k33}
 & vanishing of a diagram with an automorphism that reverses the cyclic order at an odd number of vertices
 & lemma~5.6.3 in~\cite{Chmutov:2012}; (6.59) in~\cite{Cvitanovic:2008}\\
coincidence patterns, \S\,\ref{sec-color-algebra}; the words of a block,~\eqref{eq-quartic-networks-chain}; their number,~\eqref{eq-quartic-networks-moebius}
 & set partitions and Bell numbers; half-ladder basis of color factors, counted by the Kleiss--Kuijf relations; modulus of the M\"obius function of the partition lattice
 & section~1.9, example~3.1.1(d), (3.37)--(3.38) and example~3.10.4 in~\cite{Stanley:EC1}; sections~3 and~7 in~\cite{Rota:1964}; (2.1)--(2.4) in~\cite{DelDuca:1999rs}; \cite{Kleiss:1988ne}\\
\hline
\end{longtable}
\endgroup

\section{Conclusions}\label{sec-B8}

We have reduced the color factors of the three- and four-gluon squares on the full hard color space for arbitrary hard-parton representations. The $36$ and $576$ ordered pairs fall into $9$ and $37$ classes, respectively. For each class we reduce the bare pairing or its endpoint-symmetrized closure, retaining all contact terms in products of up to eight charges. These terms can account for the entire contribution at coincident hard labels, as in~\eqref{B1-six-charge-contact}.

For any number of soft gluons, the master identity collects the commutators on each hard line. With real chain coefficients and a real symmetric polarization sum, the odd charge layers in the symmetrized expansion cancel between conjugate contributions (theorem~\ref{B3-parity}). For three and four gluons, we show that the endpoint exchanges needed under the hard-label sums preserve the kinematic weights when each gluon has a real symmetric polarization sum independent of the hard labels (theorem~\ref{B5-prop-closure}). The tripole pairs from two four-gluon classes cancel in the weighted sum. At four gluons, subtracting symmetrized products of lower-order correlations leaves three color structures in $\mathbf{W}_4$. These are dipoles, quadrupoles and four charges contracted with the fully symmetrized quartic adjoint trace (sections~\paperref{sec-four}{6.3} and~\paperref{sec-W4}{7.1} in~\cite{SoftGluons:III}).

For $N_c\geq3$ the quadrupole with four distinct labels is a nested commutator of dipoles but admits no universal expression as a commutative polynomial in dipoles and Casimirs. If the two pairs share one or both labels and each pair has distinct entries, the obstruction extends to noncommutative polynomials in dipoles and Casimirs. For $N_c\geq4$ the primitive quartic operator on four distinct lines is independent of quadrupoles and dipole anticommutators at charge degree four. These statements concern identities valid in every representation on the full hard color space. A fixed representation or a singlet projection can admit further reductions (\S\,\ref{sec-B6}). For $\mathrm{SU}(2)$ and $\mathrm{SU}(3)$ the primitive tensor vanishes, but the trace terms in the quartic operator still contribute.

For five soft gluons, the master identity still applies, but the space of invariant tensors can grow. The counting in \S\,\ref{app-tensors} allows two-index graphs with four loops, where the invariant $d_A^{abcd}d_A^{abcd}/N_A$ familiar from the four-loop $\beta$ function~\cite{vanRitbergen:1997} can enter. A three-index graph obtained by removing a vertex from a cube has neither a bubble nor a triangle. Connected structures with six charges are also allowed. An automorphism fixing the free indices and reversing the cyclic order at an odd number of vertices forces a graph to vanish by the argument of lemma~\ref{lem-k33}. For the remaining graphs, one must determine a basis of invariant tensors and express the color factors in this basis, taking account of Jacobi relations.

\phantomsection
\section*{Data availability}
\addcontentsline{toc}{section}{Data availability}
The color identities, including contact terms for coincident hard labels, and the orbit tables are available in machine-readable form on Zenodo~\cite{SoftGluons:Zenodo}.

\phantomsection
\section*{Acknowledgments}
\addcontentsline{toc}{section}{Acknowledgments}
ZL thanks Xinguang Chen, Vittorio Del Duca, Claude Duhr, Einan Gardi and Rayan Haindl for fruitful collaborations on this topic and is especially grateful to Claude for introducing him to the subject and sharing many ideas. This work was supported in part by the Start-up Research Fund of Southeast University (No.\,RF1028624160). Large language models (primarily \mbox{GPT-5.5} and Kimi~K3) were used under the authors' direction to help formulate Lie algebra identities, develop and check their proofs, write verification code, search the literature, and edit the manuscript. The authors take full responsibility for the results and the final manuscript.
\appendix

\section{Proofs of the Czakon and triple identities}\label{app-czakon-triple-proofs}\label{BappA-four-charge}\label{app-triple-proofs}
This appendix proves the second Czakon identity~\eqref{Czakon-id-2} with its bare pairing~\eqref{Czakon-id-2-bare}, the six triple identities~\eqref{eq-triple-ff-ff}--\eqref{eq-triple-fifth} and~\eqref{eq:triple-sixth-result} of \S\,\ref{sec-B4}, the outer-anticommutator identity~\eqref{eq-fifth-anticommutator} and the Jacobi relation~\eqref{eq-quadrupole-jacobi} of the quadrupoles. We also reduce two symmetric four-charge products in which the adjoint indices are contracted pairwise by $\delta$'s or by $f^{cde}f^{eab}$. These reductions underlie the proofs here and in appendix~\ref{app-quartic-proofs}. The hard labels remain unrestricted throughout.

The proofs with four charges (appendices~\ref{app-czakon-proof}--\ref{app-quadrupole-jacobi}) use the bubble and triangle contractions, the Jacobi identity, the first Czakon identity~\eqref{Czakon-id-1} and identities valid in any associative algebra. The proofs with five or six charges (appendices~\ref{app-fifth-proof}--\ref{app-fifth-anticommutator}) use the PBW formula~\eqref{eq-pbw-phi} and lemma~\ref{lem-reversal} on reversal parity.

\subsection{The second Czakon identity}\label{app-czakon-proof}
The dipole terms in~\eqref{Czakon-id-2} and~\eqref{Czakon-id-2-bare} follow from two identities valid in any associative algebra and from the bubble contraction~\eqref{eq-f-contraction-2}. Set
\begin{align*}
A_1=\mathbf{T}_i^a,\qquad A_2=\mathbf{T}_j^b,\qquad
A_3=\mathbf{T}_k^a,\qquad A_4=\mathbf{T}_l^b.
\end{align*}
Charges with the same adjoint index commute even on the same line, so $[A_1,A_3]=[A_2,A_4]=0$. These two relations suffice to establish the following identity by expansion. We sum over $a$ and $b$ throughout.
\begin{align*}
&\{\{A_1,A_2\},\{A_3,A_4\}\}+\{\{A_1,A_4\},\{A_3,A_2\}\}-8\{A_1A_3,A_2A_4\}
\\
&\quad=2\{A_1,[A_2,[A_3,A_4]]\}-2\{A_2,[A_1,[A_3,A_4]]\}
\\
&\qquad\quad+2\{A_3,[A_4,[A_1,A_2]]\}-2\{A_4,[A_3,[A_1,A_2]]\}
\\
&\qquad\quad-3\{[A_1,A_2],[A_3,A_4]\}-3\{[A_1,A_4],[A_3,A_2]\}.
\end{align*}
Every term on the right contains two commutators, so the difference vanishes at distinct labels. After summation over the two adjoint indices, $\{A_1A_3,A_2A_4\}$ is $\{\mathbf{D}_{ik},\mathbf{D}_{jl}\}$.

The six terms on the right reduce separately, with three instances of the bubble~\eqref{eq-f-contraction-2},
\begin{align*}
f^{abc}f^{abd}=C_A\delta^{cd},\qquad
f^{abc}f^{bcd}=C_A\delta^{ad},\qquad
f^{abc}f^{acd}=-C_A\delta^{bd}.
\end{align*}
For example,
\begin{align*}
[A_2,[A_3,A_4]]
&=-\delta_{kl}\delta_{jk}f^{abc}f^{bcd}\mathbf{T}_k^d
=-C_A\delta_{kl}\delta_{jk}\mathbf{T}_k^a,
\\
\{A_1,[A_2,[A_3,A_4]]\}
&=-C_A\delta_{kl}\delta_{jk}\{\mathbf{T}_i^a,\mathbf{T}_k^a\}
=-2C_A\delta_{kl}\delta_{jk}\mathbf{D}_{ik},
\\
\{[A_1,A_2],[A_3,A_4]\}
&=-\delta_{ij}\delta_{kl}f^{abc}f^{abd}
  \{\mathbf{T}_i^c,\mathbf{T}_k^d\}
=-2C_A\delta_{ij}\delta_{kl}\mathbf{D}_{ik}.
\end{align*}
The complete list is
\begin{align*}
\{A_1,[A_2,[A_3,A_4]]\}&=-2C_A\delta_{jk}\delta_{kl}\mathbf{D}_{ik},
\\
\{A_2,[A_1,[A_3,A_4]]\}&=+2C_A\delta_{ik}\delta_{kl}\mathbf{D}_{ij},
\\
\{A_3,[A_4,[A_1,A_2]]\}&=-2C_A\delta_{ij}\delta_{il}\mathbf{D}_{ik},
\\
\{A_4,[A_3,[A_1,A_2]]\}&=+2C_A\delta_{ij}\delta_{ik}\mathbf{D}_{il},
\\
\{[A_1,A_2],[A_3,A_4]\}&=-2C_A\delta_{ij}\delta_{kl}\mathbf{D}_{ik},
\\
\{[A_1,A_4],[A_3,A_2]\}&=-2C_A\delta_{il}\delta_{jk}\mathbf{D}_{ik}.
\end{align*}
Multiplied by $2,-2,2,-2,-3,-3$, respectively, and summed with $\delta_{ij}\delta_{il}=\delta_{ij}\delta_{jl}$, $\delta_{ij}\delta_{ik}=\delta_{ij}\delta_{jk}$ and $\delta_{jk}\mathbf{D}_{ik}=\delta_{jk}\mathbf{D}_{ij}$, the six rows give the correction in~\eqref{Czakon-id-2}.

\paragraph{The bare pairing.} The left-hand side of~\eqref{Czakon-id-2-bare} consists of four nested words $\mathbf{T}_x^a\mathbf{T}_y^b\mathbf{T}_z^b\mathbf{T}_w^a$ and four crossed words $\mathbf{T}_x^a\mathbf{T}_y^b\mathbf{T}_z^a\mathbf{T}_w^b$. Its associative identity is
\begin{align*}
&\{\{A_1,A_2\},\{A_3,A_4\}\}-4\{A_1A_3,A_2A_4\}
\\
&\quad=\{A_1,[A_2,[A_3,A_4]]\}-\{A_2,[A_1,[A_3,A_4]]\}
 +\{A_3,[A_4,[A_1,A_2]]\}-\{A_4,[A_3,[A_1,A_2]]\}
\\
&\qquad-\{[A_1,A_2],[A_3,A_4]\}-2\{[A_1,A_4],[A_3,A_2]\},
\end{align*}
which again follows by expanding the brackets. Adding its image under $A_2\leftrightarrow A_4$ recovers the identity above. With $[A_1,A_3]=[A_2,A_4]=0$ the Jacobi identity of the commutator gives $[A_4,[A_3,A_2]]=[A_2,[A_3,A_4]]$, $[A_1,[A_3,A_2]]=[A_3,[A_1,A_2]]$, $[A_2,[A_1,A_4]]=[A_4,[A_1,A_2]]$ and $[A_3,[A_1,A_4]]=[A_1,[A_3,A_4]]$. The four double-commutator terms of the image therefore coincide with those of the bare identity, and the anticommutators of commutators add up to $-3\{[A_1,A_2],[A_3,A_4]\}-3\{[A_1,A_4],[A_3,A_2]\}$. The six terms on the right of the bare identity are the six rows of the list above times $1,-1,1,-1,-1,-2$:
\begin{align*}
&-2C_A\delta_{jk}\delta_{kl}\mathbf{D}_{ik}
 -2C_A\delta_{ik}\delta_{kl}\mathbf{D}_{ij}
 -2C_A\delta_{ij}\delta_{il}\mathbf{D}_{ik}
\\*
&\qquad{}-2C_A\delta_{ij}\delta_{ik}\mathbf{D}_{il}
 +2C_A\delta_{ij}\delta_{kl}\mathbf{D}_{ik}
 +4C_A\delta_{il}\delta_{jk}\mathbf{D}_{ik}.
\end{align*}
With $\delta_{jk}\delta_{kl}\mathbf{D}_{ik}=\delta_{jk}\delta_{jl}\mathbf{D}_{ij}$, $\delta_{ik}\delta_{kl}=\delta_{ik}\delta_{il}$ and $\delta_{il}\delta_{jk}\mathbf{D}_{ik}=\delta_{il}\delta_{jk}\mathbf{D}_{ij}$ this is the correction in~\eqref{Czakon-id-2-bare}. Under $j\leftrightarrow l$ the term $4\{\mathbf{D}_{ik},\mathbf{D}_{jl}\}$ is invariant, the two supports in $2\delta_{il}\delta_{jk}\mathbf{D}_{ij}$ and $\delta_{ij}\delta_{kl}\mathbf{D}_{ik}$ are exchanged, and the four remaining supports are permuted ($\delta_{ij}\delta_{ik}\mathbf{D}_{il}\leftrightarrow\delta_{ik}\delta_{il}\mathbf{D}_{ij}$, the other two fixed). Thus the sum of~\eqref{Czakon-id-2-bare} and its image has the coefficients $8$, $3$, $3$, $-2$, $-2$, $-2$, $-2$ in~\eqref{Czakon-id-2}.

\subsection{The first four triple identities}\label{app-triple-first-four}

\subsubsection{The first triple identity}\label{app-first-proof}
The four structure constants of the first triple identity~\eqref{eq-triple-ff-ff} are contracted among themselves and reduce with one triangle and one bubble. The triangle contraction
\begin{align}
f^{abx}f^{byc}f^{caz}=-\frac{C_A}{2}f^{xyz}
\label{eq-triple-triangle}
\end{align}
follows from the total antisymmetry of $f^{abc}$ and the triangle~\eqref{eq-f-contraction-3}. With $(x,y,z)=(e,c,h)$ and the summed index $c$ in~\eqref{eq-triple-triangle} renamed $g$, it reads
\begin{align*}
f^{abe}f^{bcg}f^{gah}=-\frac{C_A}{2}f^{ech}.
\end{align*}
The bubble $f^{ech}f^{ecd}=C_A\delta^{hd}$, applied to the remaining structure constant, and multiplication by $\mathbf{T}_i^d\mathbf{T}_j^h$ prove~\eqref{eq-triple-ff-ff}.

\subsubsection{The second triple identity}\label{app-second-proof}
One triangle contraction reduces the second triple identity~\eqref{eq-triple-ff-fTT} to the first Czakon identity. By~\eqref{eq-triple-triangle},
\begin{align*}
f^{abd}f^{bce}f^{eah}=-\frac{C_A}{2}f^{dch}.
\end{align*}
The left-hand side of~\eqref{eq-triple-ff-fTT} is therefore $-C_A/2$ times that of~\eqref{Czakon-id-1} with $(a,b,c)\mapsto(d,c,h)$, that is,
\begin{align*}
-\frac{C_A}{2}\,2C_A(\delta_{ik}-\delta_{jk})\mathbf{D}_{ij}
=C_A^2(\delta_{jk}-\delta_{ik})\mathbf{D}_{ij},
\end{align*}
which proves the identity.

\subsubsection{The third triple identity}\label{app-third-proof}
The left-hand side of the third triple identity~\eqref{eq-triple-ff-TTT} differs from $6\mathbf{Q}_{iklm}$ by one double commutator, which the triangle contraction and the first Czakon identity reduce to dipoles. Expanding the six words of the inner symmetrization gives
\begin{align*}
\{A_1,A_2,A_3\}
=\frac{3}{2}\{A_3,\{A_1,A_2\}\}
+\frac{1}{2}\big([A_1,[A_3,A_2]]+[A_2,[A_3,A_1]]\big).
\end{align*}
For $A_1=\mathbf{T}_i^c$, $A_2=\mathbf{T}_k^d$ and $A_3=\mathbf{T}_l^a$ the last two terms require $i=k=l$; their sum is symmetric in $c,d$ and vanishes in the contraction with $f^{cde}$.

Subtracting $6\mathbf{Q}_{iklm}$ in the form~\eqref{def-quadrupole} gives
\begin{align}
&f^{cde}f^{eab}
 \big\{\mathbf{T}_m^b,
       \{\mathbf{T}_i^c,\mathbf{T}_k^d,\mathbf{T}_l^a\}\big\}
 -6\mathbf{Q}_{iklm}
\nonumber\\*
&\qquad=\frac{3}{2} f^{cde}f^{eab}
 [\mathbf{T}_m^b,[\mathbf{T}_l^a,
                  \{\mathbf{T}_i^c,\mathbf{T}_k^d\}]].
\label{eq-triple-third-remainder}
\end{align}
The triangle contraction yields
\begin{align*}
f^{cde}f^{eab}f^{ach}&=-\frac{C_A}{2}f^{hdb},
\\
f^{cde}f^{eab}f^{adh}&=-\frac{C_A}{2}f^{chb},
\\
f^{cde}f^{eab}
[\mathbf{T}_l^a,\{\mathbf{T}_i^c,\mathbf{T}_k^d\}]
&=-\frac{iC_A}{2}(\delta_{il}+\delta_{kl})
f^{cdb}\{\mathbf{T}_i^c,\mathbf{T}_k^d\}.
\end{align*}
In the last line $b$ remains free. Contracting it with the remaining charge and applying~\eqref{Czakon-id-1} gives
\begin{align*}
f^{cde}f^{eab}
 [\mathbf{T}_m^b,[\mathbf{T}_l^a,
                  \{\mathbf{T}_i^c,\mathbf{T}_k^d\}]]
&=\frac{C_A}{2}(\delta_{il}+\delta_{kl})
 i f^{cdb}[\{\mathbf{T}_i^c,\mathbf{T}_k^d\},\mathbf{T}_m^b]
\\*
&=C_A^2(\delta_{il}+\delta_{kl})
 (\delta_{im}-\delta_{km})\mathbf{D}_{ik}.
\end{align*}
Substitution proves~\eqref{eq-triple-ff-TTT}.

\subsubsection{The fourth triple identity}\label{app-fourth-proof}
The fourth triple identity~\eqref{eq-triple-fTT-fTT} follows from a seven-term identity, valid in any associative algebra. Each of the seven terms on the right contains two commutators. With $A_1=\mathbf{T}_i^c$, $A_2=\mathbf{T}_k^d$, $A_3=\mathbf{T}_l^a$, $A_4=\mathbf{T}_m^b$, expansion gives
\begin{align}
&\{\{A_1,A_3\},\{A_4,A_2\}\}
 -2\big(A_3\{A_1,A_2\}A_4+A_4\{A_1,A_2\}A_3\big)
\nonumber\\
&=-\{A_1,[A_3,[A_2,A_4]]\}+\{A_2,[A_1,[A_3,A_4]]\}
 -\{A_2,[A_3,[A_1,A_4]]\}
\nonumber\\
&\quad-\{A_3,[A_2,[A_1,A_4]]\}-\{A_4,[A_1,[A_2,A_3]]\}
 +\{[A_1,A_2],[A_3,A_4]\}+\{[A_1,A_3],[A_2,A_4]\}.
\label{eq-triple-fourth-universal}
\end{align}
Contracting the left-hand side with $f^{cde}f^{eab}$ gives the left-hand side of~\eqref{eq-triple-fTT-fTT} minus $4\mathbf{Q}_{iklm}$. The seven contractions are
\begin{align}
\begin{array}{l|l}
\text{term}&\text{contraction with }f^{cde}f^{eab}\text{, divided by }C_A^2
\\\hline
\{A_1,[A_3,[A_2,A_4]]\}&-\delta_{km}\delta_{kl}\mathbf{D}_{ik}\\[0.25em]
\{A_2,[A_1,[A_3,A_4]]\}&2\delta_{lm}\delta_{il}\mathbf{D}_{ik}\\[0.25em]
\{A_2,[A_3,[A_1,A_4]]\}&\delta_{im}\delta_{il}\mathbf{D}_{ik}\\[0.25em]
\{A_3,[A_2,[A_1,A_4]]\}&-\delta_{im}\delta_{ik}\mathbf{D}_{il}\\[0.25em]
\{A_4,[A_1,[A_2,A_3]]\}&-\delta_{kl}\delta_{ik}\mathbf{D}_{im}\\[0.25em]
\{[A_1,A_2],[A_3,A_4]\}&-2\delta_{ik}\delta_{lm}\mathbf{D}_{il}\\[0.25em]
\{[A_1,A_3],[A_2,A_4]\}&-\delta_{il}\delta_{km}\mathbf{D}_{ik}
\end{array}
\label{eq-triple-fourth-contractions}
\end{align}
The first two rows, for example, use
\begin{align*}
f^{cde}f^{eab}f^{dbh}f^{ahc_1}
 &=\frac{C_A^2}{2}\delta^{cc_1},
&f^{cde}f^{eab}f^{abh}f^{chc_1}
 &=-C_A^2\delta^{dc_1}.
\end{align*}
The two commutators supply a factor $i^2=-1$, and the remaining anticommutator of two charges with the same adjoint index, $\{\mathbf{T}_i^x,\mathbf{T}_k^x\}=2\mathbf{D}_{ik}$, a factor $2$. The other rows follow from the same bubble and triangle contractions. Inserting the tabulated terms into~\eqref{eq-triple-fourth-universal} with the indicated signs and using $\delta_{lm}\delta_{il}=\delta_{im}\delta_{il}$ and $\delta_{kl}\delta_{ik}=\delta_{il}\delta_{ik}$ proves~\eqref{eq-triple-fTT-fTT}.

Equivalently, let $Q^{(U)}$, $Q^{(S)}$ and $Q^{(D)}$ be the operators of~(B.1)--(B.3) in~\cite{Catani:2019nqv}, the three orderings of four charges contracted with $f^{abe}f^{ecd}$, each added to its Hermitian conjugate. Expanding the braces with the antisymmetry of $f$ alone gives, for arbitrary labels,
\begin{align*}
f^{cde}f^{eab}\big\{\mathbf{T}_m^b,\{\mathbf{T}_i^c,\mathbf{T}_k^d,\mathbf{T}_l^a\}\big\}
&=Q^{(U)}_{iklm}-Q^{(U)}_{kilm}+Q^{(S)}_{iklm}-Q^{(S)}_{kilm}+Q^{(D)}_{lmik}-Q^{(D)}_{lmki},
\\*
f^{cde}f^{eab}\big\{\{\mathbf{T}_i^c,\mathbf{T}_l^a\},\{\mathbf{T}_m^b,\mathbf{T}_k^d\}\big\}
&=Q^{(S)}_{iklm}+Q^{(S)}_{kiml}-Q^{(D)}_{ikml}-Q^{(D)}_{lmki}.
\end{align*}
With (B.7), (B.9) and~(B.11) in~\cite{Catani:2019nqv} and the symmetries~\eqref{eq-quadrupole-symmetries}, these give the right-hand sides of~\eqref{eq-triple-ff-TTT} and~\eqref{eq-triple-fTT-fTT}, including all contact terms, for every coincidence pattern of the four labels.

\subsection{Symmetric four-charge products}\label{app-four-charge-sym}
Two reductions of symmetric four-charge products enter the proofs of the fifth and sixth triple identities (appendices~\ref{app-fifth-proof} and~\ref{app-sixth-proof}). The second reduction and the trace subtraction~\eqref{eq-quartic-trace-dipoles} derived from the first are used throughout appendix~\ref{app-quartic-proofs}. With the unnormalized brace $\{\cdots\}=4!\operatorname{Sym}(\cdots)$ defined in~\eqref{def-symmetrization}, they read
\begin{align}
\frac{1}{24}\{\mathbf{T}_p^a,\mathbf{T}_q^a,\mathbf{T}_r^b,\mathbf{T}_s^b\}
={}&\frac{1}{2}\{\mathbf{D}_{pq},\mathbf{D}_{rs}\}
+\frac{C_A}{4}(\delta_{pr}\delta_{qs}+\delta_{ps}\delta_{qr})\mathbf{D}_{pq}
\nonumber\\*
&-\frac{C_A}{6}\Big(
\delta_{pq}\delta_{pr}\mathbf{D}_{ps}
+\delta_{pq}\delta_{ps}\mathbf{D}_{pr}
+\delta_{rs}\delta_{rp}\mathbf{D}_{rq}
+\delta_{rs}\delta_{rq}\mathbf{D}_{rp}\Big),
\label{eq:triple-sixth-W}
\end{align}
and
\begin{align}
f^{cde}f^{eab}
 \{\mathbf T_i^c,\mathbf T_k^d,\mathbf T_l^a,\mathbf T_m^b\}
=12\,\mathbf Q_{iklm}
+3C_A^2(\delta_{im}\delta_{kl}-\delta_{il}\delta_{km})\mathbf D_{ik},
\label{eq-quartic-symmetric-four-charge}
\end{align}
for arbitrary labels and arbitrary coincidences among them.

For the first equation, expand the three pairings:
\[
\{\mathbf{T}_p^a,\mathbf{T}_q^a,\mathbf{T}_r^b,\mathbf{T}_s^b\}
=\big\{\{\mathbf{T}_p^a,\mathbf{T}_q^a\},\{\mathbf{T}_r^b,\mathbf{T}_s^b\}\big\}
 +\big\{\{\mathbf{T}_p^a,\mathbf{T}_r^b\},\{\mathbf{T}_q^a,\mathbf{T}_s^b\}\big\}
 +\big\{\{\mathbf{T}_p^a,\mathbf{T}_s^b\},\{\mathbf{T}_q^a,\mathbf{T}_r^b\}\big\}.
\]
The first term is $4\{\mathbf{D}_{pq},\mathbf{D}_{rs}\}$. The other two together form the left-hand side of~\eqref{Czakon-id-2} with $(i,j,k,l)\to(p,r,q,s)$. Dividing by $24$ and using the delta equalities gives~\eqref{eq:triple-sixth-W}.

For the second, apply the third triple identity~\eqref{eq-triple-ff-TTT}, whose proof (appendix~\ref{app-third-proof}) does not use these reductions, to the ordered quadruples $(i,k,l,m)$, $(i,k,m,l)$, $(l,m,i,k)$ and $(l,m,k,i)$ with coefficients $+1,-1,+1,-1$. After the summed adjoint indices are renamed, each signed left-hand side is $f^{cde}f^{eab}$ contracted with the twelve words of $\{\mathbf{T}_i^c,\mathbf{T}_k^d,\mathbf{T}_l^a,\mathbf{T}_m^b\}$ in which the charge on $m$, $l$, $k$ or $i$, respectively, stands first or last. The signs $-1$ compensate for the antisymmetry of $f^{eab}$ and $f^{cde}$ under the renaming. Every word has two end letters, so the four choices count each word twice. The signed right-hand sides add up to $24\mathbf{Q}_{iklm}$ plus the dipole terms
\[
3C_A^2(\delta_{im}\delta_{kl}-\delta_{il}\delta_{km})
(\mathbf{D}_{ik}+\mathbf{D}_{lm}).
\]
On either double-delta support $\mathbf{D}_{lm}=\mathbf{D}_{ik}$, and dividing by $2$ proves~\eqref{eq-quartic-symmetric-four-charge}. After relabeling the summed adjoint indices, we can write the left-hand side as $12\mathbf{Q}^{\rm sym}_{iklm}$. Dividing by $12$ and solving for $\mathbf{Q}_{iklm}$ gives the relation~\eqref{Q-relation} between the quadrupole and the fully symmetrized quadrupole for arbitrary coincidences of the four labels.

Appendix~\ref{app-quartic-proofs} applies~\eqref{eq-quartic-symmetric-four-charge} after relabeling the partons. Since the brace is symmetric, only the assignment of the adjoint indices $c,d,a,b$ of the color tensor to the four labels matters. The two $ff$ color tensors in~\eqref{eq-quartic-adjoint-ring} are of this form: $f^{c_3c_2x}f^{c_1xc_4}=f^{c_3c_2x}f^{xc_4c_1}$ is $f^{cde}f^{eab}$ with $(c,d,e,a,b)\to(c_3,c_2,x,c_4,c_1)$, and $f^{c_1c_3x}f^{c_2c_4x}=f^{c_1c_3x}f^{xc_2c_4}$ is $f^{cde}f^{eab}$ with $(c,d,e,a,b)\to(c_1,c_3,x,c_2,c_4)$.

\paragraph{The trace subtraction in operator form.}
To reduce the trace subtraction in~\eqref{eq-quartic-primitive-adjoint}, we contract $\delta_3^{abcd}$ with $\{\mathbf T_i^a,\mathbf T_j^b,\mathbf T_k^c,\mathbf T_l^d\}$. By symmetry of the brace the three contractions are $24$ times~\eqref{eq:triple-sixth-W} at $(p,q,r,s)=(i,j,k,l)$, $(i,k,j,l)$ and $(i,l,j,k)$. In terms of dipole anticommutators and dipole contact terms they read
\begin{align}
\{\mathbf T_i^a,\mathbf T_j^a,\mathbf T_k^b,\mathbf T_l^b\}
={}&12\{\mathbf D_{ij},\mathbf D_{kl}\}
 +6C_A(\delta_{ik}\delta_{jl}+\delta_{il}\delta_{jk})\mathbf D_{ij}
\nonumber\\
&-4C_A\big(
 \delta_{ij}\delta_{ik}\mathbf D_{il}
+\delta_{ij}\delta_{il}\mathbf D_{ik}
+\delta_{kl}\delta_{ik}\mathbf D_{jk}
+\delta_{kl}\delta_{jk}\mathbf D_{ik}\big),
\nonumber\\
\{\mathbf T_i^a,\mathbf T_k^a,\mathbf T_j^b,\mathbf T_l^b\}
={}&12\{\mathbf D_{ik},\mathbf D_{jl}\}
 +6C_A(\delta_{ij}\delta_{kl}+\delta_{il}\delta_{jk})\mathbf D_{ik}
\nonumber\\
&-4C_A\big(
 \delta_{ik}\delta_{ij}\mathbf D_{il}
+\delta_{ik}\delta_{il}\mathbf D_{ij}
+\delta_{jl}\delta_{ij}\mathbf D_{jk}
+\delta_{jl}\delta_{jk}\mathbf D_{ij}\big),
\nonumber\\
\{\mathbf T_i^a,\mathbf T_l^a,\mathbf T_j^b,\mathbf T_k^b\}
={}&12\{\mathbf D_{il},\mathbf D_{jk}\}
 +6C_A(\delta_{ij}\delta_{kl}+\delta_{ik}\delta_{jl})\mathbf D_{il}
\nonumber\\
&-4C_A\big(
 \delta_{il}\delta_{ij}\mathbf D_{ik}
+\delta_{il}\delta_{ik}\mathbf D_{ij}
+\delta_{jk}\delta_{ij}\mathbf D_{jl}
+\delta_{jk}\delta_{jl}\mathbf D_{ij}\big).
\label{eq-quartic-D2-three-instances}
\end{align}
Their sum is the left-hand side of~\eqref{eq-quartic-trace-dipoles}. The $6C_A$ and $-4C_A$ terms are collected with delta transitivity, $\delta_{xy}\mathbf D_{xz}=\delta_{xy}\mathbf D_{yz}$. Every dipole is written in the canonical form of appendix~\ref{app-quartic-D1}, with the positions $(1,2,3,4)=(i,j,k,l)$. Among the $6C_A$ terms, $\delta_{il}\delta_{jk}\mathbf D_{ik}=\delta_{il}\delta_{jk}\mathbf D_{ij}$, $\delta_{ij}\delta_{kl}\mathbf D_{il}=\delta_{ij}\delta_{kl}\mathbf D_{ik}$ and $\delta_{ik}\delta_{jl}\mathbf D_{il}=\delta_{ik}\delta_{jl}\mathbf D_{ij}$, so each of the supports $\delta_{ik}\delta_{jl}$, $\delta_{il}\delta_{jk}$, $\delta_{ij}\delta_{kl}$ receives $6C_A$ twice:
\begin{align}
&6C_A\Big[(\delta_{ik}\delta_{jl}+\delta_{il}\delta_{jk})\mathbf D_{ij}
 +(\delta_{ij}\delta_{kl}+\delta_{il}\delta_{jk})\mathbf D_{ik}
 +(\delta_{ij}\delta_{kl}+\delta_{ik}\delta_{jl})\mathbf D_{il}\Big]
\nonumber\\*
&\quad=12C_A\big(\delta_{ik}\delta_{jl}\mathbf D_{ij}
 +\delta_{il}\delta_{jk}\mathbf D_{ij}
 +\delta_{ij}\delta_{kl}\mathbf D_{ik}\big).
\label{eq-quartic-D2-6CA-collected}
\end{align}
The twelve $-4C_A$ terms occur in groups of three on the four three-label supports: $\mathbf D_{il}$, $\mathbf D_{il}$ and $\delta_{jk}\delta_{ij}\mathbf D_{jl}=\delta_{ij}\delta_{ik}\mathbf D_{il}$ on $\delta_{ij}\delta_{ik}$; $\mathbf D_{ik}$, $\delta_{jl}\delta_{ij}\mathbf D_{jk}=\delta_{ij}\delta_{il}\mathbf D_{ik}$ and $\mathbf D_{ik}$ on $\delta_{ij}\delta_{il}$; $\delta_{kl}\delta_{ik}\mathbf D_{jk}=\delta_{ik}\delta_{il}\mathbf D_{ij}$, $\mathbf D_{ij}$ and $\mathbf D_{ij}$ on $\delta_{ik}\delta_{il}$; $\delta_{kl}\delta_{jk}\mathbf D_{ik}=\delta_{jk}\delta_{jl}\mathbf D_{ij}$, $\mathbf D_{ij}$ and $\mathbf D_{ij}$ on $\delta_{jk}\delta_{jl}$. Hence
\begin{align}
-4C_A\big(\cdots\big)
=-12C_A\big(
 \delta_{ij}\delta_{ik}\mathbf D_{il}
+\delta_{ij}\delta_{il}\mathbf D_{ik}
+\delta_{ik}\delta_{il}\mathbf D_{ij}
+\delta_{jk}\delta_{jl}\mathbf D_{ij}\big),
\label{eq-quartic-D2-4CA-collected}
\end{align}
where the dots stand for the twelve terms in~\eqref{eq-quartic-D2-three-instances}. With the three dipole anticommutators, \eqref{eq-quartic-D2-6CA-collected} and \eqref{eq-quartic-D2-4CA-collected} give the operator reduction of the trace subtraction,
\begin{align}
&\big(\delta^{ab}\delta^{cd}+\delta^{ac}\delta^{bd}
      +\delta^{ad}\delta^{bc}\big)
 \{\mathbf T_i^a,\mathbf T_j^b,\mathbf T_k^c,\mathbf T_l^d\}
\nonumber\\
&\quad=12\Bigl(
 \{\mathbf D_{ij},\mathbf D_{kl}\}
 +\{\mathbf D_{ik},\mathbf D_{jl}\}
 +\{\mathbf D_{il},\mathbf D_{jk}\}
\nonumber\\
&\qquad\quad+C_A\big(
 \delta_{ij}\delta_{kl}\mathbf D_{ik}
 +\delta_{ik}\delta_{jl}\mathbf D_{ij}
 +\delta_{il}\delta_{jk}\mathbf D_{ij}
 -\delta_{ij}\delta_{ik}\mathbf D_{il}
\nonumber\\
&\hspace{12em}
 -\delta_{ij}\delta_{il}\mathbf D_{ik}
 -\delta_{ik}\delta_{il}\mathbf D_{ij}
 -\delta_{jk}\delta_{jl}\mathbf D_{ij}\big)\Bigr),
\label{eq-quartic-trace-dipoles}
\end{align}
valid for arbitrary coincidences of the four labels. Whenever a symmetrized adjoint trace $d_A^{abcd}$ in a four-charge product is replaced by $\widehat d_A^{abcd}+c_A\delta_3^{abcd}$, \eqref{eq-quartic-trace-dipoles} times $c_A$ supplies the accompanying $\{\mathbf D,\mathbf D\}$ and $C_A^3\mathbf D$ terms. The trace subtraction accounts for every $1/(N_A+2)$ in the quartic identities of \S\,\ref{sec-quartic} and in the pairing identities of \S\,\ref{sec-B5}.

\subsection{The Jacobi relation of the quadrupoles}
\label{app-quadrupole-jacobi}
\begin{proof}[Proof of~\eqref{eq-quadrupole-jacobi}]
Since the charges are Hermitian and the structure constants real, \eqref{def-quadrupole} gives $\mathbf{Q}_{iklm}=\frac12\big(\mathbf{H}_{iklm}+\mathbf{H}_{iklm}^{\dagger}\big)$ with $\mathbf{H}_{iklm}=f^{abe}f^{ecd}\,\mathbf{T}_l^a\{\mathbf{T}_i^c,\mathbf{T}_k^d\}\mathbf{T}_m^b$, so it suffices to prove the relation for $\mathbf{H}$. In the three orderings in~\eqref{eq-quadrupole-jacobi} the charge $\mathbf{T}_l^b$ stands last, and the three anticommutators expand into the six arrangements of the labels $i,j,k$. After relabeling the summed indices and accounting for the signs from the antisymmetry of $f^{eyz}$, we obtain
\begin{align}
\mathbf{H}_{ijkl}+\mathbf{H}_{jkil}-\mathbf{H}_{ikjl}
\,=\,f^{xbe}f^{eyz}\sum_{\sigma\in\mathfrak{S}_3}\operatorname{sgn}(\sigma)\,
 \mathbf{T}^x_{\sigma(i)}\mathbf{T}^y_{\sigma(j)}\mathbf{T}^z_{\sigma(k)}\,\mathbf{T}_l^b\,,
\label{eq-quadrupole-jacobi-step2}
\end{align}
with $\sigma$ permuting the three labels. If two of the labels $i,j,k$ coincide, the terms cancel in pairs. If they are distinct, the charges commute, and the right-hand side is $2\big(f^{xbe}f^{eyz}+f^{ybe}f^{ezx}+f^{zbe}f^{exy}\big)\mathbf{T}_i^x\mathbf{T}_j^y\mathbf{T}_k^z\mathbf{T}_l^b=0$ by the Jacobi identity~\eqref{eq-jacobi-id}.
\end{proof}

\subsection{The fifth triple identity}\label{app-fifth-proof}
In the PBW decomposition of the five-charge word sum in the fifth triple identity~\eqref{eq-triple-fifth}, only four-block and two-block terms survive. Appendix~\ref{app-four-charge-sym} reduces the former to quadrupoles, anticommutators of dipoles and dipole contact terms. The two-block terms are dipole contact terms. Set
\begin{align*}
A_1=\mathbf{T}_i^a,\qquad A_2=\mathbf{T}_j^b,\qquad
A_3=\mathbf{T}_k^c,\qquad A_4=\mathbf{T}_l^d,\qquad
A_5=\mathbf{T}_m^c,
\end{align*}
and decompose the words of its left-hand side with~\eqref{eq-pbw-phi}, in terms of the normalized symmetric products defined in~\eqref{eq-pbw-sym}. Since $A_3$ and $A_5$ carry the same adjoint index, $[A_3,A_5]=0$ even when $k=m$. The exchange in~\eqref{eq-triple-fifth} is $A_3\leftrightarrow A_5$.

The signed word sum, an outer commutator of two braces, is odd under reversal. By lemma~\ref{lem-reversal} a term with $r$ blocks changes under reversal by $(-1)^{5-r}$, so only the four- and two-block parts survive. The four-block part is
\begin{align}
&12\operatorname{Sym}([A_1,A_3],A_2,A_4,A_5)
 +24\operatorname{Sym}([A_1,A_4],A_2,A_3,A_5)
 +12\operatorname{Sym}([A_1,A_5],A_2,A_3,A_4)
\nonumber\\
&\quad+12\operatorname{Sym}([A_2,A_3],A_1,A_4,A_5)
 +24\operatorname{Sym}([A_2,A_4],A_1,A_3,A_5)
 +12\operatorname{Sym}([A_2,A_5],A_1,A_3,A_4)
\nonumber\\
&\quad+12\operatorname{Sym}([A_3,A_4],A_1,A_2,A_5)
 -12\operatorname{Sym}([A_4,A_5],A_1,A_2,A_3).
\label{eq-fifth-comm-four-block-pbw}
\end{align}
These eight terms follow from $E(XY)=[X,Y]/2$ in every two-element block of~\eqref{eq-pbw-phi}; all other pair blocks cancel or contain $[A_3,A_5]$.

Once the charge commutators~\eqref{def-color-algebra} are evaluated, the six terms whose pair contains $A_3$ or $A_5$ reduce with $\tfrac{1}{24}$ times~\eqref{eq-quartic-symmetric-four-charge}. For example,
\begin{align*}
12i f^{abd}\operatorname{Sym}([A_1,A_3],A_2,A_4,A_5)
=-6\delta_{ik}\mathbf{Q}_{mijl}
-\frac{3C_A^2}{2}\delta_{ik}
 (\delta_{ml}\delta_{ij}-\delta_{mj}\delta_{il})
 \mathbf{D}_{mi}.
\end{align*}
The remaining two terms combine before applying~\eqref{eq:triple-sixth-W}:
\begin{align*}
&24i f^{abd}\Big(
 \operatorname{Sym}([A_1,A_4],A_2,A_3,A_5)
 +\operatorname{Sym}([A_2,A_4],A_1,A_3,A_5)\Big)
\nonumber\\*
&\qquad=24C_A(\delta_{il}-\delta_{jl})
 \operatorname{Sym}(\mathbf{T}_i^x,\mathbf{T}_j^x,
                       \mathbf{T}_k^c,\mathbf{T}_m^c).
\end{align*}
With the quadrupole symmetries and the delta supports the four-block part is therefore
\begin{align}
&12C_A(\delta_{il}-\delta_{jl})
 \{\mathbf{D}_{ij},\mathbf{D}_{km}\}
\nonumber\\
&\quad+6\Bigl(
 (\delta_{im}-\delta_{ik})\mathbf{Q}_{jlmk}
 +(\delta_{jk}-\delta_{jm})\mathbf{Q}_{likm}
 +(\delta_{lm}-\delta_{kl})\mathbf{Q}_{ijkm}\Bigr)
\nonumber\\
&\quad+C_A^2(\delta_{il}-\delta_{jl})\Bigl(
 -4(\delta_{ik}\delta_{im}+\delta_{jk}\delta_{jm})
 +9(\delta_{ik}\delta_{jm}+\delta_{im}\delta_{jk})\Bigr)
 \mathbf{D}_{ij}.
\label{eq-fifth-comm-four-block-result}
\end{align}

For the two-block part, the table lists every unordered partition of the five letters that gives a nonzero contribution. Within each block, we sum the orderings with the coefficients in~\eqref{eq-pbw-theta}. Here $13|245$ stands for the blocks $\{A_1,A_3\}$ and $\{A_2,A_4,A_5\}$.
\begin{align}
\begin{array}{c|l}
\text{blocks}&\text{contraction with }i f^{abd}\\ \hline
1|2345&5C_A^2\delta_{jk}\delta_{jl}\delta_{jm}\mathbf{D}_{ij}\\[0.25em]
13|245&-\frac{3}{2}C_A^2\delta_{ik}\delta_{jl}\delta_{jm}\mathbf{D}_{ij}\\[0.25em]
134|25&\frac{3}{2}C_A^2\delta_{ik}\delta_{il}\delta_{jm}\mathbf{D}_{ij}\\[0.25em]
1345|2&-5C_A^2\delta_{ik}\delta_{il}\delta_{im}\mathbf{D}_{ij}\\[0.25em]
135|24&2C_A^2\delta_{ik}\delta_{im}\delta_{jl}\mathbf{D}_{ij}\\[0.25em]
14|235&-2C_A^2\delta_{il}\delta_{jk}\delta_{jm}\mathbf{D}_{ij}\\[0.25em]
145|23&\frac{3}{2}C_A^2\delta_{il}\delta_{im}\delta_{jk}\mathbf{D}_{ij}\\[0.25em]
15|234&-\frac{3}{2}C_A^2\delta_{im}\delta_{jk}\delta_{jl}\mathbf{D}_{ij}
\end{array}
\label{eq-fifth-comm-two-block-table}
\end{align}
They sum to
\begin{align}
\frac{C_A^2}{2}\Bigl(
 &(\delta_{il}-\delta_{jl})\Bigl(
 -7(\delta_{ik}\delta_{im}+\delta_{jk}\delta_{jm})
 +3(\delta_{ik}\delta_{jm}+\delta_{im}\delta_{jk})\Bigr)
\nonumber\\*
&-3(\delta_{il}+\delta_{jl})
 (\delta_{ik}\delta_{im}-\delta_{jk}\delta_{jm})\Bigr)
 \mathbf{D}_{ij}.
\label{eq-fifth-comm-two-block-result}
\end{align}
Adding~\eqref{eq-fifth-comm-four-block-result} and \eqref{eq-fifth-comm-two-block-result} and collecting the dipole coefficient gives~\eqref{eq-triple-fifth}.

\subsection{The sixth triple identity}\label{app-sixth-proof}
The sixth triple identity~\eqref{eq:triple-sixth-result} contains six charges. In the PBW decomposition of its word sum a term with $r$ blocks contains $6-r$ commutators. After we subtract the symmetrized product of three dipoles, only the four-block (two-commutator) and two-block (four-commutator) terms survive. It suffices to retain the $24$ relabelings with an even number of endpoint exchanges. The terms in parentheses in~\eqref{eq:triple-sixth-result} are the representative terms. Their images under the $24$ relabelings make up the sum.

\subsubsection{Six-block term and reversal parity}
Use the six formal letters
\[
(A_1,A_2,A_3,A_4,A_5,A_6)
=(\mathbf{T}_{i_1}^{a_1},\mathbf{T}_{j_1}^{a_1},
  \mathbf{T}_{i_2}^{a_2},\mathbf{T}_{j_2}^{a_2},
  \mathbf{T}_{i_3}^{a_3},\mathbf{T}_{j_3}^{a_3}).
\]
The two letters of each pair $(1,2)$, $(3,4)$, $(5,6)$ carry the same adjoint index and commute even when parton labels coincide. Expanding the four terms on the left of~\eqref{eq:triple-sixth-result} and subtracting $48\{\mathbf{D}_{i_1j_1},\mathbf{D}_{i_2j_2},\mathbf{D}_{i_3j_3}\}$ gives the word sum
\begin{align}
\sum_{\sigma\in\mathfrak{S}_6}s_{\sigma}A_{\sigma(1)}\cdots A_{\sigma(6)},
\label{eq:triple-sixth-rho}
\end{align}
where $s_\sigma=1$ when the first three positions contain one member of each original pair, $s_\sigma=-6$ when the consecutive position pairs $(1,2),(3,4),(5,6)$ are the three complete original pairs, and $s_\sigma=0$ otherwise; the two nonzero cases are disjoint. There are $8(3!)^2=288$ words of weight $1$ and $2^3 3!=48$ words of weight $-6$, the latter weight coming from averaging the orientations of the commuting pairs in the subtracted dipole product.

Reversal leaves the word sum invariant, so in the decomposition~\eqref{eq-pbw-phi} the partitions with an odd number of blocks cancel by lemma~\ref{lem-reversal}. The six-block part vanishes because $288-6\times48=0$. Only four-block and two-block terms remain.

\subsubsection{Four-block (two-commutator) terms}
The possible block sizes are $(3,1,1,1)$ and $(2,2,1,1)$. With the other letters restored as singleton factors of the four-factor product $\operatorname{Sym}$, the nonzero block factors are
\begin{center}
\begin{tabular}{l l}
Pattern & Contribution\\\hline
A complete pair $X,Y$ and one other letter $U$ & $72[[X,U],Y]$\\
Two crossed complete pairs $X,Y$ and $U,V$ & $-108[X,U][Y,V]$\\
A central pair $X,Y$, with $U,V$ from the other pairs & $-42[X,U][Y,V]$
\end{tabular}
\end{center}
The last two rows contain two separate factors in the symmetric product. For example, the six relative-order weights for a three-letter block with $X,Y$ a complete pair are $(-36,72,-36,72,-36,-36)$ in the order $(XYU,XUY,YXU,YUX,UXY,UYX)$. With these weights $w_o$ the sum $\sum_ow_oE(o)$ over the six orders $o$ is $36([[X,U],Y]+[[Y,U],X])=72[[X,U],Y]$, by $[X,Y]=0$ and the Jacobi identity. Three letters from three different pairs give zero. On two letters $E(XY)=[X,Y]/2$, which gives the other rows.

The corresponding color contractions are
\begin{align}
[[\mathbf{T}_p^a,\mathbf{T}_r^b],\mathbf{T}_q^a]
 &=-C_A\delta_{pr}\delta_{pq}\mathbf{T}_p^b,
\nonumber\\
[\mathbf{T}_p^a,\mathbf{T}_r^b][\mathbf{T}_q^a,\mathbf{T}_s^b]
 &=-C_A\delta_{pr}\delta_{qs}\mathbf{T}_p^c\mathbf{T}_q^c,
\nonumber\\
[\mathbf{T}_p^a,\mathbf{T}_r^b][\mathbf{T}_q^a,\mathbf{T}_s^c]
 &=-\delta_{pr}\delta_{qs}f^{abe}f^{acg}\mathbf{T}_p^e\mathbf{T}_q^g.
\label{eq:triple-sixth-four-blocks}
\end{align}
Restoring the singleton factors and inserting the four-charge reductions of appendix~\ref{app-four-charge-sym} gives, per distinct placement, two dipole-anticommutator terms with coefficients $-36C_A$ and $54C_A$ and one quadrupole term with coefficient $21$. The three classes have $12$, $6$ and $24$ placements, respectively. For the quadrupole representative, the support $\delta_{i_1i_2}\delta_{j_1i_3}$ makes the three pairs form the path $j_2-i_1-j_1-j_3$, with the natural orientation $\mathbf{Q}_{i_1j_2j_1j_3}=\mathbf{Q}_{j_3j_1j_2i_1}$, obtained by reversing both ordered pairs and exchanging them. In the $24$-term relabeling sum the stabilizer multiplicities are $2$, $4$ and $1$. With the prefactor $1/2$ of the sum, the coefficients $-36$, $27$ and $42$ of the representative terms become $-36$, $54$ and $21$ per distinct placement. The same four-charge reductions also generate dipole terms, which are added to the two-block contribution.

\subsubsection{Two-block (four-commutator) terms}
A partition of the six formal positions into two nonempty unordered blocks $B_1\mid B_2$ contributes
\begin{align}
\frac{1}{2}\sum_{\sigma\in\mathfrak{S}_6}s_{\sigma}
\big\{E(A_{\sigma|B_1}),E(A_{\sigma|B_2})\big\},
\label{eq:triple-sixth-two-blocks}
\end{align}
where $A_{\sigma|B_1}$ is the subword of $A_{\sigma(1)}\cdots A_{\sigma(6)}$ retaining the letters with original labels in $B_1$, in order, and similarly for $B_2$. Thus~\eqref{eq-pbw-theta} and \eqref{eq:triple-sixth-rho} specify every coefficient.

Each block forces all its parton labels to be equal and leaves one charge. After the two free adjoint indices are contracted, the operator is the dipole joining the two blocks. Distinct blocks need not have distinct parton labels, so these equality conditions are not exclusive. There are $31$ unordered two-block partitions.

The four commutators supply $i^4=1$ and four structure constants. A nonzero connected contraction with four trivalent vertices and two external legs contains a two-vertex bubble or a triangle, which~\eqref{eq-f-contraction-2} and \eqref{eq-f-contraction-3} replace by $C_A\delta^{ab}$ and $(C_A/2)f^{abc}$. The final bubble thus gives a factor proportional to $C_A^2\delta^{ab}$, with an additional factor of one half if the first contraction was a triangle. A loop on a single vertex vanishes by antisymmetry.

The table gives the contributions for one partition of each type in units of $C_A^2$. The Bubbles and Triangle columns show the two-block PBW contribution. We reduce a bubble first whenever possible. The next two columns give the additional dipoles from the four-charge reductions.
\begin{center}
\small
\begin{tabular}{l r r r r r r}
Partition type & Count & Bubbles & Triangle
 &~\eqref{eq:triple-sixth-W}
 &~\eqref{eq-quartic-symmetric-four-charge} & Total\\\hline
$1+5$ & $6$ & $-16/5$ & $76/5$ & $36$ & $0$ & $48$\\
$2+4$: a complete pair & $3$ & $0$ & $0$ & $0$ & $0$ & $0$\\
$2+4$: different pairs & $12$ & $6$ & $-3/2$ & $-54$ & $-21/2$ & $-60$\\
$3+3$: one from each pair & $4$ & $-13$ & $-13/2$ & $81$ & $63/2$ & $93$\\
$3+3$: a complete pair & $6$ & $-6$ & $0$ & $24$ & $0$ & $18$
\end{tabular}
\end{center}
The row descriptions concern the smaller block for $2+4$ and either block for $3+3$. For two distinct partons, the numbers of pairs joining them in the four nonzero rows are one, two, three and one, respectively. The other pairs collapse at the same endpoint in the $1+5$ row and at opposite endpoints in the complete-pair $3+3$ row.

Once the $24$-term relabeling sum is taken into account, the four nonzero totals are the representative dipole terms in~\eqref{eq:triple-sixth-result}, each supported on one partition of the six labels of the type named in the table:
\begin{align*}
&24\,\delta_{j_1j_2}\delta_{j_1j_3}\delta_{j_1i_2}\delta_{j_1i_3}\mathbf{D}_{i_1j_1} &&\text{on } \{i_1\}\mid\{j_1,j_2,j_3,i_2,i_3\} &&(1+5),\\
&-60\,\delta_{j_1j_2}\delta_{j_1j_3}\delta_{i_1i_2}\delta_{j_1i_3}\mathbf{D}_{i_1j_1} &&\text{on } \{i_1,i_2\}\mid\{j_1,j_2,j_3,i_3\} &&(2+4\text{: different pairs}),\\
&31\,\delta_{j_1j_2}\delta_{j_1j_3}\delta_{i_1i_2}\delta_{i_1i_3}\mathbf{D}_{i_1j_1} &&\text{on } \{i_1,i_2,i_3\}\mid\{j_1,j_2,j_3\} &&(3+3\text{: one from each pair}),\\
&9\,\delta_{i_1j_1}\delta_{i_1i_3}\delta_{i_2j_2}\delta_{i_2j_3}\mathbf{D}_{i_1i_2} &&\text{on } \{i_1,j_1,i_3\}\mid\{i_2,j_2,j_3\} &&(3+3\text{: a complete pair}).
\end{align*}
The $2+4$ partition is the one whose smaller block joins endpoints of two different pairs. Of the two $3+3$ partitions, the first has one endpoint of every pair in each block and the second contains a complete pair in each block. The $24$-term sum includes only relabelings with an even number of endpoint exchanges. By $\mathbf{D}_{ij}=\mathbf{D}_{ji}$ and the support of its delta factors, each representative term is fixed as an operator by the even relabelings that preserve its partition.

For the $1+5$ term, the stabilizing relabelings fix $i_1$: they are the four even elements among the eight that permute and flip the pairs $(i_2,j_2)$ and $(i_3,j_3)$. For the $2+4$ term, they are the identity and the exchange of the pairs $(i_1,j_1)\leftrightarrow(i_2,j_2)$ (the flip of the third pair would be odd). For the $3+3$ term with one endpoint of every pair in each block they are the six permutations of the pairs. For the last term, with complete pairs, the stabilizer consists of the identity, the simultaneous flips of the first two pairs, and the exchange $(i_1,j_1)\leftrightarrow(i_2,j_2)$ combined with the flip of the third pair and of one of the first two. These subgroups have orders $4$, $2$, $6$ and $4$, so each distinct placement of a representative term is generated $4$, $2$, $6$ or $4$ times. With the prefactor $\tfrac12$ of the relabeling sum, the contributions per distinct placement are
\begin{align}
\tfrac{1}{2}\newcdot 24\newcdot 4=48,\qquad
\tfrac{1}{2}\newcdot(-60)\newcdot 2=-60,\qquad
\tfrac{1}{2}\newcdot 31\newcdot 6=93,\qquad
\tfrac{1}{2}\newcdot 9\newcdot 4=18,
\label{eq:triple-sixth-seed-totals}
\end{align}
which are the four nonzero entries of the Total column; the numbers of distinct placements, $24/4=6$, $24/2=12$, $24/6=4$ and $24/4=6$, are the entries of the Count column.

\subsubsection{Reducing the relabeling sum}
The sum of each representative term over all $48$ relabelings of the three pairs is twice its sum over the $24$ even relabelings in~\eqref{eq:triple-sixth-result}. The group $G=\mathfrak{S}_3\ltimes(\mathbb{Z}_2)^3$ acts by permuting the three pairs and independently exchanging their endpoints. Its $48$ elements split into $24$ with an even number of endpoint exchanges, which form an index-two subgroup $H$, and $24$ with an odd number.

Every representative term in~\eqref{eq:triple-sixth-result} has an odd stabilizing relabeling: $i_3\leftrightarrow j_3$ for the terms with coefficients $-36$, $27$, $24$ and $-60$; $i_2\leftrightarrow j_2$ for the term with $9$; simultaneous endpoint exchanges in all three pairs for the term with $31$; and, for the quadrupole term, $i_1\leftrightarrow j_1$ together with the exchange of the complete pairs $(i_2,j_2)\leftrightarrow(i_3,j_3)$, which gives
\begin{align*}
&\delta_{j_1i_3}\delta_{i_1i_2}
 \mathbf{Q}_{j_2i_1j_3j_1}
=\delta_{i_1i_2}\delta_{j_1i_3}
 \mathbf{Q}_{j_3j_1j_2i_1},
\end{align*}
by $\mathbf{Q}_{iklm}=\mathbf{Q}_{lmik}$. These statements also use $\mathbf{D}_{ij}=\mathbf{D}_{ji}$ and the support of the delta factors.

For a representative term $X$ and an odd stabilizing relabeling $g_X\in G$, right multiplication by $g_X$ maps $H$ bijectively onto its odd coset, and $(hg_X)X=hX$. Consequently,
\begin{align*}
\sum_{g\in G}gX=2\sum_{h\in H}hX.
\end{align*}
Thus $1/4$ times the sum over all $48$ elements of $G$ equals $1/2$ times the sum over the $24$ elements of $H$, which is the relabeling sum in~\eqref{eq:triple-sixth-result}. With the multiplicities of the four-block and two-block terms found above, this gives the coefficients in~\eqref{eq:triple-sixth-result} and proves it without restrictions on the six parton labels.

\subsection{The outer anticommutator of the fifth pairing}
\label{app-fifth-anticommutator}
The fifth pairing~\eqref{eq-triple-fifth} is an outer commutator. The identity~\eqref{eq-fifth-anticommutator} reduces its outer anticommutator to anticommutators of tripoles with dipoles and to tripoles weighted by $C_A$ and Kronecker deltas.
In its last term the coefficient and $\mathbf{F}_{klm}$ are separately antisymmetric under the exchange $k\leftrightarrow m$, so their product is symmetric. The proof uses the PBW method of appendix~\ref{app-fifth-proof}.

With the letters $A_1=\mathbf{T}_i^a$, $A_2=\mathbf{T}_j^b$, $A_3=\mathbf{T}_k^c$, $A_4=\mathbf{T}_l^d$, $A_5=\mathbf{T}_m^c$ of appendix~\ref{app-fifth-proof}, $[A_3,A_5]=0$, and hence
\begin{align}\label{eq-fifth-anticommutator-subtraction}
 i f^{abd}\big\{\{A_1,A_2,A_4\},\{A_3,A_5\}\big\}
 =12i\{\mathbf{F}_{ijl},\mathbf{D}_{km}\}.
\end{align}
Subtracted from the unexchanged left-hand side of~\eqref{eq-fifth-anticommutator}, this expression leaves, before contraction with $i f^{abd}$, the word difference
\[
\big\{\{A_1,A_2,A_3\},\{A_4,A_5\}\big\}
-\big\{\{A_1,A_2,A_4\},\{A_3,A_5\}\big\}.
\]
The word difference is invariant under reversal, so by lemma~\ref{lem-reversal} only odd block numbers $r$ survive in~\eqref{eq-pbw-phi}. The five-block component cancels between two sets of 24 words, and the one-block component forces all five labels to coincide and vanishes by the antisymmetry in $a,b$. Only the three-block component remains.

For each word, apply $E$ in the forms~\eqref{eq-pbw-low-theta} to every block and sum over the 25 partitions into three nonempty blocks. The table lists every nonzero contraction. The first row occurs once. Every other entry in the middle column has an $A_1\leftrightarrow A_2$ partner, represented in the last column by $-(i\leftrightarrow j)$ acting also on the tripole indices.
\begin{align}\label{eq-fifth-anticommutator-pbw-table}
\begin{array}{c|l|l}
\text{blocks}
 &\text{three-block PBW contribution}
 &\text{contraction with }i f^{abd}
\\ \hline
1|2|345
 &6\operatorname{Sym}(A_1,A_2,[[A_3,A_4],A_5])
 &-6iC_A\delta_{kl}\delta_{km}\mathbf{F}_{ijk}
\\[0.4em]
1|23|45
 &-6\operatorname{Sym}(A_1,[A_2,A_3],[A_4,A_5])
 &3iC_A\delta_{jk}\delta_{lm}\mathbf{F}_{ijl}
\\[0.4em]
1|234|5
 &-6\operatorname{Sym}(A_1,[[A_3,A_4],A_2],A_5)
 &-3iC_A\delta_{jk}\delta_{jl}\mathbf{F}_{ijm}
\\[0.4em]
1|235|4
 &-6\operatorname{Sym}(A_1,[[A_2,A_3],A_5],A_4)
 &-6iC_A\delta_{jk}\delta_{jm}\mathbf{F}_{ijl}
\\[0.4em]
1|245|3
 &6\operatorname{Sym}(A_1,[[A_2,A_5],A_4],A_3)
 &3iC_A\delta_{jl}\delta_{jm}\mathbf{F}_{ijk}
\\[0.4em]
1|25|34
 &12\operatorname{Sym}(A_1,[A_2,A_5],[A_3,A_4])
 &6iC_A\delta_{jm}\delta_{kl}\mathbf{F}_{ijk}
\\[0.4em]
13|25|4
 &-6\operatorname{Sym}([A_1,A_3],[A_2,A_5],A_4)
 &3iC_A\delta_{ik}\delta_{jm}\mathbf{F}_{ijl}
\\[0.4em]
14|25|3
 &6\operatorname{Sym}([A_1,A_4],[A_2,A_5],A_3)
 &-6iC_A\delta_{il}\delta_{jm}\mathbf{F}_{ijk}
\end{array}
\end{align}
The omitted partitions have zero coefficients, contain $[A_3,A_5]=0$, or require $i=j$ and vanish after the antisymmetric color contraction. The middle column follows from~\eqref{eq-pbw-low-theta}, with the Jacobi identity and $[A_3,A_5]=0$ combining the three-letter blocks.

Every entry of the last column uses only the charge commutator~\eqref{def-color-algebra} and the bubble and triangle contractions~\eqref{eq-f-contraction-2} and~\eqref{eq-f-contraction-3}, for example
\begin{align*}
f^{abd}f^{bcx}f^{dcy}&=\frac{C_A}{2}f^{axy},
\\
-6i f^{abd}\operatorname{Sym}(A_1,[A_2,A_3],[A_4,A_5])
 &=3iC_A\delta_{jk}\delta_{lm}\mathbf{F}_{ijl},
\\
\sum_c[[\mathbf{T}^c,\mathbf{T}^d],\mathbf{T}^c]
 &=-C_A\mathbf{T}^d.
\end{align*}
The first two equalities give the second table entry, with~\eqref{eq-tripole-dipoles}, and the last gives the first entry. The other rows follow from the same contractions with the displayed index orders.

Add the displayed terms and their $A_1\leftrightarrow A_2$ partners, then the $A_3\leftrightarrow A_5$ image. The leading term in~\eqref{eq-fifth-anticommutator-subtraction} doubles. The rows $1|234|5$ and $1|245|3$ and their partners cancel against each other's $A_3\leftrightarrow A_5$ images: the image of $-3iC_A\delta_{jk}\delta_{jl}\mathbf{F}_{ijm}$ is $-3iC_A\delta_{jl}\delta_{jm}\mathbf{F}_{ijk}$, minus the row $1|245|3$. In the remaining terms use
\[
\delta_{kl}\mathbf{F}_{ijk}=\delta_{kl}\mathbf{F}_{ijl},\qquad
\delta_{lm}\mathbf{F}_{ijm}=\delta_{lm}\mathbf{F}_{ijl}.
\]
Complete antisymmetry of $\mathbf{F}$ also gives
\begin{align*}
&-(\delta_{il}\delta_{jm}+\delta_{jl}\delta_{im})
 \mathbf{F}_{ijk}
 -(\delta_{il}\delta_{jk}+\delta_{jl}\delta_{ik})
 \mathbf{F}_{ijm}
\\*
&\qquad=\bigl(\delta_{il}(\delta_{jk}-\delta_{jm})
 -\delta_{jl}(\delta_{ik}-\delta_{im})\bigr)
 \mathbf{F}_{klm}.
\end{align*}
Together with $\delta_{kl}\delta_{km}=\delta_{kl}\delta_{lm}$, these substitutions give the coefficients in~\eqref{eq-fifth-anticommutator}.

\clearpage

\section{The primitive quartic tensor}\label{app-primitive-tensor}\label{app-B-lemmas}
\label{app-quartic-D2}

The color reduction separates the symmetric adjoint trace into its metric part and the traceless tensor $\widehat d_A$ defined in~\eqref{eq-quartic-primitive-adjoint}. We determine the subtraction coefficient and the norm of the remainder. For $N_c\ge4$ its nonzero norm and orthogonality to the $\delta\delta$ and $ff$ tensors establish that an independent quartic operator is needed at charge degree four for unrestricted hard labels (part~(c)).

\paragraph{Adjoint matrices.}
The adjoint generators $F_A^a$ of \S\,\ref{sec-color-algebra} are purely imaginary and antisymmetric, $(F_A^a)^{\mathsf T}=-F_A^a$, and represent the algebra, $[F_A^a,F_A^b]=if^{abc}F_A^c$, by the Jacobi identity~\eqref{eq-jacobi-id}. Tracing a product of adjoint matrices closes a chain of structure constants into a loop. The contractions~\eqref{eq-f-contraction-2} and \eqref{eq-f-contraction-3} give
\begin{align}
\operatorname{Tr}_A(F_A^aF_A^b)
&=(-i)^2f^{axy}f^{byx}=f^{axy}f^{bxy}=C_A\delta^{ab},
\nonumber\\
\operatorname{Tr}_A(F_A^aF_A^bF_A^c)
&=(-i)^3f^{axy}f^{byz}f^{czx}=\frac{i}{2}C_Af^{abc},
\nonumber\\
\operatorname{Tr}_A(F_A^aF_A^bF_A^cF_A^d)
&=(-i)^4f^{axy}f^{byz}f^{czw}f^{dwx}
=f^{axy}f^{byz}f^{czw}f^{dwx}.
\label{eq-quartic-D1-adjoint-traces}
\end{align}

\paragraph{The sandwich identity.}
Let $T_R^a$ be the generators of an irreducible representation $R$, with $[T_R^a,T_R^b]=if^{abc}T_R^c$. The quadratic Casimir operator commutes with every generator and is therefore a multiple of the identity, $T_R^aT_R^a=C_R\mathbf 1$, as recalled below~\eqref{def-casimir}. Then
\begin{align}
T_R^aT_R^bT_R^a=\Big(C_R-\frac{C_A}{2}\Big)T_R^b .
\label{eq-quartic-adjoint-sandwich}
\end{align}
To prove it, move the right generator $T_R^a$ to the left of $T_R^b$:
\begin{align*}
T_R^aT_R^bT_R^a
=T_R^a[T_R^b,T_R^a]+T_R^aT_R^aT_R^b
=if^{bac}T_R^aT_R^c+C_RT_R^b .
\end{align*}
The first term is contracted with a tensor antisymmetric in $a$ and $c$, so only the commutator survives:
\begin{align*}
if^{bac}T_R^aT_R^c
=\frac{i}{2}f^{bac}[T_R^a,T_R^c]
=\frac{i}{2}f^{bac}\,if^{acd}T_R^d
=-\frac{1}{2}f^{bac}f^{dac}T_R^d
=-\frac{C_A}{2}T_R^b,
\end{align*}
by $f^{acd}=f^{dac}$ and the bubble \eqref{eq-f-contraction-2}.

For the adjoint representation, $C_R=C_A$, so $F_A^aF_A^bF_A^a=\frac{C_A}{2}F_A^b$. Together with $F_A^aF_A^a=C_A\mathbf 1$ and the cyclicity of the trace, this gives the two contractions of a four-index adjoint trace,
\begin{align}
\operatorname{Tr}_A(F_A^aF_A^aF_A^cF_A^d)=C_A\operatorname{Tr}_A(F_A^cF_A^d)=C_A^2\delta^{cd},
\quad
\operatorname{Tr}_A(F_A^aF_A^cF_A^aF_A^d)=\frac{C_A}{2}\operatorname{Tr}_A(F_A^cF_A^d)=\frac{C_A^2}{2}\delta^{cd},
\label{eq-quartic-D1-trace-contractions}
\end{align}
which part~(a) uses to prove that $\widehat d_A$ is traceless.

\paragraph{Symmetry and reality.}
In~\eqref{eq-quartic-primitive-adjoint} the symmetrized adjoint trace $d_A^{abcd}$ (the tensor $d_R$ defined in~\eqref{eq-dR-def} at $R=A$) and $\delta_3^{abcd}$ are both fully symmetric. Their reality follows from the last line of~\eqref{eq-quartic-D1-adjoint-traces}, which expresses every four-index adjoint trace as a real contraction of structure constants. Hence $\widehat d_A^{abcd}$ is a real, fully symmetric invariant tensor.

\paragraph{(a) Tracelessness.}
Contract the first two indices of $d_A^{abcd}$. In the $24$ orderings of the symmetrized trace, the two contracted generators $F_A^a$, $F_A^a$ occupy an ordered pair of positions in the cyclic trace with $4\cdot3=12$ possible values. Of these, $8$ are cyclically adjacent (positions $(1,2)$, $(2,3)$, $(3,4)$, $(4,1)$ in either order) and $4$ are separated (positions $(1,3)$, $(2,4)$ in either order). Each choice is completed by the two orderings of $F_A^c$, $F_A^d$. Thus $16$ orderings have the contracted pair cyclically adjacent and $8$ have it separated. By cyclicity every adjacent ordering is $\operatorname{Tr}_A(F_A^aF_A^aF_A^cF_A^d)$ or $\operatorname{Tr}_A(F_A^aF_A^aF_A^dF_A^c)$, and every separated one $\operatorname{Tr}_A(F_A^aF_A^cF_A^aF_A^d)$ or $\operatorname{Tr}_A(F_A^aF_A^dF_A^aF_A^c)$. Equation~\eqref{eq-quartic-D1-trace-contractions} evaluates both classes. The two orderings of $F_A^c,F_A^d$ give the same value $\propto\delta^{cd}$. Therefore
\begin{align}
\delta^{ab}d_A^{abcd}
=\frac{1}{24}\Big(16\,C_A^2+8\newcdot\frac{C_A^2}{2}\Big)\delta^{cd}
=\frac{5C_A^2}{6}\delta^{cd}.
\label{eq-quartic-D2-trace-dA}
\end{align}
For the sum $\delta_3$ of the three metric pairings, $\delta^{ab}\delta^{ab}=N_A$ gives
\begin{align}
\delta^{ab}\delta_3^{abcd}
=N_A\delta^{cd}+\delta^{cd}+\delta^{cd}
=(N_A+2)\,\delta^{cd}.
\label{eq-quartic-D2-trace-d3}
\end{align}
Hence
\begin{align}
\delta^{ab}\widehat d_A^{abcd}
=\Big(\frac{5C_A^2}{6}-c_A(N_A+2)\Big)\delta^{cd}=0,
\label{eq-quartic-D2-traceless}
\end{align}
and by full symmetry every contraction of two indices of $\widehat d_A$ vanishes. The subtraction coefficient $c_A$ in~\eqref{eq-quartic-primitive-adjoint} is the unique value with this property.

For $N_c\ge4$ the tensor $\widehat d_A$ is, up to normalization, the unique fully symmetric invariant tensor of rank four orthogonal to $\delta_3$, and for $N_c=2,3$ there is none (\S\,\ref{app-deep-invariant-polynomials}).

\paragraph{(b) The norm.}
The squared norm of $\delta_3$ has three diagonal terms $\delta^{ab}\delta^{cd}\delta^{ab}\delta^{cd}=N_A^2$ and six cross terms $\delta^{ab}\delta^{cd}\delta^{ac}\delta^{bd}=N_A$,
\begin{align}
\delta_3^{abcd}\delta_3^{abcd}=3N_A^2+6N_A=3N_A(N_A+2).
\label{eq-quartic-D2-norm-d3}
\end{align}
The mixed contraction $d_A^{abcd}\delta_3^{abcd}$ follows from~\eqref{eq-quartic-D2-trace-dA}, because the three contractions of the fully symmetric $d_A$ with the pairings of $\delta_3$ are equal:
\begin{align}
d_A^{abcd}\delta_3^{abcd}
=3\,\delta^{ab}\delta^{cd}d_A^{abcd}
=3\newcdot\frac{5C_A^2}{6}\,\delta^{cd}\delta^{cd}
=\frac{5}{2}C_A^2N_A .
\label{eq-quartic-D2-cross}
\end{align}
The squared norm of $d_A$ itself is a standard group invariant; with $\operatorname{Tr}_F(t^at^b)=\delta^{ab}/2$ (\S\,\ref{sec-color-algebra}) and the normalization $1/4!$ in~\eqref{eq-dR-def}, as in (12) and (13) in~\cite{vanRitbergen:1998pn}, its $\mathrm{SU}(N_c)$ value is
\begin{align}
\frac{1}{N_A}\,d_A^{abcd}d_A^{abcd}=\frac{N_c^2(N_c^2+36)}{24}.
\label{eq-quartic-D2-norm-dA}
\end{align}
Equation~\eqref{eq-quartic-D2-norm-dA} agrees with equation~(13) in~\cite{Czakon:2004bu} (see also~\cite{vanRitbergen:1997}). The value in table~7.3 in~\cite{Cvitanovic:2008} is larger by a factor of~$16$ because the normalization there is $a=1$. Expanding the square of $\widehat d_A=d_A-c_A\delta_3$ and inserting~\eqref{eq-quartic-D2-norm-d3}, \eqref{eq-quartic-D2-cross} and \eqref{eq-quartic-D2-norm-dA}, we obtain
\begin{align}
\frac{1}{N_A}\widehat d_A^{abcd}\widehat d_A^{abcd}
&=\frac{1}{N_A}\Big(d_A^{abcd}d_A^{abcd}
 -2c_A\,d_A^{abcd}\delta_3^{abcd}
 +c_A^2\,\delta_3^{abcd}\delta_3^{abcd}\Big)
\nonumber\\*
&=\frac{N_c^2(N_c^2+36)}{24}
 -\frac{25C_A^4}{6(N_A+2)}
 +\frac{25C_A^4}{12(N_A+2)}
 =\frac{N_c^2(N_c^2+36)}{24}
 -\frac{25N_c^4}{12(N_c^2+1)},
\label{eq-quartic-D2-norm-expansion}
\end{align}
with $C_A=N_c$ and $N_A+2=N_c^2+1$ in the last step. Over a common denominator,
\begin{align}
\frac{1}{N_A}\widehat d_A^{abcd}\widehat d_A^{abcd}
&=\frac{N_c^2\big[(N_c^2+36)(N_c^2+1)-50N_c^2\big]}{24(N_c^2+1)}
=\frac{N_c^2(N_c^4-13N_c^2+36)}{24(N_c^2+1)}
\nonumber\\*
&=\frac{N_c^2(N_c^2-4)(N_c^2-9)}{24(N_c^2+1)}.
\label{eq-quartic-primitive-norm}
\end{align}
The left-hand side is a sum of squares of real components, so $\widehat d_A^{abcd}$ vanishes identically for $N_c=2$ and $N_c=3$ and is a nonzero tensor for every $N_c\ge4$. Section~\ref{app-integrated-classical-quartic} gives its norm for the other compact simple Lie algebras.

\paragraph{(c) Orthogonality and irreducibility.}
At the level of coefficient tensors, the degree-four $\mathbf Q$--$\mathbf D$ structures are built from the six invariant tensors
\begin{align}
&\delta^{ab}\delta^{cd},\quad \delta^{ac}\delta^{bd},\quad \delta^{ad}\delta^{bc},
\nonumber\\*
&f^{abe}f^{cde},\quad f^{ace}f^{bde},\quad f^{ade}f^{bce}.
\label{eq-quartic-QD-tensor-span}
\end{align}
The primitive quartic tensor is orthogonal to all six:
\begin{align}
\widehat d_A^{abcd}\delta^{ab}\delta^{cd}=0,
\qquad
\widehat d_A^{abcd}f^{abe}f^{cde}=0 .
\label{eq-quartic-primitive-orthogonality}
\end{align}
The first equation is the tracelessness \eqref{eq-quartic-D2-traceless}; the second holds because $\widehat d_A^{abcd}$ is symmetric in $a,b$ while $f^{abe}$ is antisymmetric. The full symmetry of $\widehat d_A$ transfers both statements to the other two pairings of each row of~\eqref{eq-quartic-QD-tensor-span}. By the Jacobi identity~\eqref{eq-jacobi-id}, $f^{abe}f^{cde}-f^{ace}f^{bde}+f^{ade}f^{bce}=0$, the span of the six tensors has dimension at most five. It is exactly five for $N_c\ge3$, and three for $\mathrm{SU}(2)$, where $f^{abe}f^{cde}=\delta^{ac}\delta^{bd}-\delta^{ad}\delta^{bc}$; adjoining $\widehat d_A$ raises it to six precisely for $N_c\ge4$ (\S\,\ref{app-deep-four-tensor-completeness}). The argument below uses only the orthogonality \eqref{eq-quartic-primitive-orthogonality}.

For $N_c\ge4$ the tensor $\widehat d_A^{abcd}$ is not a linear combination of the six tensors \eqref{eq-quartic-QD-tensor-span}: if it were, $\widehat d_A^{abcd}\widehat d_A^{abcd}$ would be a linear combination of the six vanishing contractions \eqref{eq-quartic-primitive-orthogonality} and hence zero, contradicting~\eqref{eq-quartic-primitive-norm}. To pass to operators, take four distinct hard partons $i,j,k,l$ in nontrivial representations. The charges then commute, and the degree-four operators reduce to monomials with the coefficient tensors
\begin{align}
\widehat d_A^{abcd}\{\mathbf T_i^a,\mathbf T_j^b,\mathbf T_k^c,\mathbf T_l^d\}
 &=24\,\widehat d_A^{abcd}\,\mathbf T_i^a\mathbf T_j^b\mathbf T_k^c\mathbf T_l^d,
\nonumber\\
\{\mathbf D_{ij},\mathbf D_{kl}\}
 &=2\,\delta^{ab}\delta^{cd}\,\mathbf T_i^a\mathbf T_j^b\mathbf T_k^c\mathbf T_l^d,
\nonumber\\
\mathbf Q_{ijkl}
 &=2\,f^{abe}f^{cde}\,\mathbf T_i^a\mathbf T_j^b\mathbf T_k^c\mathbf T_l^d,
\label{eq-quartic-D2-distinct-monomials}
\end{align}
and the analogous forms for $\{\mathbf D_{ik},\mathbf D_{jl}\}$, $\{\mathbf D_{il},\mathbf D_{jk}\}$, $\mathbf Q_{ikjl}$, $\mathbf Q_{iljk}$ with the corresponding tensors in~\eqref{eq-quartic-QD-tensor-span}. The quadrupole line follows from~\eqref{def-quadrupole} because both anticommutators become $2\mathbf T_i^c\mathbf T_j^d$ and the two terms are equal. The lower-degree contact terms in this reduction contain at least one hard-label delta and therefore vanish for four distinct partons. The monomials $\mathbf T_i^a\mathbf T_j^b\mathbf T_k^c\mathbf T_l^d$ are tensor products of generators of four nontrivial representations. The generators of a nontrivial representation of the simple algebra $\mathfrak{su}(N_c)$ are linearly independent. Hence so are these $N_A^4$ monomials. An operator of this multidegree determines its coefficient tensor uniquely.

Consider four distinct partons in nontrivial representations with $N_c\ge4$. The primitive operator $\widehat d_A^{abcd}\{\mathbf T_i^a,\mathbf T_j^b,\mathbf T_k^c,\mathbf T_l^d\}$ cannot be expressed as a linear combination of the three dipole anticommutators and the quadrupoles with label-independent numerical coefficients. A universal identity, valid for arbitrary parton labels, must hold in particular at four distinct labels. No such identity therefore removes a primitive term whose four labels are unrestricted, such as the $\widehat d_A$ term in~\eqref{eq-quartic-ff-split-split}, from the right-hand sides of \S\,\ref{sec-B4}. Reductions that hold only in a fixed representation, only after color conservation is imposed, or only at coincident labels are not universal and do not affect this statement.

The last point matters for the delta-supported primitive terms of \S\,\ref{sec-quartic} and for the tables of appendix~\ref{app-quartic-D8}. When labels of a primitive term coincide, e.g.\ in $\widehat d_A^{abcd}\{\mathbf T_i^a,\mathbf T_k^b,\mathbf T_k^c,\mathbf T_m^d\}$, the product $\mathbf T_k^b\mathbf T_k^c$ of two charges of the same parton appears, and its reduction depends on the representation of parton $k$. In the fundamental representation $\{t^b,t^c\}=\delta^{bc}/N_c+d^{bce}t^e$, with $d^{bce}$ of \S\,\ref{sec-color-algebra}, whereas in the adjoint representation $\{F_A^b,F_A^c\}$ is not a combination of the identity and the generators. It may therefore be possible to express such entries in terms of $\mathbf Q$ and dipoles with representation-dependent coefficients. The tables retain the delta-supported $\widehat d_A$ entries in their canonical, representation-independent form, which need not be minimal for a given representation.

\paragraph{(d) Ordered adjoint traces and symmetric tensors.}
The four structure constants that close into a box in the split--split pairing~\eqref{eq-quartic-ff-split-split} form an ordered adjoint trace; written cyclically,
\begin{align}
f^{abc_1}f^{cdc_2}f^{bcc_3}f^{dac_4}
=f^{c_1ab}f^{c_3bc}f^{c_2cd}f^{c_4da}
=\operatorname{Tr}_A(F_A^{c_1}F_A^{c_3}F_A^{c_2}F_A^{c_4}),
\label{eq-quartic-D2-ring-trace}
\end{align}
by the four-index trace in~\eqref{eq-quartic-D1-adjoint-traces} with $(a,b,c,d)\to(c_1,c_3,c_2,c_4)$ and loop indices $(x,y,z,w)\to(a,b,c,d)$. A trace of four adjoint generators is invariant under cyclic permutations of its factors and, since the adjoint matrices are antisymmetric, under their reversal. Inserting $d_A=\widehat d_A+c_A\delta_3$ into~\eqref{box-dA} at $(a,b,c,d)\to(c_1,c_3,c_2,c_4)$ and rewriting its two chains with the Jacobi identity~\eqref{eq-jacobi-id} gives the decomposition of the box
\begin{align}
f^{abc_1}f^{cdc_2}f^{bcc_3}f^{dac_4}
={}&\operatorname{Tr}_A(F_A^{c_1}F_A^{c_3}F_A^{c_2}F_A^{c_4})
\nonumber\\
={}&\widehat d_A^{c_1c_2c_3c_4}
 +c_A\,\delta_3^{c_1c_2c_3c_4}
 -\frac{C_A}{6}\big(f^{c_3c_2x}f^{c_1xc_4}+f^{c_1c_3x}f^{c_2c_4x}\big).
\label{eq-quartic-adjoint-ring}
\end{align}

Contracted with a fully symmetric coefficient tensor $\tau^{c_1c_2c_3c_4}$, each of the $24$ words in $\{\mathbf T_i^{c_1},\mathbf T_j^{c_2},\mathbf T_k^{c_3},\mathbf T_l^{c_4}\}$ gives the same operator $\tau^{c_1c_2c_3c_4}\mathbf T_i^{c_1}\mathbf T_j^{c_2}\mathbf T_k^{c_3}\mathbf T_l^{c_4}$. Adjacent charges with distinct labels commute. On the same parton, transposing two adjacent charges exchanges their dummy adjoint indices, $\mathbf T_i^{c_1}\mathbf T_i^{c_2}\to\mathbf T_i^{c_2}\mathbf T_i^{c_1}$. The contraction with the symmetric $\tau$ is unchanged after we relabel these indices. Hence, also for anticommutators of anticommutators,
\begin{align}
\tau^{c_1c_2c_3c_4}\{\mathbf T_i^{c_1},\mathbf T_j^{c_2},\mathbf T_k^{c_3},\mathbf T_l^{c_4}\}
&=24\,\tau^{c_1c_2c_3c_4}\mathbf T_i^{c_1}\mathbf T_j^{c_2}\mathbf T_k^{c_3}\mathbf T_l^{c_4},
\nonumber\\
\tau^{c_1c_2c_3c_4}\big\{\{\mathbf T_i^{c_1},\mathbf T_j^{c_2}\},\{\mathbf T_k^{c_3},\mathbf T_l^{c_4}\}\big\}
&=\frac{1}{3}\,\tau^{c_1c_2c_3c_4}\{\mathbf T_i^{c_1},\mathbf T_j^{c_2},\mathbf T_k^{c_3},\mathbf T_l^{c_4}\},
\label{eq-quartic-D2-symmetric-pairing}
\end{align}
for arbitrary coincidences of the labels, and likewise for the two other pairings, $\{\{\mathbf T_i^{c_1},\mathbf T_k^{c_3}\},$ $\{\mathbf T_j^{c_2},\mathbf T_l^{c_4}\}\}$ and $\{\{\mathbf T_i^{c_1},\mathbf T_l^{c_4}\},$ $\{\mathbf T_j^{c_2},\mathbf T_k^{c_3}\}\}$, since every pairing contains eight of the $24$ words. Equation~\eqref{eq-quartic-D2-symmetric-pairing} applies to $\tau=\widehat d_A$ and to $\tau=\delta_3$.

\paragraph{Normalizations in the literature.}
Table~\ref{tab-primitive-normalizations} gives the conversion to our normalization of $\widehat d_A$ and its contractions. Orthogonality to the metric fixes the subtraction in~\eqref{eq-quartic-primitive-adjoint}, with the same factor $5/6$ for all simple Lie algebras with one primitive quartic invariant. The case of $\mathfrak{so}(8)$, which has two, is treated separately in~\cite{Okubo:1982}. In
\begin{align}
\widehat{d}_A^{abcd}=I_4(A)\,d_\perp^{abcd}=2N_c\,\widehat{d}_F^{abcd},
\qquad
t^{(4)\,abcd}=\frac{N_c^2+1}{30}\,\widehat{d}_A^{abcd},
\label{eq-quartic-dA-normalizations}
\end{align}
the first relation follows from \S\,\ref{app-deep-invariant-polynomials}, with $d_\perp$ and $\widehat{d}_F$ defined in \S\,\ref{sec-literature-quartic-invariants}. For the second we use the definition of $t^{(4)}$ and its $\mathfrak{su}(N_c)$ form, (3.15) and (6.14) in~\cite{deAzcarraga:1997ya}, together with
\begin{align}
\widehat{d}_A^{abcd}
=\frac{N_c}{4}d^{e(ab}d^{cd)e}
-\frac{N_c^2-4}{2(N_c^2+1)}\delta^{(ab}\delta^{cd)},
\label{eq-integrated-quartic-dd-dictionary}
\end{align}
which follows from the completeness relation for the fundamental generators. Here $d^{abc}$ is the symmetric tensor of \S\,\ref{sec-color-algebra}, and parentheses on adjoint indices denote their normalized symmetrization. The third relation connects Okubo's fourth-order index $J_4(R)$~\cite{Okubo:1982} to the eigenvalue $X_4(R)$ in~\eqref{eq-quartic-X4-closed},
\begin{align}
X_4(R)=\frac{3N_c}{N_c^2+1}J_4(R),
\label{eq-integrated-okubo-conversion}
\end{align}
which follows from~\eqref{eq-deep-primitive-polynomial} and Okubo's values of $J_4$, because for $N_c\geq4$ the traceless quartic direction is unique and fixed by its normalization on the fundamental representation; for $N_c=2,3$ the traceless tensor vanishes.

\begin{table}[htbp]
\centering
\footnotesize
\renewcommand{\arraystretch}{1.3}
\begin{tabular}{@{}>{\raggedright\arraybackslash}p{38mm}>{\raggedright\arraybackslash}p{57mm}>{\raggedright\arraybackslash}p{52mm}@{}}
\hline
Source & Quantity & Relation to this work\\
\hline
Okubo~\cite{Okubo:1982}
 & traceless part of the symmetrized quartic trace of an irreducible representation; modified fourth-order invariant $g^{abcd}$ of a simple Lie algebra, with the adjoint representation as reference
 & on the adjoint representation,~\eqref{eq-quartic-primitive-adjoint}; $g^{abcd}=(N_A+2)\,\widehat{d}_A^{abcd}$\\
Okubo~\cite{Okubo:1982}
 & fourth-order index $J_4(R)$, the modified quartic eigenvalue with the defining representation as reference; on the adjoint representation $J_4=N_c(N_c^2-4)(N_c^2-9)/3$
 & \eqref{eq-integrated-okubo-conversion}\\
van Ritbergen, Vermaseren, Larin~\cite{vanRitbergen:1997}, display preceding~(13); van Ritbergen, Schellekens, Vermaseren~\cite{vanRitbergen:1998pn}, (150), (154)
 & $d_R=I_4(R)\,d_\perp+\tfrac13I_{2,2}(R)\,\delta_3$, with $d_\perp$ traceless
 & \eqref{eq-literature-quartic-dictionary}; $\widehat{d}_A=I_4(A)\,d_\perp$\\
\cite{vanRitbergen:1997}, (13)
 & $I_{2,2}(R)=3J_{2,2}(R)/(N_A+2)$, $J_{2,2}(R)=I_2(R)(C_R-C_A/6)$
 & $\tfrac13I_{2,2}(A)=c_A$, with $J_{2,2}(A)=5C_A^2/6$, printed there as $5C_A/6$\\
\cite{vanRitbergen:1997}, table following~(16)
 & $I_4(A)=2N_c$ for $I_4(F)=1$; in the normalization $b=1$ of~(16), $I_4(A)=2N$, $N-8$, $2r+8$ for $\mathrm{SU}(N)$, $\mathrm{SO}(N)$, $\mathrm{Sp}(2r)$
 & first relation in~\eqref{eq-quartic-dA-normalizations}\\
\cite{vanRitbergen:1997}, (15)
 & $d_\perp^{abcd}d_\perp^{abcd}$ for $\mathrm{SU}(N)$, $\mathrm{SO}(N)$, $\mathrm{Sp}(2r)$; for $\mathrm{SU}(N_c)$, $N_A(N_A-3)(N_A-8)/(96(N_A+2))$
 & $N_A/(4N_c^2)$ times~\eqref{eq-quartic-primitive-norm}; $I_4(A)^2\,d_\perp^{abcd}d_\perp^{abcd}/(N_AC_A^4)$ is~\eqref{eq-quartic-primitive-norm-classical}\\
\cite{Cvitanovic:2008}, table~7.4, in the normalization $a=1$, where $C_A=2N$, $N-2$, $2r+2$ for $\mathrm{SU}(N)$, $\mathrm{SO}(N)$, $\mathrm{Sp}(2r)$
 & first column: quartic Dynkin index, $(N^2-4)(N^2-9)/(6(N^2+1))$ for $\mathrm{SU}(N)$; second column: $N-8$ for $\mathrm{SO}(N)$, $2r+8$ for $\mathrm{Sp}(2r)$
 & first column times the square of the second, divided by $C_A^4$: \eqref{eq-quartic-primitive-norm-classical}\\
de Azc\'arraga, Macfarlane, Mountain, P\'erez Bueno~\cite{deAzcarraga:1997ya}, (3.15), (6.14)
 & primitive quartic tensor $t^{(4)}$
 & second relation in~\eqref{eq-quartic-dA-normalizations}, by~\eqref{eq-integrated-quartic-dd-dictionary}\\
\cite{deAzcarraga:1997ya}, (6.22)
 & $K^{(4)}(n)$, the squared norm of $t^{(4)}$
 & \eqref{eq-quartic-primitive-norm} with~\eqref{eq-quartic-dA-normalizations}\\
de Azc\'arraga, Macfarlane~\cite{Azcarraga:2000}, (29)
 & $t^{(4)}$ (eight times the tensor in~\cite{deAzcarraga:1997ya} by convention) and the eigenvalue $c^{(4)}(R)$ of its contraction with an ordered product of four charges
 & $t^{(4)}=\frac{4(N_c^2+1)}{15}\,\widehat{d}_A$; $X_4(R)=\frac{90}{N_c^2+1}\,c^{(4)}(R)$, the unnormalized brace giving a factor $24$ relative to the ordered product\\
\hline
\end{tabular}
\caption{Normalizations of quartic invariants. Each row relates a quantity defined in the cited reference to $\widehat{d}_A$~\eqref{eq-quartic-primitive-adjoint}, its squared norm~\eqref{eq-quartic-primitive-norm}, the ratios~\eqref{eq-quartic-primitive-norm-classical} or the eigenvalue $X_4(R)$~\eqref{eq-quartic-X4-closed}. The tensor $\delta_3$, the coefficient $c_A$ and the index $I_2(R)$ are those of \S\,\ref{sec-literature-quartic-invariants}, and both $N$ and $n$ denote the dimension of the defining representation.}
\label{tab-primitive-normalizations}
\end{table}

\section{Proofs of the quartic identities}\label{app-quartic-proofs}

The quartic identities in \S\,\ref{sec-quartic} and the four additional pairings in \S\,\ref{sec-quartic-four-further} require two kinds of reduction. We first contract structure constants using bubbles, triangles and the Jacobi identity. We then reduce the remaining charge products. Lemma~\ref{lem-four-charge} handles four charges. For the split pairing~\eqref{eq-quartic-ff-fTTT-split} and the pairings with six to eight charges we separate the charge layers as in appendix~\ref{app-quartic-D7}. Table~\ref{tab-quartic-status} locates each proof.

\subsection{Structure-constant contractions and the four-charge reduction}
\label{app-quartic-D1}
The pure structure-constant contractions used below follow from the bubble and triangle contractions \eqref{eq-f-contraction-2} and \eqref{eq-f-contraction-3}, the Jacobi identity~\eqref{eq-jacobi-id} and the total antisymmetry of $f^{abc}$. For each contraction, we give the relabeling that brings it to one of these forms. We evaluate further contractions as they arise. All letters are adjoint indices, and $f^{abc}=f^{bca}=f^{cab}=-f^{bac}$ is used without comment.

\paragraph{The common triangle.}
The seven triangle-reducible pairings,~\eqref{eq-quartic-fff-fff}--\eqref{eq-quartic-fff-fTTT}, \eqref{eq-quartic-ff-ff-triangle} and \eqref{eq-quartic-ff-fTTT-triangle}, share the contraction of the first two structure constants $f^{abc_1}f^{c_1cc_2}$ of the $fff\mathbf T$ or $ff\mathbf T\mathbf T$ chain with the structure constant $f^{bcc_3}$ of the partner. Using cyclic permutations of the three sets of indices and antisymmetry once, we obtain
\begin{align*}
f^{abc_1}f^{c_1cc_2}f^{bcc_3}
=f^{abc_1}f^{c_2c_1c}f^{c_3bc}
=-f^{abc_1}f^{c_2c_1c}f^{c_3cb},
\end{align*}
where the last product is the triangle \eqref{eq-f-contraction-3} with $(a,b,c)\to(a,c_2,c_3)$ and $(x,y,z)\to(b,c_1,c)$. Hence
\begin{align}
f^{abc_1}f^{c_1cc_2}f^{bcc_3}=-\frac{C_A}{2}f^{ac_2c_3}
=-\frac{C_A}{2}f^{c_3ac_2}
=\frac{C_A}{2}f^{ac_3c_2}.
\label{eq-quartic-common-triangle}
\end{align}
All three forms on the right are used below.

\paragraph{The six-structure-constant contraction of $fff\mathbf T\otimes fff\mathbf T$.}
Applying~\eqref{eq-quartic-common-triangle} to the first, second and fourth factors of the color tensor in~\eqref{eq-quartic-fff-fff} gives
\begin{align}
f^{abc_1}f^{c_1cc_2}f^{c_2de}\,f^{bcc_3}f^{c_3dc_4}f^{c_4ah}
=-\frac{C_A}{2}\,f^{ac_2c_3}f^{c_2de}f^{c_3dc_4}\,f^{c_4ah}.
\label{eq-quartic-D1-sixf-step1}
\end{align}
The remaining three factors, with the summed indices $c_2,c_3,d$, form a second triangle. With $f^{c_3dc_4}=f^{c_4c_3d}$ and $f^{c_2de}=-f^{edc_2}$,
\begin{align}
f^{ac_2c_3}f^{c_2de}f^{c_3dc_4}
=-f^{ac_2c_3}f^{c_4c_3d}f^{edc_2}
=-\frac{C_A}{2}f^{ac_4e}
=\frac{C_A}{2}f^{aec_4},
\label{eq-quartic-D1-second-triangle}
\end{align}
where the second equality is~\eqref{eq-f-contraction-3} with $(a,b,c)\to(a,c_4,e)$ and $(x,y,z)\to(c_2,c_3,d)$. The bubble
\begin{align}
f^{aec_4}f^{c_4ah}=f^{eac_4}f^{hac_4}=C_A\delta^{eh}
\label{eq-quartic-D1-bubble}
\end{align}
is~\eqref{eq-f-contraction-2} with $(a,b)\to(e,h)$ and $(c,d)\to(a,c_4)$. Multiplying the three factors,
\begin{align}
f^{abc_1}f^{c_1cc_2}f^{c_2de}\,f^{bcc_3}f^{c_3dc_4}f^{c_4ah}
=-\frac{C_A}{2}\newcdot\frac{C_A}{2}\newcdot C_A\,\delta^{eh}
=-\frac{C_A^3}{4}\delta^{eh}.
\label{eq-quartic-D1-sixf}
\end{align}

\paragraph{The two five-structure-constant contractions of $fff\mathbf T\otimes ff\mathbf T\mathbf T$.}
The chain and split color tensors in~\eqref{eq-quartic-fff-ff-chain} and \eqref{eq-quartic-fff-ff-split} differ in their last factor. In both cases we contract the common triangle first. For the chain, the remaining three factors are the triangle \eqref{eq-quartic-D1-second-triangle}:
\begin{align*}
f^{abc_1}f^{c_1cc_2}f^{c_2de}\,f^{bcc_3}f^{c_3dc_4}
=-\frac{C_A}{2}\,f^{ac_2c_3}f^{c_2de}f^{c_3dc_4}
=-\frac{C_A}{2}\newcdot\frac{C_A}{2}f^{aec_4}.
\end{align*}
For the split, the remaining factors $f^{ac_2c_3}f^{c_2de}f^{dac_4}$ have the summed indices $a,c_2,d$. Written cyclically as $f^{c_3ac_2}f^{ec_2d}f^{c_4da}$, they are the triangle \eqref{eq-f-contraction-3} with $(a,b,c)\to(c_3,e,c_4)$ and $(x,y,z)\to(a,c_2,d)$:
\begin{align*}
f^{abc_1}f^{c_1cc_2}f^{c_2de}\,f^{bcc_3}f^{dac_4}
=-\frac{C_A}{2}\,f^{c_3ac_2}f^{ec_2d}f^{c_4da}
=-\frac{C_A}{2}\newcdot\frac{C_A}{2}f^{c_3ec_4}.
\end{align*}
Therefore
\begin{align}
f^{abc_1}f^{c_1cc_2}f^{c_2de}f^{bcc_3}f^{c_3dc_4}
 &=-\frac{C_A^2}{4}f^{aec_4},
\nonumber\\*
f^{abc_1}f^{c_1cc_2}f^{c_2de}f^{bcc_3}f^{dac_4}
 &=-\frac{C_A^2}{4}f^{c_3ec_4}=+\frac{C_A^2}{4}f^{c_3c_4e}.
\label{eq-quartic-five-f-reductions}
\end{align}

\paragraph{The four-structure-constant color tensor of $fff\mathbf T\otimes f\mathbf T\mathbf T\mathbf T$.}
Only the common triangle is available in~\eqref{eq-quartic-fff-fTTT}; with the last form in~\eqref{eq-quartic-common-triangle},
\begin{align}
f^{abc_1}f^{c_1cc_2}f^{c_2de}f^{bcc_3}
=-\frac{C_A}{2}f^{ac_2c_3}f^{c_2de}
=\frac{C_A}{2}f^{ac_3c_2}f^{c_2de}.
\label{eq-quartic-D1-fourf-kernel}
\end{align}
The right-hand side is $C_A/2$ times the color tensor $f^{cde}f^{eab}$ in~\eqref{eq-triple-ff-TTT} relabeled by $(c,d,e,a,b)\to(a,c_3,c_2,d,e)$.

\paragraph{The two color tensors of $ff\mathbf T\mathbf T\otimes ff\mathbf T\mathbf T$, chain--chain and chain--split.}
The two color tensors in~\eqref{eq-quartic-ff-ff-triangle} contain the common triangle and one further structure constant:
\begin{align}
f^{abc_1}f^{c_1cc_2}f^{bcc_3}f^{c_3dc_4}
 &=-\frac{C_A}{2}f^{ac_2c_3}f^{c_3dc_4}
  =\frac{C_A}{2}f^{c_2ac_3}f^{c_3dc_4},
\nonumber\\*
f^{abc_1}f^{c_1cc_2}f^{bcc_3}f^{dac_4}
 &=-\frac{C_A}{2}f^{ac_2c_3}f^{dac_4}
  =-\frac{C_A}{2}f^{c_2c_3x}f^{dxc_4}
  =\frac{C_A}{2}f^{c_2c_3x}f^{xdc_4}.
\label{eq-quartic-D1-ffTT-ffTT-kernels}
\end{align}
In the second line the summed index $a$ is renamed $x$, $f^{xc_2c_3}=f^{c_2c_3x}$ cyclically, and $f^{dxc_4}=-f^{xdc_4}$. Both right-hand sides are $C_A/2$ times the color tensor $f^{cde}f^{eab}$ in~\eqref{eq-triple-fTT-fTT}, the first with $(c,d,e,a,b)\to(c_2,a,c_3,d,c_4)$ and the second with $(c,d,e,a,b)\to(c_2,c_3,x,d,c_4)$.

\paragraph{The four-charge reduction.}
At the end of several proofs below, a color tensor with four free adjoint indices contracts with four charges in one of three symmetrized products. The reduction uses three ingredients besides~\eqref{eq-quartic-trace-dipoles}. The first is the seven-term dipole combination in the last two lines of~\eqref{eq-quartic-trace-dipoles},
\begin{align}
\Xi_{ijkl}\equiv{}&
 \delta_{ij}\delta_{kl}\mathbf{D}_{ik}
 +\delta_{ik}\delta_{jl}\mathbf{D}_{ij}
 +\delta_{il}\delta_{jk}\mathbf{D}_{ij}
 -\delta_{ij}\delta_{ik}\mathbf{D}_{il}
 -\delta_{ij}\delta_{il}\mathbf{D}_{ik}
 -\delta_{ik}\delta_{il}\mathbf{D}_{ij}
 -\delta_{jk}\delta_{jl}\mathbf{D}_{ij}
\nonumber\\*
={}&\delta_{ij}\delta_{kl}\mathbf{D}_{ik}
 -\delta_{ij}(\delta_{ik}\mathbf{D}_{il}+\delta_{il}\mathbf{D}_{ik})
 +(\delta_{ik}-\delta_{jk})(\delta_{jl}-\delta_{il})\mathbf{D}_{ij}.
\label{eq-quartic-D5-seven-term}
\end{align}
Its second line is the form in which it appears in~\eqref{eq-quartic-ff-split-split}; expanding its last product gives $\delta_{ik}\delta_{jl}-\delta_{ik}\delta_{il}-\delta_{jk}\delta_{jl}+\delta_{jk}\delta_{il}$, the four $\mathbf{D}_{ij}$ terms of the first line. The second is the brace contracted with an $ff$ tree, which by~\eqref{def-symmetrization} and the first line of~\eqref{Q-relation} is twelve times the fully symmetrized quadrupole,
\begin{align}
f^{cde}f^{eab}
 \{\mathbf T_I^c,\mathbf T_K^d,\mathbf T_L^a,\mathbf T_M^b\}
=12\mathbf Q^{\rm sym}_{IKLM},
\label{eq-quartic-D4-F-def}
\end{align}
which is reduced by~\eqref{eq-quartic-symmetric-four-charge}. The third is the pair of triple identities~\eqref{eq-triple-ff-TTT} and \eqref{eq-triple-fTT-fTT}, written with primed labels:
\begin{align}
f^{c'd'e}f^{ea'b'}
 \big\{\mathbf{T}_{m'}^{b'},\{\mathbf{T}_{i'}^{c'},\mathbf{T}_{k'}^{d'},\mathbf{T}_{l'}^{a'}\}\big\}
=6\mathbf{Q}_{i'k'l'm'}
 +\frac{3C_A^2}{2}(\delta_{i'l'}+\delta_{k'l'})(\delta_{i'm'}-\delta_{k'm'})\mathbf{D}_{i'k'},
\label{eq-quartic-D9-N3-template}
\end{align}
in which the single charge carries the index $b'$ of the second structure constant, and
\begin{align}
f^{cde}f^{eab}
 \big\{\{\mathbf{T}_{i'}^c,\mathbf{T}_{l'}^a\},
       \{\mathbf{T}_{m'}^b,\mathbf{T}_{k'}^d\}\big\}
={}&4\mathbf{Q}_{i'k'l'm'}
 +C_A^2\Bigl(
   (\delta_{i'l'}\delta_{i'm'}+\delta_{k'l'}\delta_{k'm'}
        -\delta_{i'l'}\delta_{k'm'})\mathbf{D}_{i'k'}
\nonumber\\*
&+\delta_{i'k'}(\delta_{i'm'}-2\delta_{l'm'})\mathbf{D}_{i'l'}
   +\delta_{i'k'}\delta_{i'l'}\mathbf{D}_{i'm'}\Bigr).
\label{eq-quartic-D5-template}
\end{align}
A tree is read in the form $f^{CDE}f^{EAB}$, written cyclically with its summed index in the third and fourth positions; its slot map $(I,K,L,M)$ lists the partons whose charges carry $C$, $D$, $A$ and $B$. The symmetries $f^{CDE}f^{EAB}=-f^{DCE}f^{EAB}=-f^{CDE}f^{EBA}=f^{ABE}f^{ECD}$ change the reading.

\begin{lemma}[Four-charge reduction]
\label{lem-four-charge}
Let $t_1,t_2,t_3,t_4$ be parton labels with arbitrary coincidences, and let $\mathcal U^{c_1c_2c_3c_4}$ be one of the three products
\begin{align*}
\{\mathbf T_{t_1}^{c_1},\mathbf T_{t_2}^{c_2},\mathbf T_{t_3}^{c_3},\mathbf T_{t_4}^{c_4}\},\qquad
\big\{\{\mathbf T_{t_1}^{c_1},\mathbf T_{t_2}^{c_2}\},\{\mathbf T_{t_3}^{c_3},\mathbf T_{t_4}^{c_4}\}\big\},\qquad
\big\{\mathbf T_{t_1}^{c_1},\{\mathbf T_{t_2}^{c_2},\mathbf T_{t_3}^{c_3},\mathbf T_{t_4}^{c_4}\}\big\},
\end{align*}
the brace, the anticommutator of anticommutators and the $3+1$ brace, which sum over $|\mathcal U|=24$, $8$ and $12$ of the $24$ words of the brace, respectively.
\begin{itemize}
\item[(a)] For every fully symmetric coefficient tensor $\tau$, the contraction of $\tau^{c_1c_2c_3c_4}$ with $\mathcal U^{c_1c_2c_3c_4}$ is $\frac{|\mathcal U|}{24}=1$, $\frac13$ or $\frac12$ times its contraction with the brace. In particular, with $\delta_3$ and $c_A$ defined in~\eqref{eq-quartic-primitive-adjoint},
\begin{align}
&\big(\widehat d_A^{c_1c_2c_3c_4}+c_A\delta_3^{c_1c_2c_3c_4}\big)\,\mathcal U^{c_1c_2c_3c_4}
=\frac{|\mathcal U|}{24}\,\widehat d_A^{wxyz}\{\mathbf T_{t_1}^w,\mathbf T_{t_2}^x,\mathbf T_{t_3}^y,\mathbf T_{t_4}^z\}
\nonumber\\*
&\qquad+\frac{|\mathcal U|}{2}\,c_A\Big(\{\mathbf D_{t_1t_2},\mathbf D_{t_3t_4}\}+\{\mathbf D_{t_1t_3},\mathbf D_{t_2t_4}\}+\{\mathbf D_{t_1t_4},\mathbf D_{t_2t_3}\}+C_A\,\Xi_{t_1t_2t_3t_4}\Big).
\label{eq-quartic-four-charge-sym}
\end{align}
\item[(b)] Let a tree $f^{CDE}f^{EAB}$ be contracted with $\mathcal U$, with its indices $C$, $D$, $A$, $B$ carried by the charges with the labels $I$, $K$, $L$, $M$, which are $t_1,t_2,t_3,t_4$ in some order. For the brace, the contraction is $12\mathbf Q^{\rm sym}_{IKLM}=12\mathbf Q_{IKLM}+3C_A^2(\delta_{IM}\delta_{KL}-\delta_{IL}\delta_{KM})\mathbf D_{IK}$, by~\eqref{eq-quartic-symmetric-four-charge}. For the anticommutator of anticommutators with $C$ and $A$ in one inner anticommutator, it is the right-hand side of~\eqref{eq-quartic-D5-template} at $(i',k',l',m')=(I,K,L,M)$. For the $3+1$ brace with $B$ on the single charge, it is the right-hand side of~\eqref{eq-quartic-D9-N3-template} at $(i',k',l',m')=(I,K,L,M)$. In all three cases the quadrupole term is $\frac{|\mathcal U|}{2}\mathbf Q_{IKLM}$.
\item[(c)] For the brace, $\delta^{c_1c_2}\delta^{c_3c_4}\,\mathcal U^{c_1c_2c_3c_4}$ is $24$ times the right-hand side of~\eqref{eq:triple-sixth-W} at $(p,q,r,s)=(t_1,t_2,t_3,t_4)$.
\end{itemize}
\end{lemma}

\begin{proof}
(a) Transposing two adjacent charges of a word does not change its contraction with $\tau$: charges with distinct labels commute, and for two charges with the same label the transposition is undone by renaming their dummy adjoint indices and using the symmetry of $\tau$. This is the argument of~\eqref{eq-quartic-D2-symmetric-pairing}. Every word of $\mathcal U$ contracted with $\tau$ is therefore $\tau^{c_1c_2c_3c_4}\mathbf T_{t_1}^{c_1}\mathbf T_{t_2}^{c_2}\mathbf T_{t_3}^{c_3}\mathbf T_{t_4}^{c_4}$, one twenty-fourth of the contraction with the brace. With $\tau=\widehat d_A$, and with $\tau=c_A\delta_3$ and~\eqref{eq-quartic-trace-dipoles}, this gives~\eqref{eq-quartic-four-charge-sym}.

(b) The brace is symmetric, and so are the inner and outer anticommutators of the other two products. The contraction is therefore the left-hand side of~\eqref{eq-quartic-symmetric-four-charge}, of~\eqref{eq-quartic-D5-template}, which is the fourth triple identity~\eqref{eq-triple-fTT-fTT}, or of~\eqref{eq-quartic-D9-N3-template}, the third triple identity~\eqref{eq-triple-ff-TTT}, at the stated labels. The corresponding quadrupole terms are $12$, $4$ and $6$ times $\mathbf Q_{IKLM}$. (c) The contraction is $\{\mathbf T_{t_1}^a,\mathbf T_{t_2}^a,\mathbf T_{t_3}^b,\mathbf T_{t_4}^b\}$, $24$ times the left-hand side of~\eqref{eq:triple-sixth-W}. All identities used hold for arbitrary coincidences of the labels.
\end{proof}

Tree symmetries allow us to read every tree with $B$ on the single charge of the $3+1$ brace. A tree can be read with $C$ and $A$ in one inner anticommutator if and only if each inner anticommutator carries one index of each structure constant. One tree in the adjacent box of appendix~\ref{app-quartic-D5} fails this condition, so we first split it using the Jacobi identity.

\paragraph{Canonical form.}
Two conventions fix the form of the operators on the right-hand sides. Of the three quadrupole orderings on four labels $t_1,t_2,t_3,t_4$ in position order, we keep $\mathbf{Q}_{t_1t_2t_3t_4}$ and $\mathbf{Q}_{t_1t_3t_2t_4}$ and eliminate the third, $\mathbf{Q}_{t_1t_4t_2t_3}=\mathbf{Q}_{t_2t_3t_1t_4}$, by $\mathbf{Q}_{t_1t_4t_2t_3}=\mathbf{Q}_{t_1t_3t_2t_4}-\mathbf{Q}_{t_1t_2t_3t_4}$, which is~\eqref{eq-quadrupole-jacobi}. On each support, delta transitivity ($\delta_{i'j'}\mathbf{D}_{i'k'}=\delta_{i'j'}\mathbf{D}_{j'k'}$ and its analogues for the other operators) lets us replace every label of an operator by the label in the first position of its block. We write the symmetric $\widehat{d}_A$ brace with its four labels in position order and the dummy indices $w,x,y,z$. In this canonical form, used throughout this appendix, terms with the same support add.

\subsection{Triangle-reducible pairings}
\label{app-quartic-D3}
In the seven pairings~\eqref{eq-quartic-fff-fff}--\eqref{eq-quartic-fff-fTTT}, \eqref{eq-quartic-ff-ff-triangle} and \eqref{eq-quartic-ff-fTTT-triangle}, which contain the common triangle, the contractions of appendix~\ref{app-quartic-D1} act on the color tensor alone and leave the charges untouched. The left-hand side becomes a multiple of $\mathbf D_{ij}$ or of the left-hand side of a lower identity, so it suffices to relabel the adjoint indices and include the corresponding prefactor:
\begin{center}
\scriptsize
\setlength{\tabcolsep}{3pt}
\renewcommand{\arraystretch}{1.3}
\begin{tabular}{l l l l l l}
pairing & reduced color tensor & lower identity & substitution & prefactor & result\\\hline
$fff\mathbf T\otimes fff\mathbf T$ & $\delta^{eh}$, \eqref{eq-quartic-D1-sixf} & --- & --- & $-\frac{C_A^3}{4}$ & \eqref{eq-quartic-D3-41}\\
$fff\mathbf T\otimes ff\mathbf T\mathbf T$, chain & $f^{c_4ae}$, \eqref{eq-quartic-five-f-reductions} & \eqref{Czakon-id-1} & $(a,b,c)\to(c_4,a,e)$ & $-\frac{C_A^2}{4}$ & \eqref{eq-quartic-D3-42c}\\
$fff\mathbf T\otimes ff\mathbf T\mathbf T$, split & $f^{c_3c_4e}$, \eqref{eq-quartic-five-f-reductions} & \eqref{Czakon-id-1} & $(a,b,c)\to(c_3,c_4,e)$ & $+\frac{C_A^2}{4}$ & \eqref{eq-quartic-D3-42s}\\
$fff\mathbf T\otimes f\mathbf T\mathbf T\mathbf T$ & $f^{ac_3c_2}f^{c_2de}$, \eqref{eq-quartic-D1-fourf-kernel} & \eqref{eq-triple-ff-TTT} & $(c,d,e,a,b)\to(a,c_3,c_2,d,e)$ & $\frac{C_A}{2}$ & \eqref{eq-quartic-D3-43}\\
$ff\mathbf T\mathbf T\otimes ff\mathbf T\mathbf T$, chain--chain & $f^{c_2ac_3}f^{c_3dc_4}$, \eqref{eq-quartic-D1-ffTT-ffTT-kernels} & \eqref{eq-triple-fTT-fTT} & $(c,d,e,a,b)\to(c_2,a,c_3,d,c_4)$ & $\frac{C_A}{2}$ & \eqref{eq-quartic-D3-45}\\
$ff\mathbf T\mathbf T\otimes ff\mathbf T\mathbf T$, chain--split & $f^{c_2c_3x}f^{xdc_4}$, \eqref{eq-quartic-D1-ffTT-ffTT-kernels} & \eqref{eq-triple-fTT-fTT} & $(c,d,e,a,b)\to(c_2,c_3,x,d,c_4)$ & $\frac{C_A}{2}$ & \eqref{eq-quartic-D3-45}\\
$ff\mathbf T\mathbf T\otimes f\mathbf T\mathbf T\mathbf T$, chain & $f^{c_3ac_2}$, \eqref{eq-quartic-common-triangle} & \eqref{eq-triple-fifth} & $(a,b,d,c)\to(c_3,a,c_2,d)$ & $-\frac{C_A}{2}\cdot(-1)$ & \eqref{eq-quartic-D3-46-full}
\end{tabular}
\end{center}
A substitution renames the adjoint letters of the lower identity simultaneously in its color tensor and in its charges while leaving the parton labels unchanged. In the last row the factor $-1$ reverses the commutator.

\paragraph{$fff\mathbf T\otimes fff\mathbf T$.}
The color tensor in~\eqref{eq-quartic-fff-fff} is the contraction~\eqref{eq-quartic-D1-sixf}, $-\frac{C_A^3}{4}\delta^{eh}$, and the two charges carry the free indices $e$ and $h$:
\begin{align}
f^{abc_1}f^{c_1cc_2}f^{c_2de}f^{bcc_3}f^{c_3dc_4}f^{c_4ah}\,\mathbf T_i^e\mathbf T_j^h
=-\frac{C_A^3}{4}\,\delta^{eh}\,\mathbf T_i^e\mathbf T_j^h
=-\frac{C_A^3}{4}\,\mathbf D_{ij},
\label{eq-quartic-D3-41}
\end{align}
which is~\eqref{eq-quartic-fff-fff}. No Kronecker delta in the parton labels appears: the value is $-\frac{C_A^3}{4}\mathbf D_{ij}$ for $i\ne j$ and $-\frac{C_A^3}{4}C_i$ for $i=j$. Compared with the triple identity~\eqref{eq-triple-ff-ff}, $-\frac{C_A^2}{2}\mathbf D_{ij}$, whose color tensor is one triangle and one bubble, the second triangle~\eqref{eq-quartic-D1-second-triangle} supplies one more factor $+\frac{C_A}{2}$.

\paragraph{$fff\mathbf T\otimes ff\mathbf T\mathbf T$, chain topology.}
The first line of~\eqref{eq-quartic-five-f-reductions} reduces the chain color tensor to $-\frac{C_A^2}{4}f^{aec_4}$, and the commutator in~\eqref{eq-quartic-fff-ff-chain} is left unchanged:
\begin{align}
i f^{abc_1}f^{c_1cc_2}f^{c_2de}f^{bcc_3}f^{c_3dc_4}
 \big[\{\mathbf T_i^{c_4},\mathbf T_j^a\},\mathbf T_k^e\big]
&=-\frac{C_A^2}{4}\; i f^{aec_4}\big[\{\mathbf T_i^{c_4},\mathbf T_j^a\},\mathbf T_k^e\big]
\nonumber\\*
&=-\frac{C_A^2}{4}\; i f^{c_4ae}\big[\{\mathbf T_i^{c_4},\mathbf T_j^a\},\mathbf T_k^e\big],
\label{eq-quartic-D3-42c-step}
\end{align}
where the cyclic rewriting $f^{aec_4}=f^{c_4ae}$ brings the letters into the order of the partons $i,j,k$. The last expression is the first Czakon identity~\eqref{Czakon-id-1} with $(a,b,c)\to(c_4,a,e)$: as in $i f^{abc}[\{\mathbf T_i^a,\mathbf T_j^b\},\mathbf T_k^c]$, the charges on $i$, $j$ and $k$ carry the first, second and third indices of the structure constant, respectively. Hence
\begin{align}
i f^{c_4ae}\big[\{\mathbf T_i^{c_4},\mathbf T_j^a\},\mathbf T_k^e\big]
&=2C_A(\delta_{ik}-\delta_{jk})\mathbf D_{ij},
\nonumber\\*
-\frac{C_A^2}{4}\newcdot 2C_A(\delta_{ik}-\delta_{jk})\mathbf D_{ij}
&=\frac{C_A^3}{2}(\delta_{jk}-\delta_{ik})\mathbf D_{ij},
\label{eq-quartic-D3-42c}
\end{align}
which is~\eqref{eq-quartic-fff-ff-chain}.

\paragraph{$fff\mathbf T\otimes ff\mathbf T\mathbf T$, split topology.}
The second line of~\eqref{eq-quartic-five-f-reductions} gives $+\frac{C_A^2}{4}f^{c_3c_4e}$, whose free letters already stand in the order of the partons $i,j,k$ of the commutator in~\eqref{eq-quartic-fff-ff-split}:
\begin{align}
i f^{abc_1}f^{c_1cc_2}f^{c_2de}f^{bcc_3}f^{dac_4}
 \big[\{\mathbf T_i^{c_3},\mathbf T_j^{c_4}\},\mathbf T_k^e\big]
&=+\frac{C_A^2}{4}\; i f^{c_3c_4e}\big[\{\mathbf T_i^{c_3},\mathbf T_j^{c_4}\},\mathbf T_k^e\big]
\nonumber\\*
&=\frac{C_A^2}{4}\newcdot 2C_A(\delta_{ik}-\delta_{jk})\mathbf D_{ij}
=\frac{C_A^3}{2}(\delta_{ik}-\delta_{jk})\mathbf D_{ij},
\label{eq-quartic-D3-42s}
\end{align}
by~\eqref{Czakon-id-1} with $(a,b,c)\to(c_3,c_4,e)$. This is~\eqref{eq-quartic-fff-ff-split}. In both topologies the commutator is the same instance of the Czakon identity, so no sign arises from it or from a reordering of its charges. The opposite delta differences $(\delta_{jk}-\delta_{ik})$ and $(\delta_{ik}-\delta_{jk})$ come from the opposite signs $-\frac{C_A^2}{4}$ and $+\frac{C_A^2}{4}$ of the two lines of~\eqref{eq-quartic-five-f-reductions}. These signs reflect the inequivalent ways in which the last structure constant, $f^{c_3dc_4}$ (chain) or $f^{dac_4}$ (split), closes the second triangle. On the supports where they do not vanish, the chain identity gives $+\frac{C_A^3}{2}\mathbf D_{ij}$ for $k=j\ne i$ and $-\frac{C_A^3}{2}\mathbf D_{ij}$ for $k=i\ne j$. The split identity gives the opposite signs.

\paragraph{$fff\mathbf T\otimes f\mathbf T\mathbf T\mathbf T$.}
Equation~\eqref{eq-quartic-D1-fourf-kernel} reduces the color tensor in~\eqref{eq-quartic-fff-fTTT} to $\frac{C_A}{2}f^{ac_3c_2}f^{c_2de}$. Writing the common triangle $-\frac{C_A}{2}f^{ac_2c_3}$ with $f^{ac_2c_3}=-f^{ac_3c_2}$ puts the letters $a,c_3$ of the inner brace into the order in which they are matched:
\begin{align}
f^{abc_1}f^{c_1cc_2}f^{c_2de}f^{bcc_3}
 \Big\{\mathbf T_m^e,\{\mathbf T_i^a,\mathbf T_k^{c_3},\mathbf T_l^d\}\Big\}
=\frac{C_A}{2}\,f^{ac_3c_2}f^{c_2de}
 \Big\{\mathbf T_m^e,\{\mathbf T_i^a,\mathbf T_k^{c_3},\mathbf T_l^d\}\Big\}.
\label{eq-quartic-D3-43-step}
\end{align}
The substitution $(c,d,e,a,b)\to(a,c_3,c_2,d,e)$ turns the color tensor $f^{cde}f^{eab}$ of the third triple identity~\eqref{eq-triple-ff-TTT} into $f^{ac_3c_2}f^{c_2de}$ and its charges $\mathbf T_m^b,\mathbf T_i^c,\mathbf T_k^d,\mathbf T_l^a$ into $\mathbf T_m^e,\mathbf T_i^a,\mathbf T_k^{c_3},\mathbf T_l^d$, with the same parton labels. Its left-hand side is thus the right-hand side of~\eqref{eq-quartic-D3-43-step} without the prefactor, and
\begin{align}
f^{abc_1}f^{c_1cc_2}f^{c_2de}f^{bcc_3}
 \Big\{\mathbf T_m^e,\{\mathbf T_i^a,\mathbf T_k^{c_3},\mathbf T_l^d\}\Big\}
&=\frac{C_A}{2}\Big(6\mathbf Q_{iklm}
 +\frac{3C_A^2}{2}(\delta_{il}+\delta_{kl})(\delta_{im}-\delta_{km})\mathbf D_{ik}\Big)
\nonumber\\*
&=3C_A\mathbf Q_{iklm}
 +\frac{3C_A^3}{4}(\delta_{il}+\delta_{kl})(\delta_{im}-\delta_{km})\mathbf D_{ik},
\label{eq-quartic-D3-43}
\end{align}
which is~\eqref{eq-quartic-fff-fTTT}.

\paragraph{$ff\mathbf T\mathbf T\otimes ff\mathbf T\mathbf T$, chain--chain and chain--split.}
Equation~\eqref{eq-quartic-D1-ffTT-ffTT-kernels} reduces the two color tensors in~\eqref{eq-quartic-ff-ff-triangle} to $\frac{C_A}{2}f^{c_2ac_3}f^{c_3dc_4}$ and $\frac{C_A}{2}f^{c_2c_3x}f^{xdc_4}$:
\begin{align}
f^{abc_1}f^{c_1cc_2}f^{bcc_3}f^{c_3dc_4}
 \Big\{\{\mathbf T_i^{c_2},\mathbf T_l^d\},\{\mathbf T_m^{c_4},\mathbf T_k^a\}\Big\}
&=\frac{C_A}{2}\,f^{c_2ac_3}f^{c_3dc_4}
 \Big\{\{\mathbf T_i^{c_2},\mathbf T_l^d\},\{\mathbf T_m^{c_4},\mathbf T_k^a\}\Big\},
\nonumber\\*
f^{abc_1}f^{c_1cc_2}f^{bcc_3}f^{dac_4}
 \Big\{\{\mathbf T_i^{c_2},\mathbf T_l^d\},\{\mathbf T_m^{c_4},\mathbf T_k^{c_3}\}\Big\}
&=\frac{C_A}{2}\,f^{c_2c_3x}f^{xdc_4}
 \Big\{\{\mathbf T_i^{c_2},\mathbf T_l^d\},\{\mathbf T_m^{c_4},\mathbf T_k^{c_3}\}\Big\}.
\label{eq-quartic-D3-45-step}
\end{align}
In the fourth triple identity~\eqref{eq-triple-fTT-fTT}, the substitution $(c,d,e,a,b)\to(c_2,a,c_3,d,c_4)$ turns the color tensor into $f^{c_2ac_3}f^{c_3dc_4}$ and the charges $\mathbf T_i^c,\mathbf T_l^a,\mathbf T_m^b,\mathbf T_k^d$ into $\mathbf T_i^{c_2},\mathbf T_l^d,\mathbf T_m^{c_4},\mathbf T_k^a$, the first line of~\eqref{eq-quartic-D3-45-step} without the prefactor. The substitution $(c,d,e,a,b)\to(c_2,c_3,x,d,c_4)$ turns them into $f^{c_2c_3x}f^{xdc_4}$ and $\mathbf T_i^{c_2},\mathbf T_l^d,\mathbf T_m^{c_4},\mathbf T_k^{c_3}$, the second line. In both cases the parton labels $i,l,m,k$ occupy the same slots as in the triple identity, so both lines equal
\begin{align}
\frac{C_A}{2}\Big(4\mathbf Q_{iklm}+C_A^2\big(\cdots\big)\Big)
={}&2C_A\mathbf Q_{iklm}
 +\frac{C_A^3}{2}\Bigl(
 (\delta_{il}\delta_{im}+\delta_{kl}\delta_{km}-\delta_{il}\delta_{km})\mathbf D_{ik}
\nonumber\\*
&\qquad\qquad
 +\delta_{ik}(\delta_{im}-2\delta_{lm})\mathbf D_{il}
 +\delta_{ik}\delta_{il}\mathbf D_{im}\Bigr),
\label{eq-quartic-D3-45}
\end{align}
where the dots stand for the delta bracket in~\eqref{eq-triple-fTT-fTT}. This proves both equalities in~\eqref{eq-quartic-ff-ff-triangle}.

\paragraph{$ff\mathbf T\mathbf T\otimes f\mathbf T\mathbf T\mathbf T$, chain topology.}
The color tensor in~\eqref{eq-quartic-ff-fTTT-triangle} is the common triangle itself, in the second form of~\eqref{eq-quartic-common-triangle}, $f^{abc_1}f^{c_1cc_2}f^{bcc_3}=-\frac{C_A}{2}f^{c_3ac_2}$, whose letters $c_3,a,c_2$ are carried by $\mathbf T_i^{c_3}$, $\mathbf T_j^a$ and $\mathbf T_l^{c_2}$. Hence
\begin{align}
&i f^{abc_1}f^{c_1cc_2}f^{bcc_3}
 \Big[\{\mathbf T_l^{c_2},\mathbf T_m^d\},\{\mathbf T_i^{c_3},\mathbf T_j^a,\mathbf T_k^d\}\Big]
 +(k\leftrightarrow m)
\nonumber\\*
&\quad=-\frac{C_A}{2}\Big(i f^{c_3ac_2}
 \Big[\{\mathbf T_l^{c_2},\mathbf T_m^d\},\{\mathbf T_i^{c_3},\mathbf T_j^a,\mathbf T_k^d\}\Big]
 +(k\leftrightarrow m)\Big).
\label{eq-quartic-D3-46-step1}
\end{align}
The fifth triple identity~\eqref{eq-triple-fifth} has the three-charge brace on the left of its commutator, whereas \eqref{eq-quartic-D3-46-step1} has the two-charge brace on the left. Reversing the commutator, $[U,V]=-[V,U]$, introduces a minus sign that cancels the sign of the triangle:
\begin{align}
&-\frac{C_A}{2}\Big(i f^{c_3ac_2}
 \Big[\{\mathbf T_l^{c_2},\mathbf T_m^d\},\{\mathbf T_i^{c_3},\mathbf T_j^a,\mathbf T_k^d\}\Big]
 +(k\leftrightarrow m)\Big)
\nonumber\\*
&\quad=\frac{C_A}{2}\Big(i f^{c_3ac_2}
 \Big[\{\mathbf T_i^{c_3},\mathbf T_j^a,\mathbf T_k^d\},\{\mathbf T_l^{c_2},\mathbf T_m^d\}\Big]
 +(k\leftrightarrow m)\Big).
\label{eq-quartic-D3-46-step2}
\end{align}
The expression in the last parentheses is the left-hand side of~\eqref{eq-triple-fifth} with its adjoint letters renamed by $(a,b,d,c)\to(c_3,a,c_2,d)$,
\begin{align}
&i f^{abd}\Big[\{\mathbf T_i^a,\mathbf T_j^b,\mathbf T_k^c\},\{\mathbf T_l^d,\mathbf T_m^c\}\Big]+(k\leftrightarrow m)
\notag\\*
&\qquad\longrightarrow\;
i f^{c_3ac_2}\Big[\{\mathbf T_i^{c_3},\mathbf T_j^a,\mathbf T_k^d\},\{\mathbf T_l^{c_2},\mathbf T_m^d\}\Big]+(k\leftrightarrow m).
\label{eq-quartic-D3-46-subst}
\end{align}
The color tensor $f^{abd}$ becomes $f^{c_3ac_2}$, the charges $\mathbf T_i^a$, $\mathbf T_j^b$, $\mathbf T_k^c$, $\mathbf T_l^d$, $\mathbf T_m^c$ become $\mathbf T_i^{c_3}$, $\mathbf T_j^a$, $\mathbf T_k^d$, $\mathbf T_l^{c_2}$, $\mathbf T_m^d$, and the exchange $k\leftrightarrow m$ acts on the entire commutator in both, since it commutes with the renaming of adjoint letters. Therefore the left-hand side of~\eqref{eq-quartic-ff-fTTT-triangle} equals $\frac{C_A}{2}$ times the right-hand side of~\eqref{eq-triple-fifth}:
\begin{align}
&i f^{abc_1}f^{c_1cc_2}f^{bcc_3}
 \Big[\{\mathbf T_l^{c_2},\mathbf T_m^d\},\{\mathbf T_i^{c_3},\mathbf T_j^a,\mathbf T_k^d\}\Big]
 +(k\leftrightarrow m)
\nonumber\\
&\quad=6C_A^2(\delta_{il}-\delta_{jl})\{\mathbf D_{ij},\mathbf D_{km}\}
\nonumber\\*
&\qquad{}+3C_A\Bigl((\delta_{im}-\delta_{ik})\mathbf Q_{jlmk}
 +(\delta_{jk}-\delta_{jm})\mathbf Q_{likm}
 +(\delta_{lm}-\delta_{kl})\mathbf Q_{ijkm}\Bigr)
\nonumber\\
&\qquad+\frac{3C_A^3}{4}\Bigl(
 7(\delta_{il}-\delta_{jl})(\delta_{ik}\delta_{jm}+\delta_{im}\delta_{jk})
 -6(\delta_{il}\delta_{ik}\delta_{im}-\delta_{jl}\delta_{jk}\delta_{jm})
\nonumber\\
&\hspace{6em}
 +4(\delta_{jl}\delta_{ik}\delta_{im}-\delta_{il}\delta_{jk}\delta_{jm})\Bigr)\mathbf D_{ij}.
\label{eq-quartic-D3-46-full}
\end{align}
For five distinct labels it vanishes, because the charges of the two braces then commute.

It remains to bring~\eqref{eq-quartic-D3-46-full} to the form of~\eqref{eq-quartic-ff-fTTT-triangle}: representative terms $\mathbf U$ minus their $i\leftrightarrow j$ image. This form suits the left-hand side, which is odd under $i\leftrightarrow j$: exchanging the two labels in~\eqref{eq-quartic-D3-46-step1} gives the inner brace $\{\mathbf T_j^{c_3},\mathbf T_i^a,\mathbf T_k^d\}$, and renaming the summed letters $c_3\leftrightarrow a$ restores the brace with the color tensor $f^{ac_3c_2}=-f^{c_3ac_2}$. Take
\begin{align}
\mathbf U={}&3C_A(\delta_{im}-\delta_{ik})\mathbf Q_{jlmk}
 +3C_A(\delta_{lm}-\delta_{kl})\mathbf Q_{ikjm}
 +6C_A^2\delta_{il}\{\mathbf D_{ij},\mathbf D_{km}\}
\nonumber\\*
&+\frac{3C_A^3}{4}\Bigl(
 7\delta_{il}(\delta_{ik}\delta_{jm}+\delta_{im}\delta_{jk})
 -6\delta_{il}\delta_{ik}\delta_{im}
 +4\delta_{jl}\delta_{ik}\delta_{im}\Bigr)\mathbf D_{ij},
\label{eq-quartic-D3-46-seeds}
\end{align}
the terms that precede $-(i\leftrightarrow j)$ in~\eqref{eq-quartic-ff-fTTT-triangle}. Their image under $i\leftrightarrow j$ is
\begin{align}
\mathbf U^{(i\leftrightarrow j)}={}&3C_A(\delta_{jm}-\delta_{jk})\mathbf Q_{ilmk}
 +3C_A(\delta_{lm}-\delta_{kl})\mathbf Q_{jkim}
 +6C_A^2\delta_{jl}\{\mathbf D_{ij},\mathbf D_{km}\}
\nonumber\\*
&+\frac{3C_A^3}{4}\Bigl(
 7\delta_{jl}(\delta_{jk}\delta_{im}+\delta_{jm}\delta_{ik})
 -6\delta_{jl}\delta_{jk}\delta_{jm}
 +4\delta_{il}\delta_{jk}\delta_{jm}\Bigr)\mathbf D_{ij},
\label{eq-quartic-D3-46-image}
\end{align}
where $\mathbf D_{ji}=\mathbf D_{ij}$ was used. In the difference, the two dipole anticommutators combine into the first term of~\eqref{eq-quartic-D3-46-full}, with the coefficient $6C_A^2(\delta_{il}-\delta_{jl})$. The four dipole terms of $\mathbf U$ and the four in its image reproduce the eight dipole terms in the last two lines of~\eqref{eq-quartic-D3-46-full}. For the quadrupoles, the symmetries \eqref{eq-quadrupole-symmetries} give $\mathbf Q_{ilmk}=\mathbf Q_{mkil}=\mathbf Q_{kmli}=\mathbf Q_{likm}$, so that the first quadrupole term and its image reproduce the first two quadrupole terms in~\eqref{eq-quartic-D3-46-full},
\begin{align}
3C_A(\delta_{im}-\delta_{ik})\mathbf Q_{jlmk}-3C_A(\delta_{jm}-\delta_{jk})\mathbf Q_{ilmk}
=3C_A(\delta_{im}-\delta_{ik})\mathbf Q_{jlmk}+3C_A(\delta_{jk}-\delta_{jm})\mathbf Q_{likm},
\label{eq-quartic-D3-46-Q1}
\end{align}
while the second and its image share the coefficient $3C_A(\delta_{lm}-\delta_{kl})$ and combine by the quadrupole Jacobi relation~\eqref{eq-quadrupole-jacobi}, read with $l\to m$ as $\mathbf Q_{ijkm}+\mathbf Q_{jkim}-\mathbf Q_{ikjm}=0$:
\begin{align}
3C_A(\delta_{lm}-\delta_{kl})\big(\mathbf Q_{ikjm}-\mathbf Q_{jkim}\big)
=3C_A(\delta_{lm}-\delta_{kl})\mathbf Q_{ijkm}.
\label{eq-quartic-D3-46-Q2}
\end{align}
Hence $\mathbf U-\mathbf U^{(i\leftrightarrow j)}$ is the right-hand side of~\eqref{eq-quartic-D3-46-full}, and~\eqref{eq-quartic-ff-fTTT-triangle} is proved. The two quadrupole representative terms are $\mathbf Q_{jlmk}$ and $\mathbf Q_{ikjm}$; the third quadrupole ordering of the triple identity, $\mathbf Q_{ijkm}$, is generated by the Jacobi relation from the second and its image.

\subsection{The pairing \texorpdfstring{$fff\mathbf T\otimes\mathbf T\mathbf T\mathbf T\mathbf T$}{fffT x TTTT}}
\label{app-quartic-D4}
The left-hand side of~\eqref{eq-quartic-fff-T4} contains the three-structure-constant chain $\varphi^{e}_{abcd}=f^{abc_1}f^{c_1cc_2}f^{c_2de}$ in~\eqref{eq-quartic-networks-chain}, contracted with the commutator of the brace $\{\mathbf T_i^b,\mathbf T_j^c,\mathbf T_k^d,\mathbf T_l^a\}$ and the single charge $\mathbf T_m^e$. The three structure constants form an open chain with no triangle. The Leibniz rule expands the commutator, \eqref{eq-quartic-adjoint-ring} decomposes the two ordered adjoint traces that appear, and lemma~\ref{lem-four-charge} for the brace reduces the four-charge terms.

\paragraph{Step 1: the commutator as a derivation.}
By the Leibniz rule for commutators, summed over the $24$ orderings of the brace~\eqref{def-symmetrization}, $[\{A_1,A_2,A_3,A_4\},B]=\sum_{q=1}^4\{A_1,\ldots,[A_q,B],\ldots,A_4\}$ for any operators $A_1,\ldots,A_4$ and $B$. With $A=(\mathbf T_i^b,\mathbf T_j^c,\mathbf T_k^d,\mathbf T_l^a)$, $B=\mathbf T_m^e$ and the commutation relation~\eqref{def-color-algebra}, $[\mathbf T_i^b,\mathbf T_m^e]=i\delta_{im}f^{bex}\mathbf T_i^x$ and its analogues,
\begin{align}
\big[\{\mathbf T_i^b,\mathbf T_j^c,\mathbf T_k^d,\mathbf T_l^a\},\mathbf T_m^e\big]
={}&i\delta_{im}f^{bex}\{\mathbf T_i^x,\mathbf T_j^c,\mathbf T_k^d,\mathbf T_l^a\}
 +i\delta_{jm}f^{cex}\{\mathbf T_i^b,\mathbf T_j^x,\mathbf T_k^d,\mathbf T_l^a\}
\nonumber\\*
&+i\delta_{km}f^{dex}\{\mathbf T_i^b,\mathbf T_j^c,\mathbf T_k^x,\mathbf T_l^a\}
 +i\delta_{lm}f^{aex}\{\mathbf T_i^b,\mathbf T_j^c,\mathbf T_k^d,\mathbf T_l^x\}.
\label{eq-quartic-D4-derivation}
\end{align}
When we multiply by $i\varphi^{e}_{abcd}$, the overall $i$ on the left-hand side and the $i$ of the charge commutator combine to $i^2=-1$:
\begin{align}
&i\varphi^{e}_{abcd}\big[\{\mathbf T_i^b,\mathbf T_j^c,\mathbf T_k^d,\mathbf T_l^a\},\mathbf T_m^e\big]
\nonumber\\
&\quad=-\delta_{im}\varphi^{e}_{abcd}f^{bex}\{\mathbf T_i^x,\mathbf T_j^c,\mathbf T_k^d,\mathbf T_l^a\}
 -\delta_{jm}\varphi^{e}_{abcd}f^{cex}\{\mathbf T_i^b,\mathbf T_j^x,\mathbf T_k^d,\mathbf T_l^a\}
\nonumber\\
&\qquad-\delta_{km}\varphi^{e}_{abcd}f^{dex}\{\mathbf T_i^b,\mathbf T_j^c,\mathbf T_k^x,\mathbf T_l^a\}
 -\delta_{lm}\varphi^{e}_{abcd}f^{aex}\{\mathbf T_i^b,\mathbf T_j^c,\mathbf T_k^d,\mathbf T_l^x\}.
\label{eq-quartic-D4-four-terms}
\end{align}
Each term carries one Kronecker delta $\delta_{i'm}$ with $i'\in\{i,j,k,l\}$, so the left-hand side of~\eqref{eq-quartic-fff-T4} vanishes unless $m$ coincides with one of $i,j,k,l$: charges on distinct partons commute.

\paragraph{Step 2: the four color tensors.}
The four terms in~\eqref{eq-quartic-D4-four-terms} carry the color tensors
\begin{align}
f^{abc_1}f^{c_1cc_2}f^{c_2de}f^{bex}
 &=-\operatorname{Tr}_A(F_A^aF_A^cF_A^dF_A^x),
\nonumber\\
f^{abc_1}f^{c_1cc_2}f^{c_2de}f^{cex}
 &=\frac{C_A}{2}f^{abc_1}f^{c_1dx},
\nonumber\\
f^{abc_1}f^{c_1cc_2}f^{c_2de}f^{dex}
 &=C_Af^{abc_1}f^{c_1cx},
\nonumber\\
f^{abc_1}f^{c_1cc_2}f^{c_2de}f^{aex}
 &=\operatorname{Tr}_A(F_A^bF_A^cF_A^dF_A^x).
\label{eq-quartic-fff-T4-kernels}
\end{align}
For the first line, $f^{c_1cc_2}=-f^{cc_1c_2}$, $f^{c_2de}=-f^{dc_2e}$ and $f^{bex}=-f^{xeb}$ give
\begin{align*}
f^{abc_1}f^{c_1cc_2}f^{c_2de}f^{bex}
=(-1)^3f^{abc_1}f^{cc_1c_2}f^{dc_2e}f^{xeb}
=-\operatorname{Tr}_A(F_A^aF_A^cF_A^dF_A^x),
\end{align*}
where the last product is the four-index trace in~\eqref{eq-quartic-D1-adjoint-traces} with $(a,b,c,d)\to(a,c,d,x)$ and the loop indices $(x,y,z,w)\to(b,c_1,c_2,e)$. In the second line the factors with the summed indices $c,c_2,e$ form a triangle; with $f^{c_2de}=-f^{dc_2e}$ and $f^{cex}=-f^{xec}$,
\begin{align*}
f^{c_1cc_2}f^{c_2de}f^{cex}
=f^{c_1cc_2}f^{dc_2e}f^{xec}
=\frac{C_A}{2}f^{c_1dx},
\end{align*}
which is~\eqref{eq-f-contraction-3} with $(a,b,c)\to(c_1,d,x)$ and $(x,y,z)\to(c,c_2,e)$. In the third line, $f^{c_2de}f^{dex}=f^{c_2de}f^{xde}=C_A\delta^{c_2x}$ is the bubble \eqref{eq-f-contraction-2}. For the fourth line, $f^{abc_1}=-f^{bac_1}$, $f^{c_1cc_2}=-f^{cc_1c_2}$, $f^{c_2de}=-f^{dc_2e}$ and $f^{aex}=-f^{xea}$ give
\begin{align*}
f^{abc_1}f^{c_1cc_2}f^{c_2de}f^{aex}
=(-1)^4f^{bac_1}f^{cc_1c_2}f^{dc_2e}f^{xea}
=\operatorname{Tr}_A(F_A^bF_A^cF_A^dF_A^x),
\end{align*}
the four-index trace with $(a,b,c,d)\to(b,c,d,x)$ and $(x,y,z,w)\to(a,c_1,c_2,e)$.

When we substitute these tensors into~\eqref{eq-quartic-D4-four-terms}, the minus sign of the first color tensor cancels the overall minus sign of its term, while the fourth term retains its overall minus sign:
\begin{align}
&i\varphi^{e}_{abcd}\big[\{\mathbf T_i^b,\mathbf T_j^c,\mathbf T_k^d,\mathbf T_l^a\},\mathbf T_m^e\big]
\nonumber\\
&\quad=\delta_{im}\operatorname{Tr}_A(F_A^aF_A^cF_A^dF_A^x)\{\mathbf T_i^x,\mathbf T_j^c,\mathbf T_k^d,\mathbf T_l^a\}
 -\delta_{lm}\operatorname{Tr}_A(F_A^bF_A^cF_A^dF_A^x)\{\mathbf T_i^b,\mathbf T_j^c,\mathbf T_k^d,\mathbf T_l^x\}
\nonumber\\
&\qquad-\frac{C_A}{2}\delta_{jm}f^{abc_1}f^{c_1dx}\{\mathbf T_i^b,\mathbf T_j^x,\mathbf T_k^d,\mathbf T_l^a\}
 -C_A\delta_{km}f^{abc_1}f^{c_1cx}\{\mathbf T_i^b,\mathbf T_j^c,\mathbf T_k^x,\mathbf T_l^a\}.
\label{eq-quartic-D4-kernels-inserted}
\end{align}
The first and fourth terms are ordered adjoint traces, the second and third $ff$ trees.

\paragraph{Step 3: decomposition of the two ordered adjoint traces.}
We apply~\eqref{eq-quartic-adjoint-ring} with $(c_1,c_3,c_2,c_4)\to(a,c,d,x)$ to the first trace and with $(c_1,c_3,c_2,c_4)\to(b,c,d,x)$ to the fourth, renaming its summed letter $x$ to $y$ because $x$ is now a free index. Ordering the indices of the symmetric tensors,
\begin{align}
\operatorname{Tr}_A(F_A^aF_A^cF_A^dF_A^x)
&=\widehat d_A^{acdx}+c_A\delta_3^{acdx}
 -\frac{C_A}{6}\big(f^{cdy}f^{ayx}+f^{acy}f^{dxy}\big),
\nonumber\\*
\operatorname{Tr}_A(F_A^bF_A^cF_A^dF_A^x)
&=\widehat d_A^{bcdx}+c_A\delta_3^{bcdx}
 -\frac{C_A}{6}\big(f^{cdy}f^{byx}+f^{bcy}f^{dxy}\big).
\label{eq-quartic-D4-rings}
\end{align}
The symmetric parts are contracted with braces, so the assignment of their letters to the partons is immaterial. In the first term of~\eqref{eq-quartic-D4-kernels-inserted} the letters $(x,c,d,a)$ sit on $(i,j,k,l)$. In the fourth, the corresponding letters are $(b,c,d,x)$. After relabeling the dummy indices, both terms give $(\widehat d_A^{wxyz}+c_A\delta_3^{wxyz})\{\mathbf T_i^w,\mathbf T_j^x,\mathbf T_k^y,\mathbf T_l^z\}$. With their coefficients $+\delta_{im}$ and $-\delta_{lm}$ they combine into
\begin{align}
(\delta_{im}-\delta_{lm})\big(\widehat d_A^{wxyz}+c_A\delta_3^{wxyz}\big)
 \{\mathbf T_i^w,\mathbf T_j^x,\mathbf T_k^y,\mathbf T_l^z\}.
\label{eq-quartic-D4-symmetric-part}
\end{align}

\paragraph{Step 4: the list of four-charge terms.}
Each $ff$ tree in~\eqref{eq-quartic-D4-kernels-inserted} and \eqref{eq-quartic-D4-rings}, contracted with its brace, is $12\mathbf Q^{\rm sym}_{IKLM}$,~\eqref{eq-quartic-D4-F-def}, for the slot map $(I,K,L,M)$ of the table. The origin column names the term in~\eqref{eq-quartic-D4-kernels-inserted} and, for the two ordered adjoint traces, the first or second tree of the corresponding line in~\eqref{eq-quartic-D4-rings}.
\begin{center}
\small
\begin{tabular}{c|l|c|c|l|c|c}
row & origin & tree & cyclic form & brace & $(I,K,L,M)$ & coefficient \\\hline
1 & term 1, tree 1 & $f^{cdy}f^{ayx}$ & $f^{cdy}f^{yxa}$ & $\{\mathbf T_i^x,\mathbf T_j^c,\mathbf T_k^d,\mathbf T_l^a\}$ & $(j,k,i,l)$ & $-\frac{C_A}{6}\delta_{im}$\\
2 & term 1, tree 2 & $f^{acy}f^{dxy}$ & $f^{acy}f^{ydx}$ & $\{\mathbf T_i^x,\mathbf T_j^c,\mathbf T_k^d,\mathbf T_l^a\}$ & $(l,j,k,i)$ & $-\frac{C_A}{6}\delta_{im}$\\
3 & term 4, tree 1 & $f^{cdy}f^{byx}$ & $f^{cdy}f^{yxb}$ & $\{\mathbf T_i^b,\mathbf T_j^c,\mathbf T_k^d,\mathbf T_l^x\}$ & $(j,k,l,i)$ & $+\frac{C_A}{6}\delta_{lm}$\\
4 & term 4, tree 2 & $f^{bcy}f^{dxy}$ & $f^{bcy}f^{ydx}$ & $\{\mathbf T_i^b,\mathbf T_j^c,\mathbf T_k^d,\mathbf T_l^x\}$ & $(i,j,k,l)$ & $+\frac{C_A}{6}\delta_{lm}$\\
5 & term 2 & $f^{abc_1}f^{c_1dx}$ & $f^{abc_1}f^{c_1dx}$ & $\{\mathbf T_i^b,\mathbf T_j^x,\mathbf T_k^d,\mathbf T_l^a\}$ & $(l,i,k,j)$ & $-\frac{C_A}{2}\delta_{jm}$\\
6 & term 3 & $f^{abc_1}f^{c_1cx}$ & $f^{abc_1}f^{c_1cx}$ & $\{\mathbf T_i^b,\mathbf T_j^c,\mathbf T_k^x,\mathbf T_l^a\}$ & $(l,i,j,k)$ & $-C_A\delta_{km}$
\end{tabular}
\end{center}
Each coefficient is the sign and delta of the term in~\eqref{eq-quartic-D4-kernels-inserted} multiplied by the tree factor. Rows 1 and 2 carry $(+\delta_{im})\times(-\frac{C_A}{6})$, rows 3 and 4 carry $(-\delta_{lm})\times(-\frac{C_A}{6})$, and rows 5 and 6 carry $-\frac{C_A}{2}\delta_{jm}$ and $-C_A\delta_{km}$ directly. For example, the cyclic form $f^{cdy}f^{yxa}$ of row 1 has $(C,D,A,B)=(c,d,x,a)$, and in its brace $c$ sits on $j$, $d$ on $k$, $x$ on $i$ and $a$ on $l$, whence $(I,K,L,M)=(j,k,i,l)$. Collecting~\eqref{eq-quartic-D4-symmetric-part} and the six rows, we obtain the four-charge terms
\begin{align}
&i\varphi^{e}_{abcd}\big[\{\mathbf T_i^b,\mathbf T_j^c,\mathbf T_k^d,\mathbf T_l^a\},\mathbf T_m^e\big]
\nonumber\\
&\quad=(\delta_{im}-\delta_{lm})\big(\widehat d_A^{wxyz}+c_A\delta_3^{wxyz}\big)
 \{\mathbf T_i^w,\mathbf T_j^x,\mathbf T_k^y,\mathbf T_l^z\}
\nonumber\\
&\qquad-2C_A\delta_{im}\big(\mathbf Q^{\rm sym}_{jkil}+\mathbf Q^{\rm sym}_{ljki}\big)
 +2C_A\delta_{lm}\big(\mathbf Q^{\rm sym}_{jkli}+\mathbf Q^{\rm sym}_{ijkl}\big)
 -6C_A\delta_{jm}\mathbf Q^{\rm sym}_{likj}
 -12C_A\delta_{km}\mathbf Q^{\rm sym}_{lijk}.
\label{eq-quartic-D4-intermediate}
\end{align}

\paragraph{Step 5: reduction of the four-charge terms.}
Lemma~\ref{lem-four-charge} for the brace reduces~\eqref{eq-quartic-D4-intermediate}. The $\widehat d_A$ term is already final. By part~(a), with $12c_A=10C_A^2/(N_A+2)$, the trace subtraction gives
\begin{align}
c_A\delta_3^{wxyz}\{\mathbf T_i^w,\mathbf T_j^x,\mathbf T_k^y,\mathbf T_l^z\}
={}&\frac{10C_A^2}{N_A+2}\Bigl(\{\mathbf D_{ij},\mathbf D_{kl}\}
 +\{\mathbf D_{ik},\mathbf D_{jl}\}+\{\mathbf D_{il},\mathbf D_{jk}\}\Bigr)
\nonumber\\
&+\frac{10C_A^3}{N_A+2}\Bigl(
 \delta_{ij}\delta_{kl}\mathbf D_{ik}
 +\delta_{ik}\delta_{jl}\mathbf D_{ij}
 +\delta_{il}\delta_{jk}\mathbf D_{ij}
 -\delta_{ij}\delta_{ik}\mathbf D_{il}
\nonumber\\
&\hspace{6em}
 -\delta_{ij}\delta_{il}\mathbf D_{ik}
 -\delta_{ik}\delta_{il}\mathbf D_{ij}
 -\delta_{jk}\delta_{jl}\mathbf D_{ij}\Bigr),
\label{eq-quartic-D4-trace-part}
\end{align}
to be multiplied by $(\delta_{im}-\delta_{lm})$. By part~(b), the six rows of the table give
\begin{align}
12\mathbf Q^{\rm sym}_{jkil}&=12\mathbf Q_{jkil}+3C_A^2(\delta_{jl}\delta_{ik}-\delta_{ij}\delta_{kl})\mathbf D_{jk},
\nonumber\\
12\mathbf Q^{\rm sym}_{ljki}&=12\mathbf Q_{ljki}+3C_A^2(\delta_{il}\delta_{jk}-\delta_{ij}\delta_{kl})\mathbf D_{jl},
\nonumber\\
12\mathbf Q^{\rm sym}_{jkli}&=12\mathbf Q_{jkli}+3C_A^2(\delta_{ij}\delta_{kl}-\delta_{jl}\delta_{ik})\mathbf D_{jk},
\nonumber\\
12\mathbf Q^{\rm sym}_{ijkl}&=12\mathbf Q_{ijkl}+3C_A^2(\delta_{il}\delta_{jk}-\delta_{ik}\delta_{jl})\mathbf D_{ij},
\nonumber\\
12\mathbf Q^{\rm sym}_{likj}&=12\mathbf Q_{likj}+3C_A^2(\delta_{jl}\delta_{ik}-\delta_{ij}\delta_{kl})\mathbf D_{il},
\nonumber\\
12\mathbf Q^{\rm sym}_{lijk}&=12\mathbf Q_{lijk}+3C_A^2(\delta_{ij}\delta_{kl}-\delta_{ik}\delta_{jl})\mathbf D_{il}.
\label{eq-quartic-D4-six-rows}
\end{align}
With the coefficients in~\eqref{eq-quartic-D4-intermediate}, their quadrupole parts are
\begin{align}
\mathbf S_{\mathbf Q}
=-2C_A\delta_{im}\big(\mathbf Q_{jkil}+\mathbf Q_{ljki}\big)
 +2C_A\delta_{lm}\big(\mathbf Q_{jkli}+\mathbf Q_{ijkl}\big)
 -6C_A\delta_{jm}\mathbf Q_{likj}
 -12C_A\delta_{km}\mathbf Q_{lijk}.
\label{eq-quartic-D4-Q-raw}
\end{align}
By the symmetries \eqref{eq-quadrupole-symmetries}, $\mathbf Q_{ljki}=\mathbf Q_{kilj}=\mathbf Q_{ikjl}$, $\mathbf Q_{jkli}=-\mathbf Q_{jkil}$, $\mathbf Q_{likj}=\mathbf Q_{kjli}=\mathbf Q_{jkil}$ and $\mathbf Q_{lijk}=\mathbf Q_{jkli}=-\mathbf Q_{jkil}$, so that
\begin{align}
\mathbf S_{\mathbf Q}
=-2C_A\delta_{im}\big(\mathbf Q_{jkil}+\mathbf Q_{ikjl}\big)
 +2C_A\delta_{lm}\big(\mathbf Q_{ijkl}-\mathbf Q_{jkil}\big)
 -6C_A\big(\delta_{jm}-2\delta_{km}\big)\mathbf Q_{jkil}.
\label{eq-quartic-D4-Q-sym}
\end{align}
Their dipole parts are the twelve terms
\begin{align}
\mathbf S_{\mathbf D}^{ff}={}&
 -\frac{C_A^3}{2}\delta_{im}\delta_{ik}\delta_{jl}\mathbf D_{jk}
 +\frac{C_A^3}{2}\delta_{im}\delta_{ij}\delta_{kl}\mathbf D_{jk}
 -\frac{C_A^3}{2}\delta_{im}\delta_{il}\delta_{jk}\mathbf D_{jl}
\nonumber\\
&+\frac{C_A^3}{2}\delta_{im}\delta_{ij}\delta_{kl}\mathbf D_{jl}
 +\frac{C_A^3}{2}\delta_{lm}\delta_{ij}\delta_{kl}\mathbf D_{jk}
 -\frac{C_A^3}{2}\delta_{lm}\delta_{ik}\delta_{jl}\mathbf D_{jk}
\nonumber\\
&+\frac{C_A^3}{2}\delta_{lm}\delta_{il}\delta_{jk}\mathbf D_{ij}
 -\frac{C_A^3}{2}\delta_{lm}\delta_{ik}\delta_{jl}\mathbf D_{ij}
 -\frac{3C_A^3}{2}\delta_{jm}\delta_{ik}\delta_{jl}\mathbf D_{il}
\nonumber\\
&+\frac{3C_A^3}{2}\delta_{jm}\delta_{ij}\delta_{kl}\mathbf D_{il}
 -3C_A^3\delta_{km}\delta_{ij}\delta_{kl}\mathbf D_{il}
 +3C_A^3\delta_{km}\delta_{ik}\delta_{jl}\mathbf D_{il},
\label{eq-quartic-D4-row-dipoles}
\end{align}
two from each row of~\eqref{eq-quartic-D4-six-rows}, in its order, with the factors $-\frac{C_A}{6}\delta_{im}\times3C_A^2=-\frac{C_A^3}{2}\delta_{im}$ for rows 1 and 2, $+\frac{C_A^3}{2}\delta_{lm}$ for rows 3 and 4, $-\frac{3C_A^3}{2}\delta_{jm}$ for row 5 and $-3C_A^3\delta_{km}$ for row 6. The trace subtraction contributes the fourteen dipole terms $\mathbf S_{\mathbf D}^{\delta\delta}$, $(\delta_{im}-\delta_{lm})$ times the second line of~\eqref{eq-quartic-D4-trace-part}. Altogether,
\begin{align}
i\varphi^{e}_{abcd}\big[\{\mathbf T_i^b,\mathbf T_j^c,\mathbf T_k^d,\mathbf T_l^a\},\mathbf T_m^e\big]
={}&(\delta_{im}-\delta_{lm})\widehat d_A^{wxyz}\{\mathbf T_i^w,\mathbf T_j^x,\mathbf T_k^y,\mathbf T_l^z\}
 +\mathbf S_{\mathbf Q}
\nonumber\\
&+(\delta_{im}-\delta_{lm})\frac{10C_A^2}{N_A+2}\Bigl(\{\mathbf D_{ij},\mathbf D_{kl}\}
 +\{\mathbf D_{ik},\mathbf D_{jl}\}+\{\mathbf D_{il},\mathbf D_{jk}\}\Bigr)
\nonumber\\
&+\mathbf S_{\mathbf D}^{\delta\delta}+\mathbf S_{\mathbf D}^{ff}.
\label{eq-quartic-D4-reduced}
\end{align}

\paragraph{Step 6: the dipoles.}
Each of the $26$ dipole terms of $\mathbf S_{\mathbf D}^{\delta\delta}+\mathbf S_{\mathbf D}^{ff}$ carries three Kronecker deltas, one of them $\delta_{i'm}$, which merge the five labels into two blocks. The support of each term is one of the $15$ two-block set partitions of $\{i,j,k,l,m\}$, and the dipole connects the two blocks. In the canonical form of appendix~\ref{app-quartic-D1}, terms with the same support add. The trace-subtraction terms come in pairs $\pm\frac{10C_A^3}{N_A+2}$ with $\delta_{im}$ and $\delta_{lm}$. Three of the seven supports of the second line of~\eqref{eq-quartic-D4-trace-part}, $\delta_{il}\delta_{jk}\mathbf D_{ij}$ (support $\{i,l,m\}\{j,k\}$), $\delta_{ij}\delta_{il}\mathbf D_{ik}$ (support $\{i,j,l,m\}\{k\}$) and $\delta_{ik}\delta_{il}\mathbf D_{ij}$ (support $\{i,k,l,m\}\{j\}$), are invariant under $i\leftrightarrow l$ once $\delta_{im}$ or $\delta_{lm}$ is attached. The two members of each pair cancel on these supports. The other eight trace-subtraction terms and the twelve $ff$ terms are, by support and in units of $C_A^3$,
\begin{center}
\small
\setlength{\tabcolsep}{4pt}
\begin{tabular}{l|l|c|l|c}
support & dipole & trace subtraction & $ff$ rows & total \\\hline
$\{i,k,m\}\{j,l\}$ & $\delta_{im}\delta_{ik}\delta_{jl}\mathbf D_{ij}$ & $+\frac{10}{N_A+2}$ & $-\frac12$ (row 1), $+3$ (row 6) & $+\frac52+\frac{10}{N_A+2}$\\
$\{i,j,m\}\{k,l\}$ & $\delta_{im}\delta_{ij}\delta_{kl}\mathbf D_{ik}$ & $+\frac{10}{N_A+2}$ & $+\frac12$ (row 1), $+\frac12$ (row 2), $+\frac32$ (row 5) & $+\frac52+\frac{10}{N_A+2}$\\
$\{i,k\}\{j,l,m\}$ & $\delta_{lm}\delta_{ik}\delta_{jl}\mathbf D_{ij}$ & $-\frac{10}{N_A+2}$ & $-\frac12$ (row 3), $-\frac12$ (row 4), $-\frac32$ (row 5) & $-\frac52-\frac{10}{N_A+2}$\\
$\{i,j\}\{k,l,m\}$ & $\delta_{lm}\delta_{ij}\delta_{kl}\mathbf D_{ik}$ & $-\frac{10}{N_A+2}$ & $+\frac12$ (row 3), $-3$ (row 6) & $-\frac52-\frac{10}{N_A+2}$\\
$\{i,l,m\}\{j,k\}$ & $\delta_{im}\delta_{il}\delta_{jk}\mathbf D_{ij}$ & $0$ & $-\frac12$ (row 2), $+\frac12$ (row 4) & $0$\\
$\{i,j,k\}\{l,m\}$ & $\delta_{lm}\delta_{ij}\delta_{ik}\mathbf D_{il}$ & $+\frac{10}{N_A+2}$ & --- & $+\frac{10}{N_A+2}$\\
$\{i,j,k,m\}\{l\}$ & $\delta_{im}\delta_{ij}\delta_{ik}\mathbf D_{il}$ & $-\frac{10}{N_A+2}$ & --- & $-\frac{10}{N_A+2}$\\
$\{i\}\{j,k,l,m\}$ & $\delta_{jm}\delta_{jk}\delta_{jl}\mathbf D_{ij}$ & $+\frac{10}{N_A+2}$ & --- & $+\frac{10}{N_A+2}$\\
$\{i,m\}\{j,k,l\}$ & $\delta_{im}\delta_{jk}\delta_{jl}\mathbf D_{ij}$ & $-\frac{10}{N_A+2}$ & --- & $-\frac{10}{N_A+2}$
\end{tabular}
\end{center}
In the $ff$ column, delta transitivity identifies the dipoles in~\eqref{eq-quartic-D4-row-dipoles} with the dipole of the second column: $\mathbf D_{jk}$ (row 1) and $\mathbf D_{il}$ (row 6) on $\{i,k,m\}\{j,l\}$; $\mathbf D_{jk}$ (row 1), $\mathbf D_{jl}$ (row 2) and $\mathbf D_{il}$ (row 5) on $\{i,j,m\}\{k,l\}$; $\mathbf D_{jk}$ (row 3), $\mathbf D_{ij}$ (row 4) and $\mathbf D_{il}$ (row 5) on $\{i,k\}\{j,l,m\}$; $\mathbf D_{jk}$ (row 3) and $\mathbf D_{il}$ (row 6) on $\{i,j\}\{k,l,m\}$; $\mathbf D_{jl}$ (row 2) and $\mathbf D_{ij}$ (row 4) on $\{i,l,m\}\{j,k\}$. The six remaining two-block supports, $\{i,l\}\{j,k,m\}$, $\{i,j,l\}\{k,m\}$, $\{i,k,l\}\{j,m\}$, $\{i,j,l,m\}\{k\}$, $\{i,k,l,m\}\{j\}$ and $\{i,j,k,l\}\{m\}$, receive no $ff$ term. The trace subtraction supplies only the canceling pairs on $\{i,j,l,m\}\{k\}$ and $\{i,k,l,m\}\{j\}$. Of the six supports, the first five have $i=l$, where the left-hand side vanishes (step~7), and the last has $m$ distinct from $i,j,k,l$. The dipole content in~\eqref{eq-quartic-D4-reduced} is therefore
\begin{align}
\mathbf S_{\mathbf D}^{\delta\delta}+\mathbf S_{\mathbf D}^{ff}
={}&C_A^3\Big(\frac52+\frac{10}{N_A+2}\Big)
 \Big(\delta_{im}\delta_{ik}\delta_{jl}\mathbf D_{ij}
 +\delta_{im}\delta_{ij}\delta_{kl}\mathbf D_{ik}
 -\delta_{lm}\delta_{ik}\delta_{jl}\mathbf D_{ij}
 -\delta_{lm}\delta_{ij}\delta_{kl}\mathbf D_{ik}\Big)
\nonumber\\*
&+\frac{10C_A^3}{N_A+2}
 \Big(\delta_{lm}\delta_{ij}\delta_{ik}\mathbf D_{il}
 -\delta_{im}\delta_{ij}\delta_{ik}\mathbf D_{il}
 +\delta_{jm}\delta_{jk}\delta_{jl}\mathbf D_{ij}
 -\delta_{im}\delta_{jk}\delta_{jl}\mathbf D_{ij}\Big).
\label{eq-quartic-D4-dipoles-collected}
\end{align}
Equation~\eqref{eq-quartic-D4-dipoles-collected} is the difference between a sum of dipole terms and its $i\leftrightarrow l$ image. We group the representative terms into two sums,
\begin{align}
\mathbf V_{\mathbf D}
=C_A^3\Big(\frac52+\frac{10}{N_A+2}\Big)\delta_{im}
 \Bigl(\delta_{ik}\delta_{jl}\mathbf D_{ij}+\delta_{ij}\delta_{kl}\mathbf D_{ik}\Bigr)
 +\frac{10C_A^3}{N_A+2}\Bigl(\delta_{ij}\delta_{ik}\delta_{lm}\mathbf D_{il}
 +\delta_{jk}\delta_{jl}\delta_{jm}\mathbf D_{ij}\Bigr).
\label{eq-quartic-D4-XD}
\end{align}
Under $i\leftrightarrow l$ and delta transitivity, the images of their four terms are $\delta_{lm}\delta_{kl}\delta_{ij}\mathbf D_{jl}=\delta_{lm}\delta_{ij}\delta_{kl}\mathbf D_{ik}$, $\delta_{lm}\delta_{jl}\delta_{ik}\mathbf D_{kl}=\delta_{lm}\delta_{ik}\delta_{jl}\mathbf D_{ij}$, $\delta_{jl}\delta_{kl}\delta_{im}\mathbf D_{il}=\delta_{im}\delta_{jk}\delta_{jl}\mathbf D_{ij}$ and $\delta_{jk}\delta_{ij}\delta_{jm}\mathbf D_{jl}=\delta_{im}\delta_{ij}\delta_{ik}\mathbf D_{il}$. Comparing with~\eqref{eq-quartic-D4-dipoles-collected},
\begin{align}
\mathbf S_{\mathbf D}^{\delta\delta}+\mathbf S_{\mathbf D}^{ff}
=\mathbf V_{\mathbf D}-\mathbf V_{\mathbf D}^{(i\leftrightarrow l)},
\label{eq-quartic-D4-XD-check}
\end{align}
term by term. The terms $\mathbf V_{\mathbf D}$ give the two groups of dipole representatives in~\eqref{eq-quartic-fff-T4}: one from each pair of supports exchanged by $i\leftrightarrow l$, which is why $\delta_{ij}\delta_{ik}\delta_{lm}\mathbf D_{il}$ carries $\delta_{lm}$ rather than $\delta_{im}$.

\paragraph{Step 7: antisymmetry under $i\leftrightarrow l$ and the representative terms.}
The left-hand side of~\eqref{eq-quartic-fff-T4} is odd under $i\leftrightarrow l$. The exchange gives $i\varphi^{e}_{abcd}[\{\mathbf T_l^b,\mathbf T_j^c,\mathbf T_k^d,\mathbf T_i^a\},\mathbf T_m^e]$, and renaming the summed letters $a\leftrightarrow b$ restores the brace $\{\mathbf T_i^b,\mathbf T_j^c,\mathbf T_k^d,\mathbf T_l^a\}$ with the chain $\varphi^{e}_{bacd}=f^{bac_1}f^{c_1cc_2}f^{c_2de}=-\varphi^{e}_{abcd}$. Hence the right-hand side has the form $\mathbf V-\mathbf V^{(i\leftrightarrow l)}$, and both sides vanish for $i=l$; in~\eqref{eq-quartic-fff-T4} the final term $-(i\leftrightarrow l)$ subtracts the image of all preceding terms. We choose
\begin{align}
\mathbf V={}&\delta_{im}\widehat d_A^{wxyz}\{\mathbf T_i^w,\mathbf T_j^x,\mathbf T_k^y,\mathbf T_l^z\}
 +\mathbf V_{\mathbf Q}
\nonumber\\*
&+\frac{10C_A^2}{N_A+2}\delta_{im}\Bigl(\{\mathbf D_{ij},\mathbf D_{kl}\}
 +\{\mathbf D_{ik},\mathbf D_{jl}\}+\{\mathbf D_{il},\mathbf D_{jk}\}\Bigr)
 +\mathbf V_{\mathbf D},
\label{eq-quartic-D4-seeds}
\end{align}
with $\mathbf V_{\mathbf D}$ defined in~\eqref{eq-quartic-D4-XD} and the quadrupole representative terms $\mathbf V_{\mathbf Q}$ of step~8. The $\widehat d_A$ and $\{\mathbf D,\mathbf D\}$ terms in~\eqref{eq-quartic-D4-reduced} are $(\delta_{im}-\delta_{lm})$ times an operator symmetric under $i\leftrightarrow l$: the $\widehat d_A$ brace because $\widehat d_A$ and the brace are symmetric, and the sum of the three dipole anticommutators because $i\leftrightarrow l$ exchanges $\{\mathbf D_{ij},\mathbf D_{kl}\}$ and $\{\mathbf D_{ik},\mathbf D_{jl}\}$ and fixes $\{\mathbf D_{il},\mathbf D_{jk}\}$. Both are therefore the $\delta_{im}$ terms in~\eqref{eq-quartic-D4-seeds} minus their images, and the dipoles were matched in~\eqref{eq-quartic-D4-XD-check}.

\paragraph{Step 8: the quadrupoles and the Jacobi relation.}
The quadrupole Jacobi relation~\eqref{eq-quadrupole-jacobi}, $\mathbf Q_{jkil}=\mathbf Q_{ikjl}-\mathbf Q_{ijkl}$, eliminates $\mathbf Q_{jkil}$ from the $\delta_{im}$ and $\delta_{lm}$ terms in~\eqref{eq-quartic-D4-Q-sym} in favor of the two orderings with the first label $i$:
\begin{align}
-2C_A\delta_{im}\big(\mathbf Q_{jkil}+\mathbf Q_{ikjl}\big)
&=-2C_A\delta_{im}\big(2\mathbf Q_{ikjl}-\mathbf Q_{ijkl}\big)
=2C_A\delta_{im}\big(\mathbf Q_{ijkl}-2\mathbf Q_{ikjl}\big),
\nonumber\\*
2C_A\delta_{lm}\big(\mathbf Q_{ijkl}-\mathbf Q_{jkil}\big)
&=2C_A\delta_{lm}\big(2\mathbf Q_{ijkl}-\mathbf Q_{ikjl}\big),
\label{eq-quartic-D4-Q-jacobi}
\end{align}
so that
\begin{align}
\mathbf S_{\mathbf Q}
=2C_A\delta_{im}\big(\mathbf Q_{ijkl}-2\mathbf Q_{ikjl}\big)
 +2C_A\delta_{lm}\big(2\mathbf Q_{ijkl}-\mathbf Q_{ikjl}\big)
 -6C_A\big(\delta_{jm}-2\delta_{km}\big)\mathbf Q_{jkil}.
\label{eq-quartic-D4-Q-final}
\end{align}
Take the quadrupole representative terms
\begin{align}
\mathbf V_{\mathbf Q}
=C_A\Bigl(2\delta_{im}\big(\mathbf Q_{ijkl}-2\mathbf Q_{ikjl}\big)
 -3\big(\delta_{jm}-2\delta_{km}\big)\mathbf Q_{jkil}\Bigr).
\label{eq-quartic-D4-Q-seeds}
\end{align}
Under $i\leftrightarrow l$, by~\eqref{eq-quadrupole-symmetries}, $\mathbf Q_{ljki}=\mathbf Q_{ikjl}$, $\mathbf Q_{lkji}=\mathbf Q_{ijkl}$ and $\mathbf Q_{jkli}=-\mathbf Q_{jkil}$, so
\begin{align}
\mathbf V_{\mathbf Q}^{(i\leftrightarrow l)}
=C_A\Bigl(2\delta_{lm}\big(\mathbf Q_{ikjl}-2\mathbf Q_{ijkl}\big)
 +3\big(\delta_{jm}-2\delta_{km}\big)\mathbf Q_{jkil}\Bigr),
\label{eq-quartic-D4-Q-image}
\end{align}
and $\mathbf V_{\mathbf Q}-\mathbf V_{\mathbf Q}^{(i\leftrightarrow l)}$ is~\eqref{eq-quartic-D4-Q-final}. The supports $\delta_{jm}$ and $\delta_{km}$ are self-conjugate under $i\leftrightarrow l$. There the representative term $-3(\delta_{jm}-2\delta_{km})\mathbf Q_{jkil}$ carries half of the coefficient $-6(\delta_{jm}-2\delta_{km})$ in~\eqref{eq-quartic-D4-Q-final}, and the subtracted image supplies the other half through $\mathbf Q_{jkli}=-\mathbf Q_{jkil}$. Inserting~\eqref{eq-quartic-D4-Q-seeds} into~\eqref{eq-quartic-D4-seeds} gives the representative terms in~\eqref{eq-quartic-fff-T4}, whose right-hand side is thereby reproduced term by term. Every step holds for arbitrary coincidences of the five labels, and the dipoles were collected support by support. On the simplest support, $m=i$ with $i,j,k,l$ pairwise distinct, only the $\delta_{im}$ representative terms contribute, and the value is $\widehat d_A^{wxyz}\{\mathbf T_i^w,\mathbf T_j^x,\mathbf T_k^y,\mathbf T_l^z\}+2C_A(\mathbf Q_{ijkl}-2\mathbf Q_{ikjl})+\frac{10C_A^2}{N_A+2}\big(\{\mathbf D_{ij},\mathbf D_{kl}\}+\{\mathbf D_{ik},\mathbf D_{jl}\}+\{\mathbf D_{il},\mathbf D_{jk}\}\big)$.

\subsection{The split--split pairing \texorpdfstring{$ff\mathbf{T}\mathbf{T}\otimes ff\mathbf{T}\mathbf{T}$}{ffTT x ffTT} and the two box contractions}
\label{app-quartic-D5}
The color tensors in~\eqref{eq-quartic-ff-split-split}, \eqref{eq-quartic-fff-fTTT-box} and \eqref{eq-quartic-ff-ff-adjacent-box} are boxes of four structure constants, that is, ordered adjoint traces. Each proof decomposes the trace by~\eqref{eq-quartic-adjoint-ring} and reduces its symmetric part and its two $ff$ trees by lemma~\ref{lem-four-charge}, for the anticommutator of anticommutators or the $3+1$ brace. For~\eqref{eq-quartic-ff-split-split}, with the box written as an ordered adjoint trace by~\eqref{eq-quartic-D2-ring-trace}, we write
\begin{align}
\mathcal{L}_{ijkl}\equiv{}&
f^{abc_1}f^{cdc_2}f^{bcc_3}f^{dac_4}\Big\{\{\mathbf{T}_i^{c_1},\mathbf{T}_j^{c_2}\},
          \{\mathbf{T}_k^{c_3},\mathbf{T}_l^{c_4}\}\Big\}
\nonumber\\*
={}&\operatorname{Tr}_A(F_A^{c_1}F_A^{c_3}F_A^{c_2}F_A^{c_4})\Big\{\{\mathbf{T}_i^{c_1},\mathbf{T}_j^{c_2}\},
          \{\mathbf{T}_k^{c_3},\mathbf{T}_l^{c_4}\}\Big\}.
\label{eq-quartic-D5-lhs}
\end{align}

\paragraph{Step 1: decomposition of the box.}
The two indices $c_1,c_2$ of the first anticommutator sit opposite each other in the trace, and so do $c_3,c_4$. The decomposition~\eqref{eq-quartic-adjoint-ring}, with $\delta_3$ and $c_A$ defined in~\eqref{eq-quartic-primitive-adjoint}, splits the box into three parts,
\begin{align}
\operatorname{Tr}_A(F_A^{c_1}F_A^{c_3}F_A^{c_2}F_A^{c_4})
=\widehat{d}_A^{c_1c_2c_3c_4}
 +c_A\,\delta_3^{c_1c_2c_3c_4}
 -\frac{C_A}{6}\big(f^{c_3c_2x}f^{c_1xc_4}+f^{c_1c_3x}f^{c_2c_4x}\big),
\label{eq-quartic-D5-kernel-split}
\end{align}
and correspondingly
\begin{align}
\mathcal{L}_{ijkl}
=\mathcal{L}^{(\widehat{d})}_{ijkl}
+\mathcal{L}^{(\delta)}_{ijkl}
+\mathcal{L}^{(ff)}_{ijkl},
\label{eq-quartic-D5-three-parts}
\end{align}
the contractions of the three parts with the anticommutator of anticommutators.

\paragraph{Step 2: the symmetric parts.}
Lemma~\ref{lem-four-charge}(a) for the anticommutator of anticommutators, with the factor $\tfrac13$, gives the primitive part
\begin{align}
\mathcal{L}^{(\widehat{d})}_{ijkl}
=\frac{1}{3}\widehat{d}_A^{wxyz}
 \{\mathbf{T}_i^w,\mathbf{T}_j^x,\mathbf{T}_k^y,\mathbf{T}_l^z\},
\label{eq-quartic-D5-dA-part}
\end{align}
and, by~\eqref{eq-quartic-four-charge-sym} at $|\mathcal U|=8$, the trace subtraction
\begin{align}
\mathcal{L}^{(\delta)}_{ijkl}
&=\frac{c_A}{3}\,\delta_3^{c_1c_2c_3c_4}\{\mathbf{T}_i^{c_1},\mathbf{T}_j^{c_2},\mathbf{T}_k^{c_3},\mathbf{T}_l^{c_4}\}
\nonumber\\*
&=4c_A\Big(
 \{\mathbf{D}_{ij},\mathbf{D}_{kl}\}
 +\{\mathbf{D}_{ik},\mathbf{D}_{jl}\}
 +\{\mathbf{D}_{il},\mathbf{D}_{jk}\}
 +C_A\,\Xi_{ijkl}\Big)
\nonumber\\*
&=\frac{10C_A^2}{3(N_A+2)}\Big(
 \{\mathbf{D}_{ij},\mathbf{D}_{kl}\}
 +\{\mathbf{D}_{ik},\mathbf{D}_{jl}\}
 +\{\mathbf{D}_{il},\mathbf{D}_{jk}\}\Big)
 +\frac{10C_A^3}{3(N_A+2)}\,\Xi_{ijkl},
\label{eq-quartic-D5-delta-part}
\end{align}
where $4c_A=10C_A^2/(3(N_A+2))$ and $\Xi_{ijkl}$ is~\eqref{eq-quartic-D5-seven-term}.

\paragraph{Step 3: the two $ff$ trees.}
In both trees in~\eqref{eq-quartic-D5-kernel-split}, each inner anticommutator carries one index of each structure constant. The first tree, $f^{c_3c_2x}f^{c_1xc_4}=f^{c_2c_3x}f^{xc_1c_4}$ (two sign changes), has $(C,D,E,A,B)=(c_2,c_3,x,c_1,c_4)$ and the slot map $(I,K,L,M)=(j,k,i,l)$. The second, $f^{c_1c_3x}f^{c_2c_4x}=f^{c_1c_3x}f^{xc_2c_4}$ (cyclic), has $(C,D,E,A,B)=(c_1,c_3,x,c_2,c_4)$ and the slot map $(i,k,j,l)$. Lemma~\ref{lem-four-charge}(b) gives
\begin{align}
f^{c_2c_3x}f^{xc_1c_4}
 \Big\{\{\mathbf{T}_i^{c_1},\mathbf{T}_j^{c_2}\},\{\mathbf{T}_k^{c_3},\mathbf{T}_l^{c_4}\}\Big\}
={}&4\mathbf{Q}_{jkil}
 +C_A^2\Bigl(
   (\delta_{ij}\delta_{jl}+\delta_{ik}\delta_{kl}
        -\delta_{ij}\delta_{kl})\mathbf{D}_{jk}
\nonumber\\
&+\delta_{jk}(\delta_{jl}-2\delta_{il})\mathbf{D}_{ij}
   +\delta_{ij}\delta_{jk}\mathbf{D}_{jl}\Bigr),
\label{eq-quartic-D5-instance-A}\\
f^{c_1c_3x}f^{xc_2c_4}
 \Big\{\{\mathbf{T}_i^{c_1},\mathbf{T}_j^{c_2}\},\{\mathbf{T}_k^{c_3},\mathbf{T}_l^{c_4}\}\Big\}
={}&4\mathbf{Q}_{ikjl}
 +C_A^2\Bigl(
   (\delta_{ij}\delta_{il}+\delta_{jk}\delta_{kl}
        -\delta_{ij}\delta_{kl})\mathbf{D}_{ik}
\nonumber\\
&+\delta_{ik}(\delta_{il}-2\delta_{jl})\mathbf{D}_{ij}
   +\delta_{ij}\delta_{ik}\mathbf{D}_{il}\Bigr).
\label{eq-quartic-D5-instance-B}
\end{align}
Appendix~\ref{app-four-charge-sym} reads the first tree with $(c,d,e,a,b)\to(c_3,c_2,x,c_4,c_1)$. This reading differs from the one used here by the simultaneous exchange $c\leftrightarrow d$, $a\leftrightarrow b$, which leaves $f^{cde}f^{eab}$ invariant, and has the slot map $(k,j,l,i)$. The right-hand side of~\eqref{eq-quartic-D5-template} at $(k,j,l,i)$ equals that at $(j,k,i,l)$ by the symmetries~\eqref{eq-quadrupole-symmetries} and delta transitivity. When we multiply the sum of the two instances by $-C_A/6$, the quadrupole terms give
\begin{align}
-\frac{C_A}{6}\newcdot4\big(\mathbf{Q}_{jkil}+\mathbf{Q}_{ikjl}\big)
=-\frac{2C_A}{3}\big(\mathbf{Q}_{jkil}+\mathbf{Q}_{ikjl}\big).
\label{eq-quartic-D5-ff-quadrupoles}
\end{align}
In the canonical form, the twelve dipole terms of the two instances contribute by support as in the following table. The columns of the instances are in units of $C_A^2$; the column $\mathcal L^{(ff)}$, $-\frac{C_A}{6}$ times their sum, and the total with~\eqref{eq-quartic-D5-delta-part} are in units of $C_A^3$.
\begin{center}
\renewcommand{\arraystretch}{1.3}
\begin{tabular}{l|c|c|c|l}
dipole term & \eqref{eq-quartic-D5-instance-A} & \eqref{eq-quartic-D5-instance-B} & $\mathcal L^{(ff)}$ & total \\\hline
$\delta_{ij}\delta_{kl}\mathbf D_{ik}$ & $-1$ & $-1$ & $+\frac13$ & $+\frac13+\frac{10}{3(N_A+2)}$\\
$\delta_{ik}\delta_{jl}\mathbf D_{ij}$ & $0$ & $-2$ & $+\frac13$ & $+\frac13+\frac{10}{3(N_A+2)}$\\
$\delta_{il}\delta_{jk}\mathbf D_{ij}$ & $-2$ & $0$ & $+\frac13$ & $+\frac13+\frac{10}{3(N_A+2)}$\\
$\delta_{ij}\delta_{ik}\mathbf D_{il}$ & $+1$ & $+1$ & $-\frac13$ & $-\frac13-\frac{10}{3(N_A+2)}$\\
$\delta_{ij}\delta_{il}\mathbf D_{ik}$ & $+1$ & $+1$ & $-\frac13$ & $-\frac13-\frac{10}{3(N_A+2)}$\\
$\delta_{ik}\delta_{il}\mathbf D_{ij}$ & $+1$ & $+1$ & $-\frac13$ & $-\frac13-\frac{10}{3(N_A+2)}$\\
$\delta_{jk}\delta_{jl}\mathbf D_{ij}$ & $+1$ & $+1$ & $-\frac13$ & $-\frac13-\frac{10}{3(N_A+2)}$
\end{tabular}
\end{center}
Every support receives $\pm2$ from the two instances together, $-2$ times its sign in $\Xi_{ijkl}$:
\begin{align}
&C_A^2\Big[\text{dipoles in \eqref{eq-quartic-D5-instance-A}}
 +\text{dipoles in \eqref{eq-quartic-D5-instance-B}}\Big]
\nonumber\\
&\quad=2C_A^2\Big(
 \delta_{ij}\delta_{il}\mathbf{D}_{ik}
 +\delta_{ik}\delta_{il}\mathbf{D}_{ij}
 -\delta_{ij}\delta_{kl}\mathbf{D}_{ik}
 +\delta_{jk}\delta_{jl}\mathbf{D}_{ij}
 -\delta_{il}\delta_{jk}\mathbf{D}_{ij}
 +\delta_{ij}\delta_{ik}\mathbf{D}_{il}
 -\delta_{ik}\delta_{jl}\mathbf{D}_{ij}\Big)
\nonumber\\
&\quad=-2C_A^2\,\Xi_{ijkl},
\label{eq-quartic-D5-ff-dipoles}
\end{align}
with $\Xi_{ijkl}$ defined in~\eqref{eq-quartic-D5-seven-term}. Collecting~\eqref{eq-quartic-D5-ff-quadrupoles} and \eqref{eq-quartic-D5-ff-dipoles},
\begin{align}
\mathcal{L}^{(ff)}_{ijkl}
&=-\frac{C_A}{6}\big(f^{c_3c_2x}f^{c_1xc_4}+f^{c_1c_3x}f^{c_2c_4x}\big)
 \Big\{\{\mathbf{T}_i^{c_1},\mathbf{T}_j^{c_2}\},\{\mathbf{T}_k^{c_3},\mathbf{T}_l^{c_4}\}\Big\}
\nonumber\\*
&=-\frac{2C_A}{3}\big(\mathbf{Q}_{jkil}+\mathbf{Q}_{ikjl}\big)
 +\frac{C_A^3}{3}\,\Xi_{ijkl}.
\label{eq-quartic-D5-ff-part}
\end{align}

\paragraph{Assembly.}
When we insert~\eqref{eq-quartic-D5-dA-part}, \eqref{eq-quartic-D5-delta-part} and \eqref{eq-quartic-D5-ff-part} into~\eqref{eq-quartic-D5-three-parts}, the dipole combination $\Xi_{ijkl}$ receives $\frac{10C_A^3}{3(N_A+2)}$ from the trace subtraction and $\frac{C_A^3}{3}$ from the two trees:
\begin{align}
\mathcal{L}_{ijkl}
={}&\frac{1}{3}\widehat{d}_A^{wxyz}
 \{\mathbf{T}_i^w,\mathbf{T}_j^x,\mathbf{T}_k^y,\mathbf{T}_l^z\}
 -\frac{2C_A}{3}\big(\mathbf{Q}_{jkil}+\mathbf{Q}_{ikjl}\big)
\nonumber\\*
&+\frac{10C_A^2}{3(N_A+2)}\Bigl(
 \{\mathbf{D}_{ij},\mathbf{D}_{kl}\}
 +\{\mathbf{D}_{ik},\mathbf{D}_{jl}\}
 +\{\mathbf{D}_{il},\mathbf{D}_{jk}\}\Bigr)
 +\Big(\frac{C_A^3}{3}+\frac{10C_A^3}{3(N_A+2)}\Big)\Xi_{ijkl},
\label{eq-quartic-D5-assembled}
\end{align}
and $\frac{C_A^3}{3}+\frac{10C_A^3}{3(N_A+2)}=\frac{C_A^3}{3}\big(1+\frac{10}{N_A+2}\big)$. With the second line of~\eqref{eq-quartic-D5-seven-term} for $\Xi_{ijkl}$, this is~\eqref{eq-quartic-ff-split-split}.

\paragraph{Equation~\eqref{eq-quartic-fff-fTTT-box}: the $3+1$ box.}
We write the left-hand side as
\begin{align}
\mathcal{L}^{\mathrm{box}}_{ijkl}\equiv
K_{\rm box}^{c_3acc_4}\Big\{\mathbf{T}_i^{c_3},\{\mathbf{T}_j^a,\mathbf{T}_k^c,\mathbf{T}_l^{c_4}\}\Big\},
\qquad
K_{\rm box}^{c_3acc_4}\equiv f^{abc_1}f^{c_1cc_2}f^{c_2dc_3}f^{bdc_4},
\label{eq-quartic-D9-N3-lhs}
\end{align}
and follow the three steps of the proof of~\eqref{eq-quartic-ff-split-split}.

\emph{Step 1.} The summed indices $c_1$ (first and second factors), $c_2$ (second and third), $d$ (third and fourth) and $b$ (fourth and first) close into one loop. Writing each factor with its free index first and its loop indices in loop order, we obtain $f^{c_1cc_2}=-f^{cc_1c_2}$, $f^{c_2dc_3}=f^{c_3c_2d}$ and $f^{bdc_4}=-f^{c_4db}$, so that
\begin{align}
K_{\rm box}^{c_3acc_4}=f^{abc_1}f^{cc_1c_2}f^{c_3c_2d}f^{c_4db}=\operatorname{Tr}_A(F_A^aF_A^cF_A^{c_3}F_A^{c_4}),
\label{eq-quartic-D9-N3-trace}
\end{align}
the four-index trace in~\eqref{eq-quartic-D1-adjoint-traces} with $(a,b,c,d)\to(a,c,c_3,c_4)$ and loop indices $(x,y,z,w)\to(b,c_1,c_2,d)$. The charges $\mathbf{T}_j^a,\mathbf{T}_k^c,\mathbf{T}_i^{c_3},\mathbf{T}_l^{c_4}$ sit around the box in the cyclic order $(j,k,i,l)$, which by cyclicity and reversal is the order $(i,k,j,l)$ in~\eqref{eq-quartic-D5-lhs}: $K_{\rm box}$ is the split--split box tensor with $(c_1,c_3,c_2,c_4)\to(a,c,c_3,c_4)$, and~\eqref{eq-quartic-adjoint-ring} gives
\begin{align}
K_{\rm box}^{c_3acc_4}=\widehat{d}_A^{c_3acc_4}+c_A\delta_3^{c_3acc_4}
-\frac{C_A}{6}\big(f^{cc_3x}f^{axc_4}+f^{acx}f^{c_3c_4x}\big),
\label{eq-quartic-D9-N3-split}
\end{align}
and correspondingly $\mathcal{L}^{\mathrm{box}}=\mathcal{L}^{(\widehat{d})}+\mathcal{L}^{(\delta)}+\mathcal{L}^{(ff)}$.

\emph{Step 2.} The $3+1$ brace $\{\mathbf{T}_i^{c_3},\{\mathbf{T}_j^a,\mathbf{T}_k^c,\mathbf{T}_l^{c_4}\}\}$ is a sum of $2\cdot3!=12$ of the $24$ words of the fourfold brace, and lemma~\ref{lem-four-charge}(a) gives
\begin{align}
\tau^{c_3acc_4}\Big\{\mathbf{T}_i^{c_3},\{\mathbf{T}_j^a,\mathbf{T}_k^c,\mathbf{T}_l^{c_4}\}\Big\}
=12\,\tau^{c_3acc_4}\mathbf{T}_i^{c_3}\mathbf{T}_j^a\mathbf{T}_k^c\mathbf{T}_l^{c_4}
=\frac{1}{2}\,\tau^{c_3acc_4}\{\mathbf{T}_i^{c_3},\mathbf{T}_j^a,\mathbf{T}_k^c,\mathbf{T}_l^{c_4}\},
\label{eq-quartic-D9-one-half}
\end{align}
where the factor $\tfrac12$ replaces the $\tfrac13$ of an anticommutator of two anticommutators. For $\tau=\widehat{d}_A$ and $\tau=\delta_3$, with~\eqref{eq-quartic-trace-dipoles},
\begin{align}
\mathcal{L}^{(\widehat{d})}
&=\frac{1}{2}\widehat{d}_A^{wxyz}
 \{\mathbf{T}_i^w,\mathbf{T}_j^x,\mathbf{T}_k^y,\mathbf{T}_l^z\},
\nonumber\\*
\mathcal{L}^{(\delta)}
&=\frac{c_A}{2}\,\delta_3^{wxyz}\{\mathbf{T}_i^w,\mathbf{T}_j^x,\mathbf{T}_k^y,\mathbf{T}_l^z\}
=6c_A\Big(
 \{\mathbf{D}_{ij},\mathbf{D}_{kl}\}
 +\{\mathbf{D}_{ik},\mathbf{D}_{jl}\}
 +\{\mathbf{D}_{il},\mathbf{D}_{jk}\}\Big)
 +6c_A C_A\,\Xi_{ijkl},
\label{eq-quartic-D9-N3-sym}
\end{align}
with $6c_A=5C_A^2/(N_A+2)$.

\emph{Step 3.} The first tree, $f^{cc_3x}f^{axc_4}=f^{c_4ax}f^{xcc_3}$ (both factors cyclic), has $(C,D,E,A,B)=(c_4,a,x,c,c_3)$, with $B=c_3$ on the single charge $\mathbf T_i$, and the slot map $(I,K,L,M)=(l,j,k,i)$. The second, $f^{acx}f^{c_3c_4x}=-f^{acx}f^{xc_4c_3}$, carries a minus sign and has $(C,D,E,A,B)=(a,c,x,c_4,c_3)$ and the slot map $(j,k,l,i)$. Lemma~\ref{lem-four-charge}(b), with $\mathbf{Q}_{ljki}=\mathbf{Q}_{ikjl}$ by the symmetries~\eqref{eq-quadrupole-symmetries} and $\mathbf{Q}_{jkli}=-\mathbf{Q}_{iljk}=\mathbf{Q}_{ijkl}-\mathbf{Q}_{ikjl}$ by the Jacobi relation~\eqref{eq-quadrupole-jacobi}, gives
\begin{align}
f^{cc_3x}f^{axc_4}\Big\{\mathbf{T}_i^{c_3},\{\mathbf{T}_j^a,\mathbf{T}_k^c,\mathbf{T}_l^{c_4}\}\Big\}
&=6\mathbf{Q}_{ikjl}
 +\frac{3C_A^2}{2}(\delta_{kl}+\delta_{jk})(\delta_{il}-\delta_{ij})\mathbf{D}_{jl},
\label{eq-quartic-D9-N3-instance-A}\\*
f^{acx}f^{c_3c_4x}\Big\{\mathbf{T}_i^{c_3},\{\mathbf{T}_j^a,\mathbf{T}_k^c,\mathbf{T}_l^{c_4}\}\Big\}
&=-6\big(\mathbf{Q}_{ijkl}-\mathbf{Q}_{ikjl}\big)
 -\frac{3C_A^2}{2}(\delta_{jl}+\delta_{kl})(\delta_{ij}-\delta_{ik})\mathbf{D}_{jk}.
\label{eq-quartic-D9-N3-instance-B}
\end{align}
The quadrupoles add up to $12\mathbf{Q}_{ikjl}-6\mathbf{Q}_{ijkl}$. The eight dipole terms contribute by support, in the units of the split--split table:
\begin{center}
\renewcommand{\arraystretch}{1.3}
\begin{tabular}{l|c|c|c|l}
dipole term & \eqref{eq-quartic-D9-N3-instance-A} & \eqref{eq-quartic-D9-N3-instance-B} & $\mathcal L^{(ff)}$ & total \\\hline
$\delta_{ij}\delta_{kl}\mathbf D_{ik}$ & $-\frac32$ & $-\frac32$ & $+\frac12$ & $+\frac12+\frac{5}{N_A+2}$\\
$\delta_{ik}\delta_{jl}\mathbf D_{ij}$ & $0$ & $+\frac32$ & $-\frac14$ & $-\frac14+\frac{5}{N_A+2}$\\
$\delta_{il}\delta_{jk}\mathbf D_{ij}$ & $+\frac32$ & $0$ & $-\frac14$ & $-\frac14+\frac{5}{N_A+2}$\\
$\delta_{ij}\delta_{ik}\mathbf D_{il}$ & $-\frac32$ & $0$ & $+\frac14$ & $+\frac14-\frac{5}{N_A+2}$\\
$\delta_{ij}\delta_{il}\mathbf D_{ik}$ & $0$ & $-\frac32$ & $+\frac14$ & $+\frac14-\frac{5}{N_A+2}$\\
$\delta_{ik}\delta_{il}\mathbf D_{ij}$ & $+\frac32$ & $+\frac32$ & $-\frac12$ & $-\frac12-\frac{5}{N_A+2}$\\
$\delta_{jk}\delta_{jl}\mathbf D_{ij}$ & $0$ & $0$ & $0$ & $-\frac{5}{N_A+2}$
\end{tabular}
\end{center}
Multiplying the sum of the two instances by $-C_A/6$,
\begin{align}
\mathcal{L}^{(ff)}
={}&C_A\big(\mathbf{Q}_{ijkl}-2\mathbf{Q}_{ikjl}\big)
\nonumber\\*
&-\frac{C_A^3}{4}\Big(
 2\delta_{ik}\delta_{il}\mathbf{D}_{ij}
 +\delta_{il}\delta_{jk}\mathbf{D}_{ij}
 +\delta_{ik}\delta_{jl}\mathbf{D}_{ij}
 -2\delta_{ij}\delta_{kl}\mathbf{D}_{ik}
 -\delta_{ij}\delta_{ik}\mathbf{D}_{il}
 -\delta_{ij}\delta_{il}\mathbf{D}_{ik}\Big),
\label{eq-quartic-D9-N3-ff}
\end{align}
with no term on the support $\delta_{jk}\delta_{jl}$.

\emph{Assembly.} Adding~\eqref{eq-quartic-D9-N3-sym} and \eqref{eq-quartic-D9-N3-ff} gives~\eqref{eq-quartic-fff-fTTT-box}. The $\{\mathbf{D},\mathbf{D}\}$ terms come from the trace subtraction alone, with the coefficient $6c_A=5C_A^2/(N_A+2)$. The seven contact terms, in the last column of the table, are $\tfrac{5C_A^3}{N_A+2}$ times their signs in $\Xi_{ijkl}$ plus the rational parts in~\eqref{eq-quartic-D9-N3-ff}. Since $K_{\rm box}$ is the split--split box tensor contracted with twelve instead of eight words, the generic part is $\tfrac32$ times that of~\eqref{eq-quartic-ff-split-split}: $\tfrac32\cdot\tfrac13=\tfrac12$, $-\tfrac32\cdot\tfrac{2C_A}{3}(\mathbf{Q}_{jkil}+\mathbf{Q}_{ikjl})=-C_A(2\mathbf{Q}_{ikjl}-\mathbf{Q}_{ijkl})$ and $\tfrac32\cdot\tfrac{10}{3}=5$. This factor does not apply to the contact terms because the trees now reduce by the third triple identity instead of the fourth.

\paragraph{Equation~\eqref{eq-quartic-ff-ff-adjacent-box}: the adjacent $2+2$ box.}
We write the left-hand side as
\begin{align}
\mathcal{L}^{\mathrm{adj}}_{ijkl}\equiv
K_{\rm adj}^{dc_2ac_4}\Big\{\{\mathbf{T}_i^d,\mathbf{T}_j^{c_2}\},\{\mathbf{T}_k^a,\mathbf{T}_l^{c_4}\}\Big\},
\qquad
K_{\rm adj}^{dc_2ac_4}\equiv f^{abc_1}f^{c_1cc_2}f^{dcc_3}f^{c_3bc_4}.
\label{eq-quartic-D9-N4-lhs}
\end{align}

\emph{Step 1.} The summed indices $c_1$ (first and second factors), $c$ (second and third), $c_3$ (third and fourth) and $b$ (fourth and first) close into one loop. The cyclic rotations $f^{c_1cc_2}=f^{c_2c_1c}$ and $f^{c_3bc_4}=f^{c_4c_3b}$ put the free index first in every factor without changing the sign:
\begin{align}
K_{\rm adj}^{dc_2ac_4}=f^{abc_1}f^{c_2c_1c}f^{dcc_3}f^{c_4c_3b}=\operatorname{Tr}_A(F_A^aF_A^{c_2}F_A^dF_A^{c_4}),
\label{eq-quartic-D9-N4-trace}
\end{align}
with $(a,b,c,d)\to(a,c_2,d,c_4)$ and loop indices $(x,y,z,w)\to(b,c_1,c,c_3)$ in~\eqref{eq-quartic-D1-adjoint-traces}. The charges sit around the box in the cyclic order $\mathbf{T}_k^a,\mathbf{T}_j^{c_2},\mathbf{T}_i^d,\mathbf{T}_l^{c_4}$, that is, $(i,j,k,l)$ after reversal. The two charges of each anticommutator are adjacent on the box, whereas in~\eqref{eq-quartic-D5-lhs} they are opposite: $K_{\rm adj}$ is the split--split box tensor with the labels $j$ and $k$ interchanged. The decomposition~\eqref{eq-quartic-adjoint-ring} with $(c_1,c_3,c_2,c_4)\to(a,c_2,d,c_4)$ gives
\begin{align}
K_{\rm adj}^{dc_2ac_4}=\widehat{d}_A^{dc_2ac_4}+c_A\delta_3^{dc_2ac_4}
-\frac{C_A}{6}\big(f^{c_2dx}f^{axc_4}+f^{ac_2x}f^{dc_4x}\big).
\label{eq-quartic-D9-N4-split}
\end{align}

\emph{Step 2.} Lemma~\ref{lem-four-charge}(a) for the anticommutator of anticommutators gives, as in~\eqref{eq-quartic-D5-dA-part} and \eqref{eq-quartic-D5-delta-part},
\begin{align}
\mathcal{L}^{(\widehat{d})}
&=\frac{1}{3}\widehat{d}_A^{wxyz}
 \{\mathbf{T}_i^w,\mathbf{T}_j^x,\mathbf{T}_k^y,\mathbf{T}_l^z\},
\nonumber\\*
\mathcal{L}^{(\delta)}
&=4c_A\Big(
 \{\mathbf{D}_{ij},\mathbf{D}_{kl}\}
 +\{\mathbf{D}_{ik},\mathbf{D}_{jl}\}
 +\{\mathbf{D}_{il},\mathbf{D}_{jk}\}\Big)
 +4c_A C_A\,\Xi_{ijkl},
\label{eq-quartic-D9-N4-sym}
\end{align}
with $4c_A=10C_A^2/(3(N_A+2))$.

\emph{Step 3.} In the tree $f^{ac_2x}f^{dc_4x}=f^{ac_2x}f^{xdc_4}$, $a$ on $\mathbf{T}_k$ and $c_2$ on $\mathbf{T}_j$ sit in different anticommutators, and so do $d$ on $\mathbf{T}_i$ and $c_4$ on $\mathbf{T}_l$. Written as $-f^{c_2ax}f^{xdc_4}$, it has $(C,D,E,A,B)=(c_2,a,x,d,c_4)$ and the slot map $(I,K,L,M)=(j,k,i,l)$, and lemma~\ref{lem-four-charge}(b) gives
\begin{align}
&f^{ac_2x}f^{dc_4x}\Big\{\{\mathbf{T}_i^d,\mathbf{T}_j^{c_2}\},\{\mathbf{T}_k^a,\mathbf{T}_l^{c_4}\}\Big\}
\nonumber\\*
&\quad=-4\mathbf{Q}_{jkil}
 -C_A^2\Bigl(
   (\delta_{ij}\delta_{jl}+\delta_{ik}\delta_{kl}-\delta_{ij}\delta_{kl})\mathbf{D}_{jk}
   +\delta_{jk}(\delta_{jl}-2\delta_{il})\mathbf{D}_{ij}
   +\delta_{ij}\delta_{jk}\mathbf{D}_{jl}\Bigr).
\label{eq-quartic-D9-N4-instance-A}
\end{align}
The tree $f^{c_2dx}f^{axc_4}$ cannot be read in this way, because its first factor carries both indices $c_2,d$ of the first anticommutator. This distinguishes the adjacent box. The Jacobi identity~\eqref{eq-jacobi-id} with $(a,b,c,d)\to(c_2,d,c_4,a)$ splits it into two trees of the required form:
\begin{align}
f^{c_2dx}f^{axc_4}=f^{c_2dx}f^{xc_4a}=-f^{dc_4x}f^{xc_2a}-f^{c_4c_2x}f^{xda}.
\label{eq-quartic-D9-N4-jacobi}
\end{align}
The first, $-f^{dc_4x}f^{xc_2a}$, has $(C,D,E,A,B)=(d,c_4,x,c_2,a)$ and the slot map $(i,l,j,k)$; the second, $-f^{c_4c_2x}f^{xda}=f^{c_2c_4x}f^{xda}$, has $(C,D,E,A,B)=(c_2,c_4,x,d,a)$ and the slot map $(j,l,i,k)$. Hence
\begin{align}
&f^{c_2dx}f^{axc_4}\Big\{\{\mathbf{T}_i^d,\mathbf{T}_j^{c_2}\},\{\mathbf{T}_k^a,\mathbf{T}_l^{c_4}\}\Big\}
\nonumber\\
&\quad=-4\mathbf{Q}_{iljk}
 -C_A^2\Bigl(
   (\delta_{ij}\delta_{ik}+\delta_{jl}\delta_{kl}-\delta_{ij}\delta_{kl})\mathbf{D}_{il}
   +\delta_{il}(\delta_{ik}-2\delta_{jk})\mathbf{D}_{ij}
   +\delta_{ij}\delta_{il}\mathbf{D}_{ik}\Bigr)
\nonumber\\
&\qquad+4\mathbf{Q}_{jlik}
 +C_A^2\Bigl(
   (\delta_{ij}\delta_{jk}+\delta_{il}\delta_{kl}-\delta_{ij}\delta_{kl})\mathbf{D}_{jl}
   +\delta_{jl}(\delta_{jk}-2\delta_{ik})\mathbf{D}_{ij}
   +\delta_{ij}\delta_{jl}\mathbf{D}_{jk}\Bigr).
\label{eq-quartic-D9-N4-instance-B}
\end{align}
With $\mathbf{Q}_{jkil}=\mathbf{Q}_{iljk}=\mathbf{Q}_{ikjl}-\mathbf{Q}_{ijkl}$ and $\mathbf{Q}_{jlik}=\mathbf{Q}_{ikjl}$, the quadrupoles in~\eqref{eq-quartic-D9-N4-instance-A} and \eqref{eq-quartic-D9-N4-instance-B} add up to $8\mathbf{Q}_{ijkl}-4\mathbf{Q}_{ikjl}$. The dipoles contribute by support, in the units of the split--split table, with the two lines of~\eqref{eq-quartic-D9-N4-instance-B} in separate columns:
\begin{center}
\renewcommand{\arraystretch}{1.3}
\begin{tabular}{l|c|c|c|c|l}
dipole term & \eqref{eq-quartic-D9-N4-instance-A} & first line & second line & $\mathcal L^{(ff)}$ & total \\\hline
$\delta_{ij}\delta_{kl}\mathbf D_{ik}$ & $+1$ & $+1$ & $-1$ & $-\frac16$ & $-\frac16+\frac{10}{3(N_A+2)}$\\
$\delta_{ik}\delta_{jl}\mathbf D_{ij}$ & $0$ & $0$ & $-2$ & $+\frac13$ & $+\frac13+\frac{10}{3(N_A+2)}$\\
$\delta_{il}\delta_{jk}\mathbf D_{ij}$ & $+2$ & $+2$ & $0$ & $-\frac23$ & $-\frac23+\frac{10}{3(N_A+2)}$\\
$\delta_{ij}\delta_{ik}\mathbf D_{il}$ & $-1$ & $-1$ & $+1$ & $+\frac16$ & $+\frac16-\frac{10}{3(N_A+2)}$\\
$\delta_{ij}\delta_{il}\mathbf D_{ik}$ & $-1$ & $-1$ & $+1$ & $+\frac16$ & $+\frac16-\frac{10}{3(N_A+2)}$\\
$\delta_{ik}\delta_{il}\mathbf D_{ij}$ & $-1$ & $-1$ & $+1$ & $+\frac16$ & $+\frac16-\frac{10}{3(N_A+2)}$\\
$\delta_{jk}\delta_{jl}\mathbf D_{ij}$ & $-1$ & $-1$ & $+1$ & $+\frac16$ & $+\frac16-\frac{10}{3(N_A+2)}$
\end{tabular}
\end{center}
Multiplied, together with the quadrupoles, by $-C_A/6$, they give
\begin{align}
\mathcal{L}^{(ff)}
={}&-\frac{4C_A}{3}\mathbf{Q}_{ijkl}+\frac{2C_A}{3}\mathbf{Q}_{ikjl}
\nonumber\\*
&+\frac{C_A^3}{6}\Big(
 \delta_{ij}\delta_{ik}\mathbf{D}_{il}
 +\delta_{ij}\delta_{il}\mathbf{D}_{ik}
 +\delta_{ik}\delta_{il}\mathbf{D}_{ij}
 +\delta_{jk}\delta_{jl}\mathbf{D}_{ij}
\nonumber\\*
&\hspace{4em}
 -\delta_{ij}\delta_{kl}\mathbf{D}_{ik}
 +2\delta_{ik}\delta_{jl}\mathbf{D}_{ij}
 -4\delta_{il}\delta_{jk}\mathbf{D}_{ij}\Big).
\label{eq-quartic-D9-N4-ff}
\end{align}

\emph{Assembly.} Adding~\eqref{eq-quartic-D9-N4-sym} and \eqref{eq-quartic-D9-N4-ff} gives~\eqref{eq-quartic-ff-ff-adjacent-box}, with the contact terms of the last column of the table. Their $1/(N_A+2)$ parts are $\tfrac{10}{3}$ times the signs of $\Xi_{ijkl}$, as in~\eqref{eq-quartic-ff-split-split}, and their rational parts are those of~\eqref{eq-quartic-D9-N4-ff}. The generic part is that of~\eqref{eq-quartic-ff-split-split} with $j\leftrightarrow k$, which in the canonical basis is $\mathbf{Q}_{ijkl}\leftrightarrow\mathbf{Q}_{ikjl}$: $-\tfrac{2C_A}{3}(\mathbf{Q}_{jkil}+\mathbf{Q}_{ikjl})=\tfrac{2C_A}{3}\mathbf{Q}_{ijkl}-\tfrac{4C_A}{3}\mathbf{Q}_{ikjl}$ becomes $-\tfrac{4C_A}{3}\mathbf{Q}_{ijkl}+\tfrac{2C_A}{3}\mathbf{Q}_{ikjl}$. The rational parts of the contact terms differ from those obtained by relabeling~\eqref{eq-quartic-ff-split-split}, which would give $\pm\tfrac13$ on every support. The two trees have different slot maps, and one enters through the Jacobi split~\eqref{eq-quartic-D9-N4-jacobi}.

\subsection{Multi-charge pairings: method}
\label{app-quartic-D7}
The five identities~\eqref{eq-quartic-ff-T4-chain}, \eqref{eq-quartic-ff-T4-split}, \eqref{eq-quartic-fTTT-fTTT}, \eqref{eq-quartic-fTTT-T4} and \eqref{eq-quartic-T4-T4} in \S\S\,\ref{sec-quartic-ff-T4}--\ref{sec-quartic-T4-T4} contain six, seven and eight charges. For arbitrary hard labels and representations, we derive the core operators displayed in the main text and the orbit tables in appendix~\ref{app-quartic-D8}.

We use~\eqref{eq-pbw-phi} to separate the charge layers. Reversal parity (lemma~\ref{lem-reversal}) removes all odd layers. After subtracting the complete cores and the $\mathbf{T}^6$ terms derived in appendix~\ref{BS4-layers}, we reduce the four-charge remainder using~\eqref{eq-quartic-D7-span} and~\eqref{eq-quartic-D7-r4-entry}. This step can itself generate dipole terms, which must be added to the two-charge remainder. The orbit sum~\eqref{eq-quartic-table-sum} collects equivalent label assignments with the multiplicities fixed by~\eqref{eq-quartic-D7-stabilizer}. Appendix~\ref{app-quartic-D6} illustrates the method on the five-charge pairing~\eqref{eq-quartic-ff-fTTT-split}.

\paragraph{Letters and word sums.}
Each left-hand side contracts a color tensor $K$, built from its displayed structure constants, with a signed sum of words in $N$ formal letters $A_1,\ldots,A_N$, one for each charge: $A_r=\mathbf{T}_{x_r}^{z_r}$, with $x_r$ a parton label and $z_r$ an adjoint index. Every word contains every letter exactly once. With the positions of the letters numbered in the order of the parton labels of the main text, the five word sums are
\begin{align}
\text{Equation~\eqref{eq-quartic-ff-T4-chain}:}\quad
&K=f^{abc_1}f^{c_1cc_2},\quad
(A_1,\ldots,A_6)=(\mathbf{T}_i^{c_2},\mathbf{T}_j^d,\mathbf{T}_k^b,\mathbf{T}_l^c,\mathbf{T}_m^d,\mathbf{T}_n^a),
\nonumber\\
&\mathcal{W}_{\mathrm{ch}}=\big\{\{A_1,A_2\},\{A_3,A_4,A_5,A_6\}\big\}+(A_2\leftrightarrow A_5),
\label{eq-quartic-D7-words-chain}\\
\text{Equation~\eqref{eq-quartic-ff-T4-split}:}\quad
&K=f^{abc_1}f^{cdc_2},\quad
(A_1,\ldots,A_6)=(\mathbf{T}_i^{c_1},\mathbf{T}_j^{c_2},\mathbf{T}_k^b,\mathbf{T}_l^c,\mathbf{T}_m^d,\mathbf{T}_n^a),
\nonumber\\
&\mathcal{W}_{\mathrm{sp}}=\big\{\{A_1,A_2\},\{A_3,A_4,A_5,A_6\}\big\},
\nonumber\\
\text{Equation~\eqref{eq-quartic-fTTT-fTTT}:}\quad
&K=f^{abc_1}f^{bcc_2},\quad
(A_1,\ldots,A_6)=(\mathbf{T}_i^{c_1},\mathbf{T}_j^c,\mathbf{T}_k^d,\mathbf{T}_l^{c_2},\mathbf{T}_m^d,\mathbf{T}_n^a),
\nonumber\\
&\mathcal{W}_{33}=\big\{\{A_1,A_2,A_3\},\{A_4,A_5,A_6\}\big\}+(A_3\leftrightarrow A_5),
\label{eq-quartic-D7-words-f3f3}\\
\text{Equation~\eqref{eq-quartic-fTTT-T4}:}\quad
&K=i f^{abc_1},\quad
(A_1,\ldots,A_7)=(\mathbf{T}_i^{c_1},\mathbf{T}_j^c,\mathbf{T}_k^d,\mathbf{T}_l^b,\mathbf{T}_m^c,\mathbf{T}_n^d,\mathbf{T}_p^a),
\nonumber\\
&\mathcal{W}_{34}=\big[\{A_1,A_2,A_3\},\{A_4,A_5,A_6,A_7\}\big]+(A_2\leftrightarrow A_5)+(A_3\leftrightarrow A_6),
\label{eq-quartic-D7-words-f3T4}\\
\text{Equation~\eqref{eq-quartic-T4-T4}:}\quad
&K=1,\quad
(A_{2r-1},A_{2r})=(\mathbf{T}_{i_r}^{a_r},\mathbf{T}_{j_r}^{a_r}),\quad r=1,\ldots,4,
\nonumber\\
&\mathcal{W}_{44}=\big\{\{A_1,A_3,A_5,A_7\},\{A_2,A_4,A_6,A_8\}\big\}+(A_3\leftrightarrow A_4)
\nonumber\\
&\phantom{\mathcal{W}_{44}=}+(A_5\leftrightarrow A_6)+(A_7\leftrightarrow A_8).
\label{eq-quartic-D7-words-T4T4}
\end{align}
The endpoint exchanges in these five word sums always interchange two charges with the same adjoint index. In the letters they are exchanges of two letters, applied to every word of the expression preceding them. Thus $\mathcal{W}_{\mathrm{ch}}$ contains $2\cdot 2\cdot 24\cdot 2=192$ words, $\mathcal{W}_{\mathrm{sp}}$ contains $96$, $\mathcal{W}_{33}$ contains $2\cdot 2\cdot 6\cdot 6=144$, $\mathcal{W}_{34}$ contains four commutators of $2\cdot 6\cdot 24=288$ signed words each, and $\mathcal{W}_{44}$ contains $8\cdot 2\cdot 24\cdot 24=9216$ words. All coefficients are $+1$, except in $\mathcal{W}_{34}$, where the words of each commutator carry $+1$ when the three-letter brace stands first and $-1$ otherwise. The eight terms of $\mathcal{W}_{44}$ are labeled by the subsets $S\subseteq\{2,3,4\}$ of pairs whose endpoints have been exchanged. The term of $S$ is the anticommutator of the brace of $A_1$ and the letters $A_{2r}$ ($r\in S$), $A_{2r-1}$ ($r\notin S$) with the brace of the four complementary letters; its words are those in which these four letters, in any order, precede or follow the other four. Consequently
\begin{align}
\mathcal{W}_{44}=\sum_{w\in\mathcal{O}}w,
\qquad
\mathcal{O}=\big\{\text{orderings of }A_1,\ldots,A_8\text{ whose first four letters contain}
\nonumber\\*
\hspace{11em}\text{exactly one letter of each pair }\{A_{2r-1},A_{2r}\},\ r=1,\ldots,4\big\},
\label{eq-quartic-D7-T4T4-wordset}
\end{align}
and $|\mathcal{O}|=2^4(4!)^2=9216$. Each word in $\mathcal{O}$ occurs exactly once. If its first half contains $A_1$, it comes from the term with $S=\{r:A_{2r}\text{ in the first half}\}$, with the brace containing $A_1$ written first. If the first half contains $A_2$, the corresponding term has $S=\{r:A_{2r-1}\text{ in the first half}\}$, with the brace containing $A_2$ written first. Conversely, every word of every term lies in $\mathcal{O}$. Since $[\mathbf{T}_{i_r}^{a_r},\mathbf{T}_{j_r}^{a_r}]=i\delta_{i_rj_r}f^{a_ra_rc}\mathbf{T}^c_{i_r}=0$, the dipole $\mathbf{D}_{i_rj_r}=\tfrac12\{A_{2r-1},A_{2r}\}$ is the average of the two orientations of its pair, and
\begin{gather}
384\{\mathbf{D}_{i_1j_1},\mathbf{D}_{i_2j_2},\mathbf{D}_{i_3j_3},\mathbf{D}_{i_4j_4}\}
=24\sum_{w\in\mathcal{P}}w,
\nonumber\\*
\mathcal{P}=\big\{\text{orderings in which the positions }(1,2),(3,4),(5,6),(7,8)\text{ hold the four pairs}\big\},
\label{eq-quartic-D7-T4T4-pairwords}
\end{gather}
with $|\mathcal{P}|=2^4\,4!=384$, each pair in either orientation. The sets $\mathcal{O}$ and $\mathcal{P}$ are disjoint, because a word of $\mathcal{P}$ has two complete pairs in its first half. Hence $\mathcal{W}_{44}-384\{\mathbf{D},\mathbf{D},\mathbf{D},\mathbf{D}\}$ is the word sum with weight $+1$ on $\mathcal{O}$ and $-24$ on $\mathcal{P}$. Its total weight is $9216-24\cdot384=0$.

\paragraph{Charge layers.}
Apply the decomposition~\eqref{eq-pbw-phi} to every word of a word sum $\mathcal{Y}=\sum_w s_w\,w$ and collect the terms with $r$ blocks, $P_r(\mathcal{Y})$. By~\eqref{eq-pbw-theta}, each block factor $E(A_{r_1}\cdots A_{r_q})$ is a combination of left-nested commutators of the $q$ letters of the block, and each of these is evaluated by the following consequence of~\eqref{def-color-algebra}:
\begin{align}
[\mathbf{T}_{x_1}^{z_1},\mathbf{T}_{x_2}^{z_2},\ldots,\mathbf{T}_{x_q}^{z_q}]
=i^{\,q-1}\,\delta_{x_1x_2}\delta_{x_1x_3}\cdots\delta_{x_1x_q}\;
f^{z_1z_2b_1}f^{b_1z_3b_2}\cdots f^{b_{q-2}z_qb_{q-1}}\,
\mathbf{T}_{x_1}^{b_{q-1}},
\qquad q\geq2.
\label{eq-quartic-D7-block}
\end{align}
For $q=2$ this is~\eqref{def-color-algebra}. If it holds for $q$, then $[\,\cdot\,,\mathbf{T}_{x_{q+1}}^{z_{q+1}}]$ acts on the single charge $\mathbf{T}_{x_1}^{b_{q-1}}$ and gives, again by~\eqref{def-color-algebra}, the factor $i\,\delta_{x_1x_{q+1}}f^{b_{q-1}z_{q+1}b_q}$ and the charge $\mathbf{T}_{x_1}^{b_q}$. A block of $q$ letters therefore forces its $q$ parton labels to be equal, supplies $q-1$ Kronecker deltas and $q-1$ structure constants, and leaves one charge. A partition of the $N$ positions into $r$ blocks contributes $N-r$ deltas, $N-r$ structure constants and $r$ charges, symmetrized by $\operatorname{Sym}$. Contracted with $K$, the $r$-block component of $K\cdot\mathcal{Y}$ is a sum over the partitions $P$ with $r$ blocks of
\begin{align}
\Delta_P\;R_P^{c_1\cdots c_r}\,\operatorname{Sym}\big(\mathbf{T}_{t_{B_1}}^{c_1},\ldots,\mathbf{T}_{t_{B_r}}^{c_r}\big)
=\frac{1}{r!}\,\Delta_P\;R_P^{c_1\cdots c_r}\,\{\mathbf{T}_{t_{B_1}}^{c_1},\ldots,\mathbf{T}_{t_{B_r}}^{c_r}\},
\label{eq-quartic-D7-layer}
\end{align}
where $\Delta_P$ is the product of Kronecker deltas defining the support of $P$ (\S\,\ref{sec-quartic-six-eight}). We may take $t_{B}$ to be any label in block $B$, since the labels coincide on the support. The invariant tensor $R_P$ is built from $K$ and $N-r$ structure constants and has one free index per block. The $\mathbf{T}^r$ component in this expansion carries $N-r$ deltas. In particular the six-block terms of the seven-letter commutator carry one delta each.

As in \S\,\ref{app-pwb}, the homomorphism $A_r\mapsto\mathbf{T}_{x_r}^{z_r}$ takes the free associative algebra on the letters to the enveloping algebra of a direct sum of copies of $\mathfrak{g}$, one per physical parton. Since~\eqref{eq-pbw-phi} holds in the free algebra, the decomposition of $\mathcal{Y}$ maps to an identity in the enveloping algebra. Keeping the deltas symbolic in~\eqref{eq-quartic-D7-block} allows a single computation for all assignments of labels to partons, with each $\delta_{xy}$ equal to $1$ or $0$ at a given coincidence pattern. In this sense the identities of \S\S\,\ref{sec-quartic-ff-T4}--\ref{sec-quartic-T4-T4} hold for arbitrary coincidences.

\paragraph{Canonical form of the four-block tensors.}
In every multi-charge pairing the four-block tensor $R_P$ in~\eqref{eq-quartic-D7-layer} is a contraction of four structure constants, $N-4$ from the block projections and the rest from the color tensor ($2$, $2$, $2$, $1$, $0$ for the five pairings with $N=6,6,6,7,8$), with four free adjoint indices, one per surviving charge. Such a contraction is a graph with four trivalent vertices and four external legs. Two legs may also be joined directly, by a line without a vertex, when their surviving charges are two letters with the same adjoint index (the letters $\mathbf{T}_j^d,\mathbf{T}_m^d$ in~\eqref{eq-quartic-D7-words-chain}, $\mathbf{T}_k^d,\mathbf{T}_m^d$ in~\eqref{eq-quartic-D7-words-f3f3}, the pairs in~\eqref{eq-quartic-D7-words-f3T4} and \eqref{eq-quartic-D7-words-T4T4}). Every connected component carries an external leg, because every index of a structure constant is connected to a surviving charge through the letters and the chains in~\eqref{eq-quartic-D7-block}. A component with $v$ vertices and $e$ legs has $1+(v-e)/2$ loops, so the number of loops equals the number of components.

A connected graph has one loop, which is a bubble, a triangle, a box or a tadpole. We replace a bubble by $C_A\delta$ using~\eqref{eq-f-contraction-2} and a triangle by $\tfrac{C_A}{2}f$ using~\eqref{eq-f-contraction-3}. In either case the graph reduces to a rational multiple of $C_A$ times one of the three trees $f^{c_1c_2x}f^{xc_3c_4}$, $f^{c_1c_3x}f^{xc_2c_4}$, $f^{c_1c_4x}f^{xc_2c_3}$. A box is an ordered adjoint trace $\operatorname{Tr}_A(F_A^{c_1}F_A^{c_2}F_A^{c_3}F_A^{c_4})$ in some order of the legs, which~\eqref{box-dA} writes as the symmetrized trace $d_A$ plus $\tfrac{C_A}{6}$ times a combination of two $ff$ trees. Finally, a tadpole vanishes by antisymmetry.

In a disconnected graph every component has at least one leg and an even value of $v-e$, so the components are of the types $(v,e)=(0,2)$, $(1,1)$, $(1,3)$, $(2,2)$, $(3,1)$, $(3,3)$, $(4,2)$, where the type $(0,2)$ is a line without a vertex. A component of type $(1,1)$ is a tadpole and vanishes, which excludes all cases with three or four components and, among the two-component cases, $(1,1)+(3,3)$. In the two-component cases with two legs per component, either both components are bubbles with two legs, or one is a line of type $(0,2)$ and the other a two-point contraction of four structure constants, which contains a bubble or a triangle. Equations~\eqref{eq-f-contraction-2} and~\eqref{eq-f-contraction-3} reduce this contraction to a rational multiple of $C_A^2\delta$. Both cases thus give a rational multiple of $C_A^2$ times a product of two deltas. In the remaining case one component is a single vertex with three legs, and the other, with three vertices and one leg, contains a bubble contracted into a single structure constant and vanishes. Since the three trees are related by the Jacobi identity~\eqref{eq-jacobi-id}, every $R_P$ lies in the span of the six tensors
\begin{align}
R_P^{c_1c_2c_3c_4}
={}&\zeta_0\,d_A^{c_1c_2c_3c_4}
+C_A^2\big(\zeta_{12}\,\delta^{c_1c_2}\delta^{c_3c_4}
+\zeta_{13}\,\delta^{c_1c_3}\delta^{c_2c_4}
+\zeta_{14}\,\delta^{c_1c_4}\delta^{c_2c_3}\big)
\nonumber\\*
&+C_A\big(\theta_{12}\,f^{c_1c_2x}f^{xc_3c_4}
+\theta_{13}\,f^{c_1c_3x}f^{xc_2c_4}\big),
\label{eq-quartic-D7-span}
\end{align}
with rational, $N_c$-independent coefficients $\zeta_0$, $\zeta_{12}$, $\zeta_{13}$, $\zeta_{14}$, $\theta_{12}$ and $\theta_{13}$, where $d_A$ is the symmetrized trace~\eqref{eq-dR-def} for $R=A$.

The tensor is contracted with $\tfrac{1}{24}\{\mathbf{T}_{t_1}^{c_1},\ldots,\mathbf{T}_{t_4}^{c_4}\}$, where $t_1,\ldots,t_4$ are the labels of the four blocks in position order. We apply lemma~\ref{lem-four-charge} to the brace and divide by $24$. Using $d_A=\widehat d_A+c_A\delta_3$ from~\eqref{eq-quartic-primitive-adjoint} and the slot maps $(t_1,t_2,t_3,t_4)$ and $(t_1,t_3,t_2,t_4)$ for the two trees, we obtain
\begin{align}
&\frac{1}{24}R_P^{c_1c_2c_3c_4}\{\mathbf{T}_{t_1}^{c_1},\mathbf{T}_{t_2}^{c_2},\mathbf{T}_{t_3}^{c_3},\mathbf{T}_{t_4}^{c_4}\}
\nonumber\\
&\quad=\frac{\zeta_0}{24}\,\widehat{d}_A^{wxyz}\{\mathbf{T}_{t_1}^{w},\mathbf{T}_{t_2}^{x},\mathbf{T}_{t_3}^{y},\mathbf{T}_{t_4}^{z}\}
+\frac{C_A}{2}\big(\theta_{12}\mathbf{Q}_{t_1t_2t_3t_4}+\theta_{13}\mathbf{Q}_{t_1t_3t_2t_4}\big)
\nonumber\\
&\qquad+\frac{5\zeta_0\,C_A^2}{12(N_A+2)}\Big(\{\mathbf{D}_{t_1t_2},\mathbf{D}_{t_3t_4}\}+\{\mathbf{D}_{t_1t_3},\mathbf{D}_{t_2t_4}\}
+\{\mathbf{D}_{t_1t_4},\mathbf{D}_{t_2t_3}\}\Big)
\nonumber\\
&\qquad+\frac{C_A^2}{2}\Big(\zeta_{12}\{\mathbf{D}_{t_1t_2},\mathbf{D}_{t_3t_4}\}+\zeta_{13}\{\mathbf{D}_{t_1t_3},\mathbf{D}_{t_2t_4}\}
+\zeta_{14}\{\mathbf{D}_{t_1t_4},\mathbf{D}_{t_2t_3}\}\Big)
+C_A^3\,(\text{dipoles}),
\label{eq-quartic-D7-r4-entry}
\end{align}
where $C_A^3(\text{dipoles})$ collects the contact terms of the three parts. In units of $C_A^3$, they are $\tfrac{5\zeta_0}{12(N_A+2)}\Xi_{t_1t_2t_3t_4}$ from part~(a). From part~(c), the delta pairing $(t_1t_2)(t_3t_4)$ gives $\tfrac{\zeta_{12}}{4}(\delta_{t_1t_3}\delta_{t_2t_4}+\delta_{t_1t_4}\delta_{t_2t_3})\mathbf{D}_{t_1t_2}-\tfrac{\zeta_{12}}{6}(\delta_{t_1t_2}\delta_{t_1t_3}\mathbf{D}_{t_1t_4}+\delta_{t_1t_2}\delta_{t_1t_4}\mathbf{D}_{t_1t_3}+\delta_{t_3t_4}\delta_{t_3t_1}\mathbf{D}_{t_3t_2}+\delta_{t_3t_4}\delta_{t_3t_2}\mathbf{D}_{t_3t_1})$, which is $\zeta_{12}$ times the contact part in~\eqref{eq:triple-sixth-W} without its factor $C_A$, at $(p,q,r,s)=(t_1,t_2,t_3,t_4)$; the same at $(t_1,t_3,t_2,t_4)$ gives the terms of $\zeta_{13}$ and at $(t_1,t_4,t_2,t_3)$ those of $\zeta_{14}$. From part~(b), a tree with coefficient $\theta$ and slot map $(I,K,L,M)$ gives $\tfrac{\theta}{8}(\delta_{IM}\delta_{KL}-\delta_{IL}\delta_{KM})\mathbf{D}_{IK}$. Each dipole carries two further deltas, which merge the four blocks into two: the dipoles belong to the $\mathbf{T}^2$ layer, where they are added to the genuine two-block components. The right-hand side of~\eqref{eq-quartic-D7-r4-entry} without $C_A^3(\text{dipoles})$ is the $\mathbf{T}^4$ entry of the row $P$.

The two-block tensor has six structure constants and two open indices. If it is disconnected, each component has one open index. The smaller component has either one vertex or three, so a tadpole or a bubble followed by a tadpole makes it vanish. In a connected graph, a bubble or a triangle reduces the number of vertices by two and contributes a rational multiple of $C_A$. Once bubbles, triangles and tadpoles are excluded, the only possible six-vertex graph is $K_{3,3}$ with an edge cut. To see why, count the eight internal edges. An odd cycle would have to be a pentagon without chords, and the sixth vertex could meet at most two of its vertices without a triangle. Thus the graph is bipartite, with three vertices on each side since no degree exceeds three. The graph vanishes by lemma~\ref{lem-k33}. The remaining four- and two-vertex graphs reduce by triangles and bubbles, giving only rational multiples of $C_A^3\delta^{c_1c_2}$.

Equivalently, if one reduces a box first by~\eqref{eq-quartic-adjoint-ring}, its symmetric part $\widehat d_A+c_A\delta_3$ vanishes against a structure constant on two of its legs, while contracting two legs together gives $\tfrac{5C_A^2}{6}\delta$ by the trace identity in appendix~\ref{app-primitive-tensor}, part~(a). Hence $R_P^{c_1c_2}=2c_PC_A^3\delta^{c_1c_2}$ and $\tfrac12R_P^{c_1c_2}\{\mathbf{T}_{t_1}^{c_1},\mathbf{T}_{t_2}^{c_2}\}=2c_PC_A^3\mathbf{D}_{t_1t_2}$ with rational $c_P$. The $1/(N_A+2)$ parts of the $\mathbf{T}^2$ entries come only from the trace subtraction in~\eqref{eq-quartic-D7-r4-entry}. The factor $2$ in $2c_PC_A^3\mathbf{D}_{t_1t_2}$ follows from $\{\mathbf{T}_{t_1}^a,\mathbf{T}_{t_2}^a\}=2\mathbf{D}_{t_1t_2}$. The coefficient $c_P$ multiplies the unnormalized brace, so that $c_PC_A^3\delta^{c_1c_2}=\frac12R_P^{c_1c_2}$ includes the $1/2!$ of the two-argument $\operatorname{Sym}$.

\paragraph{Reversal parity.}
The word sum of each left-hand side has a definite parity under the reversal of lemma~\ref{lem-reversal}. A brace is reversal-even, and by $(UV)^{\mathrm{rev}}=V^{\mathrm{rev}}U^{\mathrm{rev}}$ the anticommutator of two reversal-even word sums is even and their commutator is odd. The exchanges of letters commute with reversal. Hence $\mathcal{W}_{\mathrm{ch}}$, $\mathcal{W}_{\mathrm{sp}}$, $\mathcal{W}_{33}$ and $\mathcal{W}_{44}$ are reversal-even and $\mathcal{W}_{34}$ is reversal-odd. Lemma~\ref{lem-reversal} then leaves only the block numbers $r\equiv N\pmod 2$ in the four even word sums and $r\equiv N+1\pmod2$ in the odd one:
\begin{align}
\text{Equations~\eqref{eq-quartic-ff-T4-chain}, \eqref{eq-quartic-ff-T4-split}, \eqref{eq-quartic-fTTT-fTTT}}&:\ N=6,\quad r\in\{6,4,2\};
\nonumber\\
\text{Equation~\eqref{eq-quartic-fTTT-T4}}&:\ N=7,\quad r\in\{6,4,2\};
\nonumber\\
\text{Equation~\eqref{eq-quartic-T4-T4}}&:\ N=8,\quad r\in\{8,6,4,2\}.
\label{eq-quartic-D7-layers}
\end{align}
The odd layers vanish as formal word sums, before any color contraction. This cancellation holds for both the chain word sum~\eqref{eq-quartic-D7-words-chain}, which consists of two anticommutators of braces, and the split word sum. For the commutator~\eqref{eq-quartic-D7-words-f3T4} the seven-charge layer is absent: every term in~\eqref{eq-quartic-fTTT-T4} carries at least one delta. The right-hand sides give the surviving layers in terms of the cores in the main text and the tables in appendix~\ref{app-quartic-D8}. There are two tables per pairing, except for~\eqref{eq-quartic-fTTT-T4} and~\eqref{eq-quartic-T4-T4}, which each have a third table. Their $\mathbf{T}^6$ tables give the orbit representatives of the displayed group sums.

\paragraph{The top layer.}
Let $\mathcal{Y}=\sum_w s_w\,w$ be a sum of words in the letters $A_1,\ldots,A_N$, every word containing every letter exactly once. The only partition of $N$ positions into $N$ blocks is the partition into singletons, and $E(A)=A$, so the $N$-block term in~\eqref{eq-pbw-phi} for a single word $A_{r_1}\cdots A_{r_N}$ is $\operatorname{Sym}(A_{r_1},\ldots,A_{r_N})=\operatorname{Sym}(A_1,\ldots,A_N)$. Summed over the words,
\begin{align}
P_N(\mathcal{Y})=\Big(\sum_w s_w\Big)\operatorname{Sym}(A_1,\ldots,A_N)
=\frac{1}{N!}\Big(\sum_w s_w\Big)\{A_1,\ldots,A_N\}.
\label{eq-quartic-D7-top}
\end{align}
For the reversal-even sums with $N=6,8$, this fixes the coefficient of the $N$-charge core. The quadrupole~\eqref{def-quadrupole} has four words of coefficient $\tfrac12$, the dipole has one word of coefficient $1$, and the tripole~\eqref{eq-tripole-dipoles} has six words of coefficient $\tfrac16$. Expanding products of these operators and renaming the summed adjoint indices gives the same letters and color tensor as on the left, up to a sign (appendix~\ref{BS4-layers}). Matching the signed total coefficients then cancels the $N$-block component by~\eqref{eq-quartic-D7-top}. By reversal parity the remainder has degree at most $N-2$. For $\mathcal{W}_{34}$ the signed total is zero and the six-block component comes from one cross-brace commutator. For $\mathcal{W}_{44}$ it comes from two commutators after subtracting the eight-charge core. Appendix~\ref{BS4-layers} derives both six-block sums. At each step we subtract the complete matched operator, including its lower-degree terms such as the one in~\eqref{B4-QD-example}. The remaining four-block component can itself generate dipoles in~\eqref{eq-quartic-D7-r4-entry}, which enter the two-charge table together with the two-block remainder.

\paragraph{Relabeling symmetries.}
A permutation of the parton labels acts on a left-hand side by relabeling the letters. The permutation is a signed symmetry if a relabeling of dummy adjoint indices restores the original word sum and maps $K$ to $\pm K$. The contracted expression then acquires the same sign. An anticommutator or commutator of two braces in~\eqref{eq-quartic-D7-words-chain}--\eqref{eq-quartic-D7-words-T4T4} is invariant under any permutation of the letters inside one of its braces. Interchanging the braces leaves an anticommutator invariant and changes the sign of a commutator. A closure is invariant under any permutation of the letters that permutes its terms.

For example, $(k\ n)$ maps the letters $\mathbf{T}_k^b,\mathbf{T}_n^a$ of the chain topology to $\mathbf{T}_n^b,\mathbf{T}_k^a$. Renaming $a\leftrightarrow b$ restores them, interchanged inside the four-letter brace, and maps $f^{abc_1}f^{c_1cc_2}$ to $f^{bac_1}f^{c_1cc_2}=-f^{abc_1}f^{c_1cc_2}$; hence $(k\ n)_-$. The exchanges $(j\ m)$ of the chain topology and $(k\ m)$ in~\eqref{eq-quartic-fTTT-fTTT} are even by construction, since $\mathcal{W}_{\mathrm{ch}}$ and $\mathcal{W}_{33}$ contain their own $(A_2\leftrightarrow A_5)$ and $(A_3\leftrightarrow A_5)$ images. So are $(j\ m)$ and $(k\ n)$ in~\eqref{eq-quartic-fTTT-T4}, because the four commutators of $\mathcal{W}_{34}$ are the images of the first under the group generated by $(A_2\leftrightarrow A_5)$ and $(A_3\leftrightarrow A_6)$. The other generators stated in \S\,\ref{sec-quartic} are verified in the same way:
\begin{center}
\renewcommand{\arraystretch}{1.2}
\begin{tabular}{c|c|c|c|c}
identity & generator & renaming & image of $K$ & sign \\ \hline
\eqref{eq-quartic-ff-T4-split} & $(l\ m)$ & $c\leftrightarrow d$ & $f^{abc_1}f^{dcc_2}$ & $-$ \\
 & $(k\ n)$ & $a\leftrightarrow b$ & $f^{bac_1}f^{cdc_2}$ & $-$ \\
 & $(i\ j)(k\ l)(m\ n)$ & $c_1\leftrightarrow c_2$, $a\leftrightarrow d$, $b\leftrightarrow c$ & $f^{dcc_2}f^{bac_1}$ & $+$ \\ \hline
\eqref{eq-quartic-fTTT-fTTT} & $(i\ j)(l\ n)$ & $c_1\leftrightarrow c$, $c_2\leftrightarrow a$ & $f^{c_2bc}f^{bc_1a}$ & $+$ \\
 & $(i\ l)(j\ n)$ & $c_1\leftrightarrow c_2$, $a\leftrightarrow c$ & $f^{cbc_2}f^{bac_1}$ & $+$ \\ \hline
\eqref{eq-quartic-fTTT-T4} & $(j\ k)(m\ n)$ & $c\leftrightarrow d$ & $if^{abc_1}$ & $+$ \\
 & $(l\ p)$ & $a\leftrightarrow b$ & $if^{bac_1}$ & $-$ \\
\end{tabular}
\end{center}
For $(i\ j)(k\ l)(m\ n)$ and $(i\ j)(l\ n)$ the renaming permutes the letters within their braces. For $(i\ l)(j\ n)$ it gives the braces $\{\mathbf{T}_l^{c_2},\mathbf{T}_n^a,\mathbf{T}_k^d\}$ and $\{\mathbf{T}_i^{c_1},\mathbf{T}_j^c,\mathbf{T}_m^d\}$, the two braces of the $(k\leftrightarrow m)$ image of the first term, so that the two terms of $\mathcal{W}_{33}$ are interchanged and their sum is invariant. The renaming $c\leftrightarrow d$ for $(j\ k)(m\ n)$ does not involve $K$.

The generators determine the structure of each group. The group $G_{\mathrm{ch}}$ defined in~\eqref{eq-quartic-ffT4-groups} is the Klein four-group. In the dihedral group $G_{\mathrm{sp}}$ of order eight, $(l\ m)$ and $(k\ n)$ commute and are interchanged by conjugation with $(i\ j)(k\ l)(m\ n)$. The three commuting involutions of sign $+$ generate $G_{33}$ in~\eqref{eq-quartic-f3f3-group}, which is isomorphic to $(\mathbb{Z}_2)^3$. The group $G_{34}$ in~\eqref{eq-quartic-f3T4-group} is a direct product of two factors. The first is the hyperoctahedral group of type $B_2$, isomorphic to the dihedral group of order eight. Its three generators of sign $+$ act on the pairs $(j,m)$ and $(k,n)$. The second is the group of order two generated by $(l\ p)_-$. In each case the signs of the generators define a character. In particular, both conjugate generators of $G_{\mathrm{sp}}$ have sign $-$.

For~\eqref{eq-quartic-T4-T4} the word set~\eqref{eq-quartic-D7-T4T4-wordset} makes the symmetry explicit. The set $\mathcal{O}$ is invariant under every permutation of the four pairs and under the exchange of the two letters of any pair, and $K=1$, while the two letters of a pair share their adjoint index. Hence the eight-term closure is invariant under all of $G_{44}$, and so is $\mathcal{P}$. Although only three endpoint exchanges are displayed, exchanging the endpoints of the first pair also permutes the eight terms. Reversing all four pairs interchanges the two braces of an anticommutator. Reversing the first pair alone therefore maps the term for $S$ to that for the complementary subset $\{2,3,4\}\setminus S$ with the braces interchanged. The group $G_{44}\cong\mathfrak{S}_4\ltimes(\mathbb{Z}_2)^4$ defined in~\eqref{eq-quartic-T4T4-group} is the hyperoctahedral group of type $B_4$. Permutations act on the four pairs $(i_r,j_r)$, and sign changes exchange the endpoints within a pair.

\paragraph{Orbit sums and stabilizers.}
In the table sum~\eqref{eq-quartic-table-sum}, the groups above act by relabeling the set partitions of the positions. The sign of a product of generators is the product of their signs. Let $H=\mathrm{Stab}_G(P)$. For each partition $Q$ in the orbit $G\cdot P$, choose $g_Q\in G$ such that $g_Q(P)=Q$. Every $g\in G$ with $g(P)=Q$ can be written as $g_Qh$ for a unique $h\in H$. By the orbit-stabilizer theorem, $|H|=|G|/|G\cdot P|$. Hence $\sum_{g\in G}g(X)=\sum_{Q}\sum_{h\in H}g_Q\big(h(X)\big)$ for an operator $X$ supported on $\Delta_P$, and
\begin{align}
\frac{|G\newcdot P|}{|G|}\sum_{g\in G}g(X)=\sum_{Q\in G\cdot P}g_Q(X)
\label{eq-quartic-D7-stabilizer}
\end{align}
holds for every choice of the representatives $g_Q$ if and only if $h(X)=X$ for all $h\in H$. If $h(X)=X$, the inner sum is $|H|\,g_Q(X)$. Conversely, replacing one representative $g_Q$ by $g_Qh$ leaves the left-hand side unchanged, so $g_Q(h(X))=g_Q(X)$ and $h(X)=X$.

\paragraph{Stabilizers of the rows.}
For each row in appendix~\ref{app-quartic-D8}, the stabilizer of the support fixes $\Delta_PX_P$ as an operator. It maps the support to itself and the entry to an operator that equals $X_P$ on the support by the symmetries \eqref{eq-quadrupole-symmetries} of $\mathbf{Q}$, by delta transitivity (appendix~\ref{app-quartic-D1}) and by the Jacobi relation~\eqref{eq-quadrupole-jacobi}. By~\eqref{eq-quartic-D7-stabilizer}, a row therefore contributes to the table sum~\eqref{eq-quartic-table-sum} the sum of its entry over the distinct images of the support, each image counted once with its sign.

The equality is an operator identity. For all but six of the $116$ rows of the fourteen tables the stabilizer image of the entry is formally identical to the entry once the symmetries of $\mathbf{Q}$ and delta transitivity are used. For six rows, five in the tables of the five multi-charge identities and one in those of the disconnected identity~\eqref{eq-quartic-f3-f3-disconnected}, it agrees only after the Jacobi relation. These are the row $1|2|34|56$ of table~\ref{tab-quartic-ffT4-split-r4}, the rows $1|2|3|456$ and $1|236|4|5$ of table~\ref{tab-quartic-f3-f3-r4}, the rows $1|235|47|68$ and $1|2357|4|68$ of table~\ref{tab-quartic-T4T4-r4}, and the row $15|2|34|6$ of table~\ref{tab-quartic-f3f3disc-r4}, whose stabilizer in $G_{\mathrm{d}}$ is $\{e,(i\ m)(j\ n)(k\ l)_+\}$. For the first of them the stabilizer of the support $\delta_{kl}\delta_{mn}$ in $G_{\mathrm{sp}}$ has order four, $|G_{\mathrm{sp}}\cdot P|=2$, and it contains $h=(i\ j)(k\ l)(m\ n)$, which maps the quadrupole part of the entry as
\begin{align}
h\big(-2C_A\mathbf{Q}_{ijkm}+4C_A\mathbf{Q}_{ikjm}\big)
&=-2C_A\mathbf{Q}_{jiln}+4C_A\mathbf{Q}_{jlin}
=2C_A\mathbf{Q}_{ijkm}+4C_A\mathbf{Q}_{jkim}
\nonumber\\*
&=-2C_A\mathbf{Q}_{ijkm}+4C_A\mathbf{Q}_{ikjm},
\label{eq-quartic-D7-jacobi-example}
\end{align}
by the support ($l=k$, $n=m$), the antisymmetry $\mathbf{Q}_{jikm}=-\mathbf{Q}_{ijkm}$, and finally $\mathbf{Q}_{jkim}=\mathbf{Q}_{ikjm}-\mathbf{Q}_{ijkm}$, which is~\eqref{eq-quadrupole-jacobi} with $(i,j,k,l)\to(i,j,k,m)$. The $\widehat{d}_A$ and $\{\mathbf{D},\mathbf{D}\}$ parts of the entry are symmetric in their labels and are fixed directly. A prescription ``sum over the distinct images of the entry'' would be ambiguous for these six rows, since formally different entries can be images of one another;~\eqref{eq-quartic-table-sum} is unambiguous, and this is why the tables are read in coset form. For the representative terms of the displayed $\mathbf{T}^6$ group sums in~\eqref{eq-quartic-fTTT-T4} and \eqref{eq-quartic-T4-T4} the table sum gives the coefficients $-72\cdot\tfrac{8}{16}=-36$, $-72\cdot\tfrac{4}{16}=-18$, $96\cdot\tfrac{2}{16}=12$ and $-384\cdot\tfrac{24}{384}=-24$, $576\cdot\tfrac{12}{384}=18$, $-336\cdot\tfrac{96}{384}=-84$ of the main text from the table entries.

\paragraph{Computation of the tables.}
For the three six-charge identities of \S\,\ref{sec-quartic-six-eight} we subtract the cores in~\eqref{eq-quartic-ff-T4-chain}, \eqref{eq-quartic-ff-T4-split} and~\eqref{eq-quartic-fTTT-fTTT} from the respective left-hand sides. For~\eqref{eq-quartic-fTTT-T4} and~\eqref{eq-quartic-T4-T4} we subtract the six-charge orbit sums and, in the latter case, the eight-charge core. Each term in a six-charge orbit sum already carries deltas. In its PBW expansion we combine these equalities with the ones from~\eqref{eq-quartic-D7-block} to obtain a partition of the original seven or eight positions. A factor $C_A$ already present in an orbit sum counts as a bubble by~\eqref{eq-f-contraction-2}. The same procedure applies to the disconnected pairing~\eqref{eq-quartic-f3-f3-disconnected} with its six-charge core in appendix~\ref{BS4-layers}.

For each partition $P$ of the positions into four blocks, we compute the four-block component of the remainder word by word. We expand the block factors using~\eqref{eq-pbw-theta} and evaluate them using~\eqref{eq-quartic-D7-block}. Summing the words with their coefficients gives $\Delta_PR_P^{c_1c_2c_3c_4}\operatorname{Sym}(\mathbf{T}_{t_1}^{c_1},\ldots,\mathbf{T}_{t_4}^{c_4})$,~\eqref{eq-quartic-D7-layer}. With $R_P$ reduced to the form \eqref{eq-quartic-D7-span}, the right-hand side of~\eqref{eq-quartic-D7-r4-entry} without the term $C_A^3(\text{dipoles})$ is the entry of the row $P$, while the dipoles are carried to the two-block partitions on which they are supported. The same procedure for each partition into two blocks gives the two-block component $2c_PC_A^3\mathbf{D}$ with $R_P^{c_1c_2}=2c_PC_A^3\delta^{c_1c_2}$. Adding the dipoles carried to this partition gives the row entry. Finally we group partitions into orbits. We check that the corresponding entries are signed images of each other as operators, then retain one representative and the size of its orbit.

As an example, take the chain topology and the partition $P=1|2|3|456$, with blocks $\{i\},\{j\},\{k\},\{l,m,n\}$ and support $\delta_{lm}\delta_{ln}$. The four-block component of the left-hand side of~\eqref{eq-quartic-ff-T4-chain} minus its core $48\{\mathbf{Q}_{ilkn},\mathbf{D}_{jm}\}$ has
\begin{align}
R_P=-16\,d_A-\frac{8}{3}C_A\,f^{c_1c_2x}f^{xc_3c_4}+\frac43C_A\,f^{c_1c_3x}f^{xc_2c_4},
\label{eq-quartic-D7-example-R}
\end{align}
and~\eqref{eq-quartic-D7-r4-entry} with $(t_1,t_2,t_3,t_4)=(i,j,k,l)$ gives the entry
\begin{align}
&-\frac23\,\widehat{d}_A^{wxyz}\{\mathbf{T}_i^{w},\mathbf{T}_j^{x},\mathbf{T}_k^{y},\mathbf{T}_l^{z}\}
-\frac{4C_A}{3}\mathbf{Q}_{ijkl}+\frac{2C_A}{3}\mathbf{Q}_{ikjl}
\nonumber\\*
&\quad-\frac{20C_A^2}{3(N_A+2)}\Big(\{\mathbf{D}_{ij},\mathbf{D}_{kl}\}+\{\mathbf{D}_{ik},\mathbf{D}_{jl}\}+\{\mathbf{D}_{il},\mathbf{D}_{jk}\}\Big),
\label{eq-quartic-D7-example-entry}
\end{align}
the first row of table~\ref{tab-quartic-ffT4-chain-r4}. It comes with the dipoles $\tfrac{5\zeta_0\,C_A^3}{12(N_A+2)}=-\tfrac{20\,C_A^3}{3(N_A+2)}$ times the seven contact terms in~\eqref{eq-quartic-trace-dipoles} with $(i,j,k,l)$, and $\tfrac{\theta_{12}}{8}=-\tfrac13$ and $\tfrac{\theta_{13}}{8}=\tfrac16$ times the tree contact terms, $-\tfrac{C_A^3}{3}(\delta_{il}\delta_{jk}-\delta_{ik}\delta_{jl})\mathbf{D}_{ij}+\tfrac{C_A^3}{6}(\delta_{il}\delta_{jk}-\delta_{ij}\delta_{kl})\mathbf{D}_{ik}$. Multiplied by $\delta_{lm}\delta_{ln}$, these dipoles are supported on the two-block partitions $1456|23$, $13|2456$, $12|3456$, $123|456$, $12456|3$, $13456|2$ and $1|23456$, where they are added to the genuine two-block components. For instance, the row $123|456$ of table~\ref{tab-quartic-ffT4-chain-r2} collects the genuine two-block component $\tfrac{31}{6}C_A^3\mathbf{D}_{il}$ of that partition and the dipoles carried to it by nine of its eleven four-block refinements. Among them is $+\tfrac{20C_A^3}{3(N_A+2)}\mathbf{D}_{il}$ from the row $1|2|3|456$ just computed, the term $-\delta_{ij}\delta_{ik}\mathbf{D}_{il}$ in~\eqref{eq-quartic-trace-dipoles} with its coefficient $-\tfrac{20C_A^3}{3(N_A+2)}$. The total is $-\big(\tfrac{40}{3}+\tfrac{70}{3(N_A+2)}\big)C_A^3\mathbf{D}_{il}$, the entry printed there. Every set partition of the positions is treated in this way, so the tables exhaust all supports.

\subsection{The split and last-leg pairings \texorpdfstring{$ff\mathbf{T}\mathbf{T}\otimes f\mathbf{T}\mathbf{T}\mathbf{T}$}{ffTT x fTTT}}
\label{app-quartic-D6}
The pairing in~\eqref{eq-quartic-ff-fTTT-split} is the smallest that requires every step of the method in appendix~\ref{app-quartic-D7}. We give the full derivation below and use the result in the last paragraph to derive~\eqref{eq-quartic-ff-fTTT-lastleg}. In the notation of appendix~\ref{app-quartic-D7}, with the positions $(1,2,3,4,5)=(i,j,k,l,m)$, the left-hand side is
\begin{align}
\mathcal{L}_{ijklm}\equiv
K^{c_1c_2c_3da}\Big[\{\mathbf{T}_i^{c_1},\mathbf{T}_j^{c_2}\},
       \{\mathbf{T}_k^{c_3},\mathbf{T}_l^d,\mathbf{T}_m^a\}\Big],
\qquad
K^{c_1c_2c_3da}\equiv i f^{abc_1}f^{cdc_2}f^{bcc_3},
\label{eq-quartic-D6-lhs}
\end{align}
with the slot assignment $c_1\to i$, $c_2\to j$, $c_3\to k$, $d\to l$, $a\to m$ of the five free indices of the color tensor; $b$ and $c$ are summed. We use $c_A$ and $\delta_3$ defined in~\eqref{eq-quartic-primitive-adjoint}, and $\Xi_{ijkl}$ for the seven-term dipole combination defined in~\eqref{eq-quartic-D5-seven-term}.

\paragraph{Step 1: the signed word sum and its antisymmetry.}
The anticommutator $\{\mathbf{T}_i^{c_1},\mathbf{T}_j^{c_2}\}$ is the sum of the two words $o_1\in\{\mathbf{T}_i^{c_1}\mathbf{T}_j^{c_2},\;\mathbf{T}_j^{c_2}\mathbf{T}_i^{c_1}\}$, and the brace $\{\mathbf{T}_k^{c_3},\mathbf{T}_l^d,\mathbf{T}_m^a\}$ is the sum of the six orderings $o_2$ of its letters. The commutator is therefore the signed sum of $24$ five-letter words,
\begin{align}
\mathcal{L}_{ijklm}
=K^{c_1c_2c_3da}\sum_{o_1}\sum_{o_2}\big(o_1 o_2-o_2 o_1\big),
\label{eq-quartic-D6-words}
\end{align}
twelve with the sign $+$ (the two letters of the first brace precede the three letters of the second) and twelve with the sign $-$ (they follow). The simultaneous relabeling $\sigma=(i\ j)(l\ m)$ maps the operator $[\{\mathbf{T}_i^{c_1},\mathbf{T}_j^{c_2}\},\{\mathbf{T}_k^{c_3},\mathbf{T}_l^d,\mathbf{T}_m^a\}]$ to $[\{\mathbf{T}_j^{c_1},\mathbf{T}_i^{c_2}\},\{\mathbf{T}_k^{c_3},\mathbf{T}_m^d,\mathbf{T}_l^a\}]$. Renaming the dummies $c_1\leftrightarrow c_2$, $d\leftrightarrow a$ restores the original operator and turns the color tensor into $K^{c_2c_1c_3ad}$; renaming also the summed pair $b\leftrightarrow c$,
\begin{align}
K^{c_2c_1c_3ad}\big|_{b\leftrightarrow c}
=i f^{dcc_2}f^{bac_1}f^{cbc_3}
=i\,(-f^{cdc_2})(-f^{abc_1})(-f^{bcc_3})
=-K^{c_1c_2c_3da},
\label{eq-quartic-D6-kernel-odd}
\end{align}
so that
\begin{align}
\sigma\,\mathcal{L}_{ijklm}\equiv\mathcal{L}_{jikml}=-\mathcal{L}_{ijklm}
\label{eq-quartic-D6-antisymmetry}
\end{align}
as a formal signed word sum: $\sigma$ maps each of the $24$ words, with its color tensor, to minus another word of the sum. The block decomposition \eqref{eq-pbw-phi} is applied word by word and commutes with the relabeling of the letters. For any word sum $\mathcal{V}$ in the five letters, the component of $\sigma\mathcal{V}$ associated with $\sigma P$, the partition $P$ with its blocks relabeled, is the relabeled component of $\mathcal{V}$ associated with $P$. Let $\mathcal{L}^{(P)}$ be the component of $\mathcal{L}_{ijklm}$ associated with $P$, a sum of terms with $|P|$ blocks. Since $\mathcal{L}_{ijklm}=-\sigma\mathcal{L}_{ijklm}$, the component $\mathcal{L}^{(\sigma P)}$ is minus the component of $\sigma\mathcal{L}_{ijklm}$ associated with $\sigma P$, which is $\sigma(\mathcal{L}^{(P)})$:
\begin{align}
\mathcal{L}^{(\sigma P)}=-\sigma\big(\mathcal{L}^{(P)}\big)
\qquad\text{for every set partition }P,
\label{eq-quartic-D6-component-odd}
\end{align}
where $\sigma(\mathcal{L}^{(P)})$ is $\mathcal{L}^{(P)}$ with the labels exchanged. In particular $\mathcal{L}^{(P)}=-\sigma(\mathcal{L}^{(P)})$ when $\sigma P=P$. Equation~\eqref{eq-quartic-D6-component-odd} halves the work: one representative of every pair $\{P,\sigma P\}$ suffices, and $\mathcal{L}^{(P)}=0$ for every $\sigma$-fixed partition $P$ whose component is $\sigma$-invariant.

\paragraph{Step 2: reversal parity.}
Each brace is reversal-even, so the commutator \eqref{eq-quartic-D6-words} is reversal-odd. By lemma~\ref{lem-reversal} with $n=5$, the sum of the terms with $r$ blocks vanishes unless $(-1)^{5-r}=-1$, i.e.\ unless $r$ is even. The five-block component (the would-be $\mathbf{T}^5$ layer), the three-block components (the $\mathbf{T}^3$ layer, $25$ set partitions) and the one-block component (a single charge carrying the five letters of one parton) therefore vanish identically, before any color contraction, and
\begin{align}
\mathcal{L}_{ijklm}=\sum_{|P|=4}\mathcal{L}^{(P)}+\sum_{|P|=2}\mathcal{L}^{(P)} .
\label{eq-quartic-D6-two-layers}
\end{align}
The ten four-block partitions form the $\mathbf{T}^4$ layer, the fifteen two-block partitions the $\mathbf{T}^2$ layer. The five-block term is also absent directly, since the fully symmetric part of a commutator vanishes, in agreement with the vanishing of $\mathcal{L}_{ijklm}$ for five distinct labels.

\paragraph{Step 3: the four-block layer.}
A four-block partition consists of one pair $\{p,q\}$ and three singletons $n_1,n_2,n_3$. In the decomposition \eqref{eq-pbw-phi} of a word, a singleton contributes $E(\mathbf{T})=\mathbf{T}$, and by~\eqref{eq-pbw-low-theta} the pair contributes $E(\mathbf{T}_p\mathbf{T}_q)=\frac{1}{2}[\mathbf{T}_p,\mathbf{T}_q]$ if $p$ precedes $q$ in the word and $E(\mathbf{T}_q\mathbf{T}_p)=\frac12[\mathbf{T}_q,\mathbf{T}_p]$ otherwise; the four factors are then symmetrized by $\operatorname{Sym}$.

\emph{Pairs inside one brace vanish.} For the pair $\{i,j\}$ the three singletons $\mathbf{T}_k^{c_3},\mathbf{T}_l^d,\mathbf{T}_m^a$ and the sign of a word do not depend on the order $o_1$ of the first brace, while the pair factor summed over the two orders is
\begin{align}
E(\mathbf{T}_i^{c_1}\mathbf{T}_j^{c_2})+E(\mathbf{T}_j^{c_2}\mathbf{T}_i^{c_1})
=\frac12[\mathbf{T}_i^{c_1},\mathbf{T}_j^{c_2}]+\frac12[\mathbf{T}_j^{c_2},\mathbf{T}_i^{c_1}]=0 .
\label{eq-quartic-D6-inbrace-cancel}
\end{align}
For a pair $\{p,q\}\subset\{k,l,m\}$, three of the six orders $o_2$ have $p$ before $q$ and three have $q$ before $p$, with the same singleton factors and the same sign, so the pair factors again cancel by~\eqref{eq-quartic-D6-inbrace-cancel}. Hence $\mathcal{L}^{(P)}=0$ for the four partitions $ij|k|l|m$, $i|j|kl|m$, $i|j|km|l$ and $i|j|lm|k$.

\emph{Cross-brace pairs.} Let $p\in\{i,j\}$ and $q\in\{k,l,m\}$. In every word $o_1 o_2$, which carries the sign $+$, the letter $p$ precedes $q$ and the pair factor is $\frac12[\mathbf{T}_p,\mathbf{T}_q]$; in every word $o_2 o_1$, which carries the sign $-$, $q$ precedes $p$ and the signed pair factor is $-\frac12[\mathbf{T}_q,\mathbf{T}_p]=+\frac12[\mathbf{T}_p,\mathbf{T}_q]$. All $24$ words contribute the same four factors, so that, with $n_1,n_2,n_3$ the three other labels,
\begin{align}
\mathcal{L}^{(pq|n_1|n_2|n_3)}
=24\operatorname{Sym}\Big(\tfrac12[\mathbf{T}_p,\mathbf{T}_q],\mathbf{T}_{n_1},\mathbf{T}_{n_2},\mathbf{T}_{n_3}\Big)
=\frac12\Big\{[\mathbf{T}_p,\mathbf{T}_q],\mathbf{T}_{n_1},\mathbf{T}_{n_2},\mathbf{T}_{n_3}\Big\},
\label{eq-quartic-D6-four-block-general}
\end{align}
where the adjoint indices and $K$ are understood. Inserting $[\mathbf{T}_p^{h_p},\mathbf{T}_q^{h_q}]=i\delta_{pq}f^{h_ph_qe}\mathbf{T}_p^e$, with $h_p,h_q$ the slots of $p,q$, and the factor $i$ of $K$,
\begin{align}
\mathcal{L}^{(pq|n_1|n_2|n_3)}
=-\frac12\,\delta_{pq}\,f^{abc_1}f^{cdc_2}f^{bcc_3}f^{h_ph_qe}
 \{\mathbf{T}_p^e,\mathbf{T}_{n_1}^{h_{n_1}},\mathbf{T}_{n_2}^{h_{n_2}},\mathbf{T}_{n_3}^{h_{n_3}}\}.
\label{eq-quartic-D6-four-block-kernel}
\end{align}
The six cross-brace pairs give six contractions of $K$ with one structure constant:
\begin{align}
(j,k):\quad& f^{cdc_2}f^{bcc_3}f^{c_2c_3e}=f^{dc_2c}\,f^{bcc_3}\,(-f^{ec_3c_2})=-\frac{C_A}{2}f^{dbe},
\nonumber\\
(j,l):\quad& f^{cdc_2}f^{c_2de}=-f^{cdc_2}f^{edc_2}=-C_A\delta^{ce},
\nonumber\\
(j,m):\quad& f^{abc_1}f^{cdc_2}f^{bcc_3}f^{c_2ae}
 =f^{c_1ab}\,f^{c_3bc}\,(-f^{dcc_2})\,f^{ec_2a}=-\operatorname{Tr}_A(F_A^{c_1}F_A^{c_3}F_A^dF_A^e),
\nonumber\\
(i,k):\quad& f^{abc_1}f^{bcc_3}f^{c_1c_3e}=f^{abc_1}\,f^{ec_1c_3}\,f^{cc_3b}=\frac{C_A}{2}f^{aec},
\nonumber\\
(i,l):\quad& f^{abc_1}f^{cdc_2}f^{bcc_3}f^{c_1de}
 =f^{abc_1}\,f^{ec_1d}\,(-f^{c_2dc})\,(-f^{c_3cb})=\operatorname{Tr}_A(F_A^aF_A^eF_A^{c_2}F_A^{c_3}),
\nonumber\\
(i,m):\quad& f^{abc_1}f^{c_1ae}=f^{bc_1a}f^{ec_1a}=C_A\delta^{be}.
\label{eq-quartic-D6-six-kernels}
\end{align}
The $(j,k)$ and $(i,k)$ lines both use the triangle identity~\eqref{eq-f-contraction-3}. For the first we take $(a,b,c)\to(d,b,e)$ with loop $(x,y,z)\to(c_2,c,c_3)$, and for the second $(a,b,c)\to(a,e,c)$ with loop $(b,c_1,c_3)$. The $(j,l)$ and $(i,m)$ lines use the bubble identity~\eqref{eq-f-contraction-2}. The $(j,m)$ and $(i,l)$ lines give the four-index trace in~\eqref{eq-quartic-D1-adjoint-traces} with loop indices $(a,b,c,c_2)$ and $(b,c_1,d,c)$, respectively. We write each factor in cyclic order with its free index first. Inserting~\eqref{eq-quartic-D6-six-kernels} into~\eqref{eq-quartic-D6-four-block-kernel} gives the six components
\begin{align}
\mathcal{L}^{(i|jk|l|m)}&=\frac{C_A}{4}\,\delta_{jk}\,f^{abc_1}f^{dbe}
 \{\mathbf{T}_i^{c_1},\mathbf{T}_j^e,\mathbf{T}_l^d,\mathbf{T}_m^a\},
\nonumber\\
\mathcal{L}^{(ik|j|l|m)}&=-\frac{C_A}{4}\,\delta_{ik}\,f^{aec}f^{cdc_2}
 \{\mathbf{T}_i^e,\mathbf{T}_j^{c_2},\mathbf{T}_l^d,\mathbf{T}_m^a\},
\nonumber\\
\mathcal{L}^{(i|jl|k|m)}&=\frac{C_A}{2}\,\delta_{jl}\,f^{abc_1}f^{bec_3}
 \{\mathbf{T}_i^{c_1},\mathbf{T}_j^e,\mathbf{T}_k^{c_3},\mathbf{T}_m^a\},
\nonumber\\
\mathcal{L}^{(im|j|k|l)}&=-\frac{C_A}{2}\,\delta_{im}\,f^{cdc_2}f^{ecc_3}
 \{\mathbf{T}_i^e,\mathbf{T}_j^{c_2},\mathbf{T}_k^{c_3},\mathbf{T}_l^d\},
\nonumber\\
\mathcal{L}^{(i|jm|k|l)}&=\frac12\,\delta_{jm}\operatorname{Tr}_A(F_A^{c_1}F_A^{c_3}F_A^dF_A^e)
 \{\mathbf{T}_i^{c_1},\mathbf{T}_j^e,\mathbf{T}_k^{c_3},\mathbf{T}_l^d\},
\nonumber\\
\mathcal{L}^{(il|j|k|m)}&=-\frac12\,\delta_{il}\operatorname{Tr}_A(F_A^aF_A^eF_A^{c_2}F_A^{c_3})
 \{\mathbf{T}_i^e,\mathbf{T}_j^{c_2},\mathbf{T}_k^{c_3},\mathbf{T}_m^a\}.
\label{eq-quartic-D6-six-components}
\end{align}
The permutation $\sigma$ maps $i|jk|l|m\to ik|j|l|m$, $i|jl|k|m\to im|j|k|l$ and $i|jm|k|l\to il|j|k|m$. By~\eqref{eq-quartic-D6-component-odd}, $\mathcal{L}^{(ik|j|l|m)}$, $\mathcal{L}^{(im|j|k|l)}$ and $\mathcal{L}^{(il|j|k|m)}$ are the negatives of the $\sigma$-images of $\mathcal{L}^{(i|jk|l|m)}$, $\mathcal{L}^{(i|jl|k|m)}$ and $\mathcal{L}^{(i|jm|k|l)}$, respectively. We therefore reduce the three representative terms $i|jk|l|m$, $i|jl|k|m$ and $i|jm|k|l$, whose supports are $\delta_{jk}$, $\delta_{jl}$ and $\delta_{jm}$, and obtain the other three by~\eqref{eq-quartic-D6-component-odd}.

\emph{The representative term with support $\delta_{jk}$.} The tensor $f^{abc_1}f^{dbe}=-f^{ac_1b}f^{bed}$ is $-f^{cde}f^{eab}$ with $(c,d,e,a,b)\to(a,c_1,b,e,d)$: the index $c=a$ sits on $\mathbf{T}_m$, $d=c_1$ on $\mathbf{T}_i$, $a=e$ on $\mathbf{T}_j$ and $b=d$ on $\mathbf{T}_l$. Equation~\eqref{eq-quartic-symmetric-four-charge} with its labels $(i,k,l,m)$ replaced by $(I,K,L,M)=(m,i,j,l)$, in the notation introduced in~\eqref{eq-quartic-D4-F-def}, gives
\begin{align}
f^{abc_1}f^{dbe}
 \{\mathbf{T}_i^{c_1},\mathbf{T}_j^e,\mathbf{T}_l^d,\mathbf{T}_m^a\}
=-12\mathbf{Q}_{mijl}
 -3C_A^2(\delta_{lm}\delta_{ij}-\delta_{jm}\delta_{il})\mathbf{D}_{im},
\label{eq-quartic-D6-jk-instance}
\end{align}
and $\mathbf{Q}_{mijl}=-\mathbf{Q}_{imjl}=-\mathbf{Q}_{jlim}$ by~\eqref{eq-quadrupole-symmetries}. With the prefactor $\frac{C_A}{4}\delta_{jk}$ and delta transitivity on the supports, $\delta_{jk}\delta_{ij}\delta_{lm}\mathbf{D}_{im}=\delta_{ij}\delta_{ik}\delta_{lm}\mathbf{D}_{il}$ and $\delta_{jk}\delta_{il}\delta_{jm}\mathbf{D}_{im}=\delta_{il}\delta_{jk}\delta_{jm}\mathbf{D}_{ij}$,
\begin{align}
\mathcal{L}^{(i|jk|l|m)}
=3C_A\,\delta_{jk}\mathbf{Q}_{jlim}
-\frac{3C_A^3}{4}\,\delta_{ij}\delta_{ik}\delta_{lm}\mathbf{D}_{il}
+\frac{3C_A^3}{4}\,\delta_{il}\delta_{jk}\delta_{jm}\mathbf{D}_{ij}.
\label{eq-quartic-D6-jk-reduced}
\end{align}

\emph{The representative term with support $\delta_{jl}$.} Likewise, $f^{abc_1}f^{bec_3}=-f^{ac_1b}f^{bec_3}$ is $-f^{cde}f^{eab}$ with $(c,d,e,a,b)\to(a,c_1,b,e,c_3)$ and $(I,K,L,M)=(m,i,j,k)$:
\begin{align}
f^{abc_1}f^{bec_3}
 \{\mathbf{T}_i^{c_1},\mathbf{T}_j^e,\mathbf{T}_k^{c_3},\mathbf{T}_m^a\}
=-12\mathbf{Q}_{mijk}
 -3C_A^2(\delta_{km}\delta_{ij}-\delta_{jm}\delta_{ik})\mathbf{D}_{im},
\label{eq-quartic-D6-jl-instance}
\end{align}
with $\mathbf{Q}_{mijk}=-\mathbf{Q}_{jkim}$. The prefactor is $\frac{C_A}{2}\delta_{jl}$, and $\delta_{jl}\delta_{ij}\delta_{km}\mathbf{D}_{im}=\delta_{ij}\delta_{il}\delta_{km}\mathbf{D}_{ik}$, $\delta_{jl}\delta_{ik}\delta_{jm}\mathbf{D}_{im}=\delta_{ik}\delta_{jl}\delta_{jm}\mathbf{D}_{ij}$:
\begin{align}
\mathcal{L}^{(i|jl|k|m)}
=6C_A\,\delta_{jl}\mathbf{Q}_{jkim}
-\frac{3C_A^3}{2}\,\delta_{ij}\delta_{il}\delta_{km}\mathbf{D}_{ik}
+\frac{3C_A^3}{2}\,\delta_{ik}\delta_{jl}\delta_{jm}\mathbf{D}_{ij}.
\label{eq-quartic-D6-jl-reduced}
\end{align}

\emph{The representative term with support $\delta_{jm}$.} The decomposition \eqref{eq-quartic-adjoint-ring} of the ordered adjoint trace with $(c_1,c_3,c_2,c_4)\to(c_1,c_3,d,e)$ reads
\begin{align}
\operatorname{Tr}_A(F_A^{c_1}F_A^{c_3}F_A^dF_A^e)
=\widehat{d}_A^{c_1dc_3e}+c_A\,\delta_3^{c_1dc_3e}
 -\frac{C_A}{6}\big(f^{c_3dx}f^{c_1xe}+f^{c_1c_3x}f^{dex}\big).
\label{eq-quartic-D6-jm-ring}
\end{align}
Lemma~\ref{lem-four-charge} for the brace reduces the trace subtraction by part~(a) and the two trees by part~(b). The primitive part of $\mathcal{L}^{(i|jm|k|l)}$ is $\frac12\delta_{jm}\widehat{d}_A^{c_1dc_3e}\{\mathbf{T}_i^{c_1},\mathbf{T}_j^e,\mathbf{T}_k^{c_3},\mathbf{T}_l^d\}$, which we write with the dummies $w,x,y,z$ in the order of the labels. By~\eqref{eq-quartic-four-charge-sym} at $|\mathcal U|=24$ and $6c_A=5C_A^2/(N_A+2)$, the trace subtraction is
\begin{align}
&\frac{c_A}{2}\,\delta_{jm}\,\delta_3^{c_1dc_3e}\{\mathbf{T}_i^{c_1},\mathbf{T}_j^e,\mathbf{T}_k^{c_3},\mathbf{T}_l^d\}
\nonumber\\*
&\quad=\frac{5C_A^2}{N_A+2}\,\delta_{jm}\Big(
 \{\mathbf{D}_{ij},\mathbf{D}_{kl}\}
 +\{\mathbf{D}_{ik},\mathbf{D}_{jl}\}
 +\{\mathbf{D}_{il},\mathbf{D}_{jk}\}\Big)
 +\frac{5C_A^3}{N_A+2}\,\delta_{jm}\,\Xi_{ijkl}.
\label{eq-quartic-D6-jm-trace}
\end{align}
The first tree, $f^{c_3dx}f^{c_1xe}=f^{c_3dx}f^{xec_1}$, has $(C,D,E,A,B)=(c_3,d,x,e,c_1)$ and the slot map $(I,K,L,M)=(k,l,j,i)$; the second, $f^{c_1c_3x}f^{dex}=f^{c_1c_3x}f^{xde}$, has $(C,D,E,A,B)=(c_1,c_3,x,d,e)$ and the slot map $(i,k,l,j)$. Part~(b) gives
\begin{align}
f^{c_3dx}f^{c_1xe}\{\mathbf{T}_i^{c_1},\mathbf{T}_j^e,\mathbf{T}_k^{c_3},\mathbf{T}_l^d\}
&=12\mathbf{Q}_{klji}
 +3C_A^2(\delta_{ik}\delta_{jl}-\delta_{jk}\delta_{il})\mathbf{D}_{kl},
\nonumber\\*
f^{c_1c_3x}f^{dex}\{\mathbf{T}_i^{c_1},\mathbf{T}_j^e,\mathbf{T}_k^{c_3},\mathbf{T}_l^d\}
&=12\mathbf{Q}_{iklj}
 +3C_A^2(\delta_{ij}\delta_{kl}-\delta_{il}\delta_{jk})\mathbf{D}_{ik},
\label{eq-quartic-D6-jm-ff-instances}
\end{align}
with $\mathbf{Q}_{klji}=\mathbf{Q}_{jikl}=-\mathbf{Q}_{ijkl}$ and $\mathbf{Q}_{iklj}=-\mathbf{Q}_{ikjl}$. The trees carry the factor $\frac12\delta_{jm}\cdot(-\frac{C_A}{6})=-\frac{C_A}{12}\delta_{jm}$. On the support $\delta_{jm}$, delta transitivity gives $\delta_{jm}\delta_{ik}\delta_{jl}\mathbf{D}_{kl}=\delta_{ik}\delta_{jl}\delta_{jm}\mathbf{D}_{ij}$, $\delta_{jm}\delta_{jk}\delta_{il}\mathbf{D}_{kl}=\delta_{jm}\delta_{jk}\delta_{il}\mathbf{D}_{ik}=\delta_{il}\delta_{jk}\delta_{jm}\mathbf{D}_{ij}$ and $\delta_{jm}\delta_{ij}\delta_{kl}\mathbf{D}_{ik}=\delta_{ij}\delta_{im}\delta_{kl}\mathbf{D}_{ik}$, and the $ff$ part of the representative term is
\begin{align}
&-\frac{C_A}{12}\,\delta_{jm}\big(f^{c_3dx}f^{c_1xe}+f^{c_1c_3x}f^{dex}\big)
 \{\mathbf{T}_i^{c_1},\mathbf{T}_j^e,\mathbf{T}_k^{c_3},\mathbf{T}_l^d\}
\nonumber\\*
&\quad=C_A\,\delta_{jm}\big(\mathbf{Q}_{ijkl}+\mathbf{Q}_{ikjl}\big)
 -\frac{C_A^3}{4}\Big(
 \delta_{ik}\delta_{jl}\delta_{jm}\mathbf{D}_{ij}
 -2\,\delta_{il}\delta_{jk}\delta_{jm}\mathbf{D}_{ij}
 +\delta_{ij}\delta_{im}\delta_{kl}\mathbf{D}_{ik}\Big).
\label{eq-quartic-D6-jm-ff}
\end{align}
Collecting the three parts,
\begin{align}
\mathcal{L}^{(i|jm|k|l)}
={}&\frac12\,\delta_{jm}\,\widehat{d}_A^{wxyz}
 \{\mathbf{T}_i^w,\mathbf{T}_j^x,\mathbf{T}_k^y,\mathbf{T}_l^z\}
 +C_A\,\delta_{jm}\big(\mathbf{Q}_{ijkl}+\mathbf{Q}_{ikjl}\big)
\nonumber\\
&+\frac{5C_A^2}{N_A+2}\,\delta_{jm}\Big(
 \{\mathbf{D}_{ij},\mathbf{D}_{kl}\}
 +\{\mathbf{D}_{ik},\mathbf{D}_{jl}\}
 +\{\mathbf{D}_{il},\mathbf{D}_{jk}\}\Big)
\nonumber\\
&+\frac{5C_A^3}{N_A+2}\,\delta_{jm}\,\Xi_{ijkl}
 -\frac{C_A^3}{4}\Big(
 \delta_{ik}\delta_{jl}\delta_{jm}\mathbf{D}_{ij}
 -2\,\delta_{il}\delta_{jk}\delta_{jm}\mathbf{D}_{ij}
 +\delta_{ij}\delta_{im}\delta_{kl}\mathbf{D}_{ik}\Big).
\label{eq-quartic-D6-jm-reduced}
\end{align}

The four-charge parts in~\eqref{eq-quartic-D6-jk-reduced}, \eqref{eq-quartic-D6-jl-reduced} and \eqref{eq-quartic-D6-jm-reduced} are the three representative terms
\begin{align}
\delta_{jk}:&\quad 3C_A\mathbf{Q}_{jlim},
\nonumber\\
\delta_{jl}:&\quad 6C_A\mathbf{Q}_{jkim},
\nonumber\\
\delta_{jm}:&\quad \frac12\widehat{d}_A^{wxyz}\{\mathbf{T}_i^w,\mathbf{T}_j^x,\mathbf{T}_k^y,\mathbf{T}_l^z\}
 +C_A(\mathbf{Q}_{ijkl}+\mathbf{Q}_{ikjl})
\nonumber\\
&\quad +\frac{5C_A^2}{N_A+2}\Big(
 \{\mathbf{D}_{ij},\mathbf{D}_{kl}\}
 +\{\mathbf{D}_{ik},\mathbf{D}_{jl}\}
 +\{\mathbf{D}_{il},\mathbf{D}_{jk}\}\Big).
\label{eq-quartic-D6-T4-seeds}
\end{align}
By~\eqref{eq-quartic-D6-component-odd}, the four-charge parts of the three image components are the negatives of the $\sigma$-images of these terms, namely $-3C_A\delta_{ik}\mathbf{Q}_{imjl}$, $-6C_A\delta_{im}\mathbf{Q}_{ikjl}$, and $-\frac12\delta_{il}\widehat{d}_A^{wxyz}\{\mathbf{T}_i^w,\mathbf{T}_j^x,\mathbf{T}_k^y,\mathbf{T}_m^z\}-C_A\delta_{il}(\mathbf{Q}_{jikm}+\mathbf{Q}_{jkim})-\frac{5C_A^2}{N_A+2}\delta_{il}(\{\mathbf{D}_{ij},\mathbf{D}_{km}\}+\{\mathbf{D}_{jk},\mathbf{D}_{im}\}+\{\mathbf{D}_{jm},\mathbf{D}_{ik}\})$. The representative terms minus their images are the $\mathbf{T}^4$ layer in~\eqref{eq-quartic-ff-fTTT-split}. The dipole terms in~\eqref{eq-quartic-D6-jk-reduced} and \eqref{eq-quartic-D6-jl-reduced} and those in the last line of~\eqref{eq-quartic-D6-jm-reduced} belong to the $\mathbf{T}^2$ layer and are collected in step~5.

\paragraph{Step 4: the two-block layer.}
A two-block partition $P=B_1|B_2$ has block sizes $(4,1)$ (five partitions) or $(3,2)$ (ten partitions); $p_1$ and $p_2$ denote the first labels of $B_1$ and $B_2$ in the order $(i,j,k,l,m)$. By~\eqref{eq-pbw-theta} and~\eqref{eq-quartic-D7-block}, each block factor $E$ of a subword vanishes unless all labels of its block coincide, and it is then a single charge multiplied by structure constants. The component is therefore
\begin{align}
\mathcal{L}^{(P)}=\Delta_P\,R_P^{ab}\operatorname{Sym}(\mathbf{T}_{p_1}^a,\mathbf{T}_{p_2}^b),
\label{eq-quartic-D6-two-block-form}
\end{align}
where $R_P^{ab}$ is a sum over the $24$ signed words and the nested commutators of the two block factors. Each term is the product of the two weights in~\eqref{eq-pbw-theta} and the contraction of $K$ with the $N-r=3$ structure constants from the commutators. Thus $R_P^{ab}$ is an invariant tensor built from six structure constants with two adjoint indices left open. The phase combines the factor $i$ from $K$ with $i^{3}$ from the three commutators, giving $i^4=1$. Hence
\begin{align}
R_P^{ab}=2c_P\,C_A^3\,\delta^{ab},
\qquad
\mathcal{L}^{(P)}=c_P\,C_A^3\,\Delta_P\{\mathbf{T}_{p_1}^a,\mathbf{T}_{p_2}^a\}=2c_P\,C_A^3\,\Delta_P\,\mathbf{D}_{p_1p_2},
\label{eq-quartic-D6-c-definition}
\end{align}
with $c_P$ normalized as in appendix~\ref{app-quartic-D7} and obtained here from bubbles, triangles and, in one case, the decomposition \eqref{eq-quartic-adjoint-ring} of the ordered adjoint trace. A row $(P;(p_1,p_2);c_P)$ of the table below contributes $2c_PC_A^3\Delta_P\mathbf{D}_{p_1p_2}$. The block factors of the four types of two-block partitions follow from the counting of the $24$ words in step~3, with $E$ extended linearly to sums of words, e.g.\ $E(\{A,B\}\{C,D\})=E(ABCD)+E(BACD)+E(ABDC)+E(BADC)$.

\emph{(a) Size $(4,1)$ with singleton $q\in\{k,l,m\}$.} Let $q',q''$ be the two other labels of the second brace and $o_2'$ the order $o_2$ with $q$ deleted; among the six orders $o_2$ each of the two orders $o_2'$ occurs three times. The four-letter subword is $o_1 o_2'$ in a word $o_1 o_2$ and $o_2'o_1$ in a word $o_2 o_1$, and the singleton factor is $\mathbf{T}_q$ in both cases. By lemma~\ref{lem-reversal} with $n=4$, $E(o_2'o_1)=E\big((o_1^{\mathrm{rev}}o_2'^{\mathrm{rev}})^{\mathrm{rev}}\big)=-E(o_1^{\mathrm{rev}}o_2'^{\mathrm{rev}})$, and the sum over the two orders $o_1$ and the two orders $o_2'$ is invariant under reversing both. The factor of the four-letter block, summed over the signed words, is therefore
\begin{align}
3\sum_{o_1,o_2'}\big[E(o_1 o_2')-E(o_2'o_1)\big]
=6\sum_{o_1,o_2'}E(o_1 o_2')
=6\,E\big(\{\mathbf{T}_i,\mathbf{T}_j\}\{\mathbf{T}_{q'},\mathbf{T}_{q''}\}\big).
\label{eq-quartic-D6-41-factor}
\end{align}
For arbitrary $A,B,C,D$,~\eqref{eq-pbw-low-theta} gives
\begin{align}
E\big(\{A,B\}\{C,D\}\big)
=-\frac16\Big([A,C,B,D]+[B,C,A,D]+[A,D,B,C]+[B,D,A,C]\Big).
\label{eq-quartic-D6-theta-2-2}
\end{align}
In the sum over $A\leftrightarrow B$ the terms $3[A,B,C,D]$ and $-[A,B,D,C]$ cancel against $3[B,A,C,D]$ and $-[B,A,D,C]$. In the sum over $C\leftrightarrow D$ the terms $-[A,C,D,B]$ and $+[A,D,C,B]$ cancel each other, while $-[A,C,B,D]$ and $-[A,D,B,C]$ are mapped into each other and add up. The result is $\frac{1}{12}(-2)$ times the four nested commutators displayed. Therefore
\begin{align}
\mathcal{L}^{(ijq'q''|q)}
&=-\operatorname{Sym}\Big(
 [\mathbf{T}_i,\mathbf{T}_{q'},\mathbf{T}_j,\mathbf{T}_{q''}]
+[\mathbf{T}_j,\mathbf{T}_{q'},\mathbf{T}_i,\mathbf{T}_{q''}]
\nonumber\\*
&\qquad\qquad
+[\mathbf{T}_i,\mathbf{T}_{q''},\mathbf{T}_j,\mathbf{T}_{q'}]
+[\mathbf{T}_j,\mathbf{T}_{q''},\mathbf{T}_i,\mathbf{T}_{q'}],\;
\mathbf{T}_q\Big),
\label{eq-quartic-D6-41-component}
\end{align}
with $[\mathbf{T}^{h_1},\mathbf{T}^{h_2},\mathbf{T}^{h_3},\mathbf{T}^{h_4}]=i^3f^{h_1h_2x}f^{xh_3y}f^{yh_4z}\mathbf{T}^z$ on the common parton of $i,j,q',q''$ and $K$ understood.

\emph{(b) Size $(4,1)$ with singleton $i$ or $j$.} For the singleton $i$ the four-letter block is $\{j,k,l,m\}$; its subword is $\mathbf{T}_j o_2$ in the words $o_1 o_2$ (for both orders $o_1$) and $o_2\mathbf{T}_j$ in the words $o_2 o_1$. By reversal, $\sum_{o_2} E(o_2\mathbf{T}_j)=-\sum_{o_2} E(\mathbf{T}_j o_2^{\mathrm{rev}})=-\sum_{o_2} E(\mathbf{T}_j o_2)$, so the block factor is $4\,E(\mathbf{T}_j\{\mathbf{T}_k,\mathbf{T}_l,\mathbf{T}_m\})$. The block factor vanishes by the following identity for arbitrary $A,B,C,D$,
\begin{align}
E\big(A\{B,C,D\}\big)=0,
\label{eq-quartic-D6-theta-1-3}
\end{align}
because each of the six nested commutators $[A,\cdot,\cdot,\cdot]$ in~\eqref{eq-pbw-low-theta}, summed over the six orders of $B,C,D$, gives the same sum of $[A,B',C',D']$ over the orderings $(B',C',D')$ of $B,C,D$, and the weights add up to $\frac{1}{12}(3-1-1-1-1+1)=0$. The same holds for the singleton $j$. Hence $\mathcal{L}^{(i|jklm)}=\mathcal{L}^{(iklm|j)}=0$.

\emph{(c) Size $(3,2)$ with the pair inside one brace.} For the pair $\{i,j\}$ the two-letter factor summed over $o_1$ vanishes by~\eqref{eq-quartic-D6-inbrace-cancel}, while the three-letter factor $E(o_2)$ and the sign do not depend on $o_1$. For a pair $\{q',q''\}\subset\{k,l,m\}$, with $q_0$ the third label of the second brace, the three-letter subword $o_1\mathbf{T}_{q_0}$ or $\mathbf{T}_{q_0}o_1$ does not depend on the order of $q',q''$ in $o_2$, whereas the two-letter factor summed over the six $o_2$ is $3[E(\mathbf{T}_{q'}\mathbf{T}_{q''})+E(\mathbf{T}_{q''}\mathbf{T}_{q'})]=0$. Hence $\mathcal{L}^{(ij|klm)}=\mathcal{L}^{(ijk|lm)}=\mathcal{L}^{(ijl|km)}=\mathcal{L}^{(ijm|kl)}=0$.

\emph{(d) Size $(3,2)$ with a cross-brace pair $\{p,q\}$, $p\in\{i,j\}$, $q\in\{k,l,m\}$.} Let $p'$ be the other label of the first brace and $q',q''$ the other two of the second, so that $B_1=\{p',q',q''\}$ and $B_2=\{p,q\}$. As in step~3, the signed two-letter factor is $\frac12[\mathbf{T}_p,\mathbf{T}_q]$ for all $24$ words. The three-letter subword is $\mathbf{T}_{p'}o_2'$ in the words $o_1 o_2$ and $o_2'\mathbf{T}_{p'}$ in the words $o_2 o_1$, with $o_2'$ the order of $q',q''$ in $o_2$; each $o_2'$ occurs three times, and both orders $o_1$ give the same subword. By lemma~\ref{lem-reversal} with $n=3$, $E(o_2'\mathbf{T}_{p'})=+E(\mathbf{T}_{p'}o_2'^{\mathrm{rev}})$, so the three-letter factor is $2\cdot3\cdot2\sum_{o_2'}E(\mathbf{T}_{p'}o_2')=12\,E(\mathbf{T}_{p'}\{\mathbf{T}_{q'},\mathbf{T}_{q''}\})$. For arbitrary $A,B,C$,~\eqref{eq-pbw-low-theta} gives
\begin{align}
E\big(A\{B,C\}\big)
=\Big(\frac13-\frac16\Big)[A,B,C]+\Big(\frac13-\frac16\Big)[A,C,B]
=\frac16\big([A,B,C]+[A,C,B]\big).
\label{eq-quartic-D6-theta-1-2}
\end{align}
Hence
\begin{align}
\mathcal{L}^{(p'q'q''|pq)}
&=\operatorname{Sym}\Big(\tfrac12[\mathbf{T}_p,\mathbf{T}_q],\;
 2\big([\mathbf{T}_{p'},\mathbf{T}_{q'},\mathbf{T}_{q''}]+[\mathbf{T}_{p'},\mathbf{T}_{q''},\mathbf{T}_{q'}]\big)\Big)
\nonumber\\*
&=\operatorname{Sym}\Big([\mathbf{T}_p,\mathbf{T}_q],\;
 [\mathbf{T}_{p'},\mathbf{T}_{q'},\mathbf{T}_{q''}]+[\mathbf{T}_{p'},\mathbf{T}_{q''},\mathbf{T}_{q'}]\Big),
\label{eq-quartic-D6-32-component}
\end{align}
with $[\mathbf{T}^{h_1},\mathbf{T}^{h_2}]=if^{h_1h_2e}\mathbf{T}^e$ and $[\mathbf{T}^{h_1},\mathbf{T}^{h_2},\mathbf{T}^{h_3}]=i^2f^{h_1h_2x}f^{xh_3e'}\mathbf{T}^{e'}$ on the respective partons.

\emph{The fifteen partitions.} The $\sigma$-fixed partitions are $ij|klm$, $ijk|lm$ and $ijlm|k$. For each of them $\sigma$ preserves both blocks, so $\sigma(\Delta_P\mathbf{D}_{p_1p_2})=\Delta_P\mathbf{D}_{p_1p_2}$ by transitivity, and~\eqref{eq-quartic-D6-component-odd} gives $c_P=-c_P$: their coefficients vanish. The first two are also covered by case~(c); for $ijlm|k$, which is of type~(a), the antisymmetry is the only reason. The remaining twelve partitions form six $\sigma$-pairs. Combining all cases,
\begin{center}
\renewcommand{\arraystretch}{1.2}
\begin{tabular}{c|c|c|c|l}
$P$ & type & $(p_1,p_2)$ & $c_P$ & origin \\ \hline
$1234|5$ & $(4,1)$, singleton $m$ & $(i,m)$ & $5/8$ & computed below \\
$1235|4$ & $(4,1)$, singleton $l$ & $(i,l)$ & $-5/8$ & $\sigma$-image of $1234|5$ \\
$1245|3$ & $(4,1)$, singleton $k$ & $(i,k)$ & $0$ & $\sigma$-fixed \\
$1345|2$ & $(4,1)$, singleton $j$ & $(i,j)$ & $0$ & case (b) \\
$1|2345$ & $(4,1)$, singleton $i$ & $(i,j)$ & $0$ & case (b) \\
$12|345$ & $(3,2)$, pair $ij$ & $(i,k)$ & $0$ & case (c), $\sigma$-fixed \\
$123|45$ & $(3,2)$, pair $lm$ & $(i,l)$ & $0$ & case (c), $\sigma$-fixed \\
$124|35$ & $(3,2)$, pair $km$ & $(i,k)$ & $0$ & case (c) \\
$125|34$ & $(3,2)$, pair $kl$ & $(i,k)$ & $0$ & case (c) \\
$13|245$ & $(3,2)$, pair $ik$ & $(i,j)$ & $-3/8$ & computed below \\
$145|23$ & $(3,2)$, pair $jk$ & $(i,j)$ & $3/8$ & $\sigma$-image of $13|245$ \\
$134|25$ & $(3,2)$, pair $jm$ & $(i,j)$ & $1/8$ & computed below \\
$14|235$ & $(3,2)$, pair $il$ & $(i,j)$ & $-1/8$ & $\sigma$-image of $134|25$ \\
$135|24$ & $(3,2)$, pair $jl$ & $(i,j)$ & $3/4$ & computed below \\
$15|234$ & $(3,2)$, pair $im$ & $(i,j)$ & $-3/4$ & $\sigma$-image of $135|24$ \\
\end{tabular}
\end{center}
We specify each block by its positions. In the canonical form the labels $(p_1,p_2)$ of the dipole $\mathbf{D}_{p_1p_2}$ are the lowest positions of the two blocks. The $\sigma$-images follow from~\eqref{eq-quartic-D6-component-odd}: $\sigma(\Delta_P\mathbf{D}_{p_1p_2})$ is $\Delta_{\sigma P}$ times the dipole of the lowest positions of the blocks of $\sigma P$, and $c_{\sigma P}=-c_P$. In the four representatives every contraction is a chain of triangles \eqref{eq-f-contraction-3} and bubbles \eqref{eq-f-contraction-2}, except the second term of $R_{134|25}$, which contains a four-cycle and is reduced by~\eqref{eq-quartic-D6-jm-ring}. The sign of each step follows from the cyclic symmetry and antisymmetry of $f$.

\emph{Partition $1234|5$.} Case~(a) with $q=m$, $(q',q'')=(k,l)$. The four nested commutators in~\eqref{eq-quartic-D6-41-component} are, with the slots of the letters,
\begin{align}
[\mathbf{T}^{c_1},\mathbf{T}^{c_3},\mathbf{T}^{c_2},\mathbf{T}^d]
&=i^3f^{c_1c_3x}f^{xc_2y}f^{ydz}\mathbf{T}_i^z,
&
[\mathbf{T}^{c_2},\mathbf{T}^{c_3},\mathbf{T}^{c_1},\mathbf{T}^d]
&=i^3f^{c_2c_3x}f^{xc_1y}f^{ydz}\mathbf{T}_i^z,
\nonumber\\*
[\mathbf{T}^{c_1},\mathbf{T}^d,\mathbf{T}^{c_2},\mathbf{T}^{c_3}]
&=i^3f^{c_1dx}f^{xc_2y}f^{yc_3z}\mathbf{T}_i^z,
&
[\mathbf{T}^{c_2},\mathbf{T}^d,\mathbf{T}^{c_1},\mathbf{T}^{c_3}]
&=i^3f^{c_2dx}f^{xc_1y}f^{yc_3z}\mathbf{T}_i^z,
\label{eq-quartic-D6-1234-commutators}
\end{align}
on the support $\delta_{ij}\delta_{ik}\delta_{il}$. With the overall $-1$ in~\eqref{eq-quartic-D6-41-component} and the phase $i\cdot i^3=1$,
\begin{align}
R_{1234|5}^{za}
&=-f^{abc_1}f^{cdc_2}f^{bcc_3}\Big(
 f^{c_1c_3x}f^{xc_2y}f^{ydz}
+f^{c_2c_3x}f^{xc_1y}f^{ydz}
\nonumber\\*
&\hspace{6em}
+f^{c_1dx}f^{xc_2y}f^{yc_3z}
+f^{c_2dx}f^{xc_1y}f^{yc_3z}\Big),
\label{eq-quartic-D6-1234-M}
\end{align}
and the four six-structure-constant contractions reduce as follows:
\begin{align}
&f^{abc_1}f^{bcc_3}f^{c_1c_3x}=\frac{C_A}{2}f^{axc},
&&f^{axc}f^{cdc_2}f^{xc_2y}=\frac{C_A}{2}f^{ady},
\nonumber\\
&f^{ady}f^{ydz}=-C_A\delta^{az},
&&\text{product: }-\frac{C_A^3}{4}\delta^{az};
\nonumber\\
&f^{cdc_2}f^{bcc_3}f^{c_2c_3x}=-\frac{C_A}{2}f^{dbx},
&&f^{dbx}f^{abc_1}f^{xc_1y}=-\frac{C_A}{2}f^{dya},
\nonumber\\
&f^{dya}f^{ydz}=-C_A\delta^{az},
&&\text{product: }-\frac{C_A^3}{4}\delta^{az};
\nonumber\\
&f^{cdc_2}f^{c_1dx}f^{xc_2y}=-\frac{C_A}{2}f^{cc_1y},
&&f^{abc_1}f^{bcc_3}f^{cc_1y}=\frac{C_A}{2}f^{ayc_3},
\nonumber\\
&f^{ayc_3}f^{yc_3z}=C_A\delta^{az},
&&\text{product: }-\frac{C_A^3}{4}\delta^{az};
\nonumber\\
&f^{cdc_2}f^{c_2dx}=-C_A\delta^{cx},
&&f^{abc_1}f^{bcc_3}f^{cc_1y}=\frac{C_A}{2}f^{ayc_3},
\nonumber\\
&f^{ayc_3}f^{yc_3z}=C_A\delta^{az},
&&\text{product: }-\frac{C_A^3}{2}\delta^{az}.
\label{eq-quartic-D6-1234-chains}
\end{align}
In the first line we apply~\eqref{eq-f-contraction-3} to both triangles. For the first we take $(a,b,c)\to(a,x,c)$, loop $(b,c_1,c_3)$, using $f^{c_1c_3x}=f^{xc_1c_3}$ and $f^{bcc_3}=f^{cc_3b}$. For the second we take $(a,b,c)\to(a,d,y)$, loop $(x,c,c_2)$, using $f^{cdc_2}=-f^{dcc_2}$ and $f^{xc_2y}=-f^{yc_2x}$. The bubble uses $f^{ydz}=-f^{zdy}$. The other lines are read in the same way. The sum of the four products is $-\frac54C_A^3\delta^{az}$, so $R_{1234|5}^{za}=\frac54C_A^3\delta^{az}$ and
\begin{align}
c_{1234|5}=\frac58,
\qquad
\mathcal{L}^{(1234|5)}=\frac54\,C_A^3\,\delta_{ij}\delta_{ik}\delta_{il}\,\mathbf{D}_{im}.
\label{eq-quartic-D6-1234-result}
\end{align}

\emph{Partitions $13|245$, $134|25$ and $135|24$.} They are of type~(d), with $(p,q;\,p';\,q',q'')=(i,k;\,j;\,l,m)$, $(j,m;\,i;\,k,l)$ and $(j,l;\,i;\,k,m)$. For $13|245$ the commutators are $[\mathbf{T}_i^{c_1},\mathbf{T}_k^{c_3}]=if^{c_1c_3e}\mathbf{T}_i^e$ and $[\mathbf{T}_j^{c_2},\mathbf{T}_l^d,\mathbf{T}_m^a]+[\mathbf{T}_j^{c_2},\mathbf{T}_m^a,\mathbf{T}_l^d]=i^2(f^{c_2dx}f^{xae'}+f^{c_2ax}f^{xde'})\mathbf{T}_j^{e'}$, and with $K$ the phase is $i\cdot i\cdot i^2=1$:
\begin{align}
R_{13|245}^{ee'}
=f^{abc_1}f^{cdc_2}f^{bcc_3}f^{c_1c_3e}\big(f^{c_2dx}f^{xae'}+f^{c_2ax}f^{xde'}\big).
\label{eq-quartic-D6-13-M}
\end{align}
In the same way, for $134|25$,
\begin{align}
R_{134|25}^{ee'}
=f^{abc_1}f^{cdc_2}f^{bcc_3}f^{c_2ae}\big(f^{c_1c_3x}f^{xde'}+f^{c_1dx}f^{xc_3e'}\big).
\label{eq-quartic-D6-134-M}
\end{align}
For $135|24$,
\begin{align}
R_{135|24}^{ee'}
&=f^{abc_1}f^{cdc_2}f^{bcc_3}f^{c_2de}\big(f^{c_1c_3x}f^{xae'}+f^{c_1ax}f^{xc_3e'}\big)
\nonumber\\*
&=-C_A\,f^{abc_1}f^{bec_3}\big(f^{c_1c_3x}f^{xae'}+f^{c_1ax}f^{xc_3e'}\big),
\label{eq-quartic-D6-135-M}
\end{align}
where the second form uses the $(j,l)$ bubble $f^{cdc_2}f^{c_2de}=-C_A\delta^{ce}$. In $R_{13|245}^{ee'}$ the two terms share the $(i,k)$ triangle in~\eqref{eq-quartic-D6-six-kernels}, $f^{abc_1}f^{bcc_3}f^{c_1c_3e}=\frac{C_A}{2}f^{aec}$. The six terms then reduce as follows, with the products as coefficients of $\delta^{ee'}$:
\begin{center}
\small
\renewcommand{\arraystretch}{1.35}
\begin{tabular}{c|l|l}
$P$ & contractions & product \\ \hline
$13|245$ & $f^{cdc_2}f^{c_2dx}=-C_A\delta^{cx}$,\ \ $f^{aec}f^{cae'}=C_A\delta^{ee'}$ & $\tfrac{C_A}{2}(-C_A)(C_A)=-\tfrac{C_A^3}{2}$ \\
 & $f^{aec}f^{cdc_2}f^{c_2ax}=-\tfrac{C_A}{2}f^{exd}$,\ \ $f^{exd}f^{xde'}=C_A\delta^{ee'}$ & $\tfrac{C_A}{2}\big(-\tfrac{C_A}{2}\big)(C_A)=-\tfrac{C_A^3}{4}$ \\ \hline
$134|25$ & $f^{abc_1}f^{bcc_3}f^{c_1c_3x}=\tfrac{C_A}{2}f^{axc}$,\ \ $f^{axc}f^{cdc_2}f^{c_2ae}=\tfrac{C_A}{2}f^{dex}$, & \\
 & $f^{dex}f^{xde'}=C_A\delta^{ee'}$ & $\tfrac{C_A^3}{4}$ \\
 & second term:~\eqref{eq-quartic-D6-134-chain2} below & $0$ \\ \hline
$135|24$ & $f^{abc_1}f^{bec_3}f^{c_1c_3x}=\tfrac{C_A}{2}f^{axe}$,\ \ $f^{axe}f^{xae'}=-C_A\delta^{ee'}$ & $(-C_A)\tfrac{C_A}{2}(-C_A)=\tfrac{C_A^3}{2}$ \\
 & $f^{abc_1}f^{c_1ax}=C_A\delta^{bx}$,\ \ $f^{bec_3}f^{bc_3e'}=-C_A\delta^{ee'}$ & $(-C_A)(C_A)(-C_A)=C_A^3$ \\
\end{tabular}
\end{center}
In the first $134|25$ line the second triangle is~\eqref{eq-f-contraction-3} with $(a,b,c)\to(d,e,x)$ and loop $(c,c_2,a)$, using $f^{cdc_2}=-f^{dcc_2}$, $f^{c_2ae}=f^{ec_2a}$ and $f^{axc}=-f^{xac}$. The second term of $R_{134|25}^{ee'}$ contains no triangle. Its first four factors are the $(j,m)$ ordered adjoint trace in~\eqref{eq-quartic-D6-six-kernels}, $-\operatorname{Tr}_A(F_A^{c_1}F_A^{c_3}F_A^dF_A^e)$, contracted with $f^{c_1dx}f^{xc_3e'}$, which is antisymmetric in $c_1,d$; in the decomposition \eqref{eq-quartic-D6-jm-ring} the symmetric tensors $\widehat{d}_A$ and $\delta_3$ therefore drop out, and
\begin{align}
-\operatorname{Tr}_A(F_A^{c_1}F_A^{c_3}F_A^dF_A^e)f^{c_1dx}f^{xc_3e'}
&=\frac{C_A}{6}\big(f^{c_3dy}f^{c_1ye}+f^{c_1c_3y}f^{dey}\big)f^{c_1dx}f^{xc_3e'}
\nonumber\\*
&=\frac{C_A}{6}\Big(\frac{C_A}{2}f^{yc_1e'}f^{c_1ye}+\frac{C_A}{2}f^{yde'}f^{dey}\Big)
\nonumber\\*
&=\frac{C_A}{6}\Big(-\frac{C_A^2}{2}+\frac{C_A^2}{2}\Big)\delta^{ee'}=0,
\label{eq-quartic-D6-134-chain2}
\end{align}
by the triangles $f^{c_3dy}f^{c_1dx}f^{xc_3e'}=\frac{C_A}{2}f^{yc_1e'}$ and $f^{c_1c_3y}f^{c_1dx}f^{xc_3e'}=\frac{C_A}{2}f^{yde'}$ and the bubbles $f^{c_1ye}f^{yc_1e'}=-C_A\delta^{ee'}$, $f^{dey}f^{yde'}=C_A\delta^{ee'}$. Hence $R_{13|245}^{ee'}=-\frac34C_A^3\delta^{ee'}$, $R_{134|25}^{ee'}=\frac14C_A^3\delta^{ee'}$ and $R_{135|24}^{ee'}=\frac32C_A^3\delta^{ee'}$, that is, $c_{13|245}=-\frac38$, $c_{134|25}=\frac18$ and $c_{135|24}=\frac34$. The four two-block representatives sum to
\begin{align}
\sum_{P\ \text{repr.}}\mathcal{L}^{(P)}
=C_A^3\Big(
 \frac54\,\delta_{ij}\delta_{ik}\delta_{il}\mathbf{D}_{im}
-\frac34\,\delta_{ik}\delta_{jl}\delta_{jm}\mathbf{D}_{ij}
+\frac14\,\delta_{ik}\delta_{il}\delta_{jm}\mathbf{D}_{ij}
+\frac32\,\delta_{ik}\delta_{im}\delta_{jl}\mathbf{D}_{ij}\Big),
\label{eq-quartic-D6-two-block-seeds}
\end{align}
and the complete two-block layer is this sum minus its $\sigma$-image.

\paragraph{Step 5: the dipoles generated by the four-block reductions.}
The dipole terms in step~3 have two sources. The $ff$ reductions \eqref{eq-quartic-D6-jk-instance}, \eqref{eq-quartic-D6-jl-instance} and \eqref{eq-quartic-D6-jm-ff-instances} contribute through the $3C_A^2$ terms in~\eqref{eq-quartic-symmetric-four-charge}. The trace subtraction~\eqref{eq-quartic-D6-jm-trace} contributes through the $C_A$ terms in~\eqref{eq-quartic-trace-dipoles}. We expand $\delta_{jm}\Xi_{ijkl}$ using transitivity on the support $\delta_{jm}$ (so that $\delta_{jm}\delta_{ij}=\delta_{ij}\delta_{im}$ and $\delta_{jm}\delta_{jk}\delta_{jl}=\delta_{jk}\delta_{jl}\delta_{jm}$). Grouping the dipoles in~\eqref{eq-quartic-D6-jk-reduced}, \eqref{eq-quartic-D6-jl-reduced} and \eqref{eq-quartic-D6-jm-reduced} by support, we obtain, in units of $C_A^3$,
\begin{align}
\delta_{ij}\delta_{ik}\delta_{lm}\mathbf{D}_{il}:\ & -\tfrac34\ \text{(from $\delta_{jk}$)},
\nonumber\\
\delta_{ij}\delta_{il}\delta_{km}\mathbf{D}_{ik}:\ & -\tfrac32\ \text{(from $\delta_{jl}$)},
\nonumber\\
\delta_{ij}\delta_{im}\delta_{kl}\mathbf{D}_{ik}:\ & \tfrac{5}{N_A+2}-\tfrac14\ \text{(from $\delta_{jm}$: trace, $ff$)},
\nonumber\\
\delta_{ij}\delta_{ik}\delta_{im}\mathbf{D}_{il}:\ & -\tfrac{5}{N_A+2}\ \text{(from $\delta_{jm}$: trace)},
\nonumber\\
\delta_{ij}\delta_{il}\delta_{im}\mathbf{D}_{ik}:\ & -\tfrac{5}{N_A+2}\ \text{(from $\delta_{jm}$: trace)},
\nonumber\\
\delta_{ik}\delta_{jl}\delta_{jm}\mathbf{D}_{ij}:\ & \tfrac32+\tfrac{5}{N_A+2}-\tfrac14\ \text{(from $\delta_{jl}$; $\delta_{jm}$: trace, $ff$)},
\nonumber\\
\delta_{il}\delta_{jk}\delta_{jm}\mathbf{D}_{ij}:\ & \tfrac34+\tfrac{5}{N_A+2}+\tfrac12\ \text{(from $\delta_{jk}$; $\delta_{jm}$: trace, $ff$)},
\nonumber\\
\delta_{ik}\delta_{il}\delta_{jm}\mathbf{D}_{ij}:\ & -\tfrac{5}{N_A+2}\ \text{(from $\delta_{jm}$: trace)},
\nonumber\\
\delta_{jk}\delta_{jl}\delta_{jm}\mathbf{D}_{ij}:\ & -\tfrac{5}{N_A+2}\ \text{(from $\delta_{jm}$: trace)}.
\label{eq-quartic-D6-generated-dipoles}
\end{align}
The seven supports of $\delta_{jm}\Xi_{ijkl}$ are $\delta_{jm}$ times the seven supports in~\eqref{eq-quartic-D5-seven-term}, and the $ff$ term in~\eqref{eq-quartic-D6-jm-ff} contributes $-\frac14$ on $\delta_{ik}\delta_{jl}\delta_{jm}$, $+\frac12$ on $\delta_{il}\delta_{jk}\delta_{jm}$ and $-\frac14$ on $\delta_{ij}\delta_{im}\delta_{kl}$.

\paragraph{Step 6: assembly of the $\mathbf{T}^2$ layer.}
Adding the two-block representative terms \eqref{eq-quartic-D6-two-block-seeds} to the list \eqref{eq-quartic-D6-generated-dipoles} gives the complete dipole content $\mathcal{D}$ of the three four-block and the four two-block representative terms, in units of $C_A^3$:
\begin{align}
\mathcal{D}={}&\tfrac54\,\delta_{ij}\delta_{ik}\delta_{il}\mathbf{D}_{im}
-\tfrac34\,\delta_{ij}\delta_{ik}\delta_{lm}\mathbf{D}_{il}
-\tfrac32\,\delta_{ij}\delta_{il}\delta_{km}\mathbf{D}_{ik}
+\big(\tfrac{5}{N_A+2}-\tfrac14\big)\delta_{ij}\delta_{im}\delta_{kl}\mathbf{D}_{ik}
\nonumber\\
&-\tfrac{5}{N_A+2}\,\delta_{ij}\delta_{ik}\delta_{im}\mathbf{D}_{il}
-\tfrac{5}{N_A+2}\,\delta_{ij}\delta_{il}\delta_{im}\mathbf{D}_{ik}
+\big(\tfrac12+\tfrac{5}{N_A+2}\big)\delta_{ik}\delta_{jl}\delta_{jm}\mathbf{D}_{ij}
\nonumber\\
&+\big(\tfrac54+\tfrac{5}{N_A+2}\big)\delta_{il}\delta_{jk}\delta_{jm}\mathbf{D}_{ij}
+\big(\tfrac14-\tfrac{5}{N_A+2}\big)\delta_{ik}\delta_{il}\delta_{jm}\mathbf{D}_{ij}
-\tfrac{5}{N_A+2}\,\delta_{jk}\delta_{jl}\delta_{jm}\mathbf{D}_{ij}
\nonumber\\
&+\tfrac32\,\delta_{ik}\delta_{im}\delta_{jl}\mathbf{D}_{ij}.
\label{eq-quartic-D6-X}
\end{align}
On $\delta_{ik}\delta_{jl}\delta_{jm}$ we added the entries $\frac32-\frac14-\frac34=\frac12$ and $\tfrac{5}{N_A+2}$. On $\delta_{il}\delta_{jk}\delta_{jm}$ we added $\frac34+\frac12=\frac54$ and $\tfrac{5}{N_A+2}$, and on $\delta_{ik}\delta_{il}\delta_{jm}$ we combined $\frac14$ and $-\tfrac{5}{N_A+2}$. By~\eqref{eq-quartic-D6-component-odd} applied to every partition, the complete $\mathbf{T}^2$ layer is $C_A^3\big(\mathcal{D}-\sigma(\mathcal{D})\big)$. Under $\sigma$ the eleven supports of $\mathcal{D}$ map as follows, each dipole rewritten with the lowest positions of its blocks: $\delta_{ij}\delta_{ik}\delta_{il}\mathbf{D}_{im}\leftrightarrow\delta_{ij}\delta_{ik}\delta_{im}\mathbf{D}_{il}$, $\delta_{ij}\delta_{il}\delta_{km}\mathbf{D}_{ik}\leftrightarrow\delta_{ij}\delta_{im}\delta_{kl}\mathbf{D}_{ik}$, $\delta_{ik}\delta_{jl}\delta_{jm}\mathbf{D}_{ij}\leftrightarrow\delta_{il}\delta_{im}\delta_{jk}\mathbf{D}_{ij}$, $\delta_{il}\delta_{jk}\delta_{jm}\mathbf{D}_{ij}\leftrightarrow\delta_{ik}\delta_{il}\delta_{jm}\mathbf{D}_{ij}$, $\delta_{jk}\delta_{jl}\delta_{jm}\mathbf{D}_{ij}\leftrightarrow\delta_{ik}\delta_{il}\delta_{im}\mathbf{D}_{ij}$, $\delta_{ik}\delta_{im}\delta_{jl}\mathbf{D}_{ij}\leftrightarrow\delta_{im}\delta_{jk}\delta_{jl}\mathbf{D}_{ij}$, while $\delta_{ij}\delta_{ik}\delta_{lm}\mathbf{D}_{il}$ and $\delta_{ij}\delta_{il}\delta_{im}\mathbf{D}_{ik}$ are $\sigma$-invariant and drop out. Subtracting the image term by term gives, again in units of $C_A^3$,
\begin{align}
\mathcal{D}-\sigma(\mathcal{D})={}&\big(\tfrac54+\tfrac{5}{N_A+2}\big)\big(
 \delta_{ij}\delta_{ik}\delta_{il}\mathbf{D}_{im}
-\delta_{ij}\delta_{ik}\delta_{im}\mathbf{D}_{il}
+\delta_{ij}\delta_{im}\delta_{kl}\mathbf{D}_{ik}
-\delta_{ij}\delta_{il}\delta_{km}\mathbf{D}_{ik}\big)
\nonumber\\
&+\big(\tfrac12+\tfrac{5}{N_A+2}\big)\big(
 \delta_{ik}\delta_{jl}\delta_{jm}
-\delta_{il}\delta_{im}\delta_{jk}\big)\mathbf{D}_{ij}
-\big(1+\tfrac{10}{N_A+2}\big)\big(
 \delta_{ik}\delta_{il}\delta_{jm}
-\delta_{il}\delta_{jk}\delta_{jm}\big)\mathbf{D}_{ij}
\nonumber\\
&+\tfrac{5}{N_A+2}\,\big(
 \delta_{ik}\delta_{il}\delta_{im}
-\delta_{jk}\delta_{jl}\delta_{jm}\big)\mathbf{D}_{ij}
+\tfrac32\,\big(
 \delta_{ik}\delta_{im}\delta_{jl}
-\delta_{im}\delta_{jk}\delta_{jl}\big)\mathbf{D}_{ij}.
\label{eq-quartic-D6-Y}
\end{align}
For instance, on $\delta_{il}\delta_{jk}\delta_{jm}\mathbf{D}_{ij}$ the coefficient is $\frac54+\tfrac{5}{N_A+2}-(\frac14-\tfrac{5}{N_A+2})=1+\tfrac{10}{N_A+2}$. The result consists of six $\sigma$-pairs of supports with opposite coefficients. Choosing in each pair the term written first in~\eqref{eq-quartic-D6-Y} as the representative term, $C_A^3\big(\mathcal{D}-\sigma(\mathcal{D})\big)$ is the sum of the representative terms
\begin{align}
&C_A^3\Big(\frac54+\frac{5}{N_A+2}\Big)\delta_{ij}
 \big(\delta_{ik}\delta_{il}\mathbf{D}_{im}+\delta_{im}\delta_{kl}\mathbf{D}_{ik}\big)
+C_A^3\Big(\frac12+\frac{5}{N_A+2}\Big)\delta_{ik}\delta_{jm}(\delta_{jl}-2\delta_{il})\mathbf{D}_{ij}
\nonumber\\*
&+C_A^3\,\delta_{ik}\delta_{im}\Big(\frac{5}{N_A+2}\delta_{il}+\frac32\delta_{jl}\Big)\mathbf{D}_{ij},
\label{eq-quartic-D6-T2-seeds}
\end{align}
minus its $\sigma$-image, where $-(1+\tfrac{10}{N_A+2})\delta_{ik}\delta_{il}\delta_{jm}=-2(\frac12+\tfrac{5}{N_A+2})\delta_{ik}\delta_{jm}\delta_{il}$ has been combined with $(\frac12+\tfrac{5}{N_A+2})\delta_{ik}\delta_{jm}\delta_{jl}$. These are the three $\mathbf{T}^2$ representative terms in~\eqref{eq-quartic-ff-fTTT-split}, with the coefficients $(\frac54+\frac{5}{N_A+2})$, $(\frac12+\frac{5}{N_A+2})$ and $(\frac{5}{N_A+2},\frac32)$.

\paragraph{Step 7: subtracting the simultaneous image.}
By~\eqref{eq-quartic-D6-two-layers} and \eqref{eq-quartic-D6-component-odd},
\begin{align}
\mathcal{L}_{ijklm}
&=\big(\mathcal{L}^{(i|jk|l|m)}+\mathcal{L}^{(i|jl|k|m)}+\mathcal{L}^{(i|jm|k|l)}+\!\!\sum_{P\ \text{repr.}}\!\!\mathcal{L}^{(P)}\big)
\nonumber\\*
&\quad-\sigma\big(\mathcal{L}^{(i|jk|l|m)}+\mathcal{L}^{(i|jl|k|m)}+\mathcal{L}^{(i|jm|k|l)}+\!\!\sum_{P\ \text{repr.}}\!\!\mathcal{L}^{(P)}\big),
\label{eq-quartic-D6-final-structure}
\end{align}
and the first bracket is the sum of the three four-charge representative terms \eqref{eq-quartic-D6-T4-seeds} and of $C_A^3\mathcal{D}$. Since $C_A^3\big(\mathcal{D}-\sigma(\mathcal{D})\big)$ is~\eqref{eq-quartic-D6-T2-seeds} minus its $\sigma$-image, the first bracket may be replaced by the four-charge representative terms plus~\eqref{eq-quartic-D6-T2-seeds}. This is the expression preceding the final $-(i\leftrightarrow j,\;l\leftrightarrow m)$ in~\eqref{eq-quartic-ff-fTTT-split}, and the second bracket subtracts its simultaneous image. The two brackets therefore reproduce~\eqref{eq-quartic-ff-fTTT-split} for arbitrary coincidences of the five labels. The reduction from the block factors to~\eqref{eq-quartic-symmetric-four-charge} and \eqref{eq-quartic-trace-dipoles} accounts for every partition with an even number of blocks, including those with zero coefficient. The odd-block contributions vanished in step~2. For $\mathrm{SU}(2)$ and $\mathrm{SU}(3)$ the $\widehat{d}_A$ terms vanish identically, and the four-charge layer reduces to $C_A\mathbf{Q}$ and $C_A^2\{\mathbf{D},\mathbf{D}\}$ with the same rational coefficients.

\paragraph{Equation~\eqref{eq-quartic-ff-fTTT-lastleg}: reduction by the Jacobi identity.}
The color tensor in~\eqref{eq-quartic-ff-fTTT-lastleg} is $f^{abc_1}f^{c_1cc_2}f^{dcc_3}$: its internal index $c_1$ joins the structure constant carrying the two charges $\mathbf{T}_k^a,\mathbf{T}_m^b$ of the threefold brace to the one carrying the chain charge $\mathbf{T}_j^{c_2}$. The Jacobi identity~\eqref{eq-jacobi-id} with $(a,b,c,d)\to(a,b,c,c_2)$ and the summation index called $c_1$,
\begin{align}
f^{abc_1}f^{c_1cc_2}=-f^{bcc_1}f^{c_1ac_2}-f^{cac_1}f^{c_1bc_2},
\label{eq-quartic-D9-N2-jacobi}
\end{align}
replaces the chain by two chains in which $f^{dcc_3}$ is joined, through $c$, to the first structure constant of the new chain, $f^{bcc_1}$ or $f^{cac_1}$. That factor carries a charge of the threefold brace and not the chain charge $\mathbf{T}_j^{c_2}$, so the new color tensors are of the split topology in~\eqref{eq-quartic-ff-fTTT-split}. Denote by $\mathcal{R}(i,j,k,l,m)$ the right-hand side of~\eqref{eq-quartic-ff-fTTT-split}, so that
\begin{align}
i f^{a'b'c_1'}f^{c'd'c_2'}f^{b'c'c_3'}
 \Big[\{\mathbf{T}_{i}^{c_1'},\mathbf{T}_{j}^{c_2'}\},
       \{\mathbf{T}_{k}^{c_3'},\mathbf{T}_{l}^{d'},\mathbf{T}_{m}^{a'}\}\Big]
=\mathcal{R}(i,j,k,l,m)
\label{eq-quartic-D9-N2-template}
\end{align}
for arbitrary labels and arbitrary coincidences. In the first term of~\eqref{eq-quartic-D9-N2-jacobi} the central factor $f^{bcc_1}$, joined by $c_1$ to $f^{c_1ac_2}$ and by $c$ to $f^{dcc_3}$, has its free index $b$ on $\mathbf{T}_m^b$. The outer factor $f^{c_1ac_2}$ carries $\mathbf{T}_k^a$ and the chain charge $\mathbf{T}_j^{c_2}$, and $f^{dcc_3}$ carries $\mathbf{T}_i^d$ and $\mathbf{T}_l^{c_3}$. In the color tensor in~\eqref{eq-quartic-D9-N2-template} the central factor $f^{b'c'c_3'}$ carries $\mathbf{T}_{k}^{c_3'}$, and each outer factor, $f^{a'b'c_1'}$ or $f^{c'd'c_2'}$, carries one charge of the twofold brace ($c_1'$, $c_2'$) and one of the threefold brace ($a'$, $d'$). Matching the factors gives
\begin{align*}
f^{bcc_1}f^{c_1ac_2}f^{dcc_3}
=(-f^{c_1cb})(-f^{ac_1c_2})(f^{cc_3d})
=f^{a'b'c_1'}f^{c'd'c_2'}f^{b'c'c_3'}\Big|_{(a',b',c_1',c',d',c_2',c_3')=(a,c_1,c_2,c,c_3,d,b)},
\end{align*}
with the labels $(i,j,k,l,m)\to(j,i,m,l,k)$: the charges carrying $c_1'=c_2$, $c_2'=d$, $c_3'=b$, $d'=c_3$ and $a'=a$ are $\mathbf{T}_j$, $\mathbf{T}_i$, $\mathbf{T}_m$, $\mathbf{T}_l$ and $\mathbf{T}_k$. Since the braces are symmetric, the first term of~\eqref{eq-quartic-D9-N2-jacobi} contributes $-\mathcal{R}(j,i,m,l,k)$ to the left-hand side of~\eqref{eq-quartic-ff-fTTT-lastleg}. In the second term the central factor is $f^{cac_1}$, with free index $a$ on $\mathbf{T}_k^a$, joined by $c_1$ to $f^{c_1bc_2}$, which carries $\mathbf{T}_m^b$ and $\mathbf{T}_j^{c_2}$, and by $c$ to $f^{dcc_3}$; here
\begin{align*}
f^{cac_1}f^{c_1bc_2}f^{dcc_3}
=(f^{c_1ca})(-f^{bc_1c_2})(f^{cc_3d})
=-f^{a'b'c_1'}f^{c'd'c_2'}f^{b'c'c_3'}\Big|_{(a',b',c_1',c',d',c_2',c_3')=(b,c_1,c_2,c,c_3,d,a)},
\end{align*}
with the labels $(i,j,k,l,m)\to(j,i,k,l,m)$, and the second term contributes $+\mathcal{R}(j,i,k,l,m)$. Hence
\begin{align}
i f^{abc_1}f^{c_1cc_2}f^{dcc_3}
 \Big[\{\mathbf{T}_i^d,\mathbf{T}_j^{c_2}\},
       \{\mathbf{T}_k^a,\mathbf{T}_l^{c_3},\mathbf{T}_m^b\}\Big]
&=\mathcal{R}(j,i,k,l,m)-\mathcal{R}(j,i,m,l,k)
\nonumber\\*
&=\mathcal{R}(i,j,m,k,l)-\mathcal{R}(i,j,k,m,l),
\label{eq-quartic-D9-N2-result}
\end{align}
where the last form uses the antisymmetry of~\eqref{eq-quartic-ff-fTTT-split} under the simultaneous exchange $(i\leftrightarrow j,\ l\leftrightarrow m)$, $\mathcal{R}(j,i,k,l,m)=-\mathcal{R}(i,j,k,m,l)$ and $\mathcal{R}(j,i,m,l,k)=-\mathcal{R}(i,j,m,k,l)$. To obtain the right-hand side of~\eqref{eq-quartic-D9-N2-result}, replace the labels $(k,l,m)$ by $(m,k,l)$ on the right-hand side of~\eqref{eq-quartic-ff-fTTT-split} and subtract the $(k\leftrightarrow m)$ image of the result. In applying this relabeling to~\eqref{eq-quartic-ff-fTTT-split}, we expand its $-(i\leftrightarrow j,\,l\leftrightarrow m)$ image as well. We put the quadrupoles in canonical order using the symmetries~\eqref{eq-quadrupole-symmetries} and the Jacobi relation~\eqref{eq-quadrupole-jacobi}. Reducing the dipoles to canonical form by delta transitivity then gives the $25$ terms in~\eqref{eq-quartic-ff-fTTT-lastleg}. For instance, the $\widehat{d}_A$ term $\tfrac12\delta_{jm}\widehat{d}_A\{\mathbf{T}_i,\mathbf{T}_j,\mathbf{T}_k,\mathbf{T}_l\}$ of $\mathcal{R}(i,j,k,l,m)$ becomes $\tfrac12\delta_{jl}\widehat{d}_A\{\mathbf{T}_i,\mathbf{T}_j,\mathbf{T}_m,\mathbf{T}_k\}$ in $\mathcal{R}(i,j,m,k,l)$ and $\tfrac12\delta_{jl}\widehat{d}_A\{\mathbf{T}_i,\mathbf{T}_j,\mathbf{T}_k,\mathbf{T}_m\}$ in $\mathcal{R}(i,j,k,m,l)$, which cancel. Its image under $-(i\leftrightarrow j,\,l\leftrightarrow m)$, $-\tfrac12\delta_{il}\widehat{d}_A\{\mathbf{T}_j,\mathbf{T}_i,\mathbf{T}_k,\mathbf{T}_m\}$, becomes $-\tfrac12\delta_{ik}\widehat{d}_A\{\mathbf{T}_i,\mathbf{T}_j,\mathbf{T}_m,\mathbf{T}_l\}$ in $\mathcal{R}(i,j,m,k,l)$ and $-\tfrac12\delta_{im}\widehat{d}_A\{\mathbf{T}_i,\mathbf{T}_j,\mathbf{T}_k,\mathbf{T}_l\}$ in $\mathcal{R}(i,j,k,m,l)$; these enter~\eqref{eq-quartic-D9-N2-result} with opposite signs and are the two primitive terms in~\eqref{eq-quartic-ff-fTTT-lastleg}. Since~\eqref{eq-quartic-ff-fTTT-split} holds for arbitrary coincidences, so does~\eqref{eq-quartic-ff-fTTT-lastleg}.

\subsection{The \texorpdfstring{$\mathbf{T}^6$ and $\mathbf{T}^8$}{T6 and T8} layers}
\label{BS4-layers}
The $\mathbf{T}^6$ and $\mathbf{T}^8$ layers of the multi-charge identities follow from the top layer~\eqref{eq-quartic-D7-top} and the block factor~\eqref{eq-quartic-D7-block}, in the notation of appendix~\ref{app-quartic-D7}. The lower layers are tabulated in appendix~\ref{app-quartic-D8}.

\paragraph{The $\mathbf{T}^6$ cores.}
For the chain topology,~\eqref{eq-quartic-ff-T4-chain},~\eqref{eq-quartic-D7-top} and the word count give
\begin{align}
P_6(\mathcal{W}_{\mathrm{ch}})=192\operatorname{Sym}(A_1,\ldots,A_6)
=\frac{4}{15}\{\mathbf{T}_i^{c_2},\mathbf{T}_j^d,\mathbf{T}_k^b,\mathbf{T}_l^c,\mathbf{T}_m^d,\mathbf{T}_n^a\};
\label{eq-quartic-D7-chain-top}
\end{align}
each of the two anticommutators contributes $96$ words, $96\operatorname{Sym}(A_1,\ldots,A_6)=\tfrac{2}{15}\{A_1,\ldots,A_6\}$. The renaming $(a,b,c,c_2,c_1,d)\to(b,a,d,c,e,x)$ of the summed indices gives
\begin{align}
f^{abc_1}f^{c_1cc_2}\,\{\mathbf{T}_i^{c_2},\mathbf{T}_k^b,\mathbf{T}_l^c,\mathbf{T}_n^a\}
=f^{bae}f^{edc}\,\{\mathbf{T}_i^c,\mathbf{T}_k^a,\mathbf{T}_l^d,\mathbf{T}_n^b\}
=f^{abe}f^{ecd}\,\{\mathbf{T}_i^c,\mathbf{T}_l^d,\mathbf{T}_k^a,\mathbf{T}_n^b\},
\label{eq-quartic-D7-chain-kernel}
\end{align}
an identity between color tensors contracted with symmetric braces of formal letters, which is all that the comparison of top layers requires. It identifies $\mathbf{T}_i^{c_2},\mathbf{T}_k^b,\mathbf{T}_l^c,\mathbf{T}_n^a$ with the letters $\mathbf{T}_i^c,\mathbf{T}_k^a,\mathbf{T}_l^d,\mathbf{T}_n^b$ of $\mathbf{Q}_{ilkn}=\tfrac12f^{abe}f^{ecd}\big(\mathbf{T}_k^a\{\mathbf{T}_i^c,\mathbf{T}_l^d\}\mathbf{T}_n^b+\mathbf{T}_n^b\{\mathbf{T}_l^d,\mathbf{T}_i^c\}\mathbf{T}_k^a\big)$, with the sign $+1$ of the color tensor, and $\mathbf{T}_j^d,\mathbf{T}_m^d$ with the two letters of $\mathbf{D}_{jm}$, which share their index in both. The operator $\{\mathbf{Q}_{ilkn},\mathbf{D}_{jm}\}$ is a sum of eight words of coefficient $\tfrac12$, of total coefficient $4$. By~\eqref{eq-quartic-D7-top}, $P_6(\{\mathbf{Q}_{ilkn},\mathbf{D}_{jm}\})=4f^{abe}f^{ecd}\operatorname{Sym}(\mathbf{T}_i^c,\mathbf{T}_l^d,\mathbf{T}_k^a,\mathbf{T}_n^b,\mathbf{T}_j^x,\mathbf{T}_m^x)$, and
\begin{align}
P_6\big(f^{abc_1}f^{c_1cc_2}\,\mathcal{W}_{\mathrm{ch}}\big)=48\,P_6\big(\{\mathbf{Q}_{ilkn},\mathbf{D}_{jm}\}\big).
\label{eq-quartic-D7-chain-core}
\end{align}
At six pairwise distinct labels all charges commute and every word equals the ordered product. The braces in~\eqref{eq-quartic-D7-chain-kernel} are then $24$ times the ordered products, $f^{abc_1}f^{c_1cc_2}\,\mathbf{T}_i^{c_2}\mathbf{T}_k^b\mathbf{T}_l^c\mathbf{T}_n^a=f^{abe}f^{ecd}\,\mathbf{T}_i^c\mathbf{T}_l^d\mathbf{T}_k^a\mathbf{T}_n^b=\tfrac12\mathbf{Q}_{ilkn}$, and the left-hand side of~\eqref{eq-quartic-ff-T4-chain} is $192\cdot\tfrac12\mathbf{Q}_{ilkn}\mathbf{D}_{jm}=48\{\mathbf{Q}_{ilkn},\mathbf{D}_{jm}\}$, as stated in \S\,\ref{sec-quartic-ff-T4}. For the symmetric brace the same statement, $f^{cde}f^{eab}\{\mathbf{T}_i^c,\mathbf{T}_k^d,\mathbf{T}_l^a,\mathbf{T}_m^b\}=12\mathbf{Q}_{iklm}$ at four pairwise distinct labels, is~\eqref{eq-quartic-symmetric-four-charge} without its contact terms.

Table~\ref{tab-quartic-D7-cores} lists the same steps for all four $\mathbf{T}^6$ cores. Let $K$ be the color tensor of a left-hand side and $n_{\mathcal{W}}$ the number of words in the corresponding sum $\mathcal{W}$, each with coefficient $1$. By~\eqref{eq-quartic-D7-top}, $P_6(\mathcal{W})=n_{\mathcal{W}}\operatorname{Sym}(A_1,\ldots,A_6)=\tfrac{n_{\mathcal{W}}}{720}\{A_1,\ldots,A_6\}$. A renaming of the summed indices maps $K$, contracted with the six letters, to $\epsilon=\pm1$ times the color tensor of a core operator $O$ contracted with the letters of $O$. If $O$ is a sum of words of total coefficient $s_O$, then $P_6(K\mathcal{W})=\tfrac{\epsilon n_{\mathcal{W}}}{s_O}P_6(O)$, and at six pairwise distinct labels the left-hand side equals $\tfrac{\epsilon n_{\mathcal{W}}}{s_O}\,O$. The braces $\{\mathbf{Q},\mathbf{D}\}$ have $s_O=4$, as for the chain. With the tripole $\mathbf{F}_{ikn}=\tfrac{1}{6}f^{abc}\{\mathbf{T}_i^a,\mathbf{T}_k^b,\mathbf{T}_n^c\}$ in~\eqref{eq-tripole-dipoles}, the anticommutator
\begin{align}
\{\mathbf{F}_{ikn},\mathbf{F}_{jlm}\}=\frac{1}{36}f^{abc}f^{def}\Big\{\{\mathbf{T}_i^a,\mathbf{T}_k^b,\mathbf{T}_n^c\},\{\mathbf{T}_j^d,\mathbf{T}_l^e,\mathbf{T}_m^f\}\Big\}
\label{eq-quartic-D7-WW-words}
\end{align}
is a sum of $72$ words of coefficient $\tfrac{1}{36}$, so $s_O=2$; the same holds for $\{\mathbf{F}_{ijl},\mathbf{F}_{kmn}\}$, with the labels $(i,k,n,j,l,m)\to(i,j,l,k,m,n)$. The left-hand side of the disconnected identity~\eqref{eq-quartic-f3-f3-disconnected} is the color tensor $f^{cdc_1}f^{abc_2}$ contracted with the word sum
\begin{equation*}
\mathcal{W}_{\mathrm{d}}=\Big\{\{\mathbf{T}_i^a,\mathbf{T}_j^b,\mathbf{T}_k^{c_1}\},\{\mathbf{T}_l^{c_2},\mathbf{T}_m^c,\mathbf{T}_n^d\}\Big\},
\end{equation*}
a sum of $2\cdot3!\cdot3!=72$ words of coefficient $1$ in the six letters $(A_1,\ldots,A_6)=(\mathbf{T}_i^a,\mathbf{T}_j^b,\mathbf{T}_k^{c_1},\mathbf{T}_l^{c_2},\mathbf{T}_m^c,\mathbf{T}_n^d)$. It is reversal-even, so by lemma~\ref{lem-reversal} only the layers $\mathbf{T}^6$, $\mathbf{T}^4$ and $\mathbf{T}^2$ occur.

\begingroup
\footnotesize
\renewcommand{\arraystretch}{1.3}
\setlength{\tabcolsep}{2.8pt}
\begin{longtable}{cccccccc}
\caption{The $\mathbf{T}^6$ cores. The columns give the initial color tensor $K$, the word count $n_{\mathcal{W}}$, the top-layer factor $n_{\mathcal{W}}/720$ and the effect of relabeling the summed indices. The sign $\epsilon$ compares the image of $K$ with $f^{abe}f^{ecd}$ for $\{\mathbf{Q},\mathbf{D}\}$ or $f^{abc}f^{def}$ for $\{\mathbf{F},\mathbf{F}\}$. For a core operator $O$ with total word coefficient $s_O$, the core coefficient is $\epsilon n_{\mathcal{W}}/s_O$.}\label{tab-quartic-D7-cores}\\
\hline
identity & $K$ & $n_{\mathcal{W}}$, $\frac{n_{\mathcal{W}}}{720}$ & renaming & image of $K$ & $\epsilon$ & $O$, $s_O$ & $\frac{\epsilon n_{\mathcal{W}}}{s_O}$\\
\hline
\endfirsthead
\hline
identity & $K$ & $n_{\mathcal{W}}$, $\frac{n_{\mathcal{W}}}{720}$ & renaming & image of $K$ & $\epsilon$ & $O$, $s_O$ & $\frac{\epsilon n_{\mathcal{W}}}{s_O}$\\
\hline
\endhead
\eqref{eq-quartic-ff-T4-chain} & $f^{abc_1}f^{c_1cc_2}$ & $192$, $\frac{4}{15}$ & $(a,b,c,c_2,c_1,d)\to(b,a,d,c,e,x)$ & $f^{bae}f^{edc}$ & $+1$ & $\{\mathbf{Q}_{ilkn},\mathbf{D}_{jm}\}$, $4$ & $\frac{192}{4}=48$\\
\eqref{eq-quartic-ff-T4-split} & $f^{abc_1}f^{cdc_2}$ & $96$, $\frac{2}{15}$ & $(c_1,b,a,c_2,c,d)\to(a,b,c,d,e,f)$ & $f^{cba}f^{efd}$ & $-1$ & $\{\mathbf{F}_{ikn},\mathbf{F}_{jlm}\}$, $2$ & $-\frac{96}{2}=-48$\\
\eqref{eq-quartic-fTTT-fTTT} & $f^{abc_1}f^{bcc_2}$ & $144$, $\frac{1}{5}$ & $(c_1,a,c,c_2,b,d)\to(c,d,a,b,e,x)$ & $f^{dec}f^{eab}$ & $+1$ & $\{\mathbf{Q}_{injl},\mathbf{D}_{km}\}$, $4$ & $\frac{144}{4}=36$\\
\eqref{eq-quartic-f3-f3-disconnected} & $f^{cdc_1}f^{abc_2}$ & $72$, $\frac{1}{10}$ & $(a,b,c_2,c_1,c,d)\to(a,b,c,d,e,f)$ & $f^{efd}f^{abc}$ & $+1$ & $\{\mathbf{F}_{ijl},\mathbf{F}_{kmn}\}$, $2$ & $\frac{72}{2}=36$\\
\hline
\end{longtable}
\endgroup

The signs follow from $f^{bae}=-f^{abe}$, $f^{edc}=-f^{ecd}$, $f^{cba}=-f^{abc}$ and the cyclic relations $f^{efd}=f^{def}$, $f^{dec}=f^{ecd}$, $f^{eab}=f^{abe}$. In the split and disconnected rows the renamed letters are those of~\eqref{eq-quartic-D7-WW-words} and of its relabeled form. In the third row they are the letters $\mathbf{T}_i^c,\mathbf{T}_n^d,\mathbf{T}_j^a,\mathbf{T}_l^b$ of $\mathbf{Q}_{injl}=\tfrac12f^{abe}f^{ecd}\big(\mathbf{T}_j^a\{\mathbf{T}_i^c,\mathbf{T}_n^d\}\mathbf{T}_l^b+\mathbf{T}_l^b\{\mathbf{T}_n^d,\mathbf{T}_i^c\}\mathbf{T}_j^a\big)$ and the letters $\mathbf{T}_k^x,\mathbf{T}_m^x$ of $\mathbf{D}_{km}$. At six pairwise distinct labels the left-hand side of~\eqref{eq-quartic-f3-f3-disconnected} is $72\,(f^{abc_2}\mathbf{T}_i^a\mathbf{T}_j^b\mathbf{T}_l^{c_2})(f^{cdc_1}\mathbf{T}_k^{c_1}\mathbf{T}_m^c\mathbf{T}_n^d)=72\,\mathbf{F}_{ijl}\mathbf{F}_{kmn}=36\{\mathbf{F}_{ijl},\mathbf{F}_{kmn}\}$, since there $\mathbf{F}_{ijl}=\tfrac{1}{6}f^{abc}\{\mathbf{T}_i^a,\mathbf{T}_j^b,\mathbf{T}_l^c\}=f^{abc}\mathbf{T}_i^a\mathbf{T}_j^b\mathbf{T}_l^c$, in agreement with \S\,\ref{sec-quartic-f3-f3-disc}. This core is subtracted as a complete operator at every coincidence. The remaining $\mathbf{T}^4$ and $\mathbf{T}^2$ layers are supported on at least two coincidences, because the reversal-even word sum $\mathcal{W}_{\mathrm{d}}$ has no five-block layer. They are computed by the procedure at the end of appendix~\ref{app-quartic-D7}, in the canonical form of appendix~\ref{app-quartic-D1} and in orbits of the group $G_{\mathrm{d}}$ defined in~\eqref{eq-quartic-f3f3disc-group}, and listed in tables~\ref{tab-quartic-f3f3disc-r4} and \ref{tab-quartic-f3f3disc-r2}.

\paragraph{The $\mathbf{T}^6$ layer of $f\mathbf T\mathbf T\mathbf T\otimes\mathbf T\mathbf T\mathbf T\mathbf T$.}
The seven-letter word sum $\mathcal{W}_{34}$ in~\eqref{eq-quartic-fTTT-T4} has no seven-block component. Its six-block components belong to the $21$ partitions with one block $\{A_x,A_y\}$ of two letters and five singletons. The block factor is $E(A_xA_y)=\tfrac12[A_x,A_y]$ when $A_x$ precedes $A_y$ in the word and $E(A_yA_x)=-\tfrac12[A_x,A_y]$ otherwise, so the component of a word sum $\mathcal{Y}=\sum_ws_ww$ is
\begin{align}
\operatorname{Sym}\big(\Omega_{xy},(A_z)_{z\neq x,y}\big),
\qquad
\Omega_{xy}=\frac12\sum_w s_w\,\varepsilon_w(x,y)\,[A_x,A_y],
\label{eq-quartic-D7-pair-block}
\end{align}
where $(A_z)_{z\neq x,y}$ stands for the five remaining letters, each a separate argument, and $\varepsilon_w(x,y)=+1$ if $A_x$ precedes $A_y$ in $w$ and $-1$ otherwise. In one commutator $[\{A_x\}_{x\in B},\{A_y\}_{y\in B'}]$ of a three-letter brace $B$ and a four-letter brace $B'$, the $144$ words with $B$ first have $s_w=+1$ and the $144$ words with $B'$ first have $s_w=-1$. For $x\in B$ and $y\in B'$, $\varepsilon_w=+1$ in the first set and $-1$ in the second, and $\Omega_{xy}=\tfrac12(144+144)[A_x,A_y]=144[A_x,A_y]$. For $x$ and $y$ in the same brace, half of the words of each set have $A_x$ before $A_y$, and $\Omega_{xy}=0$. Hence
\begin{align}
P_6\big([\{A_x\}_{x\in B},\{A_y\}_{y\in B'}]\big)=144\sum_{x\in B}\sum_{y\in B'}\operatorname{Sym}\big([A_x,A_y],(A_z)_{z\neq x,y}\big),
\label{eq-quartic-D7-f3T4-P6}
\end{align}
and $P_6(\mathcal{W}_{34})$ is the sum of~\eqref{eq-quartic-D7-f3T4-P6} over the four commutators, $B=\{i,j,k\}$, $\{i,m,k\}$, $\{i,j,n\}$, $\{i,m,n\}$ with the complementary $B'$. The commutators are evaluated with~\eqref{eq-quartic-D7-block}, the color tensor $if^{abc_1}$ and the bubble~\eqref{eq-f-contraction-2}; the letter pairs fall into six classes. Below, $P_6(\,\cdot\,)|_{\Delta_P}$ denotes the component on the partition $P$ with support $\Delta_P$, summed over the four commutators.

The pair $(i,l)$ is a cross pair in all four commutators. In the first,
\begin{align}
if^{abc_1}\,[\mathbf{T}_i^{c_1},\mathbf{T}_l^b]
=i\newcdot i\,\delta_{il}f^{abc_1}f^{c_1bh}\mathbf{T}_i^h
=-\delta_{il}\big(-C_A\delta^{ah}\big)\mathbf{T}_i^h
=C_A\delta_{il}\,\mathbf{T}_i^a,
\label{eq-quartic-D7-f3T4-il}
\end{align}
since $f^{abc_1}f^{c_1bh}=-f^{abc_1}f^{hbc_1}=-C_A\delta^{ah}$. The remaining letters are $\mathbf{T}_p^a$ and the pairs $\mathbf{T}_j^c,\mathbf{T}_m^c$ and $\mathbf{T}_k^d,\mathbf{T}_n^d$, so the component is $144C_A\delta_{il}\operatorname{Sym}(\mathbf{T}_i^a,\mathbf{T}_p^a,\mathbf{T}_j^c,\mathbf{T}_m^c,\mathbf{T}_k^d,\mathbf{T}_n^d)$. The brace $\{\mathbf{D}_{ip},\mathbf{D}_{jm},\mathbf{D}_{kn}\}$ is a sum of six words in these letters, so its top layer is $6$ times this $\operatorname{Sym}$, and the component is $24C_A\delta_{il}$ times that top layer. The other three commutators give the same operator, since the exchanges $j\leftrightarrow m$ and $k\leftrightarrow n$ act trivially on it:
\begin{align}
P_6\big(if^{abc_1}\mathcal{W}_{34}\big)\big|_{\delta_{il}}=96C_A\,\delta_{il}\,P_6\big(\{\mathbf{D}_{ip},\mathbf{D}_{jm},\mathbf{D}_{kn}\}\big).
\label{eq-quartic-D7-f3T4-orbit3}
\end{align}
Table~\ref{tab-quartic-D7-f3T4-pairs} lists this pair, the pair $(i,p)$ of the same class and the representatives $(i,j)$ and $(n,p)$ of the two other nonvanishing classes. For $(i,j)$ the renaming in the table takes the letters $\mathbf{T}_i^h,\mathbf{T}_m^c,\mathbf{T}_l^b,\mathbf{T}_p^a$ to the letters $\mathbf{T}_i^c,\mathbf{T}_m^d,\mathbf{T}_l^a,\mathbf{T}_p^b$ of $\mathbf{Q}_{imlp}$, and the pair $\mathbf{T}_k^d,\mathbf{T}_n^d$ to the letters of $\mathbf{D}_{kn}$. For $(n,p)$ it takes $\mathbf{T}_i^{c_1},\mathbf{T}_l^b,\mathbf{T}_k^d,\mathbf{T}_n^h$ to the letters $\mathbf{T}_i^c,\mathbf{T}_l^d,\mathbf{T}_k^a,\mathbf{T}_n^b$ of $\mathbf{Q}_{ilkn}$, and the pair $\mathbf{T}_j^c,\mathbf{T}_m^c$ to the letters of $\mathbf{D}_{jm}$. In both cases the first of the two commutators gives $-144$ times $f^{abe}f^{ecd}$ contracted with the $\operatorname{Sym}$ of the six letters, that is, $-\tfrac{144}{4}=-36$ times the top layer of the $\{\mathbf{Q},\mathbf{D}\}$ brace, whose total coefficient is $4$. The second differs by $k\leftrightarrow n$, respectively $j\leftrightarrow m$, which leaves the operator unchanged.

\begingroup
\footnotesize
\renewcommand{\arraystretch}{1.3}
\setlength{\tabcolsep}{3pt}
\begin{longtable}{c>{\raggedright\arraybackslash}p{24mm}>{\raggedright\arraybackslash}p{52mm}>{\raggedright\arraybackslash}p{48mm}c}
\caption{Nonvanishing letter pairs in the $\mathbf{T}^6$ layer of~\eqref{eq-quartic-fTTT-T4}. Each row lists the commutators in which the pair is a cross pair, the contraction $if^{abc_1}[A_x,A_y]$, the component summed over all four commutators and the orbit size under $G_{34}$. For the quadrupole classes we also give the relabeling of summed indices and the resulting color tensor.}\label{tab-quartic-D7-f3T4-pairs}\\
\hline
pair & cross pair for & contraction; renaming & $P_6\big(if^{abc_1}\mathcal{W}_{34}\big)\big|_{\Delta_P}$ & orbit\\
\hline
\endfirsthead
\hline
pair & cross pair for & contraction; renaming & $P_6\big(if^{abc_1}\mathcal{W}_{34}\big)\big|_{\Delta_P}$ & orbit\\
\hline
\endhead
$(i,l)$ & all four $B$ & $C_A\delta_{il}\mathbf{T}_i^a$, \eqref{eq-quartic-D7-f3T4-il} & $96C_A\,\delta_{il}P_6(\{\mathbf{D}_{ip},\mathbf{D}_{jm},\mathbf{D}_{kn}\})$, \eqref{eq-quartic-D7-f3T4-orbit3} & $2$\\
$(i,p)$ & all four $B$ & $-\delta_{ip}f^{abc_1}f^{c_1ah}\mathbf{T}_i^h=-C_A\delta_{ip}\mathbf{T}_i^b$, partner $\mathbf{T}_l^b$ & $-96C_A\,\delta_{ip}P_6(\{\mathbf{D}_{il},\mathbf{D}_{jm},\mathbf{D}_{kn}\})$ & with $(i,l)$\\
$(i,j)$ & $B=\{i,m,k\}$, $\{i,m,n\}$ & $-\delta_{ij}f^{abc_1}f^{c_1ch}\mathbf{T}_i^h$; $(h,c,b,a,c_1,d)\to(c,d,a,b,e,c_2)$, $f^{abc_1}f^{c_1ch}\to f^{bae}f^{edc}=f^{abe}f^{ecd}$ & $-72\,\delta_{ij}P_6(\{\mathbf{Q}_{imlp},\mathbf{D}_{kn}\})$ & $4$\\
$(n,p)$ & $B=\{i,j,n\}$, $\{i,m,n\}$ & $-\delta_{np}f^{abc_1}f^{dah}\mathbf{T}_n^h$; $(c_1,b,d,h,a,c)\to(c,d,a,b,e,c_2)$, $f^{abc_1}f^{dah}\to f^{edc}f^{aeb}=f^{abe}f^{ecd}$ & $-72\,\delta_{np}P_6(\{\mathbf{Q}_{ilkn},\mathbf{D}_{jm}\})$ & $8$\\
\hline
\end{longtable}
\endgroup

The pairs $(i,l)$ and $(i,p)$ form the orbit of size $2$ for the row $\delta_{il}$ in table~\ref{tab-quartic-f3T4-r6}. The operator of $(i,p)$ is the $(l\ p)_-$ image of~\eqref{eq-quartic-D7-f3T4-orbit3}. The row $\delta_{ij}$ has the images $(i,m)$, $(i,k)$, $(i,n)$ under the even generators, which act transitively on $\{j,k,m,n\}$. The generator $(l\ p)_-$ fixes this row because $-\delta_{ij}\{\mathbf{Q}_{impl},\mathbf{D}_{kn}\}=\delta_{ij}\{\mathbf{Q}_{imlp},\mathbf{D}_{kn}\}$. Its orbit thus has $16/4=4$ elements. The orbit of the row $\delta_{np}$ consists of the eight pairs of one label in $\{j,k,m,n\}$ with one label in $\{l,p\}$. Its stabilizer $\{e,(j\ m)\}$ fixes the entry.

The remaining seven pairs vanish. The pairs $(j,m)$ and $(k,n)$ carry the same adjoint index, and $[\mathbf{T}_j^c,\mathbf{T}_m^c]=i\delta_{jm}f^{cch}\mathbf{T}_j^h=0$. The pair $(l,p)$ lies in the four-letter brace of every commutator and thus cannot be a cross pair. Each of the four pairs $(j,k)$, $(j,n)$, $(m,k)$, $(m,n)$ is a cross pair in exactly two commutators, with opposite orientations: $(j,k)$ has $k\in B$, $j\in B'$ for $B=\{i,m,k\}$, contributing $144[\mathbf{T}_k^d,\mathbf{T}_j^c]$ to $\Omega_{jk}$, and $j\in B$, $k\in B'$ for $B=\{i,j,n\}$, contributing $144[\mathbf{T}_j^c,\mathbf{T}_k^d]$. The five remaining letters $\mathbf{T}_i^{c_1},\mathbf{T}_l^b,\mathbf{T}_p^a,\mathbf{T}_m^c,\mathbf{T}_n^d$ are the same in both, and the two contributions cancel.

Of the $21$ pairs, $2+4+8=14$ have nonzero contributions and $7$ vanish. The three rows of table~\ref{tab-quartic-f3T4-r6} are therefore the complete $\mathbf{T}^6$ layer; since the stabilizers fix the rows (appendix~\ref{app-quartic-D7}),~\eqref{eq-quartic-D7-stabilizer} converts them into the group sum in~\eqref{eq-quartic-fTTT-T4}, with the orbit weights of appendix~\ref{app-quartic-D8}.

\paragraph{The $\mathbf{T}^8$ and $\mathbf{T}^6$ layers of $\mathbf T\mathbf T\mathbf T\mathbf T\otimes\mathbf T\mathbf T\mathbf T\mathbf T$.}
By~\eqref{eq-quartic-D7-top}, the word sum $\mathcal{W}_{44}$ in~\eqref{eq-quartic-T4-T4} has the top layer $P_8(\mathcal{W}_{44})=9216\operatorname{Sym}(A_1,\ldots,A_8)$, the same as $384\{\mathbf{D}_{i_1j_1},\mathbf{D}_{i_2j_2},\mathbf{D}_{i_3j_3},\mathbf{D}_{i_4j_4}\}$, a sum of $24$ words with coefficient $384$. The remainder is the word sum $\mathcal{W}_{44}'=\sum_w s'_w\,w$ with $s'_w=+1$ on $\mathcal{O}$ and $s'_w=-24$ on $\mathcal{P}$,~\eqref{eq-quartic-D7-T4T4-wordset} and \eqref{eq-quartic-D7-T4T4-pairwords}. Its six-block components belong to partitions with either two blocks of two letters and four singletons, or one block of three letters and five singletons. For two pair blocks $\{A_x,A_y\}$, $\{A_u,A_v\}$ the block factors are $\pm\tfrac12[A_x,A_y]$ and $\pm\tfrac12[A_u,A_v]$, and the component is
\begin{align}
\frac{N_{xy,uv}}{4}\operatorname{Sym}\big([A_x,A_y],[A_u,A_v],(A_z)_{z\neq x,y,u,v}\big),
\qquad
N_{xy,uv}=\sum_w s'_w\,\varepsilon_w(x,y)\,\varepsilon_w(u,v);
\label{eq-quartic-D7-T4T4-22}
\end{align}
for a three-letter block $\{A_x,A_y,A_z\}$ it is $\operatorname{Sym}(\Omega_{xyz},(A_u)_{u\neq x,y,z})$ with
\begin{align}
\Omega_{xyz}=\sum_{\text{orders }o}N_o\,E(o),
\qquad
N_o=\sum_{w:\ x,y,z\text{ appear in the order }o}s'_w,
\label{eq-quartic-D7-T4T4-3}
\end{align}
where $o$ runs over the six relative orders of the three letters and $E(o)$ is given by~\eqref{eq-pbw-low-theta}. The counts are read off from the two word sets. A word of $\mathcal{O}$ is fixed by choosing, for each pair, the letter in the first half ($16$ choices) and by ordering the two halves independently ($24\cdot24$ orderings). The first half contains exactly the chosen letters, and all relative orders within each half are equally likely. A word of $\mathcal{P}$ is fixed by ordering the four pairs ($24$ ways) and orienting each ($16$ ways).

If either two-letter block is a complete pair, $\{A_{2r-1},A_{2r}\}$, the commutator vanishes, $[\mathbf{T}_{i_r}^{a_r},\mathbf{T}_{j_r}^{a_r}]=0$. Two blocks on the same two pairs are represented by $\{A_{i_3},A_{i_4}\},\{A_{j_3},A_{j_4}\}$, the second row (orbit~2) of table~\ref{tab-quartic-T4T4-r6}, where $A_{i_r}=A_{2r-1}$ and $A_{j_r}=A_{2r}$ denote the letters of the pair $r$. In $\mathcal{O}$ the product $\varepsilon\varepsilon$ averages to zero unless $A_{i_3},A_{i_4}$ lie in different halves and so do $A_{j_3},A_{j_4}$, that is, unless pairs $3$ and $4$ choose letters of different type. If $A_{i_3}$ and $A_{j_4}$ are chosen, $\varepsilon(i_3,i_4)=+1$ and $\varepsilon(j_3,j_4)=-1$; if $A_{j_3}$ and $A_{i_4}$ are chosen, the two signs are interchanged. The product is $-1$ in both cases, and with $4$ choices for pairs $1,2$ and $576$ orderings $\mathcal{O}$ contributes $-2\cdot4\cdot576=-4608$. In $\mathcal{P}$ both signs equal the sign of the order of pairs $3$ and $4$, the product is $+1$ for all $384$ words, and the contribution is $-24\cdot384=-9216$. Thus $N=-13824$, and with
\begin{align}
[\mathbf{T}_{i_3}^{a_3},\mathbf{T}_{i_4}^{a_4}]\,[\mathbf{T}_{j_3}^{a_3},\mathbf{T}_{j_4}^{a_4}]
&=i^2\,\delta_{i_3i_4}\delta_{j_3j_4}\,f^{a_3a_4c_1}f^{a_3a_4c_2}\,\mathbf{T}_{i_3}^{c_1}\mathbf{T}_{j_3}^{c_2}
\nonumber\\*
&=-C_A\,\delta_{i_3i_4}\delta_{j_3j_4}\,\mathbf{T}_{i_3}^{c_1}\mathbf{T}_{j_3}^{c_1}
\label{eq-quartic-D7-T4T4-beta}
\end{align}
the contribution to this six-charge component is the product of $3456\,C_A\,\delta_{i_3i_4}\delta_{j_3j_4}$ and $\operatorname{Sym}(\mathbf{T}_{i_3}^{c_1},\mathbf{T}_{j_3}^{c_1},\mathbf{T}_{i_1}^{a_1},\mathbf{T}_{j_1}^{a_1},\mathbf{T}_{i_2}^{a_2},\mathbf{T}_{j_2}^{a_2})$, with $-\tfrac{13824}{4}(-C_A)=3456\,C_A$. Since $\{\mathbf{D}_{i_1j_1},\mathbf{D}_{i_2j_2},\mathbf{D}_{i_3j_3}\}$ has top layer $6$ times the $\operatorname{Sym}$ of these letters,
\begin{align}
P_6(\mathcal{W}_{44}')\big|_{\delta_{i_3i_4}\delta_{j_3j_4}}
=576\,C_A\,\delta_{i_3i_4}\delta_{j_3j_4}\,P_6\big(\{\mathbf{D}_{i_1j_1},\mathbf{D}_{i_2j_2},\mathbf{D}_{i_3j_3}\}\big),
\label{eq-quartic-D7-T4T4-orbit2}
\end{align}
orbit~2 of table~\ref{tab-quartic-T4T4-r6}. The orbit consists of the $6$ choices of two pairs times the $2$ ways of matching their endpoints, $12$ partitions.

Two blocks forming a chain through one pair are represented by $\{A_{j_2},A_{i_3}\},\{A_{j_3},A_{i_4}\}$, the third row (orbit~3). In $\mathcal{O}$ the contributions cancel in pairs unless the two letters of each block lie in different halves. If $A_{j_2}$ is in the first half, then $A_{i_3}$ is in the second, $A_{j_3}$ in the first and $A_{i_4}$ in the second, with $\varepsilon\varepsilon=(+1)(+1)$; if $A_{j_2}$ is in the second half, $A_{i_3}$ and $A_{i_4}$ are in the first and $A_{j_3}$ in the second, with $\varepsilon\varepsilon=(-1)(-1)$. With $2$ choices for pair $1$, $\mathcal{O}$ contributes $2\cdot2\cdot576=2304$. In $\mathcal{P}$, $\varepsilon(j_2,i_3)$ is the sign of the order of pairs $2$ and $3$ and $\varepsilon(j_3,i_4)$ that of pairs $3$ and $4$. Of the $24$ orders of the pairs, $8$ have pair $3$ between pairs $2$ and $4$ (product $+1$) and $16$ do not (product $-1$), so with the $16$ orientations the sum over $\mathcal{P}$ is $16\cdot(8-16)=-128$ and the contribution is $-24\cdot(-128)=3072$. Thus $N=5376$, and
\begin{align}
[\mathbf{T}_{j_2}^{a_2},\mathbf{T}_{i_3}^{a_3}]\,[\mathbf{T}_{j_3}^{a_3},\mathbf{T}_{i_4}^{a_4}]
&=-\delta_{j_2i_3}\delta_{j_3i_4}\,f^{a_2a_3c_1}f^{a_3a_4c_2}\,\mathbf{T}_{j_2}^{c_1}\mathbf{T}_{j_3}^{c_2},
\nonumber\\*
f^{a_2a_3c_1}f^{a_3a_4c_2}\,\{\mathbf{T}_{i_2}^{a_2},\mathbf{T}_{j_2}^{c_1},\mathbf{T}_{j_3}^{c_2},\mathbf{T}_{j_4}^{a_4}\}
&=f^{abe}f^{ecd}\,\{\mathbf{T}_{i_2}^c,\mathbf{T}_{j_2}^d,\mathbf{T}_{j_3}^a,\mathbf{T}_{j_4}^b\},
\label{eq-quartic-D7-T4T4-gamma}
\end{align}
the second line by the renaming $(a_2,c_1,c_2,a_4,a_3)\to(c,d,a,b,e)$, under which $f^{a_2a_3c_1}f^{a_3a_4c_2}\to f^{ced}f^{eba}=f^{abe}f^{ecd}$. These are the letters and the color tensor of $\mathbf{Q}_{i_2j_2j_3j_4}$, whose anticommutator with $\mathbf{D}_{i_1j_1}$ has total coefficient $4$, so
\begin{align}
P_6(\mathcal{W}_{44}')\big|_{\delta_{j_2i_3}\delta_{j_3i_4}}
&=-\frac{5376}{4\newcdot4}\,\delta_{j_2i_3}\delta_{j_3i_4}\,P_6\big(\{\mathbf{Q}_{i_2j_2j_3j_4},\mathbf{D}_{i_1j_1}\}\big)
\nonumber\\*
&=-336\,\delta_{j_2i_3}\delta_{j_3i_4}\,P_6\big(\{\mathbf{Q}_{i_2j_2j_3j_4},\mathbf{D}_{i_1j_1}\}\big),
\label{eq-quartic-D7-T4T4-orbit3}
\end{align}
orbit~3 of table~\ref{tab-quartic-T4T4-r6}. The orbit has $4\cdot3\cdot2\cdot2\cdot2=96$ partitions: the middle pair, the unordered choice of the two other pairs, which of them is attached to $i_s$ rather than $j_s$, and the endpoint of each of the two outer pairs.

The count vanishes for two blocks on four different pairs. In $\mathcal{O}$, sum first over the orderings of the two halves at fixed chosen letters. If $A_x$ and $A_y$ lie in the same half, the orderings that interchange their positions cancel in pairs, since this interchange flips $\varepsilon(x,y)$ and preserves $\varepsilon(u,v)$. If the letters lie in different halves, their placement fixes $\varepsilon(x,y)$. The two ways of placing $A_x$ and $A_y$ in opposite halves give $\varepsilon(x,y)=+1$ and $-1$ with the same distribution of $\varepsilon(u,v)$, so their contributions cancel. In $\mathcal{P}$ each sign depends on the relative order of two pairs, with no pair in common between the two comparisons. Each sign combination occurs six times among the $24$ orders. These vanishing partitions are the ones that would produce $\{\mathbf{F},\mathbf{F}\}$ operators, which is why no such term survives the closure.

For a three-letter block that consists of a complete pair and one more letter, take the representative $\{A_{j_3},A_{i_4},A_{j_4}\}$ of the first row (orbit~1), with $(x,y,z)=(j_3,i_4,j_4)$, so that $A_x=\mathbf{T}_{j_3}^{a_3}$, $A_y=\mathbf{T}_{i_4}^{a_4}$ and $A_z=\mathbf{T}_{j_4}^{a_4}$. In $\mathcal{O}$ exactly one of $A_y,A_z$ is in the first half, and $A_x$ is in either half. When $A_x$ shares its half with the chosen letter of pair $4$, the two relative orders occur equally often. The four combinations (half of $A_x$, chosen letter of pair $4$), each realized by $4\cdot576=2304$ words, give the counts $N_o$ for the orders $xyz$, $xzy$, $yxz$, $yzx$, $zxy$, $zyx$ as $1152$, $1152$, $2304$, $1152$, $2304$, $1152$. In $\mathcal{P}$ the letters $A_y,A_z$ are adjacent and $A_x$ precedes or follows them. Each of the four orders $xyz$, $xzy$, $yzx$, $zyx$ is then realized by $12\cdot8=96$ words of coefficient $-24$, while $yxz$ and $zxy$ do not occur, so the contributions are $-2304$, $-2304$, $0$, $-2304$, $0$, $-2304$. Altogether
\begin{align}
(N_{xyz},N_{xzy},N_{yxz},N_{yzx},N_{zxy},N_{zyx})=1152\,(-1,-1,2,-1,2,-1).
\label{eq-quartic-D7-T4T4-counts}
\end{align}
Since $[A_y,A_z]=[\mathbf{T}_{i_4}^{a_4},\mathbf{T}_{j_4}^{a_4}]=0$, every nested commutator in~\eqref{eq-pbw-low-theta} that contains $[A_y,A_z]$ vanishes, and the six projections reduce to
\begin{align}
E(xyz)&\to\tfrac13[A_x,A_y,A_z]-\tfrac16[A_x,A_z,A_y], &
E(xzy)&\to\tfrac13[A_x,A_z,A_y]-\tfrac16[A_x,A_y,A_z],
\nonumber\\
E(yxz)&\to-\tfrac13[A_x,A_y,A_z], &
E(zxy)&\to-\tfrac13[A_x,A_z,A_y],
\nonumber\\
E(yzx)&\to\tfrac16[A_x,A_y,A_z], &
E(zyx)&\to\tfrac16[A_x,A_z,A_y].
\label{eq-quartic-D7-T4T4-thetas}
\end{align}
Inserting~\eqref{eq-quartic-D7-T4T4-counts},
\begin{align}
\Omega_{xyz}=-1152\big([A_x,A_y,A_z]+[A_x,A_z,A_y]\big),
\qquad
[A_x,A_y,A_z]=[A_x,A_z,A_y]=C_A\,\delta_{j_3i_4}\delta_{j_3j_4}\,\mathbf{T}_{j_3}^{a_3},
\label{eq-quartic-D7-T4T4-alpha}
\end{align}
the second part by~\eqref{eq-quartic-D7-block}, $[A_x,A_y,A_z]=i^2\delta_{j_3i_4}\delta_{j_3j_4}f^{a_3a_4c_1}f^{c_1a_4c_2}\mathbf{T}_{j_3}^{c_2}$ and $f^{a_3a_4c_1}f^{c_1a_4c_2}=-C_A\delta^{a_3c_2}$. The component is $-2304C_A\delta_{j_3i_4}\delta_{j_3j_4}\operatorname{Sym}(\mathbf{T}_{i_3}^{a_3},\mathbf{T}_{j_3}^{a_3},\mathbf{T}_{i_1}^{a_1},\mathbf{T}_{j_1}^{a_1},\mathbf{T}_{i_2}^{a_2},\mathbf{T}_{j_2}^{a_2})$, that is,
\begin{align}
P_6(\mathcal{W}_{44}')\big|_{\delta_{j_3i_4}\delta_{j_3j_4}}
=-384\,C_A\,\delta_{j_3i_4}\delta_{j_3j_4}\,P_6\big(\{\mathbf{D}_{i_1j_1},\mathbf{D}_{i_2j_2},\mathbf{D}_{i_3j_3}\}\big),
\label{eq-quartic-D7-T4T4-orbit1}
\end{align}
orbit~1 of table~\ref{tab-quartic-T4T4-r6}, with $4\cdot6=24$ partitions in its orbit. For a three-letter block on three different pairs the counts vanish. In $\mathcal{O}$ the choices of which of the three letters occur in the first half are independent, and the orderings within each half are uniform. By symmetry, each of the six relative orders occurs $1536$ times. In $\mathcal{P}$ the three pairs are ordered uniformly, $64$ words of coefficient $-24$ for each order. The total is $0$ for every order. This exhausts the six-block partitions: $24+12+96=132$ are nonzero, and their three orbits are the three rows of table~\ref{tab-quartic-T4T4-r6}.

\subsection{Orbit tables of the lower layers}
\label{app-quartic-D8}
The tables below complete the five multi-charge identities and the disconnected identity~\eqref{eq-quartic-f3-f3-disconnected}. They list the $\mathbf{T}^4$ and $\mathbf{T}^2$ layers that remain after the cores displayed in the main text are subtracted as complete operators. For~\eqref{eq-quartic-fTTT-T4} and \eqref{eq-quartic-T4-T4} they also list the $\mathbf{T}^6$ layer, whose group sums the main text writes out, with its representative terms and orbit sizes. The rows are computed by the procedure at the end of appendix~\ref{app-quartic-D7}.

\paragraph{Contact terms are not inherited.}
Relations among operators on distinct hard lines need not hold for the contact terms in these tables, since identifying lines changes the commutators (\S\,\ref{B7-related}). At four pairwise distinct labels, for instance, the quadrupole is the nested dipole commutator~\eqref{eq-quadrupole-nested}, whereas for $i,k,m$ distinct and $N_c\geq3$ no polynomial in dipoles and Casimirs, in any ordering, represents $\mathbf{Q}_{ikim}$ in all representations (\S\,\ref{sec-coincident-quadrupoles}).

\paragraph{Reading the tables.}
All fourteen orbit tables have the same four columns. The positions are numbered from $1$ and mapped to the parton labels by the position map of each pairing. The first column lists the blocks of a set partition $P$ in increasing order of their lowest positions. For example, $1|23|456$ has the blocks $\{1\}$, $\{2,3\}$ and $\{4,5,6\}$. The second column gives the support $\Delta_P$ defined in \S\,\ref{sec-quartic-six-eight}. It equates the label at each position in a block to that at the lowest position. We write the support in parton labels so that each row can be read without the position map. The third column gives the entry $X_P$ in the canonical form of appendix~\ref{app-quartic-D1}.

In the four-charge tables $t_1,t_2,t_3,t_4$ denote the labels at the lowest positions of the four blocks, ordered by position. The coefficients are a rational number for the $\widehat{d}_A$ brace, $C_A$ times a rational number for $\mathbf{Q}$, $C_A^2$ times a rational number or a rational multiple of $1/(N_A+2)$ for $\{\mathbf{D},\mathbf{D}\}$, and $C_A^3$ times a rational linear combination of $1$ and $1/(N_A+2)$ for $\mathbf{D}$. A $\mathbf{T}^2$ entry includes the dipoles generated on its partition by the reductions of its four-block refinements. The entries of the $\mathbf{T}^6$ tables are integers times $\{\mathbf{Q},\mathbf{D}\}$ or $C_A\{\mathbf{D},\mathbf{D},\mathbf{D}\}$, in the parton labels themselves. In the $\mathbf{T}^4$ and $\mathbf{T}^2$ tables for~\eqref{eq-quartic-T4-T4} the entries are written with the placeholder partons $(i',j',k',l')$, respectively $(i',j')$, for the lowest positions of the blocks that carry the surviving charges, in position order; their values are printed in the second column below the support. The last column gives the orbit size $|G\cdot P|$ under the relabeling group $G$ specified in the column heading.

A row $(P,X_P)$ contributes its term of the table sum~\eqref{eq-quartic-table-sum}, with $G$ acting through the position map, signs included. For a given coincidence pattern we sum the signed entries for all distinct images of each listed support that refine the pattern, as in \S\,\ref{sec-quartic-six-eight}. An unlisted orbit has zero coefficient in that layer. The two $\mathbf{T}^6$ tables express the $\mathbf{T}^6$ group sums in~\eqref{eq-quartic-fTTT-T4} and~\eqref{eq-quartic-T4-T4} in orbit form. Adding the tables to those sums would count the contributions twice.

For example, the second row of table~\ref{tab-quartic-ffT4-chain-r4} has $P=1|23|4|56$, $\Delta_P=\delta_{jk}\delta_{mn}$, $X_P=12C_A\mathbf{Q}_{iljm}$ and $|G_{\mathrm{ch}}\cdot P|=2$. Of the four elements $e$, $(j\ m)_+$, $(k\ n)_-$ and $(j\ m)(k\ n)_-$ of $G_{\mathrm{ch}}$, the last fixes $P$ and maps $\Delta_PX_P$ to $-\delta_{mn}\delta_{jk}\,12C_A\mathbf{Q}_{ilmj}=\Delta_PX_P$, by the antisymmetry of $\mathbf{Q}$ in its last pair. Both $(j\ m)_+$ and $(k\ n)_-$ map $P$ to $1|26|35|4$, the first giving $\delta_{mk}\delta_{jn}\,12C_A\mathbf{Q}_{ilmj}$ and the second $-\delta_{jn}\delta_{mk}\,12C_A\mathbf{Q}_{iljm}$, the same operator. The table sum~\eqref{eq-quartic-table-sum} therefore gives for this row
\begin{align}
\frac{2}{4}\sum_{g\in G_{\mathrm{ch}}}g\big(\delta_{jk}\delta_{mn}\,12C_A\mathbf{Q}_{iljm}\big)
=12C_A\big(\delta_{jk}\delta_{mn}-\delta_{jn}\delta_{km}\big)\mathbf{Q}_{iljm},
\label{eq-quartic-D8-example}
\end{align}
one term for each of the two partitions of the orbit.

\paragraph{Orbit counts.} Table~\ref{tab-quartic-D8-summary} gives, for each pairing and layer, the number of set partitions with a nonzero entry and the number of orbits they form. These are the sum of the last column and the number of rows in the corresponding orbit table, respectively. Within each table the supports belong to distinct orbits under the stated relabelings. The symmetries~\eqref{eq-quadrupole-symmetries} and Jacobi relation~\eqref{eq-quadrupole-jacobi} of $\mathbf{Q}$ can change the form of an entry on its support, as in~\eqref{eq-quartic-D7-jacobi-example}, but leave the support unchanged.

\begingroup
\footnotesize
\renewcommand{\arraystretch}{1.3}
\setlength{\tabcolsep}{4pt}
\begin{longtable}{cccccc}
\caption{Summary of the orbit tables. The second column lists the core subtracted as a complete operator. Each layer gives the number of partitions with a nonzero entry out of all partitions with the same number of blocks. Parentheses give the number of orbits (rows). For~\eqref{eq-quartic-fTTT-T4} and \eqref{eq-quartic-T4-T4} the three $\mathbf{T}^6$ orbit sums are also subtracted as complete operators before the $\mathbf{T}^4$ and $\mathbf{T}^2$ layers.}\label{tab-quartic-D8-summary}\\
\hline
identity & core & $\mathbf{T}^6$ & $\mathbf{T}^4$ & $\mathbf{T}^2$ & tables\\
\hline
\endfirsthead
\hline
identity & core & $\mathbf{T}^6$ & $\mathbf{T}^4$ & $\mathbf{T}^2$ & tables\\
\hline
\endhead
\eqref{eq-quartic-ff-T4-chain} & $48\{\mathbf{Q}_{ilkn},\mathbf{D}_{jm}\}$ & -- & $40$ of $65$ $(14)$ & $16$ of $31$ $(6)$ & \ref{tab-quartic-ffT4-chain-r4}, \ref{tab-quartic-ffT4-chain-r2}\\
\eqref{eq-quartic-ff-T4-split} & $-48\{\mathbf{F}_{ikn},\mathbf{F}_{jlm}\}$ & -- & $38$ of $65$ $(8)$ & $8$ of $31$ $(2)$ & \ref{tab-quartic-ffT4-split-r4}, \ref{tab-quartic-ffT4-split-r2}\\
\eqref{eq-quartic-fTTT-fTTT} & $36\{\mathbf{Q}_{injl},\mathbf{D}_{km}\}$ & -- & $46$ of $65$ $(11)$ & $28$ of $31$ $(9)$ & \ref{tab-quartic-f3-f3-r4}, \ref{tab-quartic-f3-f3-r2}\\
\eqref{eq-quartic-fTTT-T4} & -- & $14$ of $21$ $(3)$ & $232$ of $350$ $(24)$ & $32$ of $63$ $(6)$ & \ref{tab-quartic-f3T4-r6}, \ref{tab-quartic-f3T4-r4}, \ref{tab-quartic-f3T4-r2}\\
\eqref{eq-quartic-T4-T4} & $384\{\mathbf{D}_{i_1j_1},\mathbf{D}_{i_2j_2},\mathbf{D}_{i_3j_3},\mathbf{D}_{i_4j_4}\}$ & $132$ of $266$ $(3)$ & $1260$ of $1701$ $(15)$ & $120$ of $127$ $(6)$ & \ref{tab-quartic-T4T4-r6}, \ref{tab-quartic-T4T4-r4}, \ref{tab-quartic-T4T4-r2}\\
\eqref{eq-quartic-f3-f3-disconnected} & $36\{\mathbf{F}_{ijl},\mathbf{F}_{kmn}\}$ & -- & $40$ of $65$ $(7)$ & $8$ of $31$ $(2)$ & \ref{tab-quartic-f3f3disc-r4}, \ref{tab-quartic-f3f3disc-r2}\\
\hline
\end{longtable}
\endgroup

\paragraph{$ff\mathbf T\mathbf T\otimes\mathbf T\mathbf T\mathbf T\mathbf T$, chain topology.}
For~\eqref{eq-quartic-ff-T4-chain} the positions are $(1,\ldots,6)=(i,j,k,l,m,n)$ and the group is $G_{\mathrm{ch}}$ defined in~\eqref{eq-quartic-ffT4-groups}, the Klein four-group $\{e,(j\ m)_+,(k\ n)_-,(j\ m)(k\ n)_-\}$; an element has the sign $-1$ exactly when it contains $(k\ n)$.

\begingroup
\footnotesize
\renewcommand{\arraystretch}{1.3}
\setlength{\tabcolsep}{3pt}
\begin{longtable}{>{\centering\arraybackslash}p{18mm}>{\raggedright\arraybackslash}p{36mm}>{\raggedright\arraybackslash}p{85mm}>{\centering\arraybackslash}p{12mm}}
\caption{$\mathbf{T}^4$ layer of the chain identity,~\eqref{eq-quartic-ff-T4-chain}: orbit representatives under $G_{\mathrm{ch}}$ for the sum~\eqref{eq-quartic-table-sum}.}\label{tab-quartic-ffT4-chain-r4}\\
$P$&$\Delta_P$&$\mathbf{T}^4$ entry $X_P$&$|G_{\mathrm{ch}}\cdot P|$\\ \hline
\endfirsthead
$P$&$\Delta_P$&$\mathbf{T}^4$ entry $X_P$&$|G_{\mathrm{ch}}\cdot P|$\\ \hline
\endhead
$1|2|3|456$ & $\delta_{lm}\delta_{ln}$ & $\begin{aligned}&-\frac{2}{3}\widehat{d}_A^{wxyz}\{\mathbf{T}_{i}^{w},\mathbf{T}_{j}^{x},\mathbf{T}_{k}^{y},\mathbf{T}_{l}^{z}\}\\[-0.15em]&{}-\frac{4C_A}{3}\mathbf{Q}_{ijkl}+\frac{2C_A}{3}\mathbf{Q}_{ikjl}\\[-0.15em]&{}-\frac{20C_A^2}{3(N_A+2)}\Big(\{\mathbf{D}_{ij},\mathbf{D}_{kl}\}+\{\mathbf{D}_{ik},\mathbf{D}_{jl}\}+\{\mathbf{D}_{il},\mathbf{D}_{jk}\}\Big)\end{aligned}$ & 4\\\addlinespace[9pt]
$1|23|4|56$ & $\delta_{jk}\delta_{mn}$ & $12C_A\mathbf{Q}_{iljm}$ & 2\\\addlinespace[9pt]
$1|23|45|6$ & $\delta_{jk}\delta_{lm}$ & $\begin{aligned}&-2\widehat{d}_A^{wxyz}\{\mathbf{T}_{i}^{w},\mathbf{T}_{j}^{x},\mathbf{T}_{l}^{y},\mathbf{T}_{n}^{z}\}\\[-0.15em]&{}-4C_A\mathbf{Q}_{ijln}+8C_A\mathbf{Q}_{iljn}\\[-0.15em]&{}-\frac{20C_A^2}{N_A+2}\Big(\{\mathbf{D}_{ij},\mathbf{D}_{ln}\}+\{\mathbf{D}_{il},\mathbf{D}_{jn}\}+\{\mathbf{D}_{in},\mathbf{D}_{jl}\}\Big)\end{aligned}$ & 4\\\addlinespace[9pt]
$1|235|4|6$ & $\delta_{jk}\delta_{jm}$ & $-24C_A\mathbf{Q}_{iljn}$ & 2\\[2pt]
$1|245|3|6$ & $\delta_{jl}\delta_{jm}$ & $-24C_A\mathbf{Q}_{ijkn}$ & 1\\\addlinespace[9pt]
$12|3|4|56$ & $\delta_{ij}\delta_{mn}$ & $\begin{aligned}&-3\widehat{d}_A^{wxyz}\{\mathbf{T}_{i}^{w},\mathbf{T}_{k}^{x},\mathbf{T}_{l}^{y},\mathbf{T}_{m}^{z}\}\\[-0.15em]&{}-6C_A\mathbf{Q}_{iklm}+12C_A\mathbf{Q}_{ilkm}\\[-0.15em]&{}-\frac{30C_A^2}{N_A+2}\Big(\{\mathbf{D}_{ik},\mathbf{D}_{lm}\}+\{\mathbf{D}_{il},\mathbf{D}_{km}\}+\{\mathbf{D}_{im},\mathbf{D}_{kl}\}\Big)\end{aligned}$ & 4\\\addlinespace[9pt]
$12|3|45|6$ & $\delta_{ij}\delta_{lm}$ & $18C_A\mathbf{Q}_{ilkn}$ & 2\\\addlinespace[9pt]
$123|4|5|6$ & $\delta_{ij}\delta_{ik}$ & $\begin{aligned}&-2\widehat{d}_A^{wxyz}\{\mathbf{T}_{i}^{w},\mathbf{T}_{l}^{x},\mathbf{T}_{m}^{y},\mathbf{T}_{n}^{z}\}\\[-0.15em]&{}-4C_A\mathbf{Q}_{ilmn}+2C_A\mathbf{Q}_{imln}\\[-0.15em]&{}-\frac{20C_A^2}{N_A+2}\Big(\{\mathbf{D}_{il},\mathbf{D}_{mn}\}+\{\mathbf{D}_{im},\mathbf{D}_{ln}\}+\{\mathbf{D}_{in},\mathbf{D}_{lm}\}\Big)\end{aligned}$ & 4\\\addlinespace[9pt]
$125|3|4|6$ & $\delta_{ij}\delta_{im}$ & $-24C_A\mathbf{Q}_{ilkn}$ & 1\\[2pt]
$13|2|4|56$ & $\delta_{ik}\delta_{mn}$ & $6C_A\mathbf{Q}_{iljm}$ & 4\\[2pt]
$13|2|45|6$ & $\delta_{ik}\delta_{lm}$ & $6C_A\big(\mathbf{Q}_{ijln}-\mathbf{Q}_{iljn}\big)$ & 4\\[2pt]
$13|2|46|5$ & $\delta_{ik}\delta_{ln}$ & $-12C_A^2\{\mathbf{D}_{il},\mathbf{D}_{jm}\}$ & 2\\[2pt]
$134|2|5|6$ & $\delta_{ik}\delta_{il}$ & $-12C_A^2\{\mathbf{D}_{in},\mathbf{D}_{jm}\}$ & 2\\*[2pt]
$14|2|3|56$ & $\delta_{il}\delta_{mn}$ & $12C_A\mathbf{Q}_{ikjm}$ & 4\\[2pt]
\hline
\end{longtable}

\begin{longtable}{>{\centering\arraybackslash}p{18mm}>{\raggedright\arraybackslash}p{36mm}>{\raggedright\arraybackslash}p{85mm}>{\centering\arraybackslash}p{12mm}}
\caption{$\mathbf{T}^2$ layer of the chain identity,~\eqref{eq-quartic-ff-T4-chain}: orbit representatives under $G_{\mathrm{ch}}$ for the sum~\eqref{eq-quartic-table-sum}.}\label{tab-quartic-ffT4-chain-r2}\\
$P$&$\Delta_P$&$\mathbf{T}^2$ entry $X_P$&$|G_{\mathrm{ch}}\cdot P|$\\ \hline
\endfirsthead
$P$&$\Delta_P$&$\mathbf{T}^2$ entry $X_P$&$|G_{\mathrm{ch}}\cdot P|$\\ \hline
\endhead
$123|456$ & $\delta_{ij}\delta_{ik}\delta_{lm}\delta_{ln}$ & $-\dfrac{10C_A^3}{3}\left(4+\dfrac{7}{N_A+2}\right)\mathbf{D}_{il}$ & 4\\*[2pt]
$1234|56$ & $\delta_{ij}\delta_{ik}\delta_{il}\delta_{mn}$ & $-\dfrac{5C_A^3}{6}\left(13+\dfrac{4}{N_A+2}\right)\mathbf{D}_{im}$ & 4\\*[2pt]
$12345|6$ & $\delta_{ij}\delta_{ik}\delta_{il}\delta_{im}$ & $\dfrac{4C_A^3}{3}\left(8+\dfrac{5}{N_A+2}\right)\mathbf{D}_{in}$ & 2\\*[2pt]
$1235|46$ & $\delta_{ij}\delta_{ik}\delta_{im}\delta_{ln}$ & $C_A^3\left(11+\dfrac{20}{N_A+2}\right)\mathbf{D}_{il}$ & 2\\*[2pt]
$13|2456$ & $\delta_{ik}\delta_{jl}\delta_{jm}\delta_{jn}$ & $\dfrac{16C_A^3}{3}\left(2+\dfrac{5}{N_A+2}\right)\mathbf{D}_{ij}$ & 2\\*[2pt]
$134|256$ & $\delta_{ik}\delta_{il}\delta_{jm}\delta_{jn}$ & $6C_A^3\mathbf{D}_{ij}$ & 2\\*[2pt]
\hline
\end{longtable}
\endgroup

\paragraph{$ff\mathbf T\mathbf T\otimes\mathbf T\mathbf T\mathbf T\mathbf T$, split topology.}
For~\eqref{eq-quartic-ff-T4-split} the positions are again $(1,\ldots,6)=(i,j,k,l,m,n)$ and the group is $G_{\mathrm{sp}}$ defined in~\eqref{eq-quartic-ffT4-groups}, with the eight elements $e$, $(l\ m)_-$, $(k\ n)_-$, $(k\ n)(l\ m)_+$, $(i\ j)(k\ l)(m\ n)_+$, $(i\ j)(k\ m)(l\ n)_+$, $(i\ j)(k\ l\ n\ m)_-$ and $(i\ j)(k\ m\ n\ l)_-$, whose signs follow from those of the generators by multiplicativity.

\begingroup
\footnotesize
\renewcommand{\arraystretch}{1.3}
\setlength{\tabcolsep}{3pt}
\begin{longtable}{>{\centering\arraybackslash}p{18mm}>{\raggedright\arraybackslash}p{36mm}>{\raggedright\arraybackslash}p{85mm}>{\centering\arraybackslash}p{12mm}}
\caption{$\mathbf{T}^4$ layer of the split identity,~\eqref{eq-quartic-ff-T4-split}: orbit representatives under $G_{\mathrm{sp}}$ for the sum~\eqref{eq-quartic-table-sum}.}\label{tab-quartic-ffT4-split-r4}\\
$P$&$\Delta_P$&$\mathbf{T}^4$ entry $X_P$&$|G_{\mathrm{sp}}\cdot P|$\\ \hline
\endfirsthead
$P$&$\Delta_P$&$\mathbf{T}^4$ entry $X_P$&$|G_{\mathrm{sp}}\cdot P|$\\ \hline
\endhead
$1|2|34|56$ & $\delta_{kl}\delta_{mn}$ & $\begin{aligned}&-\widehat{d}_A^{wxyz}\{\mathbf{T}_{i}^{w},\mathbf{T}_{j}^{x},\mathbf{T}_{k}^{y},\mathbf{T}_{m}^{z}\}\\[-0.15em]&{}-2C_A\mathbf{Q}_{ijkm}+4C_A\mathbf{Q}_{ikjm}\\[-0.15em]&{}-\frac{10C_A^2}{N_A+2}\Big(\{\mathbf{D}_{ij},\mathbf{D}_{km}\}+\{\mathbf{D}_{ik},\mathbf{D}_{jm}\}+\{\mathbf{D}_{im},\mathbf{D}_{jk}\}\Big)\end{aligned}$ & 2\\\addlinespace[9pt]
$1|23|4|56$ & $\delta_{jk}\delta_{mn}$ & $\begin{aligned}&\widehat{d}_A^{wxyz}\{\mathbf{T}_{i}^{w},\mathbf{T}_{j}^{x},\mathbf{T}_{l}^{y},\mathbf{T}_{m}^{z}\}\\[-0.15em]&{}-4C_A\mathbf{Q}_{ijlm}+2C_A\mathbf{Q}_{iljm}\\[-0.15em]&{}+\frac{10C_A^2}{N_A+2}\Big(\{\mathbf{D}_{ij},\mathbf{D}_{lm}\}+\{\mathbf{D}_{il},\mathbf{D}_{jm}\}+\{\mathbf{D}_{im},\mathbf{D}_{jl}\}\Big)\end{aligned}$ & 8\\\addlinespace[9pt]
$1|234|5|6$ & $\delta_{jk}\delta_{jl}$ & $6C_A\big(\mathbf{Q}_{ijmn}-\mathbf{Q}_{imjn}\big)$ & 8\\\addlinespace[9pt]
$12|3|4|56$ & $\delta_{ij}\delta_{mn}$ & $\begin{aligned}&-\widehat{d}_A^{wxyz}\{\mathbf{T}_{i}^{w},\mathbf{T}_{k}^{x},\mathbf{T}_{l}^{y},\mathbf{T}_{m}^{z}\}\\[-0.15em]&{}-2C_A\mathbf{Q}_{iklm}-2C_A\mathbf{Q}_{ilkm}\\[-0.15em]&{}-\frac{10C_A^2}{N_A+2}\Big(\{\mathbf{D}_{ik},\mathbf{D}_{lm}\}+\{\mathbf{D}_{il},\mathbf{D}_{km}\}+\{\mathbf{D}_{im},\mathbf{D}_{kl}\}\Big)\end{aligned}$ & 4\\\addlinespace[9pt]
$123|4|5|6$ & $\delta_{ij}\delta_{ik}$ & $6C_A\big(\mathbf{Q}_{ilmn}-\mathbf{Q}_{imln}\big)$ & 4\\[2pt]
$13|24|5|6$ & $\delta_{ik}\delta_{jl}$ & $12C_A^2\{\mathbf{D}_{in},\mathbf{D}_{jm}\}$ & 4\\[2pt]
$13|26|4|5$ & $\delta_{ik}\delta_{jn}$ & $12C_A\mathbf{Q}_{ijlm}$ & 4\\*\addlinespace[9pt]
$14|23|5|6$ & $\delta_{il}\delta_{jk}$ & $\begin{aligned}&2\widehat{d}_A^{wxyz}\{\mathbf{T}_{i}^{w},\mathbf{T}_{j}^{x},\mathbf{T}_{m}^{y},\mathbf{T}_{n}^{z}\}\\[-0.15em]&{}+4C_A\mathbf{Q}_{ijmn}-8C_A\mathbf{Q}_{imjn}\\[-0.15em]&{}+\frac{20C_A^2}{N_A+2}\Big(\{\mathbf{D}_{ij},\mathbf{D}_{mn}\}+\{\mathbf{D}_{im},\mathbf{D}_{jn}\}+\{\mathbf{D}_{in},\mathbf{D}_{jm}\}\Big)\end{aligned}$ & 4\\\addlinespace[9pt]
\hline
\end{longtable}

\begin{longtable}{>{\centering\arraybackslash}p{18mm}>{\raggedright\arraybackslash}p{36mm}>{\raggedright\arraybackslash}p{85mm}>{\centering\arraybackslash}p{12mm}}
\caption{$\mathbf{T}^2$ layer of the split identity,~\eqref{eq-quartic-ff-T4-split}: orbit representatives under $G_{\mathrm{sp}}$ for the sum~\eqref{eq-quartic-table-sum}.}\label{tab-quartic-ffT4-split-r2}\\
$P$&$\Delta_P$&$\mathbf{T}^2$ entry $X_P$&$|G_{\mathrm{sp}}\cdot P|$\\ \hline
\endfirsthead
$P$&$\Delta_P$&$\mathbf{T}^2$ entry $X_P$&$|G_{\mathrm{sp}}\cdot P|$\\ \hline
\endhead
$1234|56$ & $\delta_{ij}\delta_{ik}\delta_{il}\delta_{mn}$ & $C_A^3\left(13+\dfrac{10}{N_A+2}\right)\mathbf{D}_{im}$ & 4\\*[2pt]
$134|256$ & $\delta_{ik}\delta_{il}\delta_{jm}\delta_{jn}$ & $-C_A^3\left(13+\dfrac{10}{N_A+2}\right)\mathbf{D}_{ij}$ & 4\\*[2pt]
\hline
\end{longtable}
\endgroup

\paragraph{$f\mathbf T\mathbf T\mathbf T\otimes f\mathbf T\mathbf T\mathbf T$.}
For~\eqref{eq-quartic-fTTT-fTTT} the positions are $(1,\ldots,6)=(i,j,k,l,m,n)$ and the group is $G_{33}=\{e,(i\ j)(l\ n),(i\ l)(j\ n),(i\ n)(j\ l)\}\times\{e,(k\ m)\}$ defined in~\eqref{eq-quartic-f3f3-group}, with all elements unsigned.

\begingroup
\footnotesize
\renewcommand{\arraystretch}{1.3}
\setlength{\tabcolsep}{3pt}
\begin{longtable}{>{\centering\arraybackslash}p{18mm}>{\raggedright\arraybackslash}p{36mm}>{\raggedright\arraybackslash}p{85mm}>{\centering\arraybackslash}p{12mm}}
\caption{$\mathbf{T}^4$ layer in~\eqref{eq-quartic-fTTT-fTTT}: orbit representatives under $G_{33}$ for the sum~\eqref{eq-quartic-table-sum}.}\label{tab-quartic-f3-f3-r4}\\
$P$&$\Delta_P$&$\mathbf{T}^4$ entry $X_P$&$|G_{33}\cdot P|$\\ \hline
\endfirsthead
$P$&$\Delta_P$&$\mathbf{T}^4$ entry $X_P$&$|G_{33}\cdot P|$\\ \hline
\endhead
$1|2|3|456$ & $\delta_{lm}\delta_{ln}$ & $\begin{aligned}&-\frac{1}{2}\widehat{d}_A^{wxyz}\{\mathbf{T}_{i}^{w},\mathbf{T}_{j}^{x},\mathbf{T}_{k}^{y},\mathbf{T}_{l}^{z}\}\\[-0.15em]&{}+\frac{C_A}{2}\mathbf{Q}_{ijkl}-C_A\mathbf{Q}_{ikjl}\\[-0.15em]&{}-\frac{5C_A^2}{N_A+2}\Big(\{\mathbf{D}_{ij},\mathbf{D}_{kl}\}+\{\mathbf{D}_{ik},\mathbf{D}_{jl}\}+\{\mathbf{D}_{il},\mathbf{D}_{jk}\}\Big)\end{aligned}$ & 4\\\addlinespace[9pt]
$1|2|34|56$ & $\delta_{kl}\delta_{mn}$ & $\begin{aligned}&\frac{3}{2}\widehat{d}_A^{wxyz}\{\mathbf{T}_{i}^{w},\mathbf{T}_{j}^{x},\mathbf{T}_{k}^{y},\mathbf{T}_{m}^{z}\}\\[-0.15em]&{}-6C_A\mathbf{Q}_{ijkm}+3C_A\mathbf{Q}_{ikjm}\\[-0.15em]&{}+\frac{15C_A^2}{N_A+2}\Big(\{\mathbf{D}_{ij},\mathbf{D}_{km}\}+\{\mathbf{D}_{ik},\mathbf{D}_{jm}\}+\{\mathbf{D}_{im},\mathbf{D}_{jk}\}\Big)\end{aligned}$ & 4\\\addlinespace[9pt]
$1|2|345|6$ & $\delta_{kl}\delta_{km}$ & $18C_A\big(\mathbf{Q}_{ijkn}-\mathbf{Q}_{ikjn}\big)$ & 4\\\addlinespace[9pt]
$1|23|4|56$ & $\delta_{jk}\delta_{mn}$ & $\begin{aligned}&-\frac{9}{4}\widehat{d}_A^{wxyz}\{\mathbf{T}_{i}^{w},\mathbf{T}_{j}^{x},\mathbf{T}_{l}^{y},\mathbf{T}_{m}^{z}\}\\[-0.15em]&{}-\frac{9C_A}{2}\mathbf{Q}_{ijlm}+9C_A\mathbf{Q}_{iljm}\\[-0.15em]&{}-\frac{45C_A^2}{2(N_A+2)}\Big(\{\mathbf{D}_{ij},\mathbf{D}_{lm}\}+\{\mathbf{D}_{il},\mathbf{D}_{jm}\}+\{\mathbf{D}_{im},\mathbf{D}_{jl}\}\Big)\end{aligned}$ & 4\\\addlinespace[9pt]
$1|23|45|6$ & $\delta_{jk}\delta_{lm}$ & $-\frac{27C_A}{2}\big(\mathbf{Q}_{ijln}-\mathbf{Q}_{iljn}\big)$ & 4\\\addlinespace[9pt]
$1|236|4|5$ & $\delta_{jk}\delta_{jn}$ & $\begin{aligned}&\frac{3}{2}\widehat{d}_A^{wxyz}\{\mathbf{T}_{i}^{w},\mathbf{T}_{j}^{x},\mathbf{T}_{l}^{y},\mathbf{T}_{m}^{z}\}\\[-0.15em]&{}+3C_A\mathbf{Q}_{ijlm}-\frac{3C_A}{2}\mathbf{Q}_{iljm}\\[-0.15em]&{}+\frac{15C_A^2}{N_A+2}\Big(\{\mathbf{D}_{ij},\mathbf{D}_{lm}\}+\{\mathbf{D}_{il},\mathbf{D}_{jm}\}+\{\mathbf{D}_{im},\mathbf{D}_{jl}\}\Big)\end{aligned}$ & 4\\\addlinespace[9pt]
$1|24|3|56$ & $\delta_{jl}\delta_{mn}$ & $-9C_A\mathbf{Q}_{ijkm}$ & 8\\[2pt]
$1|246|3|5$ & $\delta_{jl}\delta_{jn}$ & $9C_A^2\{\mathbf{D}_{ij},\mathbf{D}_{km}\}$ & 4\\[2pt]
$1|26|3|45$ & $\delta_{jn}\delta_{lm}$ & $-\frac{9C_A}{2}\mathbf{Q}_{ijkl}$ & 8\\[2pt]
$12|3|46|5$ & $\delta_{ij}\delta_{ln}$ & $-9C_A^2\{\mathbf{D}_{il},\mathbf{D}_{km}\}$ & 1\\*[2pt]
$16|24|3|5$ & $\delta_{in}\delta_{jl}$ & $-18C_A^2\{\mathbf{D}_{ij},\mathbf{D}_{km}\}$ & 1\\[2pt]
\hline
\end{longtable}

\begin{longtable}{>{\centering\arraybackslash}p{18mm}>{\raggedright\arraybackslash}p{36mm}>{\raggedright\arraybackslash}p{85mm}>{\centering\arraybackslash}p{12mm}}
\caption{$\mathbf{T}^2$ layer in~\eqref{eq-quartic-fTTT-fTTT}: orbit representatives under $G_{33}$ for the sum~\eqref{eq-quartic-table-sum}.}\label{tab-quartic-f3-f3-r2}\\
$P$&$\Delta_P$&$\mathbf{T}^2$ entry $X_P$&$|G_{33}\cdot P|$\\ \hline
\endfirsthead
$P$&$\Delta_P$&$\mathbf{T}^2$ entry $X_P$&$|G_{33}\cdot P|$\\ \hline
\endhead
$1|23456$ & $\delta_{jk}\delta_{jl}\delta_{jm}\delta_{jn}$ & $C_A^3\left(-8-\dfrac{5}{N_A+2}\right)\mathbf{D}_{ij}$ & 4\\[2pt]
$12|3456$ & $\delta_{ij}\delta_{kl}\delta_{km}\delta_{kn}$ & $C_A^3\left(8+\dfrac{20}{N_A+2}\right)\mathbf{D}_{ik}$ & 2\\[2pt]
$123|456$ & $\delta_{ij}\delta_{ik}\delta_{lm}\delta_{ln}$ & $C_A^3\left(-\dfrac{23}{2}-\dfrac{35}{N_A+2}\right)\mathbf{D}_{il}$ & 2\\[2pt]
$1234|56$ & $\delta_{ij}\delta_{ik}\delta_{il}\delta_{mn}$ & $C_A^3\left(10+\dfrac{35}{2(N_A+2)}\right)\mathbf{D}_{im}$ & 8\\[2pt]
$12346|5$ & $\delta_{ij}\delta_{ik}\delta_{il}\delta_{in}$ & $C_A^3\left(-8-\dfrac{20}{N_A+2}\right)\mathbf{D}_{im}$ & 2\\[2pt]
$124|356$ & $\delta_{ij}\delta_{il}\delta_{km}\delta_{kn}$ & $-\frac{9C_A^3}{2}\mathbf{D}_{ik}$ & 4\\[2pt]
$1345|26$ & $\delta_{ik}\delta_{il}\delta_{im}\delta_{jn}$ & $C_A^3\left(-\dfrac{3}{2}-\dfrac{15}{N_A+2}\right)\mathbf{D}_{ij}$ & 2\\[2pt]
$1356|24$ & $\delta_{ik}\delta_{im}\delta_{in}\delta_{jl}$ & $\frac{27C_A^3}{2}\mathbf{D}_{ij}$ & 2\\*[2pt]
$136|245$ & $\delta_{ik}\delta_{in}\delta_{jl}\delta_{jm}$ & $C_A^3\left(-\dfrac{39}{2}-\dfrac{15}{N_A+2}\right)\mathbf{D}_{ij}$ & 2\\[2pt]
\hline
\end{longtable}
\endgroup

\paragraph{$f\mathbf T\mathbf T\mathbf T\otimes\mathbf T\mathbf T\mathbf T\mathbf T$.}
For~\eqref{eq-quartic-fTTT-T4} the positions are $(1,\ldots,7)=(i,j,k,l,m,n,p)$ and the signed group is $G_{34}$ defined in~\eqref{eq-quartic-f3T4-group}, the product of $\{e,(l\ p)_-\}$ with the dihedral group of order eight on $\{j,k,m,n\}$, whose elements are $e$, $(j\ m)$, $(k\ n)$, $(j\ m)(k\ n)$, $(j\ k)(m\ n)$, $(j\ n)(k\ m)$, $(j\ k\ m\ n)$ and $(j\ n\ m\ k)$. The sign of an element is $-1$ exactly when it contains $(l\ p)$. Nothing is subtracted before the $\mathbf{T}^6$ layer, derived in appendix~\ref{BS4-layers}.
The signed sum over $G_{34}$ in~\eqref{eq-quartic-fTTT-T4} acts on the complete supported operators. It gives the $\mathbf{T}^6$ layer by applying~\eqref{eq-quartic-table-sum} to the three rows of table~\ref{tab-quartic-f3T4-r6}. Each entry is multiplied by its orbit weight $|G_{34}\cdot P|/|G_{34}|$: $-36=-72\cdot 8/16$ for the support $\delta_{np}$, $-18=-72\cdot 4/16$ for $\delta_{ij}$, and $12=96\cdot 2/16$ for $\delta_{il}$.

\begingroup
\footnotesize
\renewcommand{\arraystretch}{1.3}
\setlength{\tabcolsep}{3pt}
\begin{longtable}{>{\centering\arraybackslash}p{18mm}>{\raggedright\arraybackslash}p{36mm}>{\raggedright\arraybackslash}p{85mm}>{\centering\arraybackslash}p{12mm}}
\caption{$\mathbf{T}^6$ layer in~\eqref{eq-quartic-fTTT-T4}: signed orbit representatives under $G_{34}$ for the sum~\eqref{eq-quartic-table-sum}. The table represents the $\mathbf{T}^6$ sum in~\eqref{eq-quartic-fTTT-T4} in orbit form. The sum enters the identity only once.}\label{tab-quartic-f3T4-r6}\\
$P$&$\Delta_P$&$\mathbf{T}^6$ entry $X_P$&$|G_{34}\cdot P|$\\ \hline
\endfirsthead
$P$&$\Delta_P$&$\mathbf{T}^6$ entry $X_P$&$|G_{34}\cdot P|$\\ \hline
\endhead
$1|2|3|4|5|67$ & $\delta_{np}$ & $-72\{\mathbf{Q}_{ilkn},\mathbf{D}_{jm}\}$ & 8\\*[2pt]
$12|3|4|5|6|7$ & $\delta_{ij}$ & $-72\{\mathbf{Q}_{imlp},\mathbf{D}_{kn}\}$ & 4\\*[2pt]
$14|2|3|5|6|7$ & $\delta_{il}$ & $96C_A\{\mathbf{D}_{ip},\mathbf{D}_{jm},\mathbf{D}_{kn}\}$ & 2\\*[2pt]
\hline
\end{longtable}

\begin{longtable}{>{\centering\arraybackslash}p{18mm}>{\raggedright\arraybackslash}p{36mm}>{\raggedright\arraybackslash}p{85mm}>{\centering\arraybackslash}p{12mm}}
\caption{$\mathbf{T}^4$ layer in~\eqref{eq-quartic-fTTT-T4}: signed orbit representatives under $G_{34}$ for the sum~\eqref{eq-quartic-table-sum}.}\label{tab-quartic-f3T4-r4}\\
$P$&$\Delta_P$&$\mathbf{T}^4$ entry $X_P$&$|G_{34}\cdot P|$\\ \hline
\endfirsthead
$P$&$\Delta_P$&$\mathbf{T}^4$ entry $X_P$&$|G_{34}\cdot P|$\\ \hline
\endhead
$1|2|34|567$ & $\delta_{kl}\delta_{mn}\delta_{mp}$ & $\begin{aligned}&-2\widehat{d}_A^{wxyz}\{\mathbf{T}_{i}^{w},\mathbf{T}_{j}^{x},\mathbf{T}_{k}^{y},\mathbf{T}_{m}^{z}\}\\[-0.15em]&{}-4C_A\mathbf{Q}_{ijkm}-7C_A\mathbf{Q}_{ikjm}\\[-0.15em]&{}-\frac{20C_A^2}{N_A+2}\Big(\{\mathbf{D}_{ij},\mathbf{D}_{km}\}+\{\mathbf{D}_{ik},\mathbf{D}_{jm}\}+\{\mathbf{D}_{im},\mathbf{D}_{jk}\}\Big)\end{aligned}$ & 16\\\addlinespace[9pt]
$1|2|3456|7$ & $\delta_{kl}\delta_{km}\delta_{kn}$ & $54C_A\big(\mathbf{Q}_{ijkp}-\mathbf{Q}_{ikjp}\big)$ & 8\\[2pt]
$1|2|346|57$ & $\delta_{kl}\delta_{kn}\delta_{mp}$ & $36C_A\mathbf{Q}_{ikjm}$ & 8\\[2pt]
$1|23|4|567$ & $\delta_{jk}\delta_{mn}\delta_{mp}$ & $-54C_A\mathbf{Q}_{iljm}$ & 8\\[2pt]
$1|235|4|67$ & $\delta_{jk}\delta_{jm}\delta_{np}$ & $36C_A\mathbf{Q}_{iljn}$ & 8\\\addlinespace[9pt]
$12|3|4|567$ & $\delta_{ij}\delta_{mn}\delta_{mp}$ & $\begin{aligned}&6\widehat{d}_A^{wxyz}\{\mathbf{T}_{i}^{w},\mathbf{T}_{k}^{x},\mathbf{T}_{l}^{y},\mathbf{T}_{m}^{z}\}\\[-0.15em]&{}+12C_A\mathbf{Q}_{iklm}-15C_A\mathbf{Q}_{ilkm}\\[-0.15em]&{}+\frac{60C_A^2}{N_A+2}\Big(\{\mathbf{D}_{ik},\mathbf{D}_{lm}\}+\{\mathbf{D}_{il},\mathbf{D}_{km}\}+\{\mathbf{D}_{im},\mathbf{D}_{kl}\}\Big)\end{aligned}$ & 16\\\addlinespace[9pt]
$12|3|45|67$ & $\delta_{ij}\delta_{lm}\delta_{np}$ & $-27C_A\mathbf{Q}_{ilkn}$ & 16\\[2pt]
$12|34|5|67$ & $\delta_{ij}\delta_{kl}\delta_{np}$ & $-18C_A\mathbf{Q}_{imkn}$ & 8\\\addlinespace[9pt]
$12|34|56|7$ & $\delta_{ij}\delta_{kl}\delta_{mn}$ & $\begin{aligned}&\frac{15}{2}\widehat{d}_A^{wxyz}\{\mathbf{T}_{i}^{w},\mathbf{T}_{k}^{x},\mathbf{T}_{m}^{y},\mathbf{T}_{p}^{z}\}\\[-0.15em]&{}+15C_A\mathbf{Q}_{ikmp}-30C_A\mathbf{Q}_{imkp}\\[-0.15em]&{}+\frac{75C_A^2}{N_A+2}\Big(\{\mathbf{D}_{ik},\mathbf{D}_{mp}\}+\{\mathbf{D}_{im},\mathbf{D}_{kp}\}+\{\mathbf{D}_{ip},\mathbf{D}_{km}\}\Big)\end{aligned}$ & 16\\\addlinespace[9pt]
$12|346|5|7$ & $\delta_{ij}\delta_{kl}\delta_{kn}$ & $36C_A\mathbf{Q}_{imkp}$ & 8\\[2pt]
$12|356|4|7$ & $\delta_{ij}\delta_{km}\delta_{kn}$ & $36C_A\mathbf{Q}_{iklp}$ & 4\\\addlinespace[9pt]
$123|4|5|67$ & $\delta_{ij}\delta_{ik}\delta_{np}$ & $\begin{aligned}&6\widehat{d}_A^{wxyz}\{\mathbf{T}_{i}^{w},\mathbf{T}_{l}^{x},\mathbf{T}_{m}^{y},\mathbf{T}_{n}^{z}\}\\[-0.15em]&{}+12C_A\mathbf{Q}_{ilmn}-15C_A\mathbf{Q}_{imln}\\[-0.15em]&{}+\frac{60C_A^2}{N_A+2}\Big(\{\mathbf{D}_{il},\mathbf{D}_{mn}\}+\{\mathbf{D}_{im},\mathbf{D}_{ln}\}+\{\mathbf{D}_{in},\mathbf{D}_{lm}\}\Big)\end{aligned}$ & 16\\\addlinespace[9pt]
$123|4|56|7$ & $\delta_{ij}\delta_{ik}\delta_{mn}$ & $-54C_A\mathbf{Q}_{imlp}$ & 4\\\addlinespace[9pt]
$1234|5|6|7$ & $\delta_{ij}\delta_{ik}\delta_{il}$ & $\begin{aligned}&7\widehat{d}_A^{wxyz}\{\mathbf{T}_{i}^{w},\mathbf{T}_{m}^{x},\mathbf{T}_{n}^{y},\mathbf{T}_{p}^{z}\}\\[-0.15em]&{}+14C_A\mathbf{Q}_{imnp}+14C_A\mathbf{Q}_{inmp}\\[-0.15em]&{}+\frac{70C_A^2}{N_A+2}\Big(\{\mathbf{D}_{im},\mathbf{D}_{np}\}+\{\mathbf{D}_{in},\mathbf{D}_{mp}\}+\{\mathbf{D}_{ip},\mathbf{D}_{mn}\}\Big)\end{aligned}$ & 8\\\addlinespace[9pt]
$1235|4|6|7$ & $\delta_{ij}\delta_{ik}\delta_{im}$ & $54C_A\mathbf{Q}_{inlp}$ & 4\\[2pt]
$124|3|5|67$ & $\delta_{ij}\delta_{il}\delta_{np}$ & $-24C_A\mathbf{Q}_{imkn}$ & 16\\[2pt]
$124|3|56|7$ & $\delta_{ij}\delta_{il}\delta_{mn}$ & $42C_A\big(\mathbf{Q}_{ikmp}-\mathbf{Q}_{imkp}\big)$ & 16\\[2pt]
$124|3|57|6$ & $\delta_{ij}\delta_{il}\delta_{mp}$ & $126C_A^2\{\mathbf{D}_{im},\mathbf{D}_{kn}\}$ & 8\\[2pt]
$1245|3|6|7$ & $\delta_{ij}\delta_{il}\delta_{im}$ & $-108C_A^2\{\mathbf{D}_{ip},\mathbf{D}_{kn}\}$ & 4\\[2pt]
$125|3|4|67$ & $\delta_{ij}\delta_{im}\delta_{np}$ & $36C_A\mathbf{Q}_{ilkn}$ & 8\\[2pt]
$14|2|35|67$ & $\delta_{il}\delta_{km}\delta_{np}$ & $-42C_A\big(\mathbf{Q}_{ijkn}-\mathbf{Q}_{ikjn}\big)$ & 16\\[2pt]
$14|2|356|7$ & $\delta_{il}\delta_{km}\delta_{kn}$ & $-72C_A^2\{\mathbf{D}_{ip},\mathbf{D}_{jk}\}$ & 8\\[2pt]
$14|2|367|5$ & $\delta_{il}\delta_{kn}\delta_{kp}$ & $-72C_A^2\{\mathbf{D}_{ik},\mathbf{D}_{jm}\}$ & 4\\*[2pt]
$14|23|56|7$ & $\delta_{il}\delta_{jk}\delta_{mn}$ & $108C_A^2\{\mathbf{D}_{ip},\mathbf{D}_{jm}\}$ & 4\\[2pt]
\hline
\end{longtable}

\begin{longtable}{>{\centering\arraybackslash}p{18mm}>{\raggedright\arraybackslash}p{36mm}>{\raggedright\arraybackslash}p{85mm}>{\centering\arraybackslash}p{12mm}}
\caption{$\mathbf{T}^2$ layer in~\eqref{eq-quartic-fTTT-T4}: signed orbit representatives under $G_{34}$ for the sum~\eqref{eq-quartic-table-sum}.}\label{tab-quartic-f3T4-r2}\\
$P$&$\Delta_P$&$\mathbf{T}^2$ entry $X_P$&$|G_{34}\cdot P|$\\ \hline
\endfirsthead
$P$&$\Delta_P$&$\mathbf{T}^2$ entry $X_P$&$|G_{34}\cdot P|$\\ \hline
\endhead
$1234|567$ & $\delta_{ij}\delta_{ik}\delta_{il}\delta_{mn}\delta_{mp}$ & $C_A^3\left(234+\dfrac{160}{N_A+2}\right)\mathbf{D}_{im}$ & 8\\*[2pt]
$12345|67$ & $\delta_{ij}\delta_{ik}\delta_{il}\delta_{im}\delta_{np}$ & $C_A^3\left(-176-\dfrac{110}{N_A+2}\right)\mathbf{D}_{in}$ & 8\\*[2pt]
$123456|7$ & $\delta_{ij}\delta_{ik}\delta_{il}\delta_{im}\delta_{in}$ & $C_A^3\left(160+\dfrac{80}{N_A+2}\right)\mathbf{D}_{ip}$ & 2\\*[2pt]
$124|3567$ & $\delta_{ij}\delta_{il}\delta_{km}\delta_{kn}\delta_{kp}$ & $C_A^3\left(-139-\dfrac{70}{N_A+2}\right)\mathbf{D}_{ik}$ & 8\\*[2pt]
$1245|367$ & $\delta_{ij}\delta_{il}\delta_{im}\delta_{kn}\delta_{kp}$ & $54C_A^3\mathbf{D}_{ik}$ & 4\\*[2pt]
$14|23567$ & $\delta_{il}\delta_{jk}\delta_{jm}\delta_{jn}\delta_{jp}$ & $96C_A^3\mathbf{D}_{ij}$ & 2\\*[2pt]
\hline
\end{longtable}
\endgroup

\paragraph{$\mathbf T\mathbf T\mathbf T\mathbf T\otimes\mathbf T\mathbf T\mathbf T\mathbf T$.}
For~\eqref{eq-quartic-T4-T4} the positions are $(1,\ldots,8)=(i_1,j_1,i_2,j_2,i_3,j_3,i_4,j_4)$, so the pair $(i_r,j_r)$ occupies the positions $2r-1$ and $2r$, and the group is $G_{44}$ defined in~\eqref{eq-quartic-T4T4-group}, of order $384$, with all elements unsigned: it permutes the four pairs in every way and exchanges the two endpoints of any pair. The $\mathbf{T}^6$ layer is derived in appendix~\ref{BS4-layers}.
The sum over $G_{44}$ in~\eqref{eq-quartic-T4-T4} is the $\mathbf{T}^6$ layer, the table sum~\eqref{eq-quartic-table-sum} of the three rows of table~\ref{tab-quartic-T4T4-r6} written out, each entry multiplied by its orbit weight $|G_{44}\cdot P|/|G_{44}|$: $-24=-384\cdot 24/384$ for the support $\delta_{j_3i_4}\delta_{j_3j_4}$, $18=576\cdot 12/384$ for $\delta_{i_3i_4}\delta_{j_3j_4}$, and $-84=-336\cdot 96/384$ for $\delta_{j_2i_3}\delta_{j_3i_4}$. The two $\{\mathbf{D},\mathbf{D},\mathbf{D}\}$ terms combine into $-24\delta_{j_3i_4}\delta_{j_3j_4}+18\delta_{i_3i_4}\delta_{j_3j_4}=6\delta_{j_3j_4}(3\delta_{i_3i_4}-4\delta_{j_3i_4})$, the form displayed in~\eqref{eq-quartic-T4-T4}.
In table~\ref{tab-quartic-T4T4-r4}, for instance, the first row has $(i',j',k',l')=(i_1,j_1,i_2,j_2)$ and therefore $X_P=768C_A^2\{\mathbf{D}_{i_1j_1},\mathbf{D}_{i_2j_2}\}$ on the support $\delta_{j_2i_3}\delta_{j_2j_3}\delta_{j_2i_4}\delta_{j_2j_4}$; the second row of table~\ref{tab-quartic-T4T4-r2} has $(i',j')=(i_1,j_2)$ and $X_P=-384C_A^3\mathbf{D}_{i_1j_2}$.

\begingroup
\footnotesize
\renewcommand{\arraystretch}{1.3}
\setlength{\tabcolsep}{3pt}
\begin{longtable}{>{\centering\arraybackslash}p{18mm}>{\raggedright\arraybackslash}p{43mm}>{\raggedright\arraybackslash}p{78mm}>{\centering\arraybackslash}p{12mm}}
\caption{$\mathbf{T}^6$ layer in~\eqref{eq-quartic-T4-T4}: orbit representatives under $G_{44}$ for the sum~\eqref{eq-quartic-table-sum}. The table represents the $\mathbf{T}^6$ sum in~\eqref{eq-quartic-T4-T4} in orbit form. The sum enters the identity only once.}\label{tab-quartic-T4T4-r6}\\
$P$&$\Delta_P$&$\mathbf{T}^6$ entry $X_P$&$|G_{44}\cdot P|$\\ \hline
\endfirsthead
$P$&$\Delta_P$&$\mathbf{T}^6$ entry $X_P$&$|G_{44}\cdot P|$\\ \hline
\endhead
$1|2|3|4|5|678$ & $\delta_{j_3i_4}\delta_{j_3j_4}$ & $-384C_A\{\mathbf{D}_{i_1j_1},\mathbf{D}_{i_2j_2},\mathbf{D}_{i_3j_3}\}$ & 24\\*[2pt]
$1|2|3|4|57|68$ & $\delta_{i_3i_4}\delta_{j_3j_4}$ & $576C_A\{\mathbf{D}_{i_1j_1},\mathbf{D}_{i_2j_2},\mathbf{D}_{i_3j_3}\}$ & 12\\*[2pt]
$1|2|3|45|67|8$ & $\delta_{j_2i_3}\delta_{j_3i_4}$ & $-336\{\mathbf{Q}_{i_2j_2j_3j_4},\mathbf{D}_{i_1j_1}\}$ & 96\\*[2pt]
\hline
\end{longtable}

\begin{longtable}{>{\centering\arraybackslash}p{16mm}>{\raggedright\arraybackslash}p{36mm}>{\raggedright\arraybackslash}p{87mm}>{\centering\arraybackslash}p{12mm}}
\caption{$\mathbf{T}^4$ layer in~\eqref{eq-quartic-T4-T4}: orbit representatives under $G_{44}$ for the sum~\eqref{eq-quartic-table-sum}; the placeholders $(i',j',k',l')$ are assigned in the second column.}\label{tab-quartic-T4T4-r4}\\
$P$&$\Delta_P$&$\mathbf{T}^4$ entry $X_P$&$|G_{44}\cdot P|$\\ \hline
\endfirsthead
$P$&$\Delta_P$&$\mathbf{T}^4$ entry $X_P$&$|G_{44}\cdot P|$\\ \hline
\endhead
$1|2|3|45678$ & $\delta_{j_2i_3}\delta_{j_2j_3}$ $\delta_{j_2i_4}\delta_{j_2j_4}$\newline$(i',j',k',l')\!=\!(i_1,j_1,i_2,j_2)$ & $768C_A^2\{\mathbf{D}_{i'j'},\mathbf{D}_{k'l'}\}$ & 24\\[2pt]
$1|2|345|678$ & $\delta_{i_2j_2}\delta_{i_2i_3}$ $\delta_{j_3i_4}\delta_{j_3j_4}$\newline$(i',j',k',l')\!=\!(i_1,j_1,i_2,j_3)$ & $288C_A^2\{\mathbf{D}_{i'j'},\mathbf{D}_{k'l'}\}$ & 24\\[2pt]
$1|2|3457|68$ & $\delta_{i_2j_2}\delta_{i_2i_3}$ $\delta_{i_2i_4}\delta_{j_3j_4}$\newline$(i',j',k',l')\!=\!(i_1,j_1,i_2,j_3)$ & $-960C_A^2\{\mathbf{D}_{i'j'},\mathbf{D}_{k'l'}\}$ & 48\\[2pt]
$1|2|357|468$ & $\delta_{i_2i_3}\delta_{i_2i_4}$ $\delta_{j_2j_3}\delta_{j_2j_4}$\newline$(i',j',k',l')\!=\!(i_1,j_1,i_2,j_2)$ & $1488C_A^2\{\mathbf{D}_{i'j'},\mathbf{D}_{k'l'}\}$ & 16\\[2pt]
$1|23|45|678$ & $\delta_{j_1i_2}\delta_{j_2i_3}$ $\delta_{j_3i_4}\delta_{j_3j_4}$\newline$(i',j',k',l')\!=\!(i_1,j_1,j_2,j_3)$ & $168C_A\mathbf{Q}_{i'j'k'l'}$ & 192\\[2pt]
$1|23|4567|8$ & $\delta_{j_1i_2}\delta_{j_2i_3}$ $\delta_{j_2j_3}\delta_{j_2i_4}$\newline$(i',j',k',l')\!=\!(i_1,j_1,j_2,j_4)$ & $300C_A\mathbf{Q}_{i'j'k'l'}$ & 192\\[2pt]
$1|23|457|68$ & $\delta_{j_1i_2}\delta_{j_2i_3}$ $\delta_{j_2i_4}\delta_{j_3j_4}$\newline$(i',j',k',l')\!=\!(i_1,j_1,j_2,j_3)$ & $-252C_A\mathbf{Q}_{i'j'k'l'}$ & 192\\[2pt]
$1|234|5|678$ & $\delta_{j_1i_2}\delta_{j_1j_2}$ $\delta_{j_3i_4}\delta_{j_3j_4}$\newline$(i',j',k',l')\!=\!(i_1,j_1,i_3,j_3)$ & $288C_A^2\{\mathbf{D}_{i'j'},\mathbf{D}_{k'l'}\}$ & 48\\[2pt]
$1|234|57|68$ & $\delta_{j_1i_2}\delta_{j_1j_2}$ $\delta_{i_3i_4}\delta_{j_3j_4}$\newline$(i',j',k',l')\!=\!(i_1,j_1,i_3,j_3)$ & $-432C_A^2\{\mathbf{D}_{i'j'},\mathbf{D}_{k'l'}\}$ & 48\\\addlinespace[9pt]
$1|23457|6|8$ & $\delta_{j_1i_2}\delta_{j_1j_2}$ $\delta_{j_1i_3}\delta_{j_1i_4}$\newline$(i',j',k',l')\!=\!(i_1,j_1,j_3,j_4)$ & $\begin{aligned}&-36\widehat{d}_A^{wxyz}\{\mathbf{T}_{i'}^{w},\mathbf{T}_{j'}^{x},\mathbf{T}_{k'}^{y},\mathbf{T}_{l'}^{z}\}\\[-0.15em]&{}-\frac{360C_A^2}{N_A+2}\Big(\{\mathbf{D}_{i'j'},\mathbf{D}_{k'l'}\}+\{\mathbf{D}_{i'k'},\mathbf{D}_{j'l'}\}+\{\mathbf{D}_{i'l'},\mathbf{D}_{j'k'}\}\Big)\end{aligned}$ & 32\\\addlinespace[9pt]
$1|235|467|8$ & $\delta_{j_1i_2}\delta_{j_1i_3}$ $\delta_{j_2j_3}\delta_{j_2i_4}$\newline$(i',j',k',l')\!=\!(i_1,j_1,j_2,j_4)$ & $\begin{aligned}&\frac{76}{3}\widehat{d}_A^{wxyz}\{\mathbf{T}_{i'}^{w},\mathbf{T}_{j'}^{x},\mathbf{T}_{k'}^{y},\mathbf{T}_{l'}^{z}\}\\[-0.15em]&{}-\frac{616C_A}{3}\mathbf{Q}_{i'j'k'l'}+\frac{152C_A}{3}\mathbf{Q}_{i'k'j'l'}\\[-0.15em]&{}+\frac{760C_A^2}{3(N_A+2)}\!\big(\{\mathbf{D}_{i'j'},\mathbf{D}_{k'l'}\}+\{\mathbf{D}_{i'k'},\mathbf{D}_{j'l'}\}+\{\mathbf{D}_{i'l'},\mathbf{D}_{j'k'}\}\big)\end{aligned}$ & 96\\\addlinespace[9pt]
$1|235|47|68$ & $\delta_{j_1i_2}\delta_{j_1i_3}$ $\delta_{j_2i_4}\delta_{j_3j_4}$\newline$(i',j',k',l')\!=\!(i_1,j_1,j_2,j_3)$ & $\begin{aligned}&-34\widehat{d}_A^{wxyz}\{\mathbf{T}_{i'}^{w},\mathbf{T}_{j'}^{x},\mathbf{T}_{k'}^{y},\mathbf{T}_{l'}^{z}\}\\[-0.15em]&{}+34C_A\mathbf{Q}_{i'j'k'l'}-68C_A\mathbf{Q}_{i'k'j'l'}\\[-0.15em]&{}-\frac{340C_A^2}{N_A+2}\Big(\{\mathbf{D}_{i'j'},\mathbf{D}_{k'l'}\}+\{\mathbf{D}_{i'k'},\mathbf{D}_{j'l'}\}+\{\mathbf{D}_{i'l'},\mathbf{D}_{j'k'}\}\Big)\end{aligned}$ & 192\\\addlinespace[9pt]
$1|2357|4|68$ & $\delta_{j_1i_2}\delta_{j_1i_3}$ $\delta_{j_1i_4}\delta_{j_3j_4}$\newline$(i',j',k',l')\!=\!(i_1,j_1,j_2,j_3)$ & $\begin{aligned}&30\widehat{d}_A^{wxyz}\{\mathbf{T}_{i'}^{w},\mathbf{T}_{j'}^{x},\mathbf{T}_{k'}^{y},\mathbf{T}_{l'}^{z}\}\\[-0.15em]&{}-120C_A\mathbf{Q}_{i'j'k'l'}+60C_A\mathbf{Q}_{i'k'j'l'}\\[-0.15em]&{}+\frac{300C_A^2}{N_A+2}\Big(\{\mathbf{D}_{i'j'},\mathbf{D}_{k'l'}\}+\{\mathbf{D}_{i'k'},\mathbf{D}_{j'l'}\}+\{\mathbf{D}_{i'l'},\mathbf{D}_{j'k'}\}\Big)\end{aligned}$ & 96\\\addlinespace[9pt]
$13|24|57|68$ & $\delta_{i_1i_2}\delta_{j_1j_2}$ $\delta_{i_3i_4}\delta_{j_3j_4}$\newline$(i',j',k',l')\!=\!(i_1,j_1,i_3,j_3)$ & $648C_A^2\{\mathbf{D}_{i'j'},\mathbf{D}_{k'l'}\}$ & 12\\*\addlinespace[9pt]
$13|25|47|68$ & $\delta_{i_1i_2}\delta_{j_1i_3}$ $\delta_{j_2i_4}\delta_{j_3j_4}$\newline$(i',j',k',l')\!=\!(i_1,j_1,j_2,j_3)$ & $\begin{aligned}&51\widehat{d}_A^{wxyz}\{\mathbf{T}_{i'}^{w},\mathbf{T}_{j'}^{x},\mathbf{T}_{k'}^{y},\mathbf{T}_{l'}^{z}\}\\[-0.15em]&{}+102C_A\mathbf{Q}_{i'j'k'l'}+102C_A\mathbf{Q}_{i'k'j'l'}\\[-0.15em]&{}+\frac{510C_A^2}{N_A+2}\Big(\{\mathbf{D}_{i'j'},\mathbf{D}_{k'l'}\}+\{\mathbf{D}_{i'k'},\mathbf{D}_{j'l'}\}+\{\mathbf{D}_{i'l'},\mathbf{D}_{j'k'}\}\Big)\end{aligned}$ & 48\\\addlinespace[9pt]
\hline
\end{longtable}

\begin{longtable}{>{\centering\arraybackslash}p{16mm}>{\raggedright\arraybackslash}p{36mm}>{\raggedright\arraybackslash}p{87mm}>{\centering\arraybackslash}p{12mm}}
\caption{$\mathbf{T}^2$ layer in~\eqref{eq-quartic-T4-T4}: orbit representatives under $G_{44}$ for the sum~\eqref{eq-quartic-table-sum}; the placeholders $(i',j')$ are assigned in the second column.}\label{tab-quartic-T4T4-r2}\\
$P$&$\Delta_P$&$\mathbf{T}^2$ entry $X_P$&$|G_{44}\cdot P|$\\ \hline
\endfirsthead
$P$&$\Delta_P$&$\mathbf{T}^2$ entry $X_P$&$|G_{44}\cdot P|$\\ \hline
\endhead
$1|2345678$ & $\delta_{j_1i_2}\delta_{j_1j_2}$ $\delta_{j_1i_3}$\newline$\delta_{j_1j_3}\delta_{j_1i_4}$ $\delta_{j_1j_4}$\newline$(i',j')\!=\!(i_1,j_1)$ & $-32C_A^3\left(52+\dfrac{25}{N_A+2}\right)\mathbf{D}_{i'j'}$ & 8\\*[2pt]
$123|45678$ & $\delta_{i_1j_1}\delta_{i_1i_2}$ $\delta_{j_2i_3}$\newline$\delta_{j_2j_3}\delta_{j_2i_4}$ $\delta_{j_2j_4}$\newline$(i',j')\!=\!(i_1,j_2)$ & $-384C_A^3\mathbf{D}_{i'j'}$ & 24\\*[2pt]
$123457|68$ & $\delta_{i_1j_1}\delta_{i_1i_2}$ $\delta_{i_1j_2}$\newline$\delta_{i_1i_3}\delta_{i_1i_4}$ $\delta_{j_3j_4}$\newline$(i',j')\!=\!(i_1,j_3)$ & $\dfrac{112C_A^3}{3}\left(52+\dfrac{25}{N_A+2}\right)\mathbf{D}_{i'j'}$ & 24\\*[2pt]
$1235|4678$ & $\delta_{i_1j_1}\delta_{i_1i_2}$ $\delta_{i_1i_3}$\newline$\delta_{j_2j_3}\delta_{j_2i_4}$ $\delta_{j_2j_4}$\newline$(i',j')\!=\!(i_1,j_2)$ & $\dfrac{4C_A^3}{3}\left(793+\dfrac{250}{N_A+2}\right)\mathbf{D}_{i'j'}$ & 24\\*[2pt]
$12357|468$ & $\delta_{i_1j_1}\delta_{i_1i_2}$ $\delta_{i_1i_3}$\newline$\delta_{i_1i_4}\delta_{j_2j_3}$ $\delta_{j_2j_4}$\newline$(i',j')\!=\!(i_1,j_2)$ & $-8C_A^3\left(328+\dfrac{175}{N_A+2}\right)\mathbf{D}_{i'j'}$ & 32\\*[2pt]
$1357|2468$ & $\delta_{i_1i_2}\delta_{i_1i_3}$ $\delta_{i_1i_4}$\newline$\delta_{j_1j_2}\delta_{j_1j_3}$ $\delta_{j_1j_4}$\newline$(i',j')\!=\!(i_1,j_1)$ & $4C_A^3\left(1027+\dfrac{625}{N_A+2}\right)\mathbf{D}_{i'j'}$ & 8\\*[2pt]
\hline
\end{longtable}
\endgroup

\paragraph{$f\mathbf T\mathbf T\mathbf T\otimes f\mathbf T\mathbf T\mathbf T$, disconnected pairing.}
For~\eqref{eq-quartic-f3-f3-disconnected} the positions are $(1,\ldots,6)=(i,j,k,l,m,n)$ and the group is $G_{\mathrm{d}}$ defined in~\eqref{eq-quartic-f3f3disc-group}, with the eight elements $e$, $(i\ j)_-$, $(m\ n)_-$, $(i\ j)(m\ n)_+$, $(i\ m)(j\ n)(k\ l)_+$, $(i\ n)(j\ m)(k\ l)_+$, $(i\ m\ j\ n)(k\ l)_-$ and $(i\ n\ j\ m)(k\ l)_-$; the four elements containing a single transposition or a four-cycle of $i,j,m,n$ carry the sign $-1$ and the other four the sign $+1$.
The left-hand side is odd under $i\leftrightarrow j$, which interchanges the slots $a,b$ of $f^{abc_2}$, odd under $m\leftrightarrow n$, which interchanges the slots $c,d$ of $f^{cdc_1}$, and symmetric under $(i\ m)(j\ n)(k\ l)$, which interchanges the two braces and the two structure constants. After the core is subtracted, only partitions with two or four blocks can contribute.

\begingroup
\footnotesize
\renewcommand{\arraystretch}{1.3}
\setlength{\tabcolsep}{3pt}
\begin{longtable}{>{\centering\arraybackslash}p{18mm}>{\raggedright\arraybackslash}p{36mm}>{\raggedright\arraybackslash}p{85mm}>{\centering\arraybackslash}p{12mm}}
\caption{$\mathbf{T}^4$ layer of the disconnected $f\mathbf T\mathbf T\mathbf T\otimes f\mathbf T\mathbf T\mathbf T$ identity,~\eqref{eq-quartic-f3-f3-disconnected}: orbit representatives under $G_{\mathrm{d}}$ for the sum~\eqref{eq-quartic-table-sum}.}\label{tab-quartic-f3f3disc-r4}\\
$P$&$\Delta_P$&$\mathbf{T}^4$ entry $X_P$&$|G_{\mathrm{d}}\cdot P|$\\ \hline
\endfirsthead
$P$&$\Delta_P$&$\mathbf{T}^4$ entry $X_P$&$|G_{\mathrm{d}}\cdot P|$\\ \hline
\endhead
$13|2|45|6$ & $\delta_{ik}\delta_{lm}$ & $\begin{aligned}&-\frac{3}{4}\widehat{d}_A^{wxyz}\{\mathbf{T}_{i}^{w},\mathbf{T}_{j}^{x},\mathbf{T}_{l}^{y},\mathbf{T}_{n}^{z}\}\\[-0.15em]&{}+3C_A\mathbf{Q}_{ijln}-\frac{3C_A}{2}\mathbf{Q}_{iljn}\\[-0.15em]&{}-\frac{15C_A^2}{2(N_A+2)}\Big(\{\mathbf{D}_{ij},\mathbf{D}_{ln}\}+\{\mathbf{D}_{il},\mathbf{D}_{jn}\}+\{\mathbf{D}_{in},\mathbf{D}_{jl}\}\Big)\end{aligned}$ & 4\\[4pt]
$13|25|4|6$ & $\delta_{ik}\delta_{jm}$ & $\begin{aligned}&\frac{3}{4}\widehat{d}_A^{wxyz}\{\mathbf{T}_{i}^{w},\mathbf{T}_{j}^{x},\mathbf{T}_{l}^{y},\mathbf{T}_{n}^{z}\}\\[-0.15em]&{}+\frac{3C_A}{2}\mathbf{Q}_{ijln}-3C_A\mathbf{Q}_{iljn}\\[-0.15em]&{}+\frac{15C_A^2}{2(N_A+2)}\Big(\{\mathbf{D}_{ij},\mathbf{D}_{ln}\}+\{\mathbf{D}_{il},\mathbf{D}_{jn}\}+\{\mathbf{D}_{in},\mathbf{D}_{jl}\}\Big)\end{aligned}$ & 8\\[4pt]
$134|2|5|6$ & $\delta_{ik}\delta_{il}$ & $-\frac{9C_A}{2}\mathbf{Q}_{ijmn}$ & 4\\[2pt]
$135|2|4|6$ & $\delta_{ik}\delta_{im}$ & $-\frac{9C_A}{2}\big(\mathbf{Q}_{ijln}-\mathbf{Q}_{iljn}\big)$ & 8\\[2pt]
$14|2|35|6$ & $\delta_{il}\delta_{km}$ & $9C_A^2\{\mathbf{D}_{ij},\mathbf{D}_{kn}\}$ & 4\\[2pt]
$14|25|3|6$ & $\delta_{il}\delta_{jm}$ & $9C_A\mathbf{Q}_{ijkn}$ & 8\\[2pt]
$15|2|34|6$ & $\delta_{im}\delta_{kl}$ & $\begin{aligned}&\frac{3}{2}\widehat{d}_A^{wxyz}\{\mathbf{T}_{i}^{w},\mathbf{T}_{j}^{x},\mathbf{T}_{k}^{y},\mathbf{T}_{n}^{z}\}\\[-0.15em]&{}-6C_A\mathbf{Q}_{ijkn}+3C_A\mathbf{Q}_{ikjn}\\[-0.15em]&{}+\frac{15C_A^2}{N_A+2}\Big(\{\mathbf{D}_{ij},\mathbf{D}_{kn}\}+\{\mathbf{D}_{ik},\mathbf{D}_{jn}\}+\{\mathbf{D}_{in},\mathbf{D}_{jk}\}\Big)\end{aligned}$ & 4\\[4pt]
\hline
\end{longtable}

\begin{longtable}{>{\centering\arraybackslash}p{18mm}>{\raggedright\arraybackslash}p{36mm}>{\raggedright\arraybackslash}p{85mm}>{\centering\arraybackslash}p{12mm}}
\caption{$\mathbf{T}^2$ layer of the disconnected $f\mathbf T\mathbf T\mathbf T\otimes f\mathbf T\mathbf T\mathbf T$ identity,~\eqref{eq-quartic-f3-f3-disconnected}: orbit representatives under $G_{\mathrm{d}}$ for the sum~\eqref{eq-quartic-table-sum}.}\label{tab-quartic-f3f3disc-r2}\\
$P$&$\Delta_P$&$\mathbf{T}^2$ entry $X_P$&$|G_{\mathrm{d}}\cdot P|$\\ \hline
\endfirsthead
$P$&$\Delta_P$&$\mathbf{T}^2$ entry $X_P$&$|G_{\mathrm{d}}\cdot P|$\\ \hline
\endhead
$1345|26$ & $\delta_{ik}\delta_{il}\delta_{im}\delta_{jn}$ & $C_A^3\left(\dfrac{39}{4}+\dfrac{15}{2(N_A+2)}\right)\mathbf{D}_{ij}$ & 4\\[2pt]
$135|246$ & $\delta_{ik}\delta_{im}\delta_{jl}\delta_{jn}$ & $-C_A^3\left(\dfrac{15}{2}+\dfrac{15}{2(N_A+2)}\right)\mathbf{D}_{ij}$ & 4\\[2pt]
\hline
\end{longtable}
\endgroup

\clearpage
\subsection{Proof of the \texorpdfstring{$K_{3,3}$}{K33} lemma}
\label{app-quartic-D9}
All three statements of lemma~\ref{lem-k33} follow from the antisymmetry of the structure constants alone. In each case, renaming the summed indices maps the contraction to its negative, so it vanishes. For the first contraction in~\eqref{eq-quartic-k33-cut}, rename $a\leftrightarrow c_1$, $c_2\leftrightarrow d$ and $c\leftrightarrow c_3$, leaving $b$, $c_4$ and the free indices $e,h$ unchanged:
\begin{align}
f^{abc_1}f^{c_1cc_2}f^{c_2de}f^{adc_3}f^{c_3cc_4}f^{c_4bh}
&=f^{c_1ba}f^{ac_3d}f^{dc_2e}f^{c_1c_2c}f^{cc_3c_4}f^{c_4bh}
\nonumber\\*
&=(-f^{abc_1})(-f^{adc_3})(-f^{c_2de})(-f^{c_1cc_2})(-f^{c_3cc_4})f^{c_4bh},
\label{eq-quartic-D9-K33-rename}
\end{align}
where the second equality uses the antisymmetry once in each of the first five factors, $f^{c_1ba}=-f^{abc_1}$, $f^{ac_3d}=-f^{adc_3}$, $f^{dc_2e}=-f^{c_2de}$, $f^{c_1c_2c}=-f^{c_1cc_2}$ and $f^{cc_3c_4}=-f^{c_3cc_4}$. The right-hand side is thus $(-1)^5$ times the original product with its second and fourth factors interchanged. The renaming exchanges these two structure constants; it is an automorphism of the graph that reverses the cyclic orientation at an odd number of vertices, so the contraction equals minus itself and vanishes. For the second contraction in~\eqref{eq-quartic-k33-cut}, rename $b\leftrightarrow c_1$, $c_2\leftrightarrow d$ and $c\leftrightarrow c_3$, leaving the free indices $a,e,h$ unchanged:
\begin{align}
f^{abc_1}f^{c_1cc_2}f^{c_2de}f^{bdc_3}f^{c_3ch}
&=f^{ac_1b}f^{bc_3d}f^{dc_2e}f^{c_1c_2c}f^{cc_3h}
\nonumber\\*
&=(-f^{abc_1})(-f^{bdc_3})(-f^{c_2de})(-f^{c_1cc_2})(-f^{c_3ch}),
\label{eq-quartic-D9-K33-cut-rename}
\end{align}
which again gives five sign changes. The tensor therefore vanishes identically. For the trace we use~\eqref{eq-quartic-D1-adjoint-traces},
\begin{align}
\operatorname{Tr}_A\big(F_A^aF_A^bF_A^cF_A^aF_A^bF_A^c\big)
=(-i)^6f^{axy}f^{byz}f^{czw}f^{awc_4}f^{bc_4c_3}f^{cc_3x}
=-f^{axy}f^{byz}f^{czw}f^{awc_4}f^{bc_4c_3}f^{cc_3x},
\label{eq-quartic-D9-K33-trace-f}
\end{align}
and rename $a\leftrightarrow x$, $c\leftrightarrow w$ and $c_3\leftrightarrow c_4$:
\begin{align}
f^{axy}f^{byz}f^{czw}f^{awc_4}f^{bc_4c_3}f^{cc_3x}
&=f^{xay}f^{byz}f^{wzc}f^{xcc_3}f^{bc_3c_4}f^{wc_4a}
\nonumber\\*
&=(-f^{axy})f^{byz}(-f^{czw})f^{cc_3x}(-f^{bc_4c_3})f^{awc_4},
\label{eq-quartic-D9-K33-trace-rename}
\end{align}
since $f^{xcc_3}=f^{cc_3x}$ and $f^{wc_4a}=f^{awc_4}$ are cyclic rearrangements. The three sign changes force the trace to vanish.

The three contractions correspond to the complete bipartite graph $K_{3,3}$ (a hexagon with its three long diagonals) and two cuts of this graph. Equation~\eqref{eq-quartic-k33-trace} is that graph closed. The first contraction in~\eqref{eq-quartic-k33-cut} is the same graph with one long diagonal cut open into the two legs $e$ and $h$. Its summed indices $c_1,c_2,d,c_3,c_4,b$ form the cycle, $a$ and $c$ join two of the three pairs of opposite vertices, and the free indices sit on the third and sixth vertices. The second contraction is $K_{3,3}$ with one vertex removed.

The renamings above are automorphisms of these graphs that fix the free indices pointwise, and the argument uses only the total antisymmetry of $f$, as the lemma states. Fixing each free index separately is essential. An automorphism that reverses the cyclic order at an odd number of vertices but permutes the legs gives only the antisymmetry of the contraction under that permutation of its free indices, not its vanishing. The planar counterpart of the second contraction in~\eqref{eq-quartic-k33-cut}, the triangular prism with one vertex removed, is an example: its only orientation-reversing automorphism exchanges two of its three legs, and its value is
\begin{align}
f^{abp}f^{bcq}f^{cae}\,f^{phx}f^{qkx}=\tfrac{C_A^2}{4}\,f^{ehk}\neq0 .
\label{eq-quartic-D9-prism-cut}
\end{align}

For orientations of trivalent graphs, see corollary~1 in~\cite{Conant:2003}. The three-point cut, the second contraction in~\eqref{eq-quartic-k33-cut}, is the left-hand graph of~(6.59) in~\cite{Cvitanovic:2008}. Equations~(A.5)--(A.7) in~\cite{Alvarez:1991} express the same cancellation in terms of fundamental traces.

\clearpage
\section{Adjoint hard partons: quadrupole eigenvalues and the cubic invariant}\label{app-adjoint-partons}
Two computations for adjoint partons support \S\,\ref{sec-B6}: the eigenvalues of $\mathbf{Q}_{1213}$ on the color singlets of three adjoint partons (\S\,\ref{app-c4-coincident-quadrupole}), and the action of the cubic invariant $d^{abc}\mathbf{T}_1^a\mathbf{T}_1^b\mathbf{T}_2^c$ on the two adjoint channels of $A\otimes A$ (\S\,\ref{B6-double}).

\subsection{Trace--Fierz evaluation of \texorpdfstring{$\mathbf{Q}_{1213}$}{Q1213}}
\label{app-singlet-trace-count}
For $N_c\geq3$ we evaluate $\mathbf{Q}_{1213}$ on the singlets $|f\rangle$ and $|d\rangle$ of \S\,\ref{app-c4-coincident-quadrupole}. We use $f^{abc}=-2i\operatorname{Tr}_F([t^a,t^b]t^c)$ and the fundamental trace formula for $d^{abc}$ in \S\,\ref{sec-color-algebra}. To contract the internal adjoint indices we apply the completeness relation
\begin{align}
\sum_a(t^a)_{\alpha\beta}(t^a)_{\gamma\delta}
=\frac{1}{2}\left(\delta_{\alpha\delta}\delta_{\beta\gamma}-\frac{1}{N_c}\delta_{\alpha\beta}\delta_{\gamma\delta}\right).
\label{eq-c4-singlet-fierz}
\end{align}
With the $N_c\times N_c$ matrix units $\mathsf{e}_{\alpha\beta}$, $(\mathsf{e}_{\alpha\beta})_{\gamma\delta}=\delta_{\alpha\gamma}\delta_{\beta\delta}$, choose the traceless matrices $X=\mathsf{e}_{12}$, $Y=\mathsf{e}_{23}$ and $Z=\mathsf{e}_{31}$ and contract the external indices with $x^a=2\operatorname{Tr}_F(Xt^a)$, $y^a=2\operatorname{Tr}_F(Yt^a)$ and $z^a=2\operatorname{Tr}_F(Zt^a)$. The two singlet tensors give nonzero contractions:
\begin{align}
f^{abc}x^ay^bz^c=-2i,
\qquad d^{abc}x^ay^bz^c=2,
\label{eq-c4-singlet-test-component}
\end{align}
so this single component fixes each eigenvalue.

Each term in~\eqref{eq-c4-singlet-component-certificate} contains six structure constants and nine internal adjoint sums. Expand each $f$ as a difference of traces and the final $f$ or $d$ as the difference or sum of $\operatorname{Tr}_F(t^{c_1}t^{c_2}t^{c_3})$ and $\operatorname{Tr}_F(t^{c_2}t^{c_1}t^{c_3})$. The $-1/N_c$ completeness term inserts the identity at a structure-constant vertex and cancels when its two orientations are recombined, so each internal edge contributes only $\delta_{\alpha\delta}\delta_{\beta\gamma}/2$. Dividing by the corresponding singlet component in~\eqref{eq-c4-singlet-test-component} gives the common factor $(-2i)^6/2^9=-1/8$.

For each ordering of the two generators on the first parton, the $2^6$ orientations of the six commutator traces give the counts below. The sign of an orientation is the product of the six signs in those commutator traces, before the final symmetric or antisymmetric combination is imposed. The multiplication rule $\mathsf{e}_{\alpha\beta}\mathsf{e}_{\gamma\delta}=\delta_{\beta\gamma}\mathsf{e}_{\alpha\delta}$ eliminates all omitted orientations, and each surviving orientation has one free fundamental index loop and contributes $N_c$.
\begin{center}
\begin{tabular}{l r r l}
\hline
Final trace & Positive orientations & Negative orientations & Signed sum\\
\hline
$\operatorname{Tr}_F(t^{c_1}t^{c_2}t^{c_3})$ & $10$ & $4$ & $6N_c$\\
$\operatorname{Tr}_F(t^{c_2}t^{c_1}t^{c_3})$ & $0$ & $6$ & $-6N_c$\\
\hline
\end{tabular}
\end{center}
In the first term, number the six vertices $1,\ldots,6$ in the order $(abe)$, $(ecd)$, $(axc_4)$, $(cc_4c_1)$, $(dyc_2)$, $(bzc_3)$. Reversing the first two entries of a vertex selects its negative trace, so that an orientation in which $n$ vertices are reversed carries the sign $(-1)^n$. For example, reversing vertices $4$ and $6$ gives one of the ten positive orientations in the first row. Reversing vertex $4$ alone gives one of the six negative orientations in the second row. Joining the nine internal pairs by~\eqref{eq-c4-singlet-fierz} gives the entries in the table. Interchanging $a$ and $c$ in the two vertices adjacent to $x$ gives the same counts for the second term.

\subsection{The cubic invariant on \texorpdfstring{$A\otimes A$}{A x A}}
\label{app-cubic-invariant}
The cubic invariant $\mathbf{G}_{112}=d^{abc}\mathbf{T}_1^a\mathbf{T}_1^b\mathbf{T}_2^c$ mixes the two adjoint channels $A_s$ and $A_a$ in~\eqref{eq-literature-adjoint-dipole-obstruction}. For $N_c\geq3$ the tensors $d^{mnk}$ and $f^{mnk}$ define the two embeddings of the adjoint into $A\otimes A$. At fixed $k$ they give unnormalized basis vectors in $A_s$ and $A_a$, respectively. Direct contraction yields
\begin{align}
\mathbf{G}_{112}\, d&=-\frac{i(N_c^2-4)}{4}f,
\qquad \mathbf{G}_{112}\, f=\frac{iN_c^2}{4}d,
\nonumber\\*
\left.\mathbf{G}_{112}\right|_{A_s\oplus A_a}
&=\frac{N_c\sqrt{N_c^2-4}}{4}
\begin{pmatrix}0&i\\-i&0\end{pmatrix}\otimes\mathbf{1}_A,
\label{eq-literature-adjoint-cubic-splitter}
\end{align}
where the matrix is written in the normalized basis ordered as $(d,f)$. The coefficients follow from the three contractions
\begin{align}
d^{abc}(F_A^aF_A^b)_{mn}&=\frac{N_c}{2}d^{cmn},\nonumber\\*
d^{cmc_1}f^{cnc_2}d^{c_1c_2k}&=\frac{N_c^2-4}{2N_c}f^{mnk},
\qquad
d^{cmc_1}f^{cnc_2}f^{c_1c_2k}=-\frac{N_c}{2}d^{mnk}.
\label{eq-literature-cubic-contractions}
\end{align}
After relabeling the indices, the contractions agree with equations~(2.16) and~(2.17) in~\cite{Macfarlane:1968} for the same normalization of $f^{abc}$ and $d^{abc}$. With $f^{mnk}f^{mnl}=N_c\delta^{kl}$ and $d^{mnk}d^{mnl}=(N_c^2-4)\delta^{kl}/N_c$, the normalized embeddings give~\eqref{eq-literature-adjoint-cubic-splitter}, whose eigenvalues are $\pm N_c\sqrt{N_c^2-4}/4$.

\section{Notation}\label{app-notation}
Table~\ref{tab-symbols} lists notation shared by several sections. Symbols local to a proof are defined there.

\begingroup
\footnotesize
\renewcommand{\arraystretch}{1.25}
\setlength{\tabcolsep}{2.5pt}
\begin{longtable}{>{\raggedright\arraybackslash}p{33mm}>{\raggedright\arraybackslash}p{98mm}>{\raggedright\arraybackslash}p{23mm}}
\caption{Symbols used in more than one section.}
\label{tab-symbols}\\
\hline
Symbol & Meaning & Defined in\\
\hline
\endfirsthead
\hline
Symbol & Meaning & Defined in\\
\hline
\endhead
$n$, $m$ & numbers of hard partons and of soft gluons & \S\,\ref{sec-B2}; \S\,\ref{sec-B1}\\
$\delta_{ij}$ & Kronecker delta of hard labels: one for the same parton & \S\,\ref{sec-B2}\\
$\mathbf{T}_i^a$ & color charge of the hard parton $i$ & \eqref{def-color-algebra}\\
$f^{abc}$; $t^a$, $F_A^a$ & structure constants; fundamental and adjoint generators & \eqref{def-color-algebra}; \S\,\ref{sec-B2}\\
$d^{abc}$ & totally symmetric invariant tensor $2\operatorname{Tr}_F(\{t^a,t^b\}t^c)$ & \S\,\ref{sec-B2}\\
$N_c$, $N_A$ & number of colors; $N_c^2-1$ & \S\,\ref{sec-B2}\\
$C_i$, $C_A$, $C_F$ & quadratic Casimirs of the parton $i$, of the adjoint and of the fundamental representation & \eqref{def-casimir}; \S\,\ref{sec-B2}\\
$R$; $T_R^a$, $N_R$, $C_R$ & representation; its generators, dimension and quadratic Casimir & \S\S\,\ref{sec-B2}, \ref{sec-literature-quartic-invariants}\\
$\operatorname{Sym}(A_1,\ldots,A_k)$ & symmetrized product, normalized by $1/k!$ & \eqref{eq-pbw-sym}\\
$\{A_1,\ldots,A_k\}$ & sum over the $k!$ orderings & \eqref{def-symmetrization}\\
$\mathfrak{S}_A$ & permutations of the set $A$ & \eqref{def-symmetrization}\\
$\mathbf{D}_{ij}$ & dipole $\mathbf{T}_i\cdot\mathbf{T}_j$ & \eqref{def-dipole}\\
$\mathbf{F}_{ijk}$ & tripole $f^{abc}\operatorname{Sym}(\mathbf{T}_i^a,\mathbf{T}_j^b,\mathbf{T}_k^c)$ & \eqref{eq-tripole-dipoles}\\
$\mathbf{Q}_{iklm}$ & quadrupole & \eqref{def-quadrupole}\\
$\mathbf{Q}^{\rm sym}_{iklm}$ & fully symmetrized quadrupole & \eqref{Q-relation}\\
$\mathbf{C}_{iklm}$ & quartic operator $d_A^{abcd}\operatorname{Sym}(\mathbf{T}_i^a,\mathbf{T}_k^b,\mathbf{T}_l^c,\mathbf{T}_m^d)$ & \S\,\ref{sec-literature-quartic-invariants}\\
$d_A^{abcd}$, $\widehat{d}_A^{abcd}$ & fully symmetrized adjoint trace; its primitive part & \eqref{dA-def}, \eqref{eq-quartic-primitive-adjoint}\\
$\delta_3^{abcd}$, $c_A$ & sum of three metric pairings and its subtraction coefficient & \eqref{eq-quartic-primitive-adjoint}\\
$X_4$; $X_4(R)$ & primitive quartic operator of one parton; its eigenvalue on irreducible $R$ & \eqref{eq-quartic-T4-T4-all-equal}; \eqref{eq-quartic-X4-closed}\\
$\mathbf{T}^r$ & charge layer of leading degree $r$ & \S\,\ref{sec-B2}\\
$\llbracket\tau\rrbracket_{l_1\cdots l_r}$ & symmetrized correlation of an invariant tensor $\tau$ & \eqref{sym-correlation}\\
$E$, $\Theta(\sigma)$ & first Eulerian idempotent; its word coefficient & \eqref{eq-pbw-theta}, \eqref{theta-descent}\\
$P$, $|P|$; $\Pi(B)$ & set partition, its number of blocks; set partitions of $B$ & \eqref{eq-pbw-phi}, \eqref{eq-current-log-partitions}\\
$P_r$ & terms with $r$ blocks of the decomposition~\eqref{eq-pbw-phi} & lemma~\ref{lem-reversal}\\
$\overline{E}(B)$, $c_v$ & block factor; its coefficients in fixed-first commutators & \eqref{thetabar-def}, \eqref{cv-explicit}\\
$\mathbf{J}(B)$, $\mathbf{J}_m$ & soft current of the gluons in $B$; of $m$ gluons & \S\,\ref{sec-reduction}\\
$\mathbf{J}_{\rm red}$ & reduced form of the current & \S\,\ref{sec-reduction}\\
$|\mathbf{J}_m|^2$ & squared current & \S\,\ref{sec-reduction}\\
$\mathbf{K}(B)$, $\mathbf{K}_i(B)$ & irreducible kernel of the block $B$; its part on the line $i$ & \eqref{eq-quartic-networks-chain}\\
$w$ & word: an ordering of the labels of a block & \eqref{eq-quartic-networks-chain}\\
$\mathbf{c}_i(w)$, $\varphi^c_w$ & formal color chain of the word $w$; its structure-constant chain & \eqref{eq-quartic-networks-chain}\\
$\widehat\Gamma_i(w)$ & reduced open chain coefficient & \eqref{eq-quartic-networks-chain}\\
$\pi$ & partition of the soft gluons into blocks; coincidence pattern & \S\S\,\ref{sec-reduction}, \ref{sec-B2}\\
$t=w^{(1)}|\cdots|w^{(k)}$; $t\times t'$ & term of the current; pairing of two terms & \S\S\,\ref{sec-reduction}, \ref{sec-quartic-networks}\\
$H_{tt'}$ & kinematic monomial of a pair of terms & \eqref{B3-term}\\
$\mathbf{W}(B)$, $\mathbf{W}_m$ & connected correlation of the gluons in $B$; of $m$ gluons & \S\,\ref{B3-connected}\\
$\mu$ & M\"obius function of the partition lattice & \eqref{eq-quartic-networks-moebius}\\
$\Delta_P$, $X_P$ & product of the Kronecker deltas of the blocks of $P$; row entry & \S\,\ref{sec-quartic-six-eight}\\
$G$; $G_{\rm ch},\ldots,G_{\rm d}$; $\mathcal{X}_{\rm ch},\ldots,\mathcal{X}_{\rm d}$ & relabeling groups; table sums of the lower charge layers & \S\S\,\ref{sec-quartic-six-eight}, \ref{sec-quartic-four-further}\\
$K_{3,3}$ & complete bipartite graph on $3+3$ vertices & \S\,\ref{app-tensors}\\
\hline
\end{longtable}
\endgroup

\newpage
\phantomsection
\addcontentsline{toc}{section}{References}

\providecommand{\href}[2]{#2}\begingroup\raggedright\endgroup

\end{document}